\documentclass[
  aps,
  prx,
  twocolumn,
  superscriptaddress,
  floatfix,
  longbibliography,
]{revtex4-2}

\usepackage{graphicx}
\usepackage{amsmath,amssymb,amsthm}
\usepackage{bm}
\usepackage{braket}
\let\arxivSIbra\bra
\let\arxivSIket\ket
\let\arxivSIbraket\braket
\let\arxivSIRe\Re
\let\arxivSIIm\Im
\usepackage{physics}
\usepackage{booktabs}
\usepackage[colorlinks=true,linkcolor=blue!60!black,citecolor=blue!60!black,
            urlcolor=blue!60!black]{hyperref}
\usepackage[dvipsnames]{xcolor}

\newcommand{\pReach}{40}        %
\newcommand{\pPinHi}{28}        %
\newcommand{\pCiv}{9}           %

\newcommand{\PStar}{0.763166}   %

\newcommand{\NoneSKpin}{205}    %
\newcommand{\NoneeightPin}{1.2\times10^{6}}   %

\makeatletter
\newcommand{\vast}{\bBigg@{3}}
\newcommand{\vVast}{\bBigg@{3.5}}
\newcommand{\Vast}{\bBigg@{4}}
\newcommand{\VAST}{\bBigg@{6}}
\makeatother

\DeclareMathOperator{\He}{He}

\makeatletter
\newtheorem*{rep@theorem}{\rep@title}
\newcommand{\newreptheorem}[2]{%
\newenvironment{rep#1}[1]{%
 \def\rep@title{#2 \ref{##1} (restated)}%
 \begin{rep@theorem}}%
 {\end{rep@theorem}}}
\makeatother

\newtheorem{corollary}{Corollary}
\newtheorem{definition}{Definition}
\newtheorem{lemma}{Lemma}

\newtheorem{proposition}{Proposition}
\newtheorem{remark}{Remark}

\newreptheorem{lemma}{Lemma}
\newreptheorem{proposition}{Proposition}
\numberwithin{conjecture}{section}
\numberwithin{corollary}{section}
\numberwithin{definition}{section}
\numberwithin{lemma}{section}
\numberwithin{notation}{section}
\numberwithin{proposition}{section}
\numberwithin{remark}{section}
\numberwithin{theorem}{section}
\numberwithin{example}{section}
\numberwithin{question}{section}

\IfFileExists{arxiv/refs.bib}{%
  \graphicspath{{arxiv/figs/}}%
}{%
  \graphicspath{{figs/}}%
}

\usepackage[caption=false]{subfig}
\makeatletter
\let\arxivMainSectionFormat\@sectioncntformat
\let\arxivMainSectionHeading\@hangfrom@section
\newcommand{\supplementarycontents}{%
    \begingroup
        \let\addcontentsline\@gobblethree
        \section*{Contents}%
    \endgroup
  \@starttoc{sitoc}%
}
\makeatother

\begin{document}

\title{Finite-size corrections to the quantum approximate optimization
  algorithm on~arbitrary order spin glasses}

\author{Abid Khan}
\thanks{Equal contribution.}
\affiliation{Global Technology Applied Research, JPMorganChase, New York, NY 10001, USA}
\author{Sami Boulebnane}
\thanks{Equal contribution.}
\affiliation{Global Technology Applied Research, JPMorganChase, New York, NY 10001, USA}
\author{Jeffrey Larson}
\affiliation{Mathematics and Computer Science Division, Argonne National Laboratory, Lemont, IL 60439, USA}
\author{Ruslan Shaydulin}
\affiliation{Global Technology Applied Research, JPMorganChase, New York, NY 10001, USA}
\date{\today}

\begin{abstract}
Spin glasses are a central testbed for understanding the performance of the Quantum Approximate Optimization Algorithm (QAOA).
Recently, a spin-boson mapping made the algorithm's performance computable in the thermodynamic (infinite-size) limit at high depth.
Here we extend this analysis to large but finite system sizes $n$ by expanding the QAOA energy density in powers of $1/n$ to arbitrary order.
This expansion rests on the observation that overlaps of spin configurations between any pair of times in the QAOA evolution concentrate in the thermodynamic limit, with their fluctuations determining the finite-size performance.
Combining the expansion with a matrix product state (MPS) simulation of the spin-boson system, we compute the leading $1/n$ correction for pure $q$-spin models with $2\le q\le8$ through depth $p=\pReach$, corrections up to order $1/n^4$ for the Sherrington--Kirkpatrick (SK) model ($q=2$) through $p=\pCiv$, and the exact finite-size energy density at $p=1$ for any spin glass.
We find that finite-size effects become much stronger at higher spin order than at lower spin order. Statevector simulations up to $n=30$ confirm the corrected predictions for SK, whereas for higher spin orders the leading-order prediction fails already at shallow depths.
In every case we examine, the finite-size energy density is lower than its thermodynamic value even though higher-order coefficients have mixed signs. We conjecture that, at fixed depth and with angles optimized in the thermodynamic limit, finite-size QAOA energy is always below its infinite-size limit.
\end{abstract}

\maketitle

\section{Introduction}
\label{sec:intro}

\begin{figure*}[t]
  \centering
  \includegraphics[width=\textwidth]{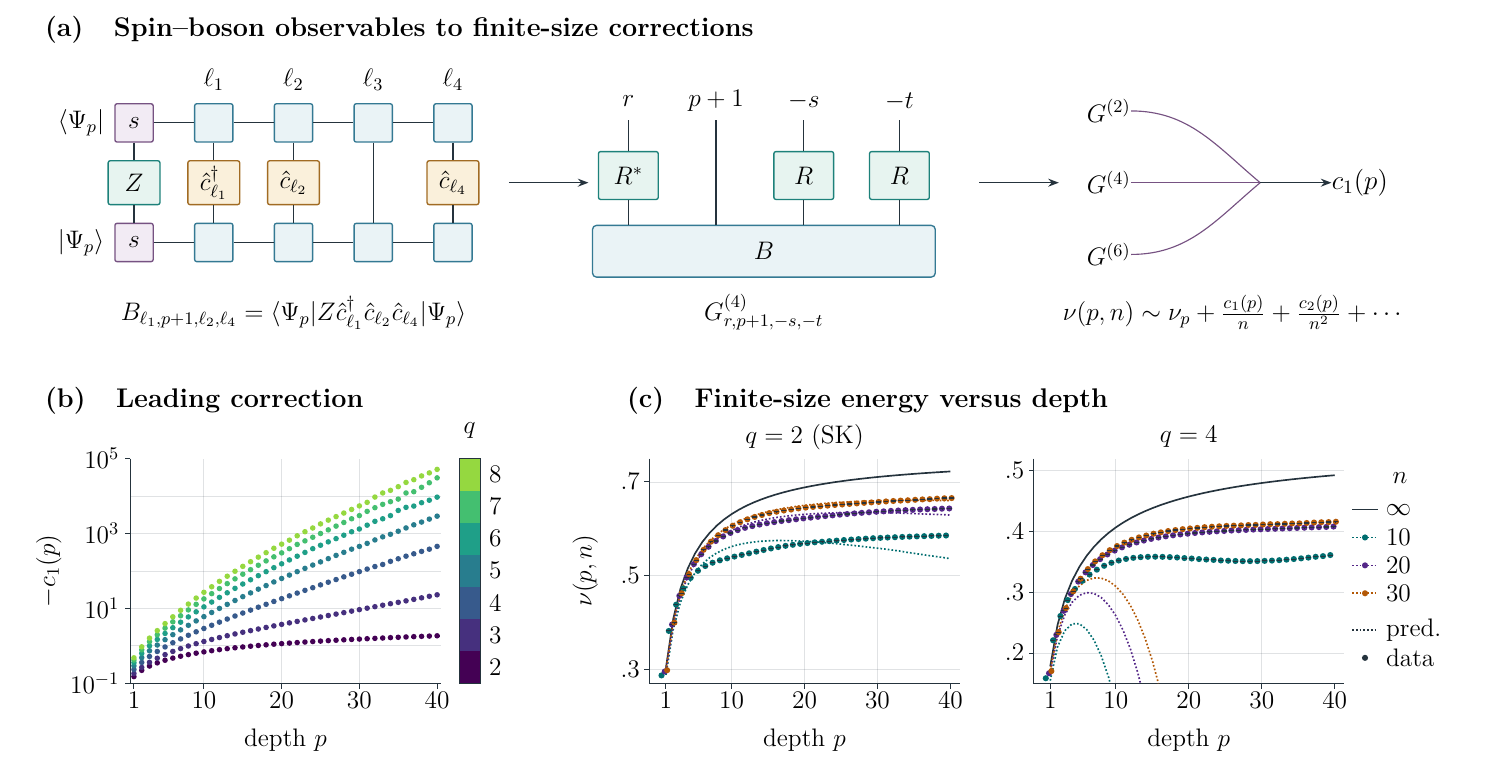}
  \caption{
  \textbf{Spin--boson correlations and the leading finite-size correction.}
    (a) One spin-boson correlation, illustrated with a spin and $p=4$ bosonic modes, is
    transformed on its bosonic indices into a component of $\bm G^{(4)}$.
    The recovered $\bm G^{(2)}$, $\bm G^{(4)}$, and $\bm G^{(6)}$ determine the leading-order
    correction coefficient $c_1(p)$ through the contractions of
    Section~\ref{sec:centered-c1-structure}.
    (b) The leading correction $c_1(p)$ vs. QAOA depth $p$ for $2\le q\le8$ and
    $p=1,\ldots,\pReach$. All computed first-order corrections are negative 
    with magnitude growing with QAOA depth $p$ and more rapidly with spin order $q$. 
    (c) Finite-size energy densities at $n=10,20,30$. Black solid lines show $\nu_p$, 
    the $n\to\infty$ prediction, while the colored dotted lines are the 
    first-order predictions $\nu_p+c_1(p)/n$. The leading correction tracks SK energy densities over a wider
    depth range than the $q=4$ energy densities at the displayed sizes.}
  \label{fig:schematic}
\end{figure*}

Spin glass models have received considerable attention from the statistical mechanics and optimization communities. In the limit of infinitely many spins, they are among the few optimization problems whose optimal value can be computed efficiently~\cite{parisi1979,crisanti2002,schmidt2008thesis,panchenko2014,auffinger2017gs} and for which approximation algorithms have been rigorously analyzed~\cite{montanari2019,alaoui2021optimization,potential_hessian_ascent}. Among quantum algorithms, the Quantum Approximate Optimization Algorithm (QAOA)~\cite{farhi2014qaoa} has recently been studied on such spin glass problems~\cite{farhi2022sk,basso2022qspin,companion_kspin}.
QAOA is particularly appealing from an analytic perspective because, for any fixed number of layers, its performance in the infinite-size limit can be evaluated exactly in finite time~\cite{farhi2022sk,basso2022qspin}. While this time scales exponentially with the number of layers, an efficient approximate evaluation at larger depth has been demonstrated~\cite{boulebnane2026spinboson,companion_kspin}. Moreover, the performance of QAOA on spin glasses connects to its performance on a broad variety of constraint satisfaction problems through a sparse-dense correspondence principle~\cite{random_max_csp_inherit_hardness_spin_glasses}.

A spin glass over $n$ spin variables is defined by a random cost function of the form:
\begin{align}
  &C_n(\bm\sigma)=\sum_{q=1}^{q_{\max}}
    \frac{\varsigma_q}{n^{(q-1)/2}}
    \sum_{i_1,\ldots,i_q=1}^n J^{(q)}_{i_1\cdots i_q}
    \prod_{\ell=1}^q \sigma_{i_\ell},
  \label{eq:cost_function_mixed}\\
  &\bm{\sigma} \in \{\pm1\}^n, \quad J^{(q)}_{i_1\cdots i_q}\sim\mathcal{N}(0,1),\nonumber
\end{align}
where the real coefficients $\varsigma_q$ set the strength of the $q$-body terms and $q_{\max}$ is the largest interaction order. The pure spin glass of order $q$, or $q$-spin model, has $q$-body couplings only:
\begin{align}
    C^{q\mathrm{-spin}}_n\left(\bm{\sigma}\right) & = \frac{1}{\sqrt{q\,n^{q - 1}}}\sum_{i_1, \ldots, i_q = 1}^n J^{(q)}_{i_1\cdots i_q}\sigma_{i_1} \cdots \sigma_{i_q}.
\end{align}
We refer to the energy per spin $C_n\left(\bm{\sigma}\right)/n$ of a configuration $\bm{\sigma} \in \{\pm1\}^n$ as the energy density of this configuration. The optimal energy density of any spin glass model, after Gaussian disorder averaging and taking the thermodynamic limit $n \to \infty$, is given by the Parisi formula~\cite{parisi1979,crisanti2002,schmidt2008thesis,panchenko2014,auffinger2017gs}. For the $2$-spin model, known as the Sherrington--Kirkpatrick (SK) model~\cite{sherrington1975}, the optimal energy density is the Parisi constant $\Pi_2 = \PStar\ldots$. Optimal values $\Pi_q$ for higher-order $q$-spin models are tabulated in Ref.~\cite{marwaha2022kxor}. For the SK model, efficient classical algorithms approach the optimal value to arbitrary additive error~\cite{montanari2019,alaoui2021optimization}, and a similar statement was recently proven for QAOA~\cite{openai2026sk}. For general spin glasses, a broad family of approximation algorithms, including QAOA, can only achieve an energy density bounded away from the optimum. This barrier is known as the algorithmic threshold and results from an intrinsic property of the problem's optimization landscape known as the overlap gap property (OGP)~\cite{gamarnik2021ogp,chen2019suboptimality}.

The study of QAOA at large depth was enabled by a mapping of the QAOA state to a spin-boson system in the thermodynamic limit~\cite{boulebnane2026spinboson,companion_kspin}. Simulating this system with matrix product states (MPS) gave the infinite-size performance of QAOA at depths up to $p = 160$, whereas exact evaluation has time complexity $\mathcal{O}\left(p^24^p\right)$. These thermodynamic-limit results leave open the performance at finite size. There, formulae amenable to numerical evaluation exist only for single-layer QAOA~\cite{ozaeta2022,farhi2022sk,claes2021}. Ref.~\cite{companion_kspin} proves convergence of finite-size energy density to the thermodynamic limit at every fixed depth with explicit but quantitatively loose bounds, which fall short of predicting the leading-order correction.

In this work, we derive an expansion of the energy density in powers of $1/n$, for any fixed depth and schedule. Writing $\nu(p,n)$ for the resulting disorder-averaged
energy density, the expansion reads
\begin{equation}
  \nu(p,n) = \nu_p + \frac{c_1(p)}{n}
  + \frac{c_2(p)}{n^2} + \cdots ,
  \label{eq:expansion-intro}
\end{equation}
where $\nu_p$ is the thermodynamic $(n\to\infty)$ energy density, the dependence on the spin order $q$ is suppressed, and $c_k(p)$ is the $k$-th order correction coefficient. The expansion rests on the path-integral representation of the disorder-averaged energy density, whose weight depends on the spin configurations $\bm\sigma,\bm\tau\in\{\pm1\}^n$ along the QAOA evolution only through their overlaps
\begin{equation}
    R_{\bm\sigma,\bm\tau} := \frac{1}{n}\sum_{i=1}^{n}\sigma_i\tau_i.
\end{equation}
In the thermodynamic limit, these overlaps concentrate on a mean-field solution, and the $1/n$ expansion describes the fluctuations around it. Our formulae express the correction coefficients in terms of correlators of the spin-boson system associated with QAOA by the construction of Ref.~\cite{companion_kspin} (Fig.~\ref{fig:schematic}(a)).

Within this expansion, we study the finite-size corrections in three regimes. Our contribution consists of the theoretical framework for computing these corrections and its large-scale numerical evaluation. On the Aurora exascale supercomputer~\cite{auroraoverview}, we evolved about $10^{3}$ MPS, computed about $10^{10}$ overlaps with them, and contracted over $10^{5}$ tensor networks for the higher-order SK coefficients.

First, we consider the leading-order correction $c_1(p)/n$ for pure $q$-spin models with $2 \leq q \leq 8$ at depths $1 \leq p \leq \pReach$ (Fig.~\ref{fig:schematic}(b)). We find $c_1(p)<0$ for every evaluated schedule, so the first-order prediction $\nu_p+c_1(p)/n$ lies below $\nu_p$. The magnitude $|c_1(p)|$ grows with depth for every spin order, but far more slowly for the SK model than for $q\ge3$. Consequently, the first-order prediction tracks statevector simulations of the SK model up to $p=\pReach$ at sizes as small as $n=30$, whereas for higher spin orders it fails already at shallow depths, where higher-order corrections are needed (Fig.~\ref{fig:schematic}(c)).

Second, we compute the higher-order corrections $c_2(p)/n^2$, $c_3(p)/n^3$, and $c_4(p)/n^4$ for the SK model. Since the cost of computing a correction grows combinatorially with its order, we restrict ourselves to $k\leq4$ and $p\leq \pCiv$. The third- and fourth-order coefficients grow much more sharply with depth than the first two, and all four are negative, so every truncation through fourth order also lies below $\nu_p$. Adding these orders brings the predictions substantially closer to statevector simulations, even at $n=10$.

Third, we consider single-layer QAOA, for which we derive the exact finite-size energy density of any spin glass. Our formula requires $\mathcal{O}(q_{\max}^2)$ arithmetic operations at any size $n$, compared with $\mathcal{O}(n^3q_{\max})$ for direct evaluation of the formula of Ref.~\cite{claes2021}, and yields an explicit procedure to extract individual correction coefficients. At $p=1$, the expansion provably converges, yet for $q\ge3$ the coefficients have mixed signs and large magnitudes, so adding a correction term can worsen the prediction at small $n$.

Overall, the finite-size corrections reveal a clear separation between the SK model and higher-order spin glasses. We speculate that this separation is related to the overlap gap property, which is present in higher-order spin glasses but believed to be absent in the SK model. Finally, in every regime we study, the finite-size energy densities obtained from statevector simulations and from the exact depth-one formula lie below the thermodynamic energy density at angles optimized in the thermodynamic limit. This leads us to conjecture that finite-size QAOA never outperforms its thermodynamic limit (Sec.~\ref{sec:discussion:thermodynamic}).

Section~\ref{sec:finite_size_corrections_derivation_sketch} derives the expansion and describes the numerical methods, Section~\ref{sec:results} presents the results in the three regimes, and Section~\ref{sec:discussion} discusses their implications.

\section{The finite-size expansion}
\label{sec:finite_size_corrections_derivation_sketch}

In this section, we introduce the asymptotic expansion of the QAOA energy density in the infinite-size limit $n \to \infty$. The expansion is enabled by an expression of the disorder-averaged energy density as the partition function of a certain spin model. The effective action defining the partition function is over a number of variables that is constant as size goes to infinity; the constant rank property in turns results from the constant depth of QAOA. Classical statistical mechanics provides rigorous and non-rigorous methods for estimating such partition functions in the thermodynamic limit. This mathematical structure makes QAOA particularly suitable for asymptotic finite-size analysis, unlike generic local algorithms for spin glass problems. The thermodynamic limit of spin-glass QAOA was identified in prior works Refs.~\cite{basso2022qspin,companion_kspin}; the present study promotes the thermodynamic limit calculation into an asymptotic expansion to arbitrary order.

At a high level, coefficients of this asymptotic expansion are obtained as tensor networks in elementary tensors called correlation tensors. A correlation tensor is in turn defined from time autocorrelators of the spin inside a spin-boson system associated to QAOA on the given spin glass problem. Sections~\ref{sec:centered-model} and \ref{sec:qaoa_energy_from_overlaps} introduce the spin path integral representation of QAOA observables. This representation is a starting point of many explicit evaluation formulae for QAOA expectation values~\cite{farhi2022sk,basso2022qspin,basso2022qspin}, and we reframe it in a form suitable for subsequent derivations. Next, Sections~\ref{sec:centered-thermodynamic-reference} and \ref{sec:centered-reference} discuss the thermodynamic limit of QAOA in terms of the mapped spin-boson system, drawing on insights from Ref.~\cite{companion_kspin}, where the approximate spin decoupling established there suggests an intuitive rewriting of the path integral, splitting relevant physical quantities between thermodynamic limit and finite-size fluctuations. Starting from Section~\ref{sec:finite_size_corrections_sketch_quadratic_case}, we focus on the quadratic Sherrington-Kirkpatrick model for simplicity, and we refer to the Supplementary Information for both a heuristic and rigorous reduction of the general case to the quadratic case. For this special spin glass model, Section~\ref{sec:finite_size_corrections_sketch_quadratic_case} sketches the asymptotic expansion of specific quantities, called path integral moments, entering the energy density. The expansion coefficients can be framed as Gaussian integrals, generating tensor networks in spin-boson correlators. Section~\ref{sec:finite_size_corrections_sketch_beyond_quadratic_case} then assembles these moment expansions to obtain an asymptotic expansion of the energy density. For a fixed asymptotic expansion order and given the relevant spin-boson correlators, the evaluation procedure for asymptotic expansion coefficients has complexity polynomial in $p$ (with polynomial degree increasing in the expansion order). However, evaluating spin-boson correlators exactly requires time exponential in $p$. To mitigate the issue, we approximately evaluate these using a Matrix-Product-States simulation of the spin-boson system, allowing extraction of the correlators from $\mathrm{poly}(p)$ expectation values of the simulated spin-boson state; the approach, building on earlier work Ref.~\cite{companion_kspin}, is outlined in Section~\ref{sec:evaluation}, with proofs of formulae deferred to SI. Finally, Section~\ref{sec:p1} focuses on the special case of $p = 1$ QAOA, deriving efficient formulae for both the exact finite-size energy density and all asymptotic expansion coefficients.

\subsection{Spin glass and QAOA}
\label{sec:centered-model}

We use the mixed Gaussian spin-glass cost described in Eq.~\eqref{eq:cost_function_mixed}. 
The couplings $\bm J$ are independent for different $q$ and for different ordered tuples $(i_1,\ldots,i_q)$, including tuples with repeated sites.
For fixed configurations $\bm\sigma,\bm\tau\in\{\pm1\}^n$, the costs
$C_n(\bm\sigma)$ and $C_n(\bm\tau)$ are jointly Gaussian with zero
mean, and their covariance depends only on the overlap of the two
configurations:
\begin{align}
  &\mathbb E_{\bm J}[C_n(\bm\sigma)C_n(\bm\tau)]=n\xi(R_{\bm\sigma,\bm\tau}),
    \label{eq:centered-disorder-covariance}\\
  &R_{\bm\sigma,\bm\tau}:=\frac1n\sum_{i=1}^{n}\sigma_i\tau_i,\qquad
  \xi(x):=\sum_{q=1}^{q_{\max}}\varsigma_q^2x^q,
  \nonumber
\end{align}
where $\mathbb E_{\bm J}$ denotes the average over all couplings $J_{i_1,\ldots,i_q}^{(q)}$.

A depth-$p$ QAOA circuit prepares
\begin{align}
  \ket{\gamma,\beta}
  &= U_p\cdots U_1\ket{\Omega},
  \label{eq:centered-qaoa-state}\\
  U_t= e^{-i\beta_tB}&e^{-i\gamma_t\hat C_n}
  ,\quad
    \ket{\Omega} = \ket{+}^{\otimes n},\nonumber
\end{align}
where $\bm\gamma=(\gamma_1,\ldots,\gamma_p)$ and
$\bm\beta=(\beta_1,\ldots,\beta_p)$ are the cost and mixer angles,
$X_i$ and $Z_i$ are the Pauli operators on qubit $i$, $B=\sum_i X_i$,
and $\hat C_n$ is the diagonal operator with entries $C_n(\bm\sigma)$.
At fixed angles,
we study the disorder-averaged energy density
\begin{align}
  \nu(p,n)&=\frac1n\mathbb E_{\bm J}
    \bra{\gamma,\beta}\hat C_n\ket{\gamma,\beta}
  \label{eq:centered-energy-density}\\
  &=\frac1n\mathbb E_{\bm J}
    \bra{\Omega}U^\dagger_{1}\cdots U^\dagger_{p}\hat{C}_n U_p \cdots U_1\ket{\Omega}
    \label{eq:energy-density-full}
\end{align}
and its infinite-size limit
\begin{equation}
    \nu_p = \lim_{n\to\infty}\nu(p,n).
    \label{eq:nu-p}
\end{equation}
Refs.~\cite{farhi2022sk,basso2022} computed $\nu_p$ for SK, and
Refs.~\cite{basso2022qspin,companion_kspin} for pure and mixed
$q$-spin models. We take the schedules $\bm\gamma,\bm\beta$ that
optimize $\nu_p$ at each depth~\cite{companion_kspin} and keep them
fixed as $n$ varies, although the derivation below holds for any
fixed real angles.

\subsection{An exact path integral representation}
\label{sec:qaoa_energy_from_overlaps}
Inserting computational basis states $\bm{z}^{[t]}$ between the operators 
in Eq.~\eqref{eq:energy-density-full} turns the energy density into a sum over spin
paths, with time slices $t$ labeled by
\begin{equation}
  t\in\mathcal T_p=\{1,\ldots,p+1,-(p+1),\ldots,-1\}.
\end{equation}
Positive labels refer to the bra evolution
$\bra{\Omega}U_1^\dagger\cdots U_p^\dagger$ and negative labels to the
ket evolution $U_p\cdots U_1\ket{\Omega}$, with the slices $\pm(p+1)$
at the end of the circuit. We denote the spin trajectory as a signed matrix
$\bm z=(z_i^{[t]})_{i\in[n],\,t\in\mathcal T_p}$, where $z_i^{[t]}$ is
the value of spin $i$ at slice $t$. Its rows and columns
\begin{equation}
  \bm z_i=\big(z_i^{[t]}\big)_{t\in\mathcal T_p},\qquad
  \bm z^{[t]}=\big(z_i^{[t]}\big)_{i\in[n]}
  \label{eq:spin-path-notation}
\end{equation}
are the trajectory of spin $i$ and the configuration of all spins at
slice $t$, respectively. The path integral weight of the circuit,
\begin{align}
  \mu(\bm z)&:=\braket{\Omega}{\bm z^{[1]}}
    \,\delta_{\bm z^{[p+1]},\bm z^{[-(p+1)]}}
    \braket{\bm z^{[-1]}}{\Omega}
  \nonumber\\
  &\quad\times\prod_{t=1}^p\bra{\bm z^{[t]}}U_t^\dagger\ket{\bm z^{[t+1]}}
    \bra{\bm z^{[-t-1]}}U_t\ket{\bm z^{[-t]}},
  \label{eq:instance-path-weight}
\end{align}
expresses every diagonal observable $O$ of the prepared state as a
weighted sum over trajectories,
\begin{equation}
  \bra{\gamma,\beta}O\ket{\gamma,\beta}
  =\sum_{\bm z}\mu(\bm z)\,O(\bm z^{[p+1]})
  =:\langle O(\bm z^{[p+1]})\rangle_\mu,
  \label{eq:same-time-expectation}
\end{equation}
and the choice $O=1$ gives the normalization $\langle1\rangle_\mu=1$.
Since $\mu$ is complex, these averages are weighted sums rather than
probabilistic expectations. 

For the spin-glass cost, the disorder-averaged weight
$\mu_n:=\mathbb E_{\bm J}\,\mu$ depends on the trajectories only through
 overlaps between spins at different time slices~\cite[Proposition~S2.10]{companion_kspin},
\begin{align}
  \mu_n(\bm z)&=\left[\prod_{i=1}^n f(\bm z_i)\right]\exp\!\left[-\frac n2\sum_{u,v\in\mathcal T_p}
      \Gamma_u\Gamma_v\xi(R_{uv})\right],
  \label{eq:path_integral_weight_cost_contribution}
\end{align}
where the overlap between slices $u$ and $v$ is given by
\begin{equation}
  R_{uv}:=R_{\bm z^{[u]},\bm z^{[v]}}
    =\frac1n\sum_{i=1}^n z_i^{[u]}z_i^{[v]}.
  \label{eq:centered-path-overlap}
\end{equation}
The initial state and the mixers contribute the amplitude
\begin{align}
  f(\bm a)&:=\frac12\delta_{a_{p+1},a_{-(p+1)}}
  \nonumber\\
  &\quad\times\prod_{t=1}^p
    \mel{a_t}{e^{i\beta_tX}}{a_{t+1}}
    \mel{a_{-t-1}}{e^{-i\beta_tX}}{a_{-t}}
  \label{eq:single_qubit_mixer_contribution}
\end{align}
of a single-spin trajectory $\bm a=(a_t)_{t\in\mathcal T_p}$,
and the cost layers contribute through the signed phases
\begin{equation}
  \bm\Gamma=(\gamma_1,\ldots,\gamma_p,1,-1,
               -\gamma_p,\ldots,-\gamma_1)
  \label{eq:centered-signed-phases}
\end{equation}
indexed by $\mathcal T_p$. The disorder-averaged energy density
is~\cite[Proposition~S2.10]{companion_kspin}
\begin{align}
  \nu(p,n)&=i\sum_{s\in\mathcal T_p}\Gamma_s
    \sum_{\bm z}\mu_n(\bm z)\xi(R_{p+1,s})
  \nonumber\\
  &=i\sum_{s\in\mathcal T_p}\Gamma_s
    \langle\xi(R_{p+1,s})\rangle_{\mu_n},
  \label{eq:qaoa_disorder_averaged_energy_density_path_integral}
\end{align}
where 
\begin{align*}
\langle F\rangle_{\mu_n}&:=\sum_{\bm z}\mu_n(\bm z)F(\bm z),\\
\langle1\rangle_{\mu_n}&=1.
\end{align*}
The weight $\mu_n$ depends on the trajectories only through their 
two-time overlaps $R_{u,v}$, as does the function 
$\xi(R_{p+1,s})$. This suggests studying the energy density
at large $n$ through the asymptotic behavior of the overlaps.

\subsection{The thermodynamic limit}
\label{sec:centered-thermodynamic-reference}
As $n\to\infty$, distinct spins decouple under
$\mu_n$~\cite[Proposition~1]{companion_kspin}, and the overlaps
concentrate at the two-time correlations $G_{rs}$ of a single spin.
These solve the fixed-point equation in the matrix $\bm G$ and the
single-spin weight $\mu_{\mathrm{SB}}$,
\begin{align}
  G_{rs}&=\langle a_ra_s\rangle_{\mu_{\mathrm{SB}}},
  \label{eq:g_fixed_point_equation}\\
  \langle F\rangle_{\mu_{\mathrm{SB}}}&:=\sum_{\bm a\in\{\pm1\}^{\mathcal T_p}}
    \mu_{\mathrm{SB}}(\bm a)F(\bm a),
  \nonumber\\
  \mu_{\mathrm{SB}}(\bm a)&:=f(\bm a)\exp\!\left[-\frac 12
    \sum_{u,v\in\mathcal T_p}\Gamma_u\Gamma_v\xi'(G_{uv})a_ua_v\right],
  \label{eq:centered-reference-weight}
\end{align}
where $\bm a$ is the trajectory of a single spin. We call
$\mu_{\mathrm{SB}}$ the spin-boson weight, because it is the path
integral weight of the single spin coupled to bosonic modes in
Section~\ref{sec:evaluation}~\cite[Proposition~S2.6]{companion_kspin},
and like any circuit weight it is normalized,
$\langle1\rangle_{\mu_{\mathrm{SB}}}=1$. 

The fixed-point equation is solved one layer at a
time~\cite{basso2022,basso2022qspin,companion_kspin}. Let
$\mu_{\mathrm{SB}}^{[m]}$ denote the weight of
Eq.~\eqref{eq:centered-reference-weight} for the circuit truncated to
its first $m$ layers, a function of trajectories
$\bm a\in\{\pm1\}^{\mathcal T_m}$ that depends on $\bm G$ only through
its block on $\mathcal T_{m-1}\times\mathcal T_{m-1}$. Starting from
$G_{\pm1,\pm1}=1$, the entries of each further layer follow from
\begin{equation}
  G_{rs}=\langle a_ra_s\rangle_{\mu_{\mathrm{SB}}^{[m]}},\qquad
  \max(|r|,|s|)=m+1,
  \label{eq:g-iteration}
\end{equation}
for $m=1,\ldots,p$, and the resulting matrix solves
Eq.~\eqref{eq:g_fixed_point_equation}.
In terms of $\bm G$, the
infinite-size energy density is~\cite{farhi2022sk,basso2022qspin,companion_kspin}
\begin{equation}
  \nu_p=i\sum_{s\in\mathcal T_p}\Gamma_s\xi(G_{p+1,s}).
  \label{eq:centered-reference-energy}
\end{equation}

\subsection{Overlap fluctuations and the exact energy density}
\label{sec:centered-reference}
Because the spins are approximately decoupled at large $n$, (See ~\cite{companion_kspin} Proposition 1), an overlap $R_{rs}$ behaves like an average of $n$ nearly independent single-spin terms
$z_i^{[r]}z_i^{[s]}$. By analogy with the law of large numbers and the
central limit theorem, $R_{rs}$ approaches $G_{rs}$ with fluctuations of
order $n^{-1/2}$. We therefore decompose the normalized overlaps into
their infinite-size limit and normalized fluctuations,
\begin{equation}
  R_{rs}=G_{rs}+\frac1{\sqrt n}\delta R_{rs},
  \label{eq:centered-overlap-definition}
\end{equation}
Since $\xi$ is a polynomial of degree $q_{\max}$, its Taylor expansion
about $G_{p+1,s}$ terminates,
\begin{align}
  \xi(R_{p+1,s})&=\sum_{j=0}^{q_{\max}}\frac{n^{-j/2}}{j!}
    \xi^{(j)}(G_{p+1,s})(\delta R_{p+1,s})^j.
  \label{eq:centered-overlap-taylor}
\end{align}

Expanding every overlap in the exponent of
Eq.~\eqref{eq:path_integral_weight_cost_contribution} in the same way,
the full weight factorizes into the spin-boson weight $\mu_{\mathrm{SB},n}$
and a non-spin boson part $\mu_{\mathrm{NSB},n}$:
\begin{align}
  \mu_n(\bm z)&=\mu_{\mathrm{SB},n}(\bm z)\,\mu_{\mathrm{NSB},n}(\bm z),
\label{eq:full_path_integral_measure_spin_boson_non_spin_boson_decomposition}
\\
  \mu_{\mathrm{NSB},n}(\bm z)&:=\exp\!\Bigg[-\frac12
    \sum_{m=2}^{q_{\max}}\frac{n^{1-m/2}}{m!}
  \nonumber\\
  &\hspace{4em}\times\sum_{u,v\in\mathcal T_p}\Gamma_u\Gamma_v
    \xi^{(m)}(G_{uv})(\delta R_{uv})^m\Bigg].
\end{align}
The spins are independent under $\mu_{\mathrm{SB},n}$, and the
non-spin-boson part $\mu_{\mathrm{NSB},n}$ couples them through powers
$m\ge2$ of the overlap fluctuations $\delta R_{uv}$.

Inserting Eqs.~\eqref{eq:centered-overlap-taylor} and ~\eqref{eq:full_path_integral_measure_spin_boson_non_spin_boson_decomposition} into
Eq.~\eqref{eq:qaoa_disorder_averaged_energy_density_path_integral}
gives
\begin{align}
  \nu(p,n)&=i\sum_{s\in\mathcal T_p}\Gamma_s
    \sum_{j=0}^{q_{\max}}\frac{n^{-j/2}}{j!}\xi^{(j)}(G_{p+1,s})
    \langle(\delta R_{p+1,s})^j\rangle_{\mu_n}.
  \label{eq:centered-energy-overlap-expansion}
\end{align}
The term $j=0$ equals $\nu_p$, and
expanding the moments $\langle(\delta R_{p+1,s})^j\rangle_{\mu_n}$ with
$j\ge1$ in powers of $n^{-1/2}$ gives the finite-size corrections.

\subsection{Gaussian reduction for the SK model}
\label{sec:finite_size_corrections_sketch_quadratic_case}
In this subsection, we derive an exact integral representation of the
moments $\langle(\delta R_{p+1,s})^j\rangle_{\mu_n}$ for the SK model,
where $\xi(x)=x^2/2$ and the energy density involves only the first two
moments. This representation enables an asymptotic expansion of the
moments to any order, with coefficients computable as Gaussian
integrals. For SK, the non-spin-boson part $\mu_{\mathrm{NSB},n}$ is
the exponential of a quadratic form in the overlap fluctuations, which
the Hubbard--Stratonovich identity
\begin{equation*}
  e^{y^2/2}=\mathbb E_{X\sim\mathcal N(0,1)}\,e^{yX}
\end{equation*}
linearizes by introducing an auxiliary Gaussian field that couples to
each spin separately. The moments then become Gaussian averages of a
power of a single-spin generating function, which we expand in
cumulants. For higher-order and mixed models, the SI expands the
additional terms with $m\ge3$ about this quadratic problem.

\subsubsection{Auxiliary Gaussian representation}

We label ordered pairs of slices by
$\alpha=(u,v)\in\mathcal A_p=\mathcal T_p\times\mathcal T_p$ and
define the pair weights $\mathcal G_{uv}$, the pair observables
$L_{\alpha,\bm a}$ of a single-spin trajectory $\bm a$, and the
weighted fluctuations $y_\alpha$,
\begin{align}
  \mathcal G_{uv}&=\sqrt{-\tfrac12\Gamma_u\Gamma_v},
  \nonumber\\
  L_{\alpha,\bm a}&=\mathcal G_{uv}a_ua_v,
  \qquad y_\alpha=\mathcal G_{uv}\delta R_{uv},
  \label{eq:centered-pair-weights}
\end{align}
where, for $x<0$, we define $\sqrt{x}:=i\sqrt{-x}$. We further write
$\mathcal G_\alpha:=\mathcal G_{uv}$ and $G_\alpha:=G_{uv}$ for
$\alpha=(u,v)$. Because
$\Gamma_{p+1}=1$, the measured overlaps have the nonzero weights
$\mathcal G_{p+1,s}^{\,2}=-\Gamma_s/2$. Let
$\bm\chi=(\chi_\alpha)_{\alpha\in\mathcal A_p}$ be independent
standard real Gaussian variables, with average
\begin{equation}
  \mathbb E_I[F]:=\int_{\mathbb R^{\mathcal A_p}}
    \frac{\mathrm d\bm\chi\,e^{-\bm\chi^{\mathsf T}\bm\chi/2}}
    {(2\pi)^{|\mathcal A_p|/2}}\,F(\bm\chi),
  \label{eq:centered-standard-gaussian}
\end{equation}
where the subscript refers to the identity covariance. For SK, each
moment becomes
\begin{align}
  \langle(\delta R_{p+1,s})^j\rangle_{\mu_n}
    &=\frac{1}{\mathcal G_{p+1,s}^{\,j}}\langle y_{p+1,s}^{\,j}\,
    e^{\bm y^{\mathsf T}\bm y/2}\rangle_{\mu_{\mathrm{SB},n}}
  \nonumber\\
    &=\frac1{\mathcal G_{p+1,s}^{\,j}}\mathbb E_I\Big[
      \He_j(\chi_{p+1,s})
      \langle e^{\bm\chi^{\mathsf T}\bm y}\rangle_{\mu_{\mathrm{SB},n}}\Big],
  \label{eq:centered-sk-auxiliary-moment}
\end{align}
where in the second equality we apply, inside the finite sum over
trajectories, the identity
\begin{equation*}
y_\alpha^{\,j}e^{\bm y^{\mathsf T}\bm y/2}
=
  \mathbb E_I\big[\He_j(\chi_\alpha)e^{\bm\chi^{\mathsf T}\bm y}\big],
\end{equation*}
which holds for any complex $\bm y$ with the probabilists' Hermite
polynomials
$\He_j(x)=(-1)^je^{x^2/2}\frac{\mathrm d^j}{\mathrm dx^j}e^{-x^2/2}$.

Since $\delta R_{uv}=\sqrt n(R_{uv}-G_{uv})$, the weighted
fluctuations are sums of single-spin terms,
\begin{equation}
  y_{\alpha}=\frac1{\sqrt n}\sum_{i=1}^n
    \big(L_{\alpha,\bm z_i}-\mathcal G_{\alpha} G_{\alpha}\big),\\
  \label{eq:centered-y-single-spin}
\end{equation}
so that at fixed $\bm\chi$ the inner sum over trajectories factorizes over
spins:
\begin{align}
    \langle e^{\bm\chi^{\mathsf T}\bm y}\rangle_{\mu_{\mathrm{SB},n}}
    &=\left\langle\exp \left[\frac1{\sqrt n}\sum_{i,\alpha} 
    \chi_\alpha
    \big(L_{\alpha,\bm z_i}- \mathcal G_{\alpha}G_{\alpha}\big)
    \right]
    \right\rangle_{\mu_{\mathrm{SB},n}}
    \nonumber
    \\
    &= \left\langle\exp \left[\frac1{\sqrt n}\sum_{\alpha} 
    \chi_\alpha
    \big(L_{\alpha,\bm a}- \mathcal G_{\alpha}G_{\alpha}\big)
    \right]\right\rangle_{\mu_{\mathrm{SB}}}^n
    \nonumber
    \\
    &=\phi\big(n^{-1/2}\bm\chi\big)^n,
    \label{eq:centered-sk-single-spin-factor}
\end{align}
where we define the single-spin generating function of the pair
observables
\begin{align}
  \phi(\bm\zeta)
    &:=\Big\langle\exp\Big[\sum_\alpha\zeta_\alpha
      \big(L_{\alpha,\bm a}-\mathcal G_\alpha G_\alpha\big)\Big]
      \Big\rangle_{\mu_{\mathrm{SB}}}.
      \label{eq:phi-zeta}
\end{align}
The moments then take the exact form
\begin{equation}
  \langle(\delta R_{p+1,s})^j\rangle_{\mu_n}
    =\frac1{\mathcal G_{p+1,s}^{\,j}}\mathbb E_I\Big[
      \He_j(\chi_{p+1,s})\,\phi\big(n^{-1/2}\bm\chi\big)^n\Big].
  \label{eq:centered-sk-moment-phi}
\end{equation}
The normalization $\langle1\rangle_{\mu_{\mathrm{SB}}}=1$ gives
$\phi(\bm0)=1$, and the fixed-point equation gives
$\nabla\phi(\bm0)=\bm0$, so the logarithm of $\phi$ starts at second
order in $\bm\zeta$.

\subsubsection{Single-spin cumulants and overlap moments}

Eq.~\eqref{eq:centered-sk-moment-phi} reduces a moment
$\langle(\delta R_{p+1,s})^j\rangle_{\mu_n}$ under the full weight to a
Gaussian average of the factorized generating function
$\phi(n^{-1/2}\bm\chi)^n$. We now expand Eq.~\eqref{eq:phi-zeta} 
asymptotically as $n\to\infty$, which is
conveniently done through the Taylor expansion of $\ln\phi$,
\begin{equation}
  \ln\phi(\bm\zeta)=\sum_{m\ge2}\frac1{m!}
    \sum_{\alpha_1,\ldots,\alpha_m}
    C^{(m,\mathrm{conn})}_{\alpha_1\cdots\alpha_m}
    \zeta_{\alpha_1}\cdots\zeta_{\alpha_m},
  \label{eq:centered-connected-tensors}
\end{equation}
whose coefficients $\bm C^{(m,\mathrm{conn})}$ are the joint cumulants of
the pair observables under $\mu_{\mathrm{SB}}$. Substituting
$\bm\zeta=n^{-1/2}\bm\chi$, and writing $\mathcal U_m$ for the
cumulants contracted with the Gaussian field, we obtain
\begin{align}
  &n\ln\phi\left(\frac{\bm\chi}{\sqrt{n}}\right)
    =\frac12\bm\chi^{\mathsf T}\bm C^{(2,\mathrm{conn})}\bm\chi
+\sum_{m\ge3}\frac{\mathcal U_m(\bm\chi)}{n^{m/2-1}},
  \label{eq:centered-sk-cumulant-expansion}\\
  &\mathcal U_m(\bm\chi):=\frac1{m!}
    \sum_{\alpha_1,\ldots,\alpha_m}
    C^{(m,\mathrm{conn})}_{\alpha_1\cdots\alpha_m}
    \chi_{\alpha_1}\cdots\chi_{\alpha_m}.
  \label{eq:centered-sk-cumulant-vertex}
\end{align}
The term with $m=2$ is independent of $n$, while the terms with
$m\ge3$ are suppressed by the factors $1/n^{m/2-1}$.

The cumulants $\bm C^{(m,\mathrm{conn})}$ 
follow from the single-spin correlations
\begin{equation}
  G^{(d)}_{t_1\cdots t_d}
    :=\langle a_{t_1}\cdots a_{t_d}\rangle_{\mu_{\mathrm{SB}}},
  \qquad G^{(2)}_{t_{1}t_{2}}\equiv G_{t_1 t_2},
  \label{eq:higher_order_g_tensor_definition}
\end{equation}
and a moment of $m$ pair observables $C^{(m)}_{\alpha_1\cdots\alpha_m}$with
$\alpha_\ell=(u_\ell,v_\ell)$ is
\begin{align}
  C^{(m)}_{\alpha_1\cdots\alpha_m}&:=\langle L_{\alpha_1,\bm a}\cdots L_{\alpha_m,\bm a}\rangle_{\mu_{\mathrm{SB}}}
  \nonumber\\
  &=\mathcal G_{\alpha_1}\cdots\mathcal G_{\alpha_m}
    G^{(2m)}_{u_1v_1\cdots u_mv_m}.
    \label{eq:moment-m-C}
\end{align}
For example, with $\alpha=(u,v)$, $\beta=(u',v')$ and $\gamma=(u'',v'')$, the
cumulants of order two and three are
\begin{align}
  C^{(2,\mathrm{conn})}_{\alpha\beta}
    &=\mathcal G_\alpha\mathcal G_\beta
      \big(G^{(4)}_{uvu'v'}-G_{uv}G_{u'v'}\big),
  \nonumber\\
  C^{(3,\mathrm{conn})}_{\alpha\beta\gamma}
  &=\mathcal G_\alpha\mathcal G_\beta\mathcal G_\gamma
    \big(G^{(6)}_{uvu'v'u''v''}-G^{(4)}_{uvu'v'}G_{u''v''}
  \nonumber\\
  &\quad-G^{(4)}_{uvu''v''}G_{u'v'}-G^{(4)}_{u'v'u''v''}G_{uv}
  \nonumber\\
  &\quad+2G_{uv}G_{u'v'}G_{u''v''}\big).
  \label{eq:centered-cumulants}
\end{align}

Inserting Eq.~\eqref{eq:centered-sk-cumulant-expansion} into
Eq.~\eqref{eq:centered-sk-moment-phi}, the quadratic cumulant changes
the covariance of the auxiliary field,
\begin{align}
  e^{-\bm\chi^{\mathsf T}\bm\chi/2}\,
  e^{\bm\chi^{\mathsf T}\bm C^{(2,\mathrm{conn})}\bm\chi/2}
  &=e^{-\bm\chi^{\mathsf T}\bm\Sigma^{-1}\bm\chi/2},
  \nonumber\\
  \bm\Sigma&:=\big(\bm I_{\mathcal A_p}-\bm C^{(2,\mathrm{conn})}\big)^{-1},
  \label{eq:centered-propagator}
\end{align}
where $\bm I_{\mathcal A_p}$ is the identity matrix on pair indices. The
real part of $\bm\Sigma^{-1}$ is bounded below by
$\frac12\bm I_{\mathcal A_p}$ and $\det\bm\Sigma=1$ (SI), so we write
$\mathbb E_{\bm\Sigma}$ for Gaussian integration with covariance $\bm\Sigma$,
for which Wick's theorem holds, and the moments become
\begin{align}
  & \langle(\delta R_{p+1,s})^j\rangle_{\mu_n}\nonumber\\
  & = \frac1{\mathcal G_{p+1,s}^{\,j}}\mathbb E_{\bm\Sigma}\Bigg[
      \He_j(\chi_{p+1,s})\exp\!\Big[
      \sum_{m\ge3}n^{1-m/2}\mathcal U_m(\bm\chi)\Big]\Bigg].
  \label{eq:centered-overlap-moment-gaussian}
\end{align}
Expanding the exponential and integrating term by term with Wick's
theorem gives each moment as a formal power series in $n^{-1/2}$,
which we use coefficient by coefficient without assuming that it
converges. The coefficients of these series are contractions of
$\bm\Sigma$ with tensor products of the cumulant tensors
$\bm C^{(d,\mathrm{conn})}$, which are thermodynamic-limit quantities
computable exactly from the spin-boson weight.

\subsection{Finite-size coefficients for SK}
\label{sec:finite_size_corrections_sketch_beyond_quadratic_case}

To read off the coefficients of the energy density, we collect the powers of
$n^{-1/2}$ in Eq.~\eqref{eq:centered-overlap-moment-gaussian} with the
complete exponential Bell polynomials $\mathcal B_h$. 
Abbreviating
\begin{equation}
  \mathcal B_h(\bm\chi):=\mathcal B_h\!\left(
    1!\,\mathcal U_3(\bm\chi),2!\,\mathcal U_4(\bm\chi),\ldots,
    h!\,\mathcal U_{h+2}(\bm\chi)\right),
  \label{eq:centered-bell-arguments}
\end{equation}
with $\mathcal B_0(\bm\chi)=1$, the exponential term in 
Eq.~\eqref{eq:centered-overlap-moment-gaussian} becomes
\begin{equation}
  \exp\Big[\sum_{m\ge3}n^{1-m/2}\mathcal U_m(\bm\chi)\Big]
    =\sum_{h\ge0}\frac{n^{-h/2}}{h!}\mathcal B_h(\bm\chi).
  \label{eq:centered-bell-generating}
\end{equation}
The Bell polynomials satisfy the recurrence relation
\begin{align*}
\mathcal{B}_{h+1}(x_1,\ldots,x_{h+1}) &:= \sum_{i=0}^{h} \binom{h}{i} \mathcal{B}_{h-i}(x_1,\ldots,x_h)x_{i+1}, \\
  \mathcal{B}_{0}&:= 1
\end{align*}
The formal series of Eq.~\eqref{eq:centered-overlap-moment-gaussian}
then becomes
\begin{align}
  \langle(\delta R_{p+1,s})^j\rangle_{\mu_n}
&=\sum_{h=0}^{\infty}\frac{\mathbb E_{\bm\Sigma}[\He_j(\chi_{p+1,s})
      \mathcal B_h(\bm\chi)]}{h!\,\mathcal G_{p+1,s}^{\,j}\; n^{h/2}}.
  \label{eq:centered-bell-moment}
\end{align}
Each term of $\mathcal B_h(\bm\chi)$ has a degree $h+2\ell$ for some integer $\ell$ in $\bm\chi$,
so $\mathcal B_h(\bm\chi)$ has the parity of $h$, while the Hermite polynomial
$\He_j(\chi_{p+1,s})$ contains only powers of $\chi_{p+1,s}$ with the parity of $j$.
 Since Gaussian averages of odd
polynomials vanish, only the terms of
Eq.~\eqref{eq:centered-bell-moment} with $j+h$ even survive. Together
with the prefactor $n^{-j/2}$ in
Eq.~\eqref{eq:centered-energy-overlap-expansion}, these terms
contribute at order $n^{-(j+h)/2}$, so only integer powers of $1/n$
appear.
The energy density then has the formal expansion
\begin{equation}
  \nu(p,n)=\sum_{k\ge0}\frac{c_k(p)}{n^k},
  \label{eq:centered-integer-energy-series}
\end{equation}
where, collecting terms in integer powers of $n$, the coefficients $c_k(p)$ for the SK model are
\begin{align}
  c_0(p)&=\frac i2\sum_s\Gamma_sG_{p+1,s}^{\,2}=\nu_p,
  \label{eq:centered-c0}\\
  c_k(p)&=i\sum_s\Gamma_s\,\mathbb E_{\bm\Sigma}\Bigg[
    \frac{G_{p+1,s}\chi_{p+1,s}}
      {\mathcal G_{p+1,s}(2k-1)!}
      \mathcal B_{2k-1}(\bm\chi)
  \nonumber\\
  &\hspace{4em}+\frac{\chi_{p+1,s}^2-1}
      {2\mathcal G_{p+1,s}^{\,2}(2k-2)!}
      \mathcal B_{2k-2}(\bm\chi)\Bigg],\quad k\ge1.
  \label{eq:centered-coefficient-formula}
\end{align}
The coefficient $c_0(p)$ reproduces the thermodynamic energy density of
Eq.~\eqref{eq:centered-reference-energy}, as $\langle1\rangle_{\mu_n}=1$. 
Each $c_k$ with $k\ge1$ is a finite sum of Wick contractions, which involve cumulants up to
$\mathcal U_{2k+1}$ and hence correlations up to $\bm G^{(4k+2)}$.

\subsubsection{The leading coefficient}
\label{sec:centered-c1-structure}

For $k=1$, we use
\begin{align*}
    &\mathcal B_0(\bm\chi)=1,\\
    &\mathcal B_1(\bm\chi)=\mathcal U_3(\bm\chi) = \frac16\sum_{\alpha,\beta,\gamma}
    C^{(3,\mathrm{conn})}_{\alpha\beta\gamma}
    \chi_\alpha\chi_\beta\chi_\gamma.
\end{align*} 
Eq.~\eqref{eq:centered-coefficient-formula} then reads
\begin{align*}
  c_1(p)&=i\sum_s\Gamma_s\,\mathbb E_{\bm\Sigma}\Bigg[
    \frac{G_{p+1,s}}{\mathcal G_{p+1,s}}\chi_{p+1,s}
    \mathcal U_3(\bm\chi)
  \nonumber\\
  &\hspace{6em}+\frac{\chi_{p+1,s}^2-1}
      {2\mathcal G_{p+1,s}^{\,2}}\Bigg]\\
&=i\sum_{s,\alpha\beta\gamma}\frac{\Gamma_sG_{p+1,s}}{6\mathcal G_{p+1,s}}
    C^{(3,\mathrm{conn})}_{\alpha\beta\gamma}
    \mathbb E_{\bm\Sigma}\left[
    \chi_{p+1,s}
    \chi_\alpha\chi_\beta\chi_\gamma
    \right]
     \nonumber\\
  &\hspace{6em}+i\sum_s \frac{\Gamma_s}{2\mathcal G_{p+1,s}^{\,2}}\,
  \left(\mathbb E_{\bm\Sigma}\left[\chi_{p+1,s}^2\right]-1\right)
\end{align*}
Wick's theorem computes
\begin{align*}
    \mathbb E_{\bm\Sigma}\left[\chi_{(p+1,s)} \chi_\alpha\chi_\beta\chi_\gamma\right] &= 
    \Sigma_{(p+1,s),\alpha}\Sigma_{\beta, \gamma}\\
    &\quad+\Sigma_{(p+1,s),\beta}\Sigma_{\alpha, \gamma}\\
    &\quad+\Sigma_{(p+1,s),\gamma}\Sigma_{\beta, \alpha},\\
    \mathbb E_{\bm\Sigma}\left[\chi_{(p+1,s)}^2\right] &= \Sigma_{(p+1,s),(p+1,s)}.
\end{align*}
Then defining 
\begin{equation}
  T_\alpha:=\sum_{\beta,\gamma}
    \Sigma_{\beta\gamma}C^{(3,\mathrm{conn})}_{\alpha\beta\gamma}.
  \label{eq:centered-contracted-third-cumulant}
\end{equation}
and since $\mathcal G_{p+1,s}^{\,2}=-\Gamma_s/2$, the SK coefficient is
\begin{align}
  c_1(p)&=-i\sum_s\mathcal G_{p+1,s}G_{p+1,s}
    (\bm\Sigma \bm T)_{(p+1,s)}
  \nonumber\\
  &\quad-i\sum_s\big(\Sigma_{(p+1,s),(p+1,s)}-1\big).
  \label{eq:centered-c1}
\end{align}
Its evaluation requires the two-, four- and six-point single-spin
correlations, which determine $\bm\Sigma$ and $\bm T$.

\subsection{Evaluation through the spin-boson mapping}
\label{sec:evaluation}

Apart from the angles, the coefficients depend on the circuit only
through the single-spin correlations $\bm G^{(d)}$ of
Eq.~\eqref{eq:higher_order_g_tensor_definition}. A direct sum over the
$2^{2p+1}$ single-spin trajectories with $a_{p+1}=a_{-(p+1)}$ gives
them exactly, but its cost grows exponentially with depth. The
spin-boson mapping~\cite{boulebnane2026spinboson,companion_kspin}
instead represents them as multi-time correlations of one spin coupled
to $p$ bosonic modes $\hat c_1,\ldots,\hat c_p$, one per layer. After
the first $m\le p$ layers, the spin and the modes are in the state
\begin{align}
  \ket{\Psi^{(m)}}&=V_m\cdots V_1\ket{\Psi_0},
  \label{eq:spinboson-state}\\
  \ket{\Psi_0}&=\ket{+}\otimes\ket{\overline0},
  \nonumber\\
  V_t&=e^{-i\beta_tX}D_Z(-i\gamma_t\bm\Lambda_{:,t}),
  \nonumber
\end{align}
where $\ket{\overline0}$ is the vacuum of all bosonic modes, unbarred
kets are spin states, and
\begin{align*}
  D_Z(\bm v)&=\dyad{0}\otimes D(\bm v)+\dyad{1}\otimes D(-\bm v),\\
  D(\bm v)&=\exp\Big[\sum_\ell\big(v_\ell\hat c_\ell^\dagger
    -v_\ell^*\hat c_\ell\big)\Big].
\end{align*}
Each layer $V_t$ thus shifts the modes by $\mp i\gamma_t\bm\Lambda_{:,t}$
according to the $Z$ eigenvalue $\pm1$ of the spin and then applies the
mixer. The displacement amplitudes $\bm\Lambda_{:,t}$ are the columns
of the upper-triangular $p\times p$ matrix fixed by the Cholesky
factorization~\cite{companion_kspin}
\begin{equation}
  (\bm\Lambda^\dagger\bm\Lambda)_{rs}=\xi'(G_{r,-s}),
  \qquad 1\le r,s\le p.
  \label{eq:Lambda-fix}
\end{equation}

In the Supplementary Information, we derive recovery formulae for higher-order correlators of Eq.~\eqref{eq:higher_order_g_tensor_definition} in terms of expectation values of spin-boson states $\ket{\Psi^{(m)}}$. We illustrate the approach for the evaluation of $\bm{G}^{(4)}$ entries
\begin{align}
    G^{(4)}_{m + 1, r, -s, -t}, \qquad 1 \leq r, s, t \leq m.
\end{align}
We establish the following linear relation between expectation values of normally ordered creation-annihilation operators and the above entries of $\bm{G}^{(4)}$:
\begin{align}
    & \bra{\Psi^{(m)}}\hat{c}_{\ell}^{\dagger}Z\hat{c}_{\ell'}\hat{c}_{\ell''}\ket{\Psi^{(m)}}\nonumber\\
    & = \sum_{1 \leq r, s, t \leq m}\mathsf{A}^*_{r\ell}\mathsf{A}_{s\ell'}\mathsf{A}_{t\ell''}G^{(4)}_{m + 1, r, -s, -t},
    \label{eq:spinboson-interchange}
\end{align}
with $\bm{\mathsf{A}} \in \mathbb{C}^{p \times p}$ defined by entries $\mathsf{A}_{t\ell} = -i\gamma_t\Lambda_{\ell t}$. Assuming invertibility of $\bm{\mathsf{A}}$, which follows for instance from invertibility of Hermitian matrix $\left(\xi'\left(G_{r, -s}\right)\right)_{1 \leq r, s \leq p}$ factorized in Eq.~\eqref{eq:Lambda-fix}, together with $\gamma_t \neq 0$ for all $1 \leq t \leq p$, inverting the above linear relation recovers the desired entries of $\bm{G}$:
\begin{align}
    & G^{(4)}_{m + 1, r, -s, -t}\nonumber\\
    & = \sum_{1 \leq \ell, \ell', \ell'' \leq m}
    \mathsf{R}^*_{\ell r} \mathsf{R}_{\ell's} \mathsf{R}_{\ell''t} \bra{\Psi^{(m)}} \hat{c}_{\ell}^{\dagger} Z \hat{c}_{\ell'} \hat{c}_{\ell''} \ket{\Psi^{(m)}},
    \label{eq:spinboson-recovery}
\end{align}
with $\bm{\mathsf{R}} := \bm{\mathsf{A}}^{-1}$.
The same steps recover every entry of $\bm G^{(d)}$. For an entry whose
largest index has magnitude $m+1$, we measure on the state
$\ket{\Psi^{(m)}}$ with a final $Z$ for that index, a creation operator
for each remaining positive index and an annihilation operator for each
remaining negative index. 

\subsection{Exact finite-size energy density at depth one}
\label{sec:p1}

In this subsection, we consider the special case of $p=1$, with
$\gamma=\gamma_1$ and $\beta=\beta_1$, where efficient formulae for the
energy density at finite $n$ exist. Ref.~\cite{claes2021} reported a
formula using $\mathcal O(n^3q_{\max})$ arithmetic operations at finite
size $n$, reducing to $\mathcal O(q_{\max}^2)$ in the infinite-size
limit. Here, we report a formula using $\mathcal O(q_{\max}^2)$
arithmetic operations at any finite size. Additionally, the finite-size
coefficients at $p=1$ can be transparently extracted from the exact
finite-size formula, and the procedure for the coefficient of order
$n^{-k}$ has complexity $\mathcal O(q_{\max}k^2)$. The proofs and the
detailed complexity analysis of these procedures are deferred to the
SI.

At $p=1$, the slices are $\mathcal T_1=\{1,2,-2,-1\}$ with
$\bm\Gamma=(\gamma,1,-1,-\gamma)$, and the energy density of
Eq.~\eqref{eq:qaoa_disorder_averaged_energy_density_path_integral} can
be expressed as
\begin{align}
  &\nu(1,n)=-2\gamma\Im M(1/n),\\
  &M(1/n)=\langle\xi(R_{2,1})\rangle_{\mu_n}\nonumber,
\end{align}
where $M(1/n)$ is a path integral moment. The SI derives an explicit
expression for this moment in terms of the QAOA angles. For the
analysis of finite-size corrections, the moment may be conveniently
regarded as a function of a complex variable $w$, evaluated at
$w=1/n$, which can be expressed as
\begin{equation}
  M(w)=\sum_{q=1}^{q_{\max}}\varsigma_q^2\sum_{j=0}^{q}
    M_j(w)P_{q,j}(w),
  \label{eq:moment_p1}
\end{equation}
where
\begin{align}
  M_j(w)&:=\sum_{d=0}^{j}\binom jd\cos^{j-d}(2\beta)
    \big(-i\sin(2\beta)\big)^d
  \nonumber\\
  &\quad\times\exp\Big(-\frac{\gamma^2}{w}\big[\xi(1)-\xi(1-2dw)\big]\Big),
  \nonumber
\end{align}
and $P_{q,j}(w)$ is a sequence of polynomials indexed by
$(q,j)\in\mathbb Z_{\ge0}\times\mathbb Z$ and defined by the recursion
in $q$
\begin{align}
  P_{0,j}(w)&=\delta_{j,0},
  \nonumber\\
  P_{q+1,j}(w)&=\big(1-(j-1)w\big)P_{q,j-1}(w)
  \nonumber\\
  &\quad+(j+1)wP_{q,j+1}(w),
  \nonumber
\end{align}
which entails $P_{q,j}(w)=0$ for $j<0$ or $j>q$. Since
Eq.~\eqref{eq:moment_p1} defines a function $M(w)$ that is analytic
in the whole complex plane, the value
$M(1/n)$ equals the absolutely convergent Taylor series of $M$ at the
origin, and the energy density has the expansion
\begin{align}
  \nu(1,n)&=-2\gamma\sum_{k\ge0}\frac{n^{-k}}{k!}\Im M^{(k)}(0)
  \nonumber\\
  &=\sum_{k\ge0}\frac{c_k(1)}{n^k},
\end{align}
with 
\begin{equation}
c_k(1)=-2\gamma\Im\frac{ M^{(k)}(0)}{k!}.
\end{equation}
In particular, at $p=1$ the
finite-size expansion is provably convergent, whereas at $p>1$ our
general techniques only establish an asymptotic expansion under
sufficiently small total $\gamma$ angle. While the methods developed in
this work fall short of proving it, we conjecture that the expansion
also converges absolutely at $p>1$.

The evaluation of $M(1/n)$ according to Eq.~\eqref{eq:moment_p1}, and
hence of the exact finite-size energy density $\nu(1,n)$, has a complexity
manifestly independent of $n$, and the same holds for the coefficients
given by the derivatives $M^{(k)}(0)$. 
\begin{figure*}[!htbp]
    \centering
    \includegraphics[width=0.6\linewidth]{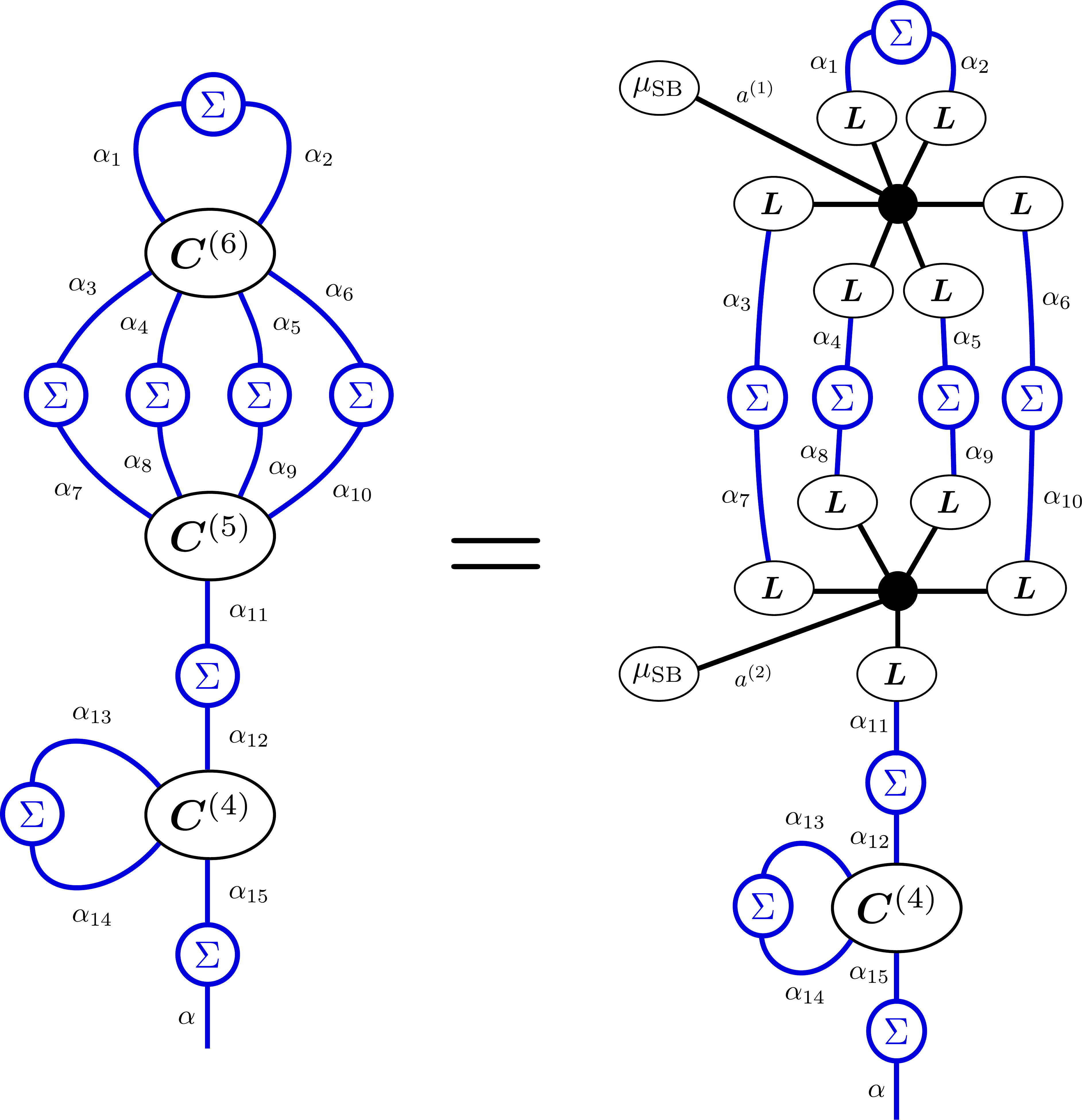}
    \caption{Combining fully stored $\bm{C}^{(d)}$ tensors and constant-rank decomposition of $\bm{C}^{(d)}$ in tensor network. In this example, $\bm{C}^{(5)}, \bm{C}^{(5)}$ are decomposed, while $\bm{C}^{(4)}$ is explicitly stored. The decomposition expresses the original tensor network as a sum over bitstrings $\bm{a}^{(1)}, \bm{a}^{(2)}$ of tensor networks in $\bm{\Sigma}, \bm{C}^{(4)}$, and slices of $\bm{L}$, with index set $\mathcal{A}_p$. The bitstring sum, weighted by $\mu_{\mathrm{SB}}\left(\bm{a}\right)$ can in turn be represented as a single tensor network in mixed indices. This tensor network includes spin-boson weights $\mu_{\mathrm{SB}}\left(\bm{a}\right)$ and copy tensors (solid black circles), with spin-boson weight and copy tensor indices running over bitstrings $\{1, -1\}^{\mathcal{T}_p}$, and other indices running over original index set $\mathcal{A}_p$.}
    \label{fig:rank_1_decomposition}
\end{figure*}
\subsection{Numerical methods}
\label{sec:numerical-methods}

\subsubsection{Computing leading-order coefficients with matrix product states}
The leading coefficient $c_1(p)$ requires the two-, four- and six-point
correlations $\bm G^{(2)}$, $\bm G^{(4)}$ and $\bm G^{(6)}$, which we extract from
the spin-boson state of Eq.~\eqref{eq:spinboson-state}. We write this
state as
\[
  \ket{\Psi^{(m)}}=\ket{0}\ket{\psi_0}+\ket{1}\ket{\psi_1}
\]
and store the two unnormalized bosonic components $\ket{\psi_0}$ and
$\ket{\psi_1}$ as matrix product states (MPS) with one site per bosonic
mode and Fock dimension $d_F=40$ per site. The state is built one layer
at a time. Before layer $t$ is applied, the depth-$(t-1)$ state
provides the correlations $G_{r,-t}$ with $r\le t$, which fix the new
column $\bm\Lambda_{:,t}$ through Eq.~\eqref{eq:Lambda-fix}. The
displacement $D_Z(-i\gamma_t\bm\Lambda_{:,t})$ then acts on each
component as a product of single-site gates, with opposite signs on
$\ket{\psi_0}$ and $\ket{\psi_1}$, and leaves the bond dimension
unchanged. The mixer $e^{-i\beta_tX}$ replaces each component by a
linear combination of both, which can double the bond dimension.
It is here that we
compress the result by discarding singular values below a cutoff
$\varepsilon$. The finite Fock dimension and this cutoff are the only
approximations in the evolution, and their effect on accuracy was
benchmarked in Ref.~\cite{boulebnane2026spinboson}.

As a dense array over the $2p+2$ slices, $\bm G^{(d)}$ has $(2p+2)^d$
entries, so at $p=\pReach$ storing $\bm G^{(2)}$, $\bm G^{(4)}$ and $\bm G^{(6)}$
in complex double precision would take $108$~kB, $723$~MB and
$4.9$~TB, respectively. Symmetry under index permutations, the
conjugation symmetry
$G^{(d)}_{-t_1\cdots-t_d}=(G^{(d)}_{t_1\cdots t_d})^*$, and the
evaluation of each entry at the depth set by its largest index
(Sec.~\ref{sec:evaluation}) reduce the expectation values needed for
$\bm G^{(d)}$ to 
\[
\tfrac12\sum_{t=1}^{p}\binom{2t+d-2}{d-1}\approx
\frac{2^{d-2}p^d}{d!},
\]
or $13$~kB, $7.5$~MB and $1.8$~GB. Forming $\bm\Sigma$
requires the dense $\bm G^{(2)}$ and $\bm G^{(4)}$, which fit in memory,
whereas $\bm G^{(6)}$ enters only through $\bm T$. We therefore evolve the
spin-boson state twice. The first evolution measures the expectation
values for $\bm G^{(2)}$ and $\bm G^{(4)}$ at each depth, from which we
assemble both tensors and obtain $\bm\Sigma$. The second, run once
$\bm\Sigma$ is known, computes the entries of $\bm G^{(6)}$ and adds each one,
weighted by $\bm\Sigma$, directly to $\bm T$ of
Eq.~\eqref{eq:centered-contracted-third-cumulant}, so that $\bm G^{(6)}$ is
never stored. The coefficient then follows from
Eq.~\eqref{eq:centered-c1}, or from its general-$\xi$ form in the SI.

We run both evolutions on the Aurora supercomputer at the Argonne
Leadership Computing Facility. An Aurora node has six Intel Data Center
GPU Max 1550 accelerators with two tiles each and $64$~GB of memory per
tile. We place one MPI rank on each tile, or on each GPU when one tile's
memory is not enough, and the tensor contractions run through PyTorch.
For the largest depths we use up to $1024$ nodes, or $12{,}288$ tiles.
At each depth, the expectation values are divided among the ranks. In
the second evolution, every rank receives
a copy of $\bm\Sigma$ and adds the $\bm G^{(6)}$ entries it computes to its own
copy of $\bm T$. Summing these copies at the end gives $\bm T$.
Appendix~\ref{app:stability} describes how we estimate the uncertainty
of the leading coefficients.

For $1 \leq p \leq \pCiv$, and $k\geq2$, we compute higher-order expansion coefficients $c_k$ exactly for the quadratic Sherrington-Kirkpatrick model. We start by solving the iterative fixed-point equation for $\bm{G}$ (Eqns.~\eqref{eq:g_fixed_point_equation}, \eqref{eq:g-iteration}) following the original procedure from Ref.~\cite{basso2022}, with time complexity $\mathcal{O}\left(p^24^p\right)$. From the computed $\bm{G}$, we explicitly evaluate all path integral weights $\mu_{\mathrm{SB}}\left(\bm{a}\right)$ of the spin-boson measure. Given these spin-boson weights, we evaluate required tensors $\bm{G}^{(2d)}$, where, for finite-size expansion order $1/n^k$, $\bm{G}$ tensors of order up to $d = 2k + 1$ are needed.  For sufficiently small $d$ (where $(2p+2)^{2d} < 2^{2p+2}$), we evaluate and store $\bm{G}^{(2d)}$ from Eq.~\eqref{eq:higher_order_g_tensor_definition}. For larger $d$, where  $\bm{G}^{(2d)}$ has too many entries to be stored, we treat it as as sum of rank-$1$ tensors:
\begin{align}
    \bm{G}^{(2d)} & = \sum_{\bm{a} \in \{1, -1\}^{\mathcal{T}_p}}\mu_{\mathrm{SB}}\left(\bm{a}\right)\bm{a}^{\otimes 2d} \in \left(\mathbb{C}^{\mathcal{T}_p}\right)^{\otimes 2d},\label{eq:g_tensor_rank_1_decomposition}
\end{align}
where for each bitstring $\bm{a}$, $\bm{a}^{\otimes 2d} \in \mathbb{C}^{\otimes 2d}$ is of rank $1$. The corresponding decomposition for tensor $\bm{C}^{(d)}$ is:
\begin{align}
    \bm{C}^{(d)} & = \sum_{\bm{a} \in \{1, -1\}^{\mathcal{T}_p}}\mu_{\mathrm{SB}}\left(\bm{a}\right)\bm{L}_{:, \bm{a}}^{\otimes d} \in \left(\mathbb{C}^{\mathcal{A}_p}\right)^{\otimes d}.\label{eq:c_tensor_rank_1_decomposition}
\end{align}
These decompositions allow us to store $\bm C^{(d)}$ with $2^{2p + 2}$ entries, independent of degree $d$. By combining explicitly stored $\bm{C}^{(d)}$ tensors with rank-$1$ decompositions, tensor network contributions to $c_k$ (Eq.~\eqref{eq:centered-coefficient-formula}) can be expressed as sums of tensor networks in $\bm{C}^{(d)}$ and $\bm{L}$. An example of such network is given on Fig.~\ref{fig:rank_1_decomposition}.

We store the moments $\bm C^{(d)}$ with $d\le4$ as dense tensors, which take $21$~GB at
$p=9$. The larger moments are never formed, since the largest, with
$m=9$ in $c_4$, would have about $3\times10^{20}$ entries at $p=9$.
The cotengra library~\cite{gray2021hyper} chooses each
contraction order within a fixed memory budget. We distribute the
graphs, about $5.6\times10^4$ at order four  on up
to $512$ Aurora nodes or on a single node, and run the $50$ graphs at
$p=9$ with two moments of degree five or more on Aurora GPU tiles. 

\begin{figure*}[t]
  \centering
  \includegraphics[width=\textwidth]{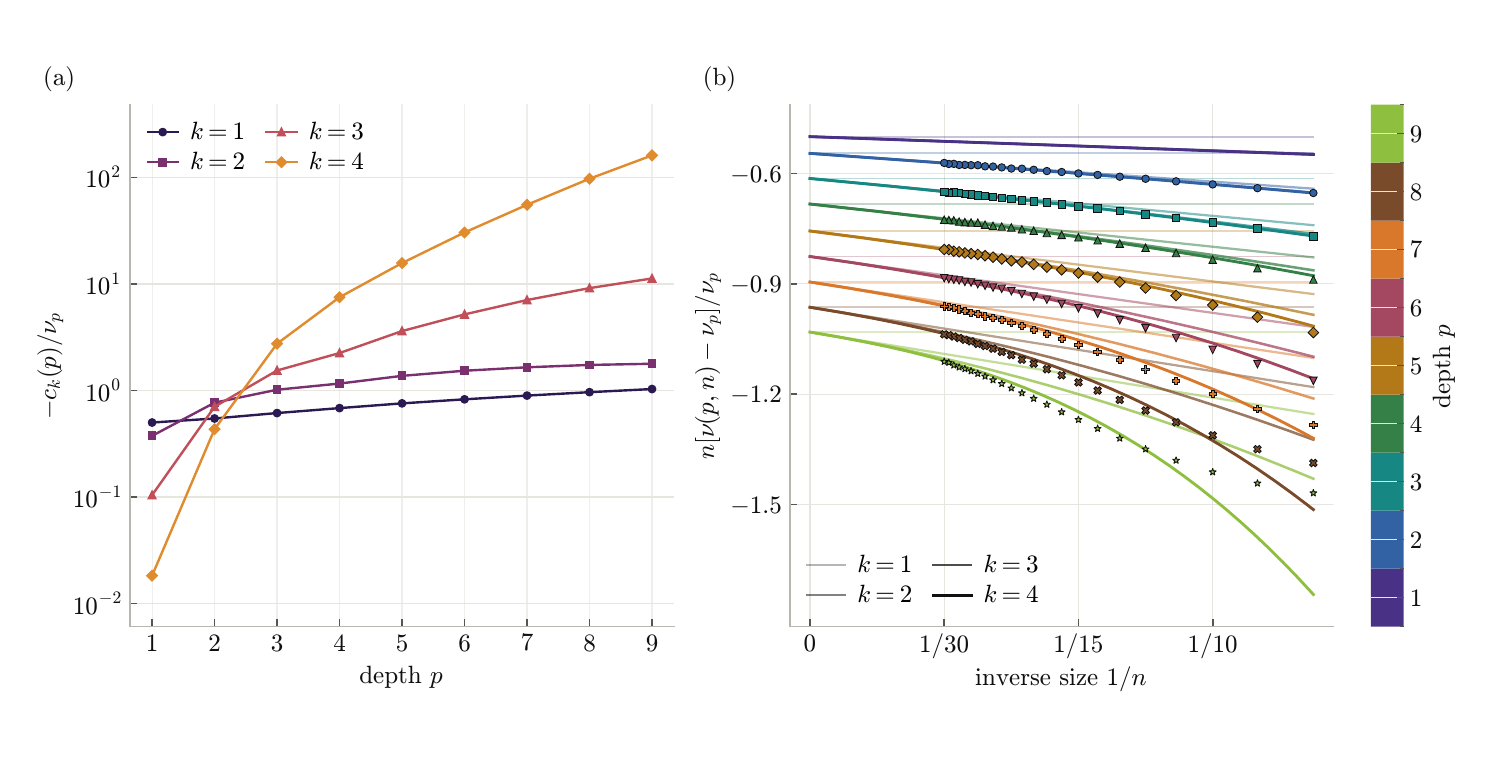}
  \caption{\textbf{SK coefficients and comparison with finite-size energy densities.}
    (a)~Normalized SK coefficient magnitudes $-c_k(p)/\nu_p$ versus
    depth for $k=1,\ldots,4$. The third- and fourth-order coefficients grow
    more sharply with depth than the first two orders.
    (b)~Finite-size energy densities and cumulative predictions through fourth
    order versus inverse size for $p=1,\ldots,\pCiv$, displayed as
    $n[\nu(p,n)-\nu_p]/\nu_p$. Points at $p\ge2$ show
    disorder-averaged statevector simulations, with $\pm3$ SEM error
    bars scaled by $n/\nu_p$. Curves use the independently computed
    coefficients; increasing opacity denotes $k=1,\ldots,4$, and
    the right colorbar identifies depth. At $p=1$, the coefficients
    and exact energy density follow from the exact solution of
    Section~\ref{sec:p1}. Adding orders improves the finite-size
    predictions, with residual discrepancies most apparent at smaller
    sizes and greater depths.}
  \label{fig:ck-coefficients}
\end{figure*}

To test the expansion, we compute the energy density $\nu(p,n)$ of
random finite instances at the same angles by exact statevector
simulation on Aurora, averaging over independent draws of the couplings
$\bm J$. For the depth
scans of Figs.~\ref{fig:schematic}(c) and~\ref{fig:allq-depth}, we
simulate $q=2,\ldots,8$ at every depth $2\le p\le\pReach$ and at
$n=10$, $20$ and $30$, using between $10^3$ --$10^{10}$ instances per point. For
the SK comparison of Fig.~\ref{fig:ck-coefficients}(b), we simulate
every size $8\le n\le30$ at $2\le p\le\pCiv$.

\subsubsection{Computational cost}
\label{sec:computational-cost}

The time complexity of evaluating an asymptotic expansion coefficient $c_k$ using Eq.~\eqref{eq:centered-coefficient-formula} depends on the order $d$ of correlation tensors $\bm{C}^{(d)}$ involved in Gaussian integral $\mathbb{E}_{\bm\Sigma}$, the number of distinct tensor networks generated by Wick's theorem, and the cost of contracting each such tensor network. Coefficient $c_k$ requires connected correlation tensors $\bm C^{(m,\,\mathrm{conn})}$ of order up to $m = 2k + 1$; this tensor has $(2k + 1)$ indices labeled by $\mathcal{A}_p$ indices, or equivalently $(4k + 2)$ indices labeled $\mathcal{I}_p$, where we recall $\mathcal{A}_p = \mathcal{T}_p \times \mathcal{T}_p$ and $|\mathcal{T}_p| = 2p + 2$.

The number of contractions generated by Wick's theorem grows factorially in $k$. Specifically, Eq.~\eqref{eq:centered-coefficient-formula} for $c_k$ requires Gaussian integration of $\chi_{p + 1, s}\,\mathcal{B}_{2k - 1}\left(\bm{\chi}\right)$, itself containing the degree-$(6k - 2)$ contribution $\chi_{p + 1, s}\,\mathcal{U}_{3}\left(\bm{\chi}\right)^{2k - 1}$. The Gaussian average of such a polynomial under $\mathbb{E}_{\bm\Sigma}$ requires enumerating $(6k - 3)!!$ matchings; for $k = 1,\, 2,\, 3,\, 4$, these amount to $3$, $945$, $2 \times 10^6$ and $1.4 \times 10^{10}$ matchings respectively. To mitigate this combinatorial explosion, we observe that several matchings may give rise to equivalent tensor networks. This converts the matching enumeration problem into a non-isomorphic graph enumeration problem, where each non-isomorphic graph is realized by an efficiently computable number of matchings. We may further eliminate provably vanishing tensor networks based on efficiently computable graph properties. We refer to the Supplementary Information for details and proofs. For $k = 1,\, 2,\, 3,\, 4$, the number of non-isomorphic graphs are $3$, $77$, $1888$ and $5.6 \times 10^4$ respectively.

For a fixed correction order $k$, asymptotic expansion coefficient $c_k$ can be expressed from a fixed number of fixed-shape tensor networks in correlations $\bm{G}^{(2d)}$, whereby tensor indices assume $(2p + 2)$ values. Such networks can be contracted in time $\mathrm{poly}(p)$, albeit with a polynomial degree increasing with correction order $k$. The computationally intensive part is the evaluation of correlations $\bm{G}^{(2d)}$. For exact evaluation, each correlation tensor entry requires $2^{2p + 2}$ steps. For approximate evaluation with the simulated spin-boson mapping, We find that all entries of $\bm{G}^{(4)}, \bm{G}^{(6)}$ needed at depth $p$ can empirically be evaluated to good approximation in time $\mathrm{poly}(p)$. It would be interesting future research to understand the dependence of the polynomial degree with the SVD cutoff $\varepsilon$, and the relation needed between $\varepsilon$ and $p$ for a fixed target relative error on computed coefficients.

\section{Numerical Results}
\label{sec:results}

For each QAOA depth $p$ and spin order $q$, we use an angle schedule
optimized in the thermodynamic limit. %
We investigate finite-size corrections in three complementary regimes:
\begin{enumerate}
\item \emph{Leading-order corrections} for $2 \leq q \leq 8$, $k=1$, and
  $1 \leq p \leq \pReach$. We examine the magnitude of this leading correction as a function of $p$ and its accuracy in predicting the true finite-size energy density, estimated to high statistical accuracy from statevector simulations. 
\item \emph{Higher-order SK corrections} for $q=2$, $1 \leq p \leq \pCiv$, and $1 \leq k \leq 4$. This allows us to refine the previous finite-size comparison for the quadratic Sherrington-Kirkpatrick model, by considering the improvement in prediction from each additional correction order. 
\item \emph{Exact depth-one corrections} for $p=1$ and $2 \leq q \leq 8$,
  using the exact finite-size solution to extract coefficients at arbitrary
  correction order $k\geq1$ and test successive truncations.
\end{enumerate}

\subsection{Leading-order corrections across spin orders}
\label{sec:results:first-order}

Figure~\ref{fig:schematic}(b) plots the leading-order correction $c_1(p)$ for pure
spin orders $2\le q\le8$ through $p=\pReach$. We observe that every evaluated
$c_1(p)$ is negative. The leading-order finite-size correction therefore lowers the energy density relative to $\nu_p$. We also observe that for all $q$ considered in this study, the magnitude $\left|c_1(p)\right|$ of the leading correction increases with $p$. The growth is faster for larger $q$, with $c_{1}(40)=-1.86$ for the quadratic SK model, versus $c_{1}(40)=-5.13 \times 10^4$ for the $8$-spin model. 
The two regimes separate sharply at late depth, both in $|c_1|$ and in
the relative correction $-c_1(p)/\nu_p$, which sets the system size
needed for a given accuracy (Sec.~\ref{sec:discussion:thermodynamic}).
Between $p=15$ and $p=\pReach$, the relative correction grows by a factor
of $1.8$ for SK but by more than two orders of magnitude at $q=8$. Its
change per layer, measured by the central difference
$-[c_1(p+1)/\nu_{p+1}-c_1(p-1)/\nu_{p-1}]/2$, decreases with
depth beyond $p\approx4$ for SK, whereas for $q\ge3$ it increases with
depth (Appendix~\ref{app:relative-c1-scaling}). The coefficients
plotted in the main-text figures are tabulated in
Appendix~\ref{app:coefficients}.

The rapid growth of the leading coefficient with spin order makes
finite-size effects increasingly important. Figure~\ref{fig:schematic}(c)
compares disorder-averaged finite-instance energy densities with the first-order
prediction
\begin{equation}
  \nu^{(1)}(p,n)=\nu_p+\frac{c_1(p)}{n}.
\end{equation}
For each $(p,q,n)$, we compute the energy density via statevector
simulations over a number of disorder realizations, where the number of samples for each configuration was chosen to keep the sampling standard error of the mean (SEM) small (Table~\ref{tab:sampling-depth} in Appendix~\ref{app:sampling}).
For SK, the prediction remains close to the $n=30$ data through
$p=\pReach$. For $q=4$, substantial discrepancies appear already at
shallow depths and grow rapidly with $p$. Higher-spin
models therefore require larger systems for a comparable leading-order
description. Appendix~\ref{app:allq-depth} extends this comparison to
all seven spin orders.

\subsection{The SK model and higher-order corrections}
\label{sec:results:higher}

A few correction terms substantially improve the SK finite-size
prediction even at small system sizes. We compute $c_k(p)$ for $1 \leq k \leq 4$ at depths $1 \leq p \leq \pCiv$.
Figure~\ref{fig:ck-coefficients}(a) plots the normalized magnitudes
$-c_k(p)/\nu_p$. Every computed SK coefficient through fourth order
is negative, so each term lowers the truncated energy density relative to
$\nu_p$. The first- and second-order
magnitudes grow mildly with depth, whereas the third and fourth grow by
about two and four orders of magnitude, respectively, between $p=1$ and
$p=\pCiv$. Their
contributions at finite $n$ are weighted by the corresponding powers
of $1/n$.
We then compare these truncated predictions to the real finite-size energy densities, estimated from statevector simulations of a large number of random instances. For each value $(p, n)$, the number of samples is selected such that the standard error of the mean for the energy density is $\leq 10^{-3}\nu_p/n$, where $\nu_p$ is the known infinite-size energy density (Table~\ref{tab:sampling-sk} in Appendix~\ref{app:sampling}).
Figure~\ref{fig:ck-coefficients}(b) tests these independently computed
coefficients by comparing the predicted energy densities with finite-instance
statevector simulations as a function of $1/n$. The predicted energy densities are
\begin{equation}
  \nu^{(k)}(p,n)=\nu_p+\sum_{j=1}^{k}\frac{c_j(p)}{n^j}.
\end{equation}
Adding higher orders brings the predictions substantially closer to the
disorder-averaged energy densities, including at the smallest simulated size $n = 10$.

\subsection{Higher-order corrections at depth one across spin orders}
\label{sec:results:depth-one}

\begin{figure*}[t]
  \centering
  \includegraphics[width=\textwidth]{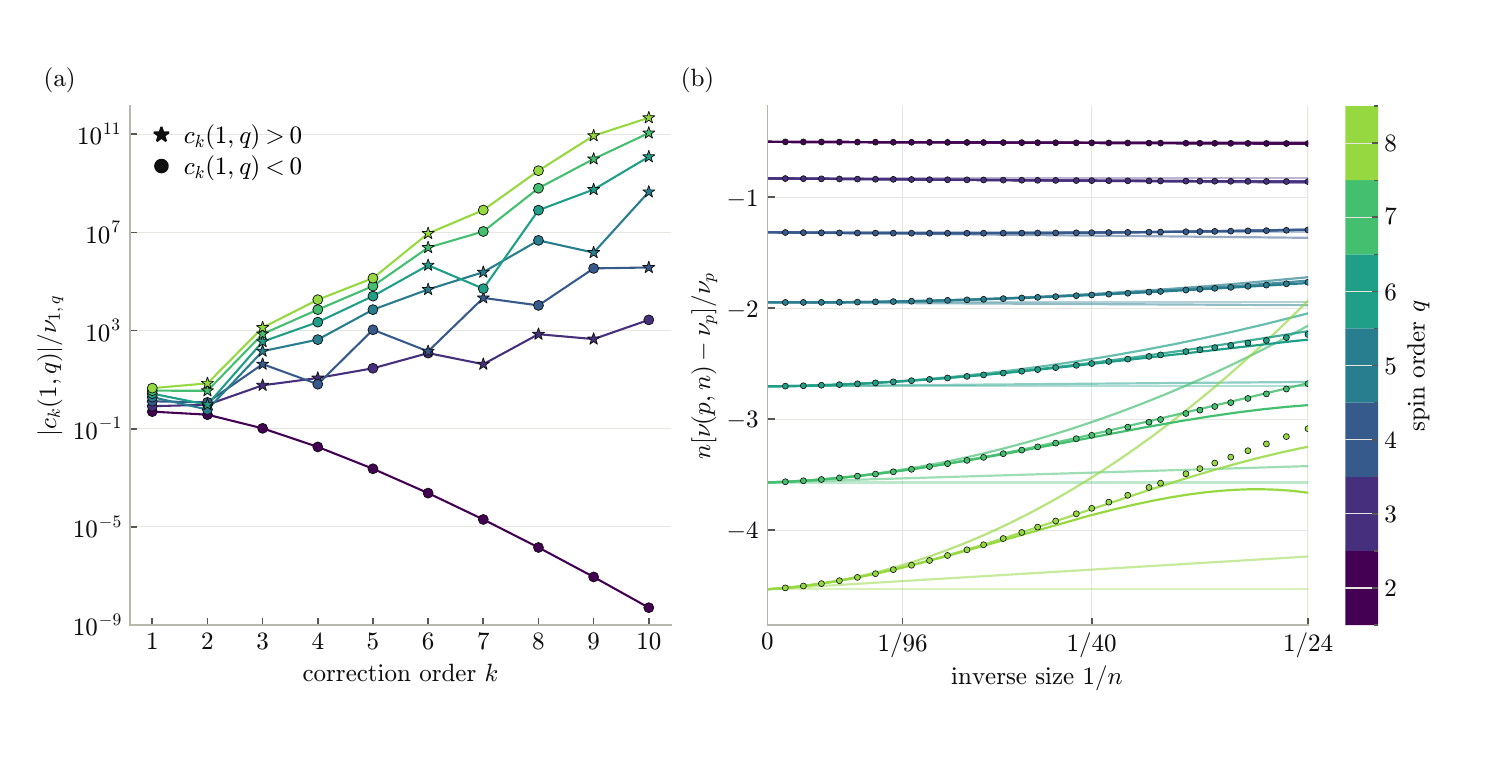}
  \caption{\textbf{Exact $p=1$ coefficients and finite-size energy densities.}
    (a)~Normalized depth-one coefficient magnitudes
    $|c_k(1,q)|/\nu_{1,q}$ versus correction order $k=1,\ldots,10$
    for $q=2,\ldots,8$, where $\nu_{1,q}$ is the thermodynamic
    depth-one energy density at each frozen schedule.
    Stars mark positive coefficients and circles mark negative coefficients.
    SK coefficients decay rapidly with order, whereas higher-spin
    coefficients have mixed signs and larger normalized magnitudes.
    (b)~Exact finite-size energy densities (points) and cumulative analytic
    predictions through orders $k=1,\ldots,5$ (curves) versus inverse
    size, displayed as $n[\nu(1,n)-\nu_{1,q}]/\nu_{1,q}$.
    The vertical colorbar identifies spin order in both panels, and curve
    opacity increases with $k$. An additional correction term can
    worsen higher-spin energy-density predictions at small sizes.}
  \label{fig:ck-depth-one}
\end{figure*}

Figure~\ref{fig:ck-depth-one}(a) displays the normalized magnitudes
$|c_k(1,q)|/\nu_{1,q}$ of the first ten depth-one coefficients for
$2\le q\le8$, with markers indicating their signs. These coefficients
are obtained from an exact
finite-$n$ expression available for any pure spin order
(Sec.~\ref{sec:p1}). For SK, the
coefficients are negative at every order and decay rapidly to zero
with increasing $k$. At the optimal SK schedule, $\gamma=1/2$ and
$\beta=\pi/8$, the exact energy density is
$\nu(1,n)=\nu_{1,2}(1-1/n)e^{1/(2n)}$, which gives
$c_k(1,2)/\nu_{1,2}=-(2k-1)/(2^kk!)$. In contrast,
the higher-spin coefficients exhibit mixed signs and a large overall
increase in magnitude across the displayed orders.
The large magnitude of correction coefficients suggest poor accuracy of truncated finite-size predictions at small size. This is confirmed by Figure~\ref{fig:ck-depth-one}(b), comparing exact finite-size energy densities
with successive cumulative analytic predictions for each $q$.
For the higher-spin models, adding a term can worsen agreement at small $n$.

\section{Discussion}
\label{sec:discussion}

In this study, we developed an exact formula for evaluating finite-size corrections to the QAOA energy density on any spin glass. Finite-size corrections present as polynomials in $1/n$, with coefficients computable from correlators of the spin-boson system associated to QAOA. Correlators of this spin-boson system can be evaluated exactly in finite, albeit exponential in $p$ time. However, generalizing the methodology of 
\cite{boulebnane2026spinboson,companion_kspin}, we empirically demonstrated efficient approximate evaluation from a matrix product state simulation of the spin-boson system. From this approximate numerical method, we obtained the leading-order finite-size coefficients at large depth, allowing comparison with finite-size energy densities at sizes within reach of statevector simulation.

\subsection{Spin order and finite-size sensitivity}
\label{sec:discussion:thermodynamic}

For all pure spin glass order $2 \leq q \leq 8$ and number of QAOA layers $1 \leq p \leq \pReach$ considered in this work, we observe a negative leading-order coefficient at infinite-size optimal angles. Hence, for sufficiently large size, and at infinite-size optimal angles, the energy density is lower than its infinite-size value. Our finite-size data show the same ordering well outside the asymptotic regime. Every statevector estimate of the energy density that we obtained, for $2\le q\le8$, $2\le p\le\pReach$ and $8\le n\le30$ (Figs.~\ref{fig:ck-coefficients}(b) and~\ref{fig:allq-depth} show subsets), lies below $\nu_p$. The exact depth-one energy densities, including all sizes in Fig.~\ref{fig:ck-depth-one}(b), likewise lie below $\nu_{1,q}$ for every $q$, although the higher-order depth-one coefficients have mixed signs for $q\ge3$. We therefore conjecture that, at fixed depth $p$ and with angles optimized in the thermodynamic limit, the finite-size energy density never exceeds its thermodynamic value, so that finite-size QAOA never outperforms its thermodynamic limit.

The dependence on depth of the correction coefficients clearly differs for the quadratic Sherrington--Kirkpatrick model and for higher-spin $q\ge3$ models. We found that the magnitudes of the coefficients $c_1(p)$ and $c_k(1)$ grow much more rapidly overall with $p$ and $k$, respectively, for the $q\ge3$ spin models than for the $q=2$ SK model over the studied ranges (Figs.~\ref{fig:schematic}(b) and~\ref{fig:ck-depth-one}(a), respectively). The leading-order correction changes the energy density by the relative amount $|c_1(p)|/(n\nu_p)$, so the size at which it falls to a fixed fraction of $\nu_p$ grows in proportion to $|c_1(p)|/\nu_p$. At $p=\pPinHi$, for instance, the correction falls below $1\%$ for $n\gtrsim\NoneSKpin$ in the SK model, but only for $n\gtrsim\NoneeightPin$ at $q=8$. For higher-order spin glasses, the leading correction is thus largest in magnitude at the depths where thermodynamic QAOA approaches the algorithmic threshold. These observations are empirical and limited to $p\le\pReach$; an analytic understanding of the depth dependence of $c_1(p)$ remains open.

\subsection{Applicability to QAOA benchmarking}
\label{sec:disc-angles}

The present study developed a method to compute finite-size corrections to the QAOA energy density of a spin glass problem, perturbatively in inverse size $1/n$. Previous works~\cite{farhi2022sk,basso2022qspin,companion_kspin} only reported a computational procedure for the infinite-size energy density at general depth $p$. Approximate Message Passing (AMP)~\cite{montanari2019,alaoui2021optimization} provides a classical algorithm bearing many resemblances to QAOA. It organizes into a sequence of layers and can be analyzed in the constant number of layers and infinite-size limit. In this regime, its thermodynamic-limit energy density can be evaluated and proven to approach the algorithmic threshold arbitrarily well for suitably large (but size-independent) number of layers. It would be interesting to obtain finite-size estimates for AMP, either in the form of finite bounds, or perturbative estimates as the ones derived for QAOA in this work. Such estimates would enable a comparative benchmark of QAOA against AMP on an equal footing. We note that while empirical convergence rates were derived for the convergence of QAOA to algorithmic threshold~\cite{boulebnane2026spinboson,companion_kspin} in the infinite-size limit, we are not aware of any such reported metrics for AMP.

\begin{acknowledgments}
An award of computer time was provided by the U.S.~Department of Energy's (DOE) Innovative and Novel Computational Impact on Theory and Experiment (INCITE) Program. This research used resources from the Argonne Leadership Computing Facility, a U.S.~DOE Office of Science user facility at Argonne National Laboratory, which is supported by the Office of Science of the U.S. DOE under Contract No. DE-AC02-06CH11357.
The work of J.L.~was supported by Q-NEXT, one of the U.S. Department of Energy Office of Science National Quantum Information Science Research Centers.
\end{acknowledgments}

\IfFileExists{arxiv/refs.bib}{%
  \bibliography{arxiv/refs}%
}{%
  \bibliography{refs}%
}

\clearpage
\onecolumngrid
\appendix
\section{Uncertainty of the leading coefficients}
\label{app:stability}

\begin{figure*}[t]
  \centering
  \includegraphics[width=\textwidth]{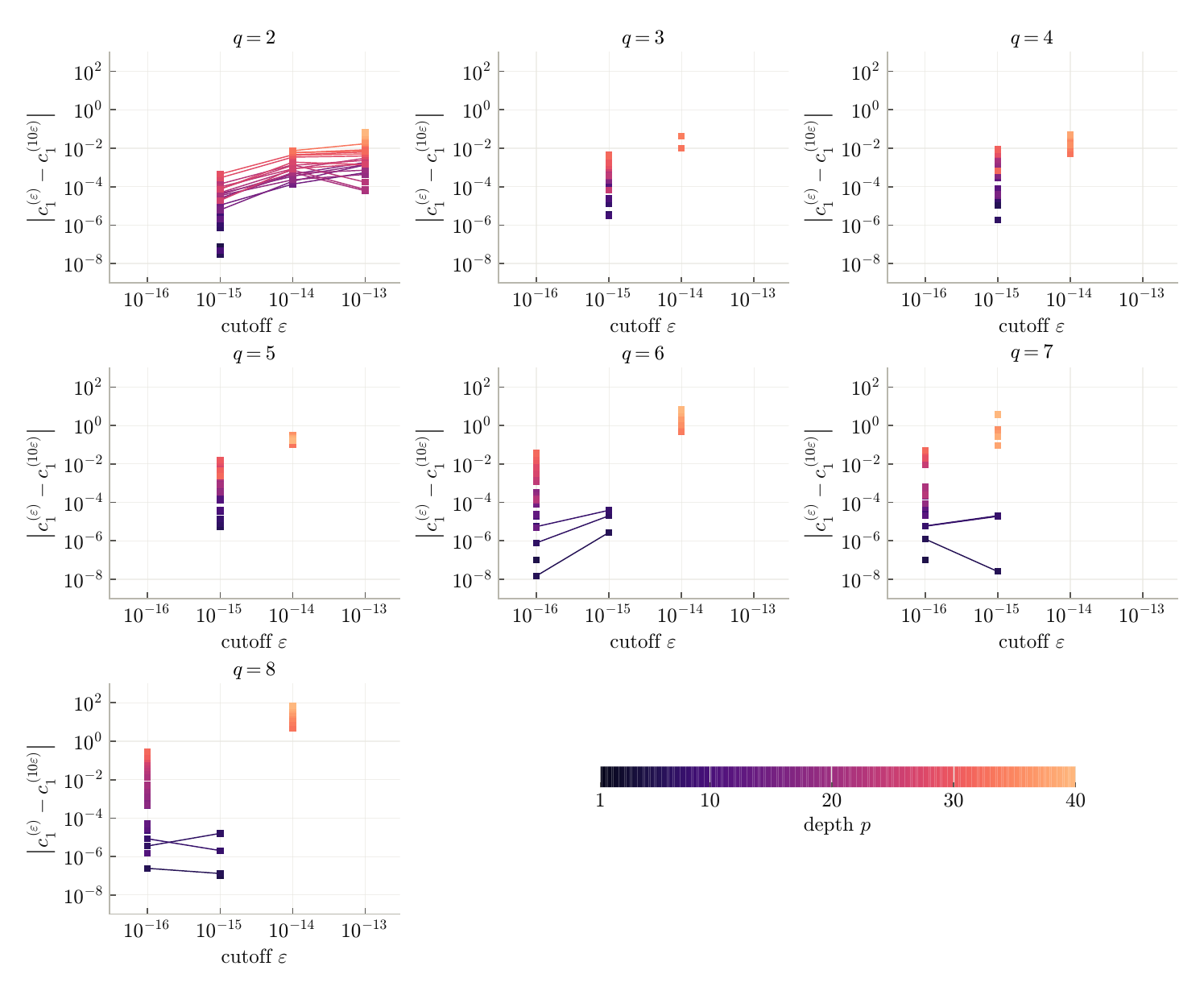}
  \caption{\textbf{Cutoff sensitivity of the leading coefficient.}
    One panel per spin order $q$, with the SVD cutoff $\varepsilon$ on the
    horizontal axis and the depth $p$ in color; lines join one depth.
    Markers show the difference
    $\bigl|c_1^{(\varepsilon)}(p)-c_1^{(10\varepsilon)}(p)\bigr|$
    between neighboring cutoffs; at each depth, the marker of the tightest
    cutoff gives $\sigma(p)$.}
  \label{fig:cutoff-sensitivity}
\end{figure*}

Each leading coefficient $c_1(p)$ is computed with the matrix product
state evolution of Section~\ref{sec:numerical-methods}, with Fock
dimension $d_F=40$ and singular values discarded below a cutoff
$\varepsilon$. We assign each computed coefficient an uncertainty
$\sigma(p)$ given by its sensitivity to the cutoff.
We compute each coefficient independently at two or more cutoffs, spaced by factors of ten between
$\varepsilon=10^{-16}$ and $10^{-12}$, with tighter cutoffs reach smaller
depths. The reported $c_1(p)$ is the value at the tightest cutoff
$\varepsilon$ that reaches depth $p$, and its uncertainty is the
difference from the next looser cutoff,
\begin{equation}
  \sigma(p)
  =\bigl|c_1^{(\varepsilon)}(p)-c_1^{(10\varepsilon)}(p)\bigr|.
  \label{eq:c1-uncertainty}
\end{equation}
Figure~\ref{fig:cutoff-sensitivity} shows these differences
between all neighboring cutoffs for every spin order. The uncertainty
$\sigma(p)$ gives the error bars of $c_1$ in Fig.~\ref{fig:schematic}(b)
and, propagated, those in Fig.~\ref{fig:relative-c1-scaling}.

\section{Finite-size energy across all spin orders}
\label{app:allq-depth}

\begin{figure*}[t]
  \centering
  \includegraphics[width=\textwidth]{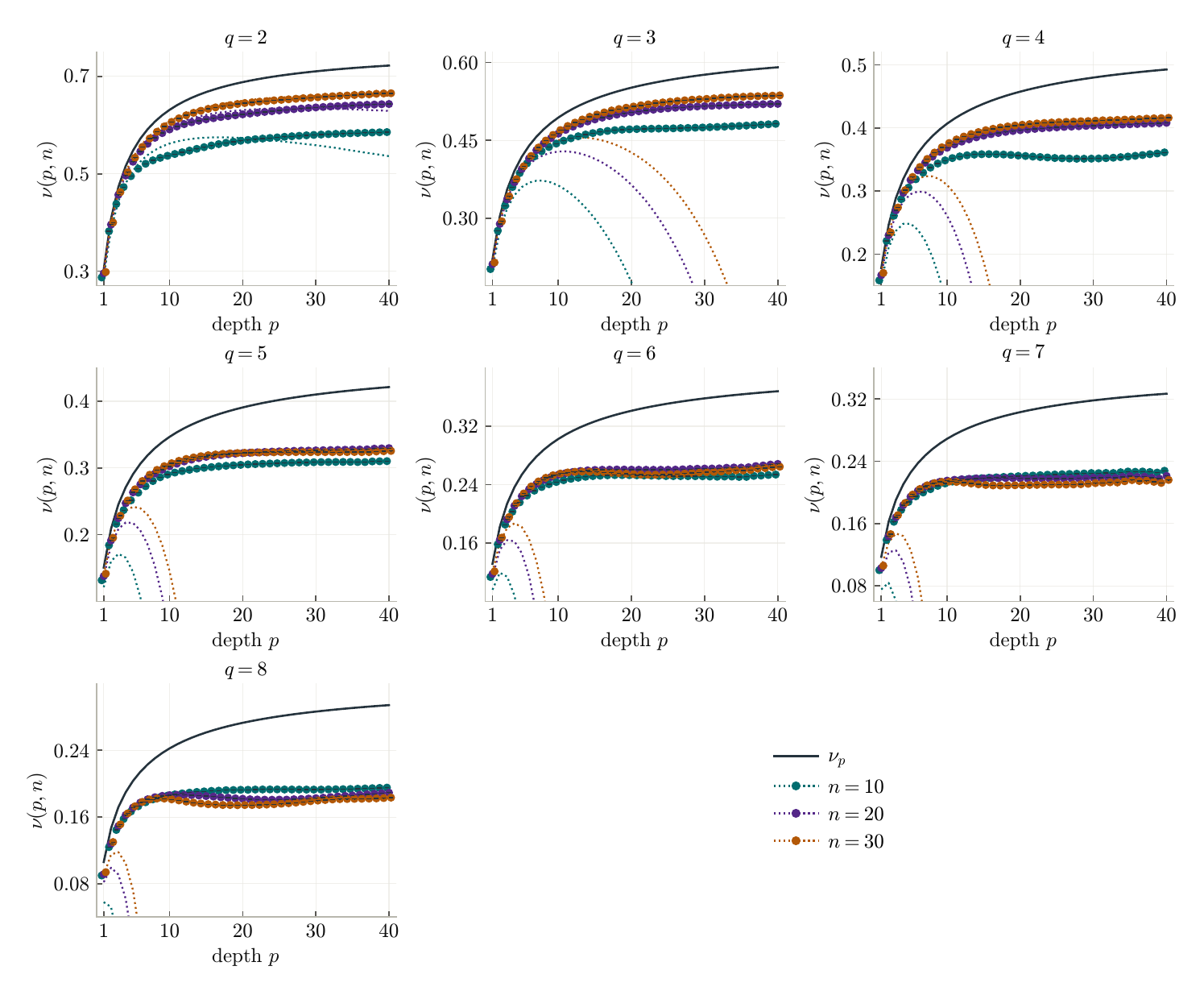}
  \caption{\textbf{Finite-size energies for all spin glass orders.} Finite-size energy densities and their predictions as a function of depth $p$ for all spin orders $q$. Finite-size energy densities (dots) are estimated from statevector simulation of randomly sampled instances, with vertical whiskers denoting the $\pm 3\,\mathrm{SEM}$ confidence interval. These statistical estimates are compared to analytic infinite-size energy densities (solid lines) and finite-size expansion up to order $1/n$ (dotted lines). For each size $n$ and interaction degree $q$, the leading-order finite-size prediction eventually diverges from the finite-size estimate for large $p$. The divergences occurs earlier as $q$ increases or $n$ decreases. For large $p$, the finite-size energy is better predicted by the infinite-size energy than its expansion to order $1/n$.}
  \label{fig:allq-depth}
\end{figure*}

\begin{figure*}[t]
  \centering
  \includegraphics[width=\textwidth]{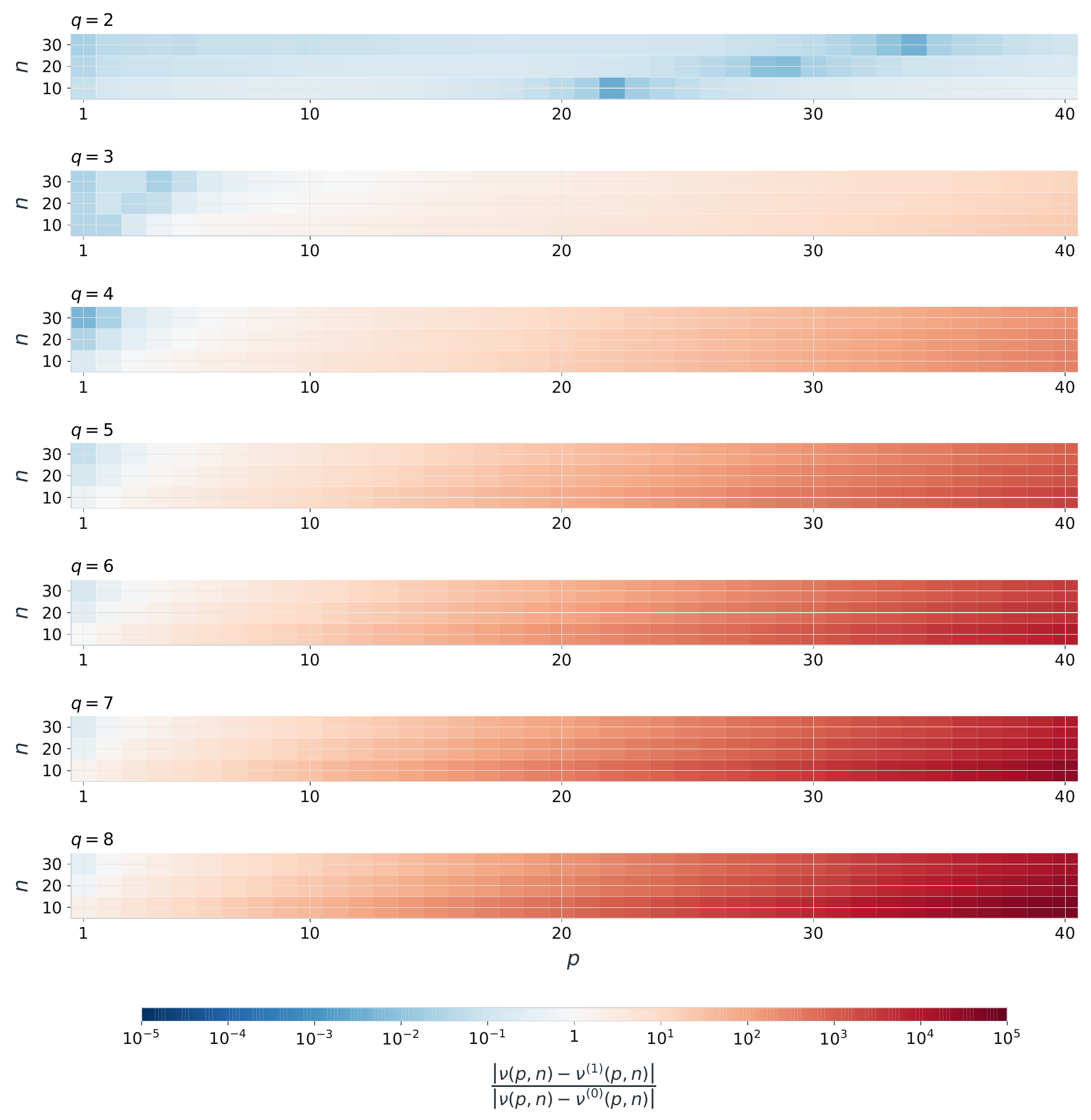}
  \caption{\textbf{Ratio of leading-order-finite size to infinite-size prediction error for energy density.} Ratio of prediction error from leading-order finite-size correction, to prediction error from infinite-size limit. The data is identical to Fig.~\ref{fig:allq-depth}, but restricted to sizes $n \in \{10, 20, 30\}$ common to all covered values $2 \leq q \leq 8$ and $1 \leq p \leq \pReach$. A ratio below $1$ (blue shades) means the leading-order finite-size prediction $\nu^{(1)}\left(p, n\right)$ outperforms the infinite-size one $\nu^{(0)}\left(p, n\right)$. A ratio above $1$ (red shades) means the infinite-size limit provides a better prediction. The relative prediction error of the infinite-size density, $\left|\nu(p, n) - \nu^{(0)}(p, n)\right|/\left|\nu(p, n)\right|$, is bounded by $0.7$ over the data range, so a ratio $r$ guarantees at least a relative error $0.7r$ for the leading-order finite-size prediction. For the quadratic Sherrington-Kirkpatrick model case ($q = 2$), the leading-order finite-size correction improves energy prediction for all covered $(p, n)$. As the interaction order $q$ increases, the $(p, n)$ region of utility of the leading-order correction increasingly shrinks towards the large $n$ and small $p$ corner of the figure.}
  \label{fig:infinite_size_vs_leading_order_finite_size_prediction_error_ratio}
\end{figure*}

Figure~\ref{fig:allq-depth}, extending Fig.~\ref{fig:schematic}(c) to further pure spin models, compares finite-size energies derived from empirical averages to estimates from perturbative finite-size expansion up to order $1/n$. For each size $n$, as the interaction degree $q$ increases, the finite-size prediction to order $1/n$ diverges from the ground truth at smaller $p$; for large $p$, the infinite-size limit predicts the energy better than including the first-order finite-size correction. Figure~\ref{fig:infinite_size_vs_leading_order_finite_size_prediction_error_ratio} quantifies this crossover through the ratio of the two prediction errors at each $(p,q,n)$.

\section{Depth dependence of the relative leading correction}
\label{app:relative-c1-scaling}

\begin{figure}[ht!]
  \centering
  \includegraphics[width=\textwidth]{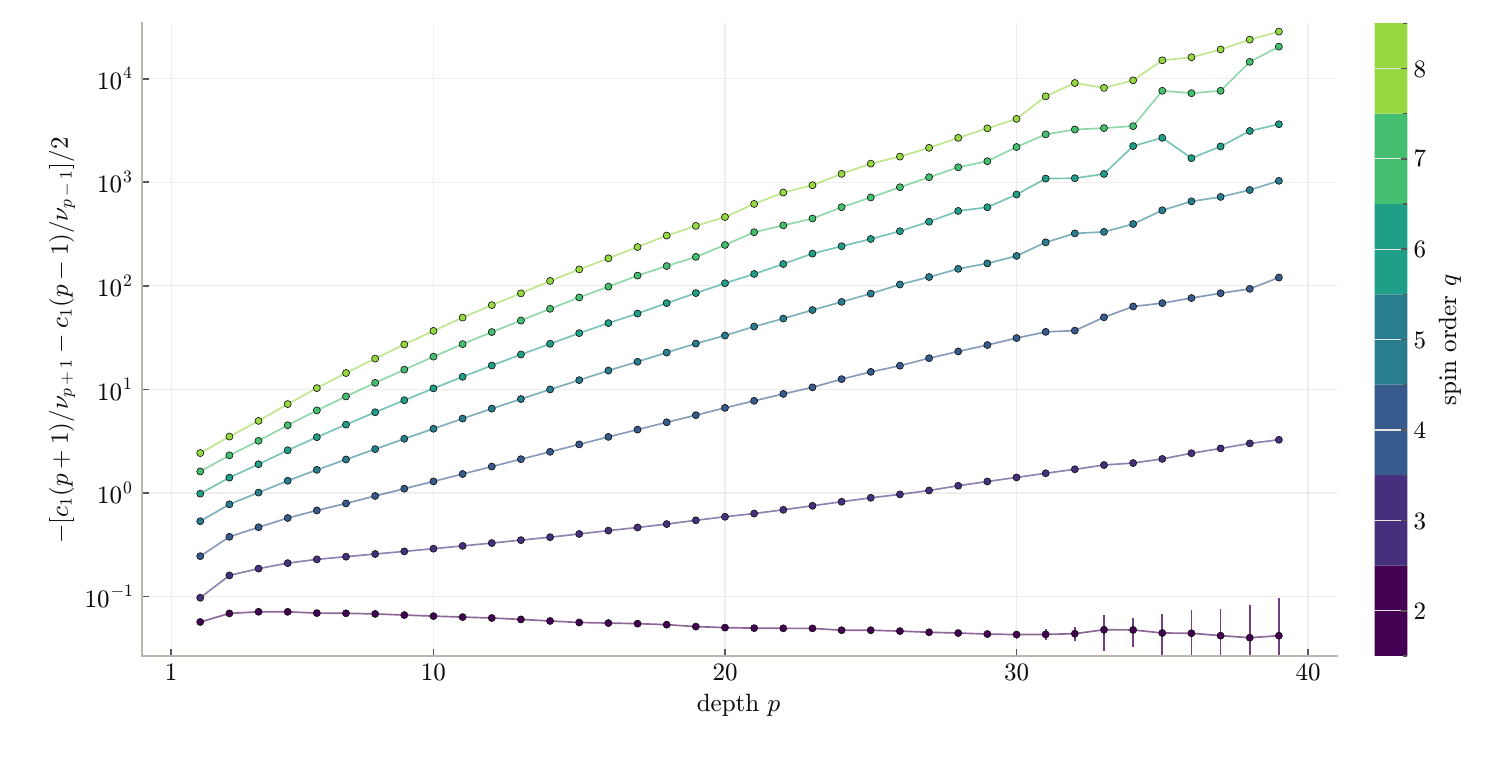}
  \caption{\textbf{Change per layer of the relative leading correction.}
    For SK this rate generally decreases with depth, whereas for
    higher spin orders it increases.
    Error bars  propagate the uncertainties of $c_1$, with bars that would reach zero running
    off the bottom edge; differences involving a depth computed at a single
    cutoff have none.}
  \label{fig:relative-c1-scaling}
\end{figure}

Figure~\ref{fig:relative-c1-scaling} shows how the relative leading
correction $r_q(p)=-c_1(p)/\nu_p$ changes per layer, through the central
difference
\begin{equation}
  \Delta r_q(p)=\frac{r_q(p+1)-r_q(p-1)}{2}
  =-\frac{1}{2}\left[\frac{c_1(p+1)}{\nu_{p+1}}-\frac{c_1(p-1)}{\nu_{p-1}}\right].
  \label{eq:relative-c1-change}
\end{equation}
The error bars propagate the uncertainty $\sigma$ of each coefficient
(Appendix~\ref{app:stability}) as $\delta r_q=\sigma/\nu_p$, treating the
two depths as independent and $\nu_p$ as exact.
For SK, this change per layer decreases with depth beyond $p\approx4$,
whereas for $q\ge3$ it increases with depth. Beyond $p\approx30$,
neighboring values scatter about these trends, within the error bars for
SK but by far more than them for $q=6$, $7$ and $8$, whose error bars
reflect only the cutoff sensitivity.

\section{Tabulated correction coefficients}
\label{app:coefficients}

Tables~\ref{tab:coefficients-leading}--\ref{tab:coefficients-depth-one}
collect the signed coefficients underlying the three main-text figures,
at the same thermodynamic-limit schedules held fixed as $n$ varies.
Table~\ref{tab:coefficients-leading} gives the numerical leading
coefficients for all studied depths and spin orders.
Table~\ref{tab:coefficients-sk} gives the independently enumerated
SK coefficients through fourth order.
Table~\ref{tab:coefficients-depth-one} gives the exact depth-one
Taylor coefficients through tenth order. Values are rounded to five
significant digits for compactness.

\begin{table*}[p]
  \centering
  \small
  \setlength{\tabcolsep}{3pt}
  \caption{Leading coefficients $c_1(p,q)$ used in Fig.~\ref{fig:schematic}(b), rounded to five significant digits at the frozen schedules.}
  \label{tab:coefficients-leading}
  \begin{tabular}{rrrrrrrr}
    \toprule
    $p$ & $q=2$ & $q=3$ & $q=4$ & $q=5$ & $q=6$ & $q=7$ & $q=8$ \\
    \midrule
    1 & $-0.15163$ & $-0.18332$ & $-0.23416$ & $-0.29341$ & $-0.35569$ & $-4.1851\times10^{-1}$ & $-4.8071\times10^{-1}$ \\
    2 & $-0.22233$ & $-0.26645$ & $-0.36159$ & $-0.48660$ & $-0.62949$ & $-7.8344\times10^{-1}$ & $-9.4441\times10^{-1}$ \\
    3 & $-0.29007$ & $-0.36408$ & $-0.52216$ & $-0.73964$ & $-1.0008$ & $-1.2950\times10^{0}$ & $-1.6146\times10^{0}$ \\
    4 & $-0.35230$ & $-0.46882$ & $-0.70979$ & $-1.0536$ & $-1.4836$ & $-1.9875\times10^{0}$ & $-2.5538\times10^{0}$ \\
    5 & $-0.41431$ & $-0.58463$ & $-0.93741$ & $-1.4636$ & $-2.1481$ & $-2.9742\times10^{0}$ & $-3.9318\times10^{0}$ \\
    6 & $-0.47249$ & $-0.71209$ & $-1.2145$ & $-1.9953$ & $-3.0593$ & $-4.3917\times10^{0}$ & $-5.9783\times10^{0}$ \\
    7 & $-0.52950$ & $-0.84782$ & $-1.5368$ & $-2.6751$ & $-4.2866$ & $-6.3731\times10^{0}$ & $-8.9126\times10^{0}$ \\
    8 & $-0.58534$ & $-0.99243$ & $-1.9209$ & $-3.5379$ & $-5.9287$ & $-9.1108\times10^{0}$ & $-1.3074\times10^{1}$ \\
    9 & $-0.63977$ & $-1.1464$ & $-2.3757$ & $-4.6401$ & $-8.1144$ & $-1.2857\times10^{1}$ & $-1.8873\times10^{1}$ \\
    10 & $-0.69236$ & $-1.3101$ & $-2.9139$ & $-6.0349$ & $-10.997$ & $-1.7935\times10^{1}$ & $-2.6921\times10^{1}$ \\
    11 & $-0.74397$ & $-1.4846$ & $-3.5514$ & $-7.7945$ & $-14.787$ & $-2.4797\times10^{1}$ & $-3.7850\times10^{1}$ \\
    12 & $-0.79394$ & $-1.6707$ & $-4.3081$ & $-10.025$ & $-19.733$ & $-3.3896\times10^{1}$ & $-5.2769\times10^{1}$ \\
    13 & $-0.84327$ & $-1.8699$ & $-5.2052$ & $-12.813$ & $-26.119$ & $-4.5890\times10^{1}$ & $-7.2322\times10^{1}$ \\
    14 & $-0.89011$ & $-2.0826$ & $-6.2687$ & $-16.286$ & $-34.343$ & $-6.1426\times10^{1}$ & $-9.8061\times10^{1}$ \\
    15 & $-0.93618$ & $-2.3105$ & $-7.5262$ & $-20.621$ & $-44.805$ & $-8.1937\times10^{1}$ & $-1.3253\times10^{2}$ \\
    16 & $-0.97999$ & $-2.5565$ & $-9.0183$ & $-25.955$ & $-58.214$ & $-1.0819\times10^{2}$ & $-1.7650\times10^{2}$ \\
    17 & $-1.0247$ & $-2.8216$ & $-10.789$ & $-32.660$ & $-74.865$ & $-1.4183\times10^{2}$ & $-2.3363\times10^{2}$ \\
    18 & $-1.0671$ & $-3.1050$ & $-12.873$ & $-40.680$ & $-95.613$ & $-1.8527\times10^{2}$ & $-3.0734\times10^{2}$ \\
    19 & $-1.1097$ & $-3.4142$ & $-15.341$ & $-50.827$ & $-122.28$ & $-2.3778\times10^{2}$ & $-4.0340\times10^{2}$ \\
    20 & $-1.1487$ & $-3.7497$ & $-18.231$ & $-62.960$ & $-155.21$ & $-3.0360\times10^{2}$ & $-5.1928\times10^{2}$ \\
    21 & $-1.1896$ & $-4.1122$ & $-21.667$ & $-77.610$ & $-196.83$ & $-3.9269\times10^{2}$ & $-6.6310\times10^{2}$ \\
    22 & $-1.2275$ & $-4.5012$ & $-25.654$ & $-95.801$ & $-247.31$ & $-5.0993\times10^{2}$ & $-8.6784\times10^{2}$ \\
    23 & $-1.2678$ & $-4.9293$ & $-30.353$ & $-117.03$ & $-312.20$ & $-6.3429\times10^{2}$ & $-1.1141\times10^{3}$ \\
    24 & $-1.3053$ & $-5.3955$ & $-35.738$ & $-143.61$ & $-393.35$ & $-7.9312\times10^{2}$ & $-1.4013\times10^{3}$ \\
    25 & $-1.3426$ & $-5.9080$ & $-42.493$ & $-174.57$ & $-484.95$ & $-9.9965\times10^{2}$ & $-1.8033\times10^{3}$ \\
    26 & $-1.3800$ & $-6.4650$ & $-50.036$ & $-212.98$ & $-597.16$ & $-1.2481\times10^{3}$ & $-2.2695\times10^{3}$ \\
    27 & $-1.4159$ & $-7.0631$ & $-58.947$ & $-259.79$ & $-728.24$ & $-1.5725\times10^{3}$ & $-2.8225\times10^{3}$ \\
    28 & $-1.4513$ & $-7.7265$ & $-69.543$ & $-313.92$ & $-898.54$ & $-1.9662\times10^{3}$ & $-3.5136\times10^{3}$ \\
    29 & $-1.4860$ & $-8.4657$ & $-81.657$ & $-381.21$ & $-1111.8$ & $-2.4708\times10^{3}$ & $-4.3776\times10^{3}$ \\
    30 & $-1.5199$ & $-9.2690$ & $-95.807$ & $-451.48$ & $-1316.6$ & $-2.9988\times10^{3}$ & $-5.4413\times10^{3}$ \\
    31 & $-1.5537$ & $-10.156$ & $-112.39$ & $-544.05$ & $-1667.3$ & $-3.8875\times10^{3}$ & $-6.7641\times10^{3}$ \\
    32 & $-1.5877$ & $-11.125$ & $-131.17$ & $-671.93$ & $-2109.0$ & $-4.8773\times10^{3}$ & $-9.3809\times10^{3}$ \\
    33 & $-1.6224$ & $-12.185$ & $-148.91$ & $-813.38$ & $-2469.8$ & $-5.9907\times10^{3}$ & $-1.2067\times10^{4}$ \\
    34 & $-1.6621$ & $-13.359$ & $-180.23$ & $-951.80$ & $-2995.0$ & $-7.0579\times10^{3}$ & $-1.4169\times10^{4}$ \\
    35 & $-1.6963$ & $-14.525$ & $-211.33$ & $-1147.5$ & $-4112.9$ & $-8.2767\times10^{3}$ & $-1.7745\times10^{4}$ \\
    36 & $-1.7315$ & $-15.925$ & $-247.73$ & $-1405.2$ & $-4972.6$ & $-1.2049\times10^{4}$ & $-2.3027\times10^{4}$ \\
    37 & $-1.7653$ & $-17.439$ & $-287.08$ & $-1701.7$ & $-5384.3$ & $-1.3030\times10^{4}$ & $-2.7257\times10^{4}$ \\
    38 & $-1.7970$ & $-19.169$ & $-332.27$ & $-2018.2$ & $-6623.3$ & $-1.7088\times10^{4}$ & $-3.4368\times10^{4}$ \\
    39 & $-1.8280$ & $-21.067$ & $-380.41$ & $-2418.5$ & $-7708.5$ & $-2.2585\times10^{4}$ & $-4.1388\times10^{4}$ \\
    40 & $-1.8623$ & $-23.108$ & $-452.40$ & $-2898.6$ & $-9329.3$ & $-3.0507\times10^{4}$ & $-5.1311\times10^{4}$ \\
    \bottomrule
  \end{tabular}
\end{table*}

\begin{table*}[p]
  \centering
  \small
  \setlength{\tabcolsep}{3pt}
  \caption{Independently enumerated SK coefficients $c_k(p)$ used in Fig.~\ref{fig:ck-coefficients}(a), rounded to five significant digits. Dashes denote orders beyond the computed depth range.}
  \label{tab:coefficients-sk}
  \begin{tabular}{rrrrr}
    \toprule
    $p$ & $c_1(p)$ & $c_2(p)$ & $c_3(p)$ & $c_4(p)$ \\
    \midrule
    1 & $-0.15163$ & $-0.11372$ & $-0.03159$ & $-0.0055283$ \\
    2 & $-0.22233$ & $-0.31286$ & $-0.28647$ & $-0.17664$ \\
    3 & $-0.29007$ & $-0.48032$ & $-0.72799$ & $-1.2986$ \\
    4 & $-0.3523$ & $-0.59885$ & $-1.1585$ & $-3.8707$ \\
    5 & $-0.41431$ & $-0.75104$ & $-1.978$ & $-8.6059$ \\
    6 & $-0.47249$ & $-0.87671$ & $-2.9639$ & $-17.417$ \\
    7 & $-0.5295$ & $-0.97629$ & $-4.1795$ & $-32.75$ \\
    8 & $-0.58534$ & $-1.0547$ & $-5.5514$ & $-59.096$ \\
    9 & $-0.63977$ & $-1.1051$ & $-6.9884$ & $-99.941$ \\
    \bottomrule
  \end{tabular}
\end{table*}

\begin{table*}[p]
  \centering
  \small
  \setlength{\tabcolsep}{3pt}
  \caption{Exact depth-one Taylor coefficients $c_k(1,q)$ used in Fig.~\ref{fig:ck-depth-one}(a), evaluated at the frozen schedules and rounded to five significant digits.}
  \label{tab:coefficients-depth-one}
  \begin{tabular}{rrrrrrrr}
    \toprule
    $k$ & $q=2$ & $q=3$ & $q=4$ & $q=5$ & $q=6$ & $q=7$ & $q=8$ \\
    \midrule
    1 & $-0.15163$ & $-0.18332$ & $-0.23416$ & $-0.29341$ & $-0.35569$ & $-0.41851$ & $-0.48071$ \\
    2 & $-0.11372$ & $-0.21147$ & $-0.21141$ & $-0.091495$ & $0.1259$ & $0.41455$ & $0.75137$ \\
    3 & $-0.03159$ & $1.3058$ & $7.6668$ & $21.909$ & $46.849$ & $85.449$ & $140.87$ \\
    4 & $-0.0055283$ & $2.588$ & $-1.1671$ & $-64.809$ & $-291.55$ & $-840.15$ & $-1930.3$ \\
    5 & $-7.1078\times10^{-4}$ & $-6.4483$ & $-192.7$ & $-1078.3$ & $-3353.7$ & $-7674.8$ & $-1.4587\times10^{4}$ \\
    6 & $-7.2394\times10^{-5}$ & $-26.801$ & $25.392$ & $7170.1$ & $6.0688\times10^{4}$ & $2.8324\times10^{5}$ & $9.6672\times10^{5}$ \\
    7 & $-6.1112\times10^{-6}$ & $9.4554$ & $3832.4$ & $3.6303\times10^{4}$ & $-6732.2$ & $-1.2858\times10^{6}$ & $-8.6814\times10^{6}$ \\
    8 & $-4.4071\times10^{-7}$ & $157.6$ & $-1894.8$ & $-7.1537\times10^{5}$ & $-1.0651\times10^{7}$ & $-7.4697\times10^{7}$ & $-3.4968\times10^{8}$ \\
    9 & $-2.7748\times10^{-8}$ & $100.03$ & $-6.1213\times10^{4}$ & $2.2790\times10^{5}$ & $7.3896\times10^{7}$ & $1.1607\times10^{9}$ & $9.3061\times10^{9}$ \\
    10 & $-1.5506\times10^{-9}$ & $-605.27$ & $6.6572\times10^{4}$ & $6.8080\times10^{7}$ & $1.5954\times10^{9}$ & $1.3240\times10^{10}$ & $5.0240\times10^{10}$ \\
    \bottomrule
  \end{tabular}
\end{table*}

\section{Statevector sampling statistics}
\label{app:sampling}

Each simulated energy is averaged over $M$ disorder realizations, with
sampling standard error $\mathrm{SEM}=s/\sqrt{M}$ for sample standard
deviation $s$; error bars show $\pm3$ SEM, and depth-one energies are
exact. Tables~\ref{tab:sampling-depth} and~\ref{tab:sampling-sk} summarize the minimum number $M$ of disorder realizations and the maximum normalized SEM, $n\,\mathrm{SEM}/\nu_p$, for the depth scans and the higher-precision SK comparison, respectively.

\begin{table}[htbp]
  \centering
  \small
  \caption{Disorder sampling of the depth scans in Figs.~\ref{fig:schematic}(c) and~\ref{fig:allq-depth}. For each spin order $q$ and size $n$, the smallest number $M$ of disorder realizations and the largest normalized SEM over the depths $p=2,\ldots,40$, rounded to two significant digits.}
  \label{tab:sampling-depth}
  \begin{tabular}{rrrrrrr}
    \toprule
    & \multicolumn{2}{c}{$n=10$} & \multicolumn{2}{c}{$n=20$} & \multicolumn{2}{c}{$n=30$} \\
    $q$ & $\min M$ & $\max n\,\mathrm{SEM}/\nu_p$ & $\min M$ & $\max n\,\mathrm{SEM}/\nu_p$ & $\min M$ & $\max n\,\mathrm{SEM}/\nu_p$ \\
    \midrule
    2 & $2.0\times10^{8}$ & $1.3\times10^{-4}$ & $9.9\times10^{5}$ & $2.2\times10^{-3}$ & $4.3\times10^{4}$ & $1.0\times10^{-2}$ \\
    3 & $2.0\times10^{8}$ & $7.8\times10^{-5}$ & $9.9\times10^{5}$ & $1.1\times10^{-3}$ & $9.2\times10^{3}$ & $1.0\times10^{-2}$ \\
    4 & $2.0\times10^{8}$ & $8.8\times10^{-5}$ & $9.9\times10^{5}$ & $1.0\times10^{-3}$ & $1.2\times10^{4}$ & $7.6\times10^{-3}$ \\
    5 & $2.0\times10^{8}$ & $5.3\times10^{-5}$ & $1.0\times10^{4}$ & $4.9\times10^{-3}$ & $1.2\times10^{4}$ & $3.8\times10^{-3}$ \\
    6 & $1.8\times10^{8}$ & $7.6\times10^{-5}$ & $1.0\times10^{4}$ & $4.6\times10^{-3}$ & $3.1\times10^{3}$ & $3.6\times10^{-3}$ \\
    7 & $1.0\times10^{4}$ & $5.0\times10^{-3}$ & $1.0\times10^{4}$ & $3.6\times10^{-3}$ & $3.1\times10^{3}$ & $2.5\times10^{-3}$ \\
    8 & $3.9\times10^{6}$ & $2.5\times10^{-4}$ & $1.0\times10^{4}$ & $3.5\times10^{-3}$ & $9.2\times10^{3}$ & $1.1\times10^{-3}$ \\
    \bottomrule
  \end{tabular}
\end{table}

\begin{table}[htbp]
  \centering
  \small
  \caption{Disorder sampling of the higher-precision SK comparison in Fig.~\ref{fig:ck-coefficients}(b). For each depth $p$, the smallest number $M$ of disorder realizations and the largest normalized SEM over the sizes $n=8,\ldots,30$, rounded to two significant digits.}
  \label{tab:sampling-sk}
  \begin{tabular}{rrr}
    \toprule
    $p$ & $\min M$ & $\max n\,\mathrm{SEM}/\nu_p$ \\
    \midrule
    2 & $2.0\times10^{6}$ & $1.0\times10^{-3}$ \\
    3 & $2.4\times10^{6}$ & $1.0\times10^{-3}$ \\
    4 & $2.8\times10^{6}$ & $1.0\times10^{-3}$ \\
    5 & $3.2\times10^{6}$ & $1.0\times10^{-3}$ \\
    6 & $3.6\times10^{6}$ & $1.0\times10^{-3}$ \\
    7 & $4.1\times10^{6}$ & $9.8\times10^{-4}$ \\
    8 & $4.4\times10^{6}$ & $9.8\times10^{-4}$ \\
    9 & $4.7\times10^{6}$ & $9.8\times10^{-4}$ \\
    \bottomrule
  \end{tabular}
\end{table}

\clearpage
\onecolumngrid
\begingroup
\let\bra\arxivSIbra
\let\ket\arxivSIket
\let\braket\arxivSIbraket
\let\Re\arxivSIRe
\let\Im\arxivSIIm
\allowdisplaybreaks
\setlength{\parindent}{0pt}
\setlength{\parskip}{0.5\baselineskip plus 2pt}
\setlength{\topsep}{1em}
\setcounter{section}{0}
\setcounter{subsection}{0}
\setcounter{subsubsection}{0}
\setcounter{equation}{0}
\setcounter{figure}{0}
\setcounter{table}{0}
\renewcommand{\thesection}{S\arabic{section}}
\renewcommand{\thesubsection}{\thesection.\arabic{subsection}}
\renewcommand{\thesubsubsection}{\thesubsection.\arabic{subsubsection}}
\renewcommand{\theequation}{S\arabic{equation}}
\renewcommand{\thefigure}{S\arabic{figure}}
\renewcommand{\thetable}{S\arabic{table}}
\renewcommand{\theHsection}{supplement.\arabic{section}}
\renewcommand{\theHsubsection}{\theHsection.\arabic{subsection}}
\renewcommand{\theHsubsubsection}{\theHsubsection.\arabic{subsubsection}}
\renewcommand{\theHequation}{supplement.\arabic{equation}}
\renewcommand{\theHfigure}{supplement.\arabic{figure}}
\renewcommand{\theHtable}{supplement.\arabic{table}}
\makeatletter
\@removefromreset{equation}{section}
\let\theequation@prefix\@empty
\let\@sectioncntformat\arxivMainSectionFormat
\let\@hangfrom@section\arxivMainSectionHeading
\let\arxivAddToContents\addtocontents
\renewcommand{\addtocontents}[2]{%
  \def\arxivContentsExtension{#1}%
  \def\arxivMainContentsExtension{toc}%
  \ifx\arxivContentsExtension\arxivMainContentsExtension
    \arxivAddToContents{sitoc}{#2}%
  \else
    \arxivAddToContents{#1}{#2}%
  \fi
}
\makeatother
\captionsetup[subfloat]{position=bottom,skip=10pt}
\pdfbookmark[0]{Supplementary Information}{supplementary-information}
\begin{center}
{\large\bfseries Supplementary Information:\\ Finite-size corrections to the quantum approximate optimization
  algorithm on arbitrary order spin glasses\par}
\end{center}

\supplementarycontents

\section{Derivation of finite-size corrections}

In this section, we rigorously derive the asymptotic expansion formulae for the disorder-averaged energy of a spin-glass QAOA in the infinite-size limit. More precisely, we prove the expansion exists for a sufficiently small total dephasing angle $\sum_{1 \leq t \leq p}|\gamma_t|$ which we do not seek to compute. We believe this limitation reflects a shortcoming of our analytic methods rather than an intrinsic property of the asymptotic expansion, and that asymptotic series in fact converges absolutely unconditionally on the total dephasing angle for any $p \geq 1$ and any size $n \geq q_{\max}$. Section~\ref{si:sec:path_integral_expansion} starts by recalling the spin path integral expansion of QAOA expectation values and outline the general proof plan. Next, Section~\ref{si:sec:gaussian_measure_reduction_heuristic} gives a heuristic account of the reduction to the quadratic Sherrington-Kirkpatrick case, starting from an arbitrary order spin glass model. Combining this account with the simplified treatment of the quadratic SK case from the main text already yields concrete expansion formula in principle. Section~\ref{si:sec:gaussian_measure_reduction_rigorous} then fleshes out the reduction argument in full rigor. Following this reduction, asymptotic expansion of the QAOA energy density amounts to asymptotic expansion of centered, scaled, moments of order bounded independently of size. Section~\ref{si:sec:centered_overlap_moments_generating_function} derives an integral representation of the generating function for these moments, and estimates of this function. Finally, based on these estimates, Section~\ref{si:sec:centered_overlap_moments_asymptotic_expansion} computes an asymptotic expansion of the moments, ultimately providing an asymptotic expansion of the disorder-averaged energy density. 

\subsection{Path integral representation of spin-glass QAOA energy density and outline of asymptotic expansion}
\label{si:sec:path_integral_expansion}

Throughout Sections~\ref{si:sec:path_integral_expansion}--\ref{si:sec:gaussian_measure_reduction_rigorous}, let $n,p\geq1$, let the QAOA angles be real, and let
\begin{align}
    \xi(x) & = \sum_{d=0}^{\deg\xi}c_dx^d, & c_d & \geq0,
\end{align}
be a finite mixture polynomial. Let $\bm G$ be the spin-boson fixed-point matrix given by the thermodynamic-limit analysis of Ref.~\cite{companion_kspin}; in particular, its entries have modulus at most $1$ and it satisfies the fixed-point and index-flip symmetries used below. Following notations of Ref.~\cite{companion_kspin}, the disorder-averaged path integral measure of spin-glass QAOA over $n$ spins can be written as:
\begin{align}
    \mu\left(\bm{z}\right) & = \mu_C\left(\bm{z}\right)\mu_B\left(\bm{z}\right),\\
    \mu_C\left(\bm{z}\right) & = \exp\left(-\frac{n}{2}\sum_{t, u \in \mathcal{T}_{p - 1}}\Gamma_t\Gamma_u\xi\left(\frac{1}{n}\left\langle  \bm{z}^{[t]}, \bm{z}^{[u]} \right\rangle\right)\right),\\
    \mu_B\left(\bm{z}\right) & := \prod_{j \in [n]}f\left(\bm{z}_j\right).
\end{align}
For all number of layers $q \geq 1$, we defined labeling
\begin{align}
    \mathcal{T}_q & := \left\{1, 2, \ldots, q, q + 1, -q - 1, -q, \ldots, -2, -1\right\}
\end{align}
for each circuit layer and its inverse. We introduce notation
\begin{align}
    \bm{\Gamma} := \left(\Gamma_1, \ldots, \Gamma_p, \Gamma_{-p}, \ldots, \Gamma_{-1}\right):= \left(\gamma_1, \ldots, \gamma_p, -\gamma_p, \ldots, -\gamma_1\right)\in \mathbb{R}^{\mathcal{T}_{p - 1}}
\end{align}
for $\bm{\gamma}$ angles occurring in QAOA layers and their inverse, and the following tensor of a spin path:
\begin{align}
    f\left(\bm{a}\right) & := \frac{1}{2}\bm{1}\left[a_{p + 1} = a_{-p - 1}\right]\prod_{1 \leq t \leq p}\bra{a_t}e^{i\beta_tX}\ket{a_{t + 1}}\bra{a_{-t - 1}}e^{-i\beta_tX}\ket{a_{-t}},\\
    \bm{a} & = \left(a_1, \ldots, a_p, a_{p + 1}, a_{-p - 1}, a_{-p}, \ldots, a_{-1}\right) \in \{1, -1\}^{\mathcal{T}_p}.
\end{align}
From this measure, various useful QAOA quantities such as the disorder-averaged energy density of time autocorrelations can be expressed. Specifically, the disorder-averaged energy density reads:
\begin{align}
    \nu_n & = \sum_{t \in \mathcal{T}_{p - 1}}i\Gamma_t\left\langle \xi\left(\frac{1}{n}\left\langle \bm{z}^{[p + 1]}, \bm{z}^{[t]} \right\rangle\right) \right\rangle_{\mu\left(\bm{z}; n\right)}.\label{si:eq:qaoa_energy_density}
\end{align}
Centering the two-times overlaps around the corresponding $\bm{G}$ entries,
\begin{align}
    \nu_n & = \sum_{t \in \mathcal{T}_{p - 1}}i\Gamma_t\left\langle \xi\left(G_{p + 1, t} + \frac{1}{n}\left\langle \bm{z}^{[p + 1]}, \bm{z}^{[t]} \right\rangle - G_{p + 1, t}\right) \right\rangle_{\mu\left(\bm{z}; n\right)}\\
    & = \sum_{t \in \mathcal{T}_{p - 1}}i\Gamma_t\sum_{0 \leq d \leq \mathrm{deg}(\xi)}\frac{\xi^{(d)}\left(G_{p + 1, t}\right)}{d!}\left\langle \left(\frac{1}{n}\left\langle \bm{z}^{[p + 1]}, \bm{z}^{[t]} \right\rangle - G_{p + 1, t}\right)^d \right\rangle_{\mu\left(\bm{z}; n\right)}\nonumber\\
    & = \sum_{t \in \mathcal{T}_{p - 1}}i\Gamma_t\sum_{0 \leq d \leq \mathrm{deg}(\xi)}\frac{\xi^{(d)}\left(G_{p + 1, t}\right)}{d!}n^{-d/2}\left\langle \delta R_{p + 1, t}\left(\bm{z}\right)^d \right\rangle_{\mu\left(\bm{z}; n\right)},\label{si:eq:energy_density_from_normalized_overlaps}
\end{align}
where we denoted by
\begin{align}
    \delta R_{t, u}\left(\bm{z}\right) & := \sqrt{n}\left(\frac{1}{n}\left\langle \bm{z}^{[t]}, \bm{z}^{[u]} \right\rangle - G_{t, u}\right).\label{si:eq:centered_scaled_moments_definition}
\end{align}
the centered, normalized overlaps between any pair of layers $(t, u) \in \mathcal{T}_p$. By Eq.~\ref{si:eq:energy_density_from_normalized_overlaps}, to expand the thermodynamic energy density to any order in $1/n$, it is sufficient to expand path integral expectations
\begin{align}
    \left\langle \prod_{t, u \in \mathcal{T}_p}\delta R_{t, u}\left(\bm{z}\right)^{r_{t, u}} \right\rangle_{\mu\left(\bm{z}; n\right)}\label{si:eq:full_measure_moment}
\end{align}
of centered, normalized overlaps under the full path integral measure $\mu\left(\bm{z}; n\right)$, with $\left(r_{t, u}\right)_{t, u \in \mathcal{T}_p}$ size-independent moment degrees.

We now outline the steps to obtain asymptotic expansions of such moments up to a target order $1/n^{\ell}$. In Section~\ref{si:sec:gaussian_measure_reduction_rigorous}, we recast generic moment Eq.~\ref{si:eq:full_measure_moment} into one under a Gaussian path integral measure $\mu_2\left(\bm{z}; n\right)$
\begin{align}
    \left\langle \prod_{t, u \in \mathcal{T}_p}\delta R_{t, u}\left(\bm{z}\right)^{r_{t, u}} \right\rangle_{\mu\left(\bm{z}; n\right)} & = \left\langle P^{(\ell)}_{3+}\left(\bm{z}; n\right)\prod_{t, u \in \mathcal{T}_p}\delta R_{t, u}\left(\bm{z}\right)^{r_{t, u}} \right\rangle_{\mu_2\left(\bm{z}; n\right)} + \mathcal{O}\left(n^{-\ell}\right),\label{si:eq:full_measure_moment_gaussian_moments_reduction}
\end{align}
for some polynomial $P_{3+}^{(\ell)}\left(\bm{z}; n\right)$ of depending on spin trajectories $\bm{z}$ only through centered, normalized overlaps; the degree of the polynomial depends on $\ell$ but not on $n$, though coefficients depend on $n$. The Gaussian path integral measure is the full measure for a quadratic problem; with higher-order terms, it needs not arise from a unitary evolution and should only be regarded as an algebraic artifact. The reduction in Eq.~\ref{si:eq:full_measure_moment_gaussian_moments_reduction} is established in Corollary~\ref{si:cor:superquadratic_truncation_quadratic_pseudomeasure}.

The problem therefore reduces to asymptotic expansion of Gaussian measure moments
\begin{align}
    \left\langle \prod_{t, u \in \mathcal{T}_p}\delta R_{t, u}\left(\bm{z}\right)^{m_{t, u}} \right\rangle_{\mu_2\left(\bm{z}; n\right)},
\end{align}
with $\left(m_{t, u}\right)_{t, u \in \mathcal{T}_p}$ size-independent moment degrees. The asymptotic expansion is obtained from an integral representation of the above moment, established in Section~\ref{si:sec:centered_overlap_moments_generating_function}:
\begin{align}
    \left\langle \prod_{t, u \in \mathcal{T}_p}\delta R_{t, u}\left(\bm{z}\right)^{m_{t, u}} \right\rangle_{\mu_2\left(\bm{z}; n\right)} & = \frac{1}{\left(2\pi\right)^{\left|\mathcal{A}_p\right|/2}}\int_{\mathbb{R}^{\mathcal{A}_p}}\!\mathrm{d}\bm{\chi}\,\exp\left(-\frac{1}{2}\bm{\chi}^T\bm{\Sigma}^{-1}\bm{\chi}\right)\varphi_2\left(\frac{\bm{\chi}}{\sqrt{n}}\right)^n\prod_{t, u \in \mathcal{T}_p}\frac{\He_{m_{t, u}}\left(\chi_{t, u}\right)}{\mathcal{G}_{t, u}^{m_{t, u}}},\label{si:eq:gaussian_measure_moment_integral_representation}
\end{align}
with
\begin{align}
    \He_m\left(x\right) & := (-1)^me^{x^2/2}\frac{\mathrm{d}^m}{\mathrm{d}x^m}e^{-x^2/2}
\end{align}
the probabilist's Hermite polynomial, $\varphi_2$ a size-independent function, $\bm{\Sigma} \in \mathbb{C}^{\mathcal{A}_p \times \mathcal{A}_p}$ a complex-valued covariance and $\mathcal{A}_p := \mathcal{T}_p \times \mathcal{T}_p$ the set of layer pairs. The factors $\mathcal{G}_{t, u}$ arise because the Hubbard--Stratonovich field couples to the weighted overlaps $\mathcal{G}_{t, u}\delta R_{t, u}$, as detailed in Proposition~\ref{si:prop:gaussian_mgf_integral_representation}. The above representation yields Gaussian moments as an integral of a polynomial of variables $\bm{\chi} = \left(\chi_{t, u}\right)_{t, u \in \mathcal{T}_p}$, indexed by pairs of layers $t, u$, against some weight $\exp\left(-\bm{\chi}^T\bm{\Sigma}^{-1}\bm{\chi}/2\right)\varphi_2\left(n^{-1/2}\bm{\chi}\right)^n$. The problem then reduces to obtaining an asymptotic expansion of the integral in Eq.~\ref{si:eq:gaussian_measure_moment_integral_representation}. The polynomial basis in this integral is the Hermite basis, but it is more convenient to use the canonical basis to analyze the asymptotic expansion. This motivates the introduction of \textit{integral moments tensors}:
\begin{align}
    \bm{S}_n^{(k)} & := \frac{1}{\left(2\pi\right)^{\left|\mathcal{A}_p\right|/2}}\int_{\mathbb{R}^{\mathcal{A}_p}}\!\mathrm{d}\bm{\chi}\,\exp\left(-\frac{1}{2}\bm{\chi}^T\bm{\Sigma}^{-1}\bm{\chi}\right)\varphi_2\left(\frac{\bm{\chi}}{\sqrt{n}}\right)^n\bm{\chi}^{\otimes k} \in \left(\mathbb{C}^{\mathcal{A}_p}\right)^{\otimes k},\label{si:eq:integral_moments_tensor}
\end{align}
from which all quantities Eq.~\ref{si:eq:gaussian_measure_moment_integral_representation} follow by linearity. Section~\ref{si:sec:centered_overlap_moments_asymptotic_expansion}, then proceeds to derive an asymptotic expansion of the integral moments tensor. The final result is stated in Corollary~\ref{si:cor:asymptotic_expansion_integral_moments_tensor_combinatorial_form}, expressing $\bm{S}_n^{(k)}$ as a weighted combination of tensors $\bm{I}^{(k, \bm{m})}$ of the form
\begin{align}
    I^{(k, \bm{m})}_{\alpha_1, \ldots, \alpha_k} & = \sum_{\mathcal{M}\,\,\mathrm{matching}\,\,\mathrm{of}\,\,[k + D] }\hspace*{5px}\sum_{\alpha_{k + 1}, \ldots, \alpha_{k + D} \in \mathcal{A}_p}C^{(\bm{m},\,\mathrm{conn})}_{\alpha_{k + 1}, \ldots, \alpha_{k + D}}\prod_{\{u, v\} \in \mathcal{M}}\Sigma_{\alpha_u, \alpha_v}.\label{si:eq:integral_moments_tensor_contribution}
\end{align}
In the above, $\bm{m} = \left(m_d\right)_{d \geq 3} \in \mathbb{N}^{\{3, \ldots, \mathrm{deg}(\xi)\}}$ is multiplicities vector; the sets of such vectors is finite for any fixed finite-size correction order. The multiplicities vector defines a tensor product
\begin{align}
    \bm{C}^{(\bm{m},\,\mathrm{conn})} & := \bigotimes_{d \geq 3}\bm{C}^{(d,\,\mathrm{conn})\otimes m_d},
\end{align}
with $\bm{C}^{(d,\,\mathrm{conn})}$ a tensor explicitly computable from time autocorrelations under the spin-boson measure. Specifically, time autocorrelations under the spin-boson measure can be exactly computed as a finite sum of $2^p$ terms; in this work, we also use empirically more efficient version based on a numerical Matrix Product States simulation of the spin-boson. The expansion of integral moments tensor into contributions of the form of Eq.~\ref{si:eq:integral_moments_tensor_contribution} results from Taylor-expanding $\varphi_2\left(n^{-1/2}\bm{\chi}\right)$ to constant-order, and explicitly computing the resulting Gaussian integral of a polynomial. Such an integral can in turn be evaluated by Isserlis theorem, where the sum over matchings in Eq.~\ref{si:eq:integral_moments_tensor_contribution} comes from.

\subsection{Reduction to Gaussian measure moments: heuristics}
\label{si:sec:gaussian_measure_reduction_heuristic}

In this section, we give a heuristic account of the reduction to Gaussian measure moments stated in Eq.~\ref{si:eq:full_measure_moment_gaussian_moments_reduction}. We reexpress the path integral measure in terms of centered overlap
\begin{align}
    \frac{1}{n}\left\langle \bm{z}^{[t]}, \bm{z}^{[u]} \right\rangle - G_{t, u}
\end{align}
by Taylor-expanding the spin glass mixture polynomial around $\bm{G}$:
\begin{align}
    \mu_C\left(\bm{z}; n\right) & = \exp\left(-\frac{n}{2}\sum_{t, u \in \mathcal{T}_{p - 1}}\Gamma_t\Gamma_u\xi\left(\frac{1}{n}\left\langle \bm{z}^{[t]}, \bm{z}^{[u]} \right\rangle\right)\right)\nonumber\\
    & = \exp\left(-\frac{n}{2}\sum_{t, u \in \mathcal{T}_{p - 1}}\Gamma_t\Gamma_u\sum_{d \geq 0}\frac{\xi^{(d)}\left(G_{t, u}\right)}{d!}\left(\frac{1}{n}\left\langle \bm{z}^{[t]}, \bm{z}^{[u]} \right\rangle - G_{t, u}\right)^d\right).\label{si:eq:path_integral_measure_cost_contribution_degree_expansion}
\end{align}
In the above summation over $d$, we single out terms $d \in \{0, 1, 2\}$. The $d = 0$ term equals
\begin{align}
    \sum_{t, u \in \mathcal{T}_{p - 1}}\Gamma_t\Gamma_u\xi\left(G_{t, u}\right) & = 0,
\end{align}
as a special case of the following signed-angle cancellation. For any function $h$ defined on the entries of $\bm{G}$,
\begin{align}
    \sum_{t, u \in \mathcal{T}_{p - 1}}\Gamma_t\Gamma_u h\left(G_{t, u}\right) & = 0.\label{si:eq:signed_angle_g_function_cancellation}
\end{align}
Indeed, fix positive absolute layer indices $r,s \in [p]$ and group the four terms with $(t,u) \in \{r,-r\} \times \{s,-s\}$. If $r \leq s$ and $g:=G_{r,s}$, the index-flip symmetries give $G_{r,-s}=g$ and $G_{-r,s}=G_{-r,-s}=\overline{g}$, so the grouped sum is
\begin{align}
    \Gamma_r\Gamma_s\left(h(g)-h(g)-h(\overline{g})+h(\overline{g})\right) & = 0.
\end{align}
If $s \leq r$, symmetry under exchanging the two indices gives the same cancellation with the middle two terms interchanged. Summing over $r,s$ proves Eq.~\ref{si:eq:signed_angle_g_function_cancellation}. Taking $h=\xi$ gives the displayed $d=0$ cancellation. The $d = 1$ term equals
\begin{align}
    \sum_{t, u \in \mathcal{T}_{p - 1}}\Gamma_t\Gamma_u\xi'\left(G_{t, u}\right)\left(\frac{1}{n}\left\langle \bm{z}^{[t]}, \bm{z}^{[u]} \right\rangle - G_{t, u}\right) & = \frac{1}{n}\sum_{t, u \in \mathcal{T}_{p - 1}}\Gamma_t\Gamma_u\xi'\left(G_{t, u}\right)\left\langle \bm{z}^{[t]}, \bm{z}^{[u]} \right\rangle - \sum_{t, u \in \mathcal{T}_{p - 1}}\Gamma_t\Gamma_u\xi'\left(G_{t, u}\right)G_{t, u}\nonumber\\
    & = \frac{1}{n}\sum_{t, u \in \mathcal{T}_{p - 1}}\Gamma_t\Gamma_u\xi'\left(G_{t, u}\right)\left\langle \bm{z}^{[t]}, \bm{z}^{[u]} \right\rangle,
\end{align}
where Eq.~\ref{si:eq:signed_angle_g_function_cancellation}, applied to $h(x)=x\xi'(x)$, makes the second term vanish.

The $d = 2$ contribution from Eq.~\ref{si:eq:path_integral_measure_cost_contribution_degree_expansion} does not transform in any particular way, but will be important to single out for the rest of the analysis. All in all, we expressed:
\begin{align}
    \mu_C\left(\bm{z}; n\right) & = \mu_{C, SB}\left(\bm{z}; n\right)\mu_{C, NSB}\left(\bm{z}; n\right),
\end{align}
with 
\begin{align}
    \mu_{C, SB}\left(\bm{z}; n\right) & = \exp\left(-\frac{1}{2}\sum_{t, u \in \mathcal{T}_{p - 1}}\Gamma_t\Gamma_u\xi'\left(G_{t, u}\right)\left\langle \bm{z}^{[t]}, \bm{z}^{[u]} \right\rangle\right)\label{si:eq:spin_boson_cost_contribution}
\end{align}
the cost contribution to the path integral measure of $n$ decoupled spin-boson systems, and we collected we remaining, non-spin-boson, cost contribution in 
\begin{align}
    \mu_{C, NSB}\left(\bm{z}; n\right) & := \exp\left(-\frac{n}{2}\sum_{t, u \in \mathcal{T}_{p - 1}}\Gamma_t\Gamma_u\sum_{d \geq 2}\frac{\xi^{(d)}\left(G_{t, u}\right)}{d!}\left(\frac{1}{n}\left\langle \bm{z}^{[t]}, \bm{z}^{[u]} \right\rangle - G_{t, u}\right)^d\right).
\end{align}
This non-spin-boson cost contribution can be further split into the $d = 2$, arising from two-body interactions, and terms generated by higher-order interactions:
\begin{align}
    \mu_{C, NSB}\left(\bm{z}; n\right) & = \mu_{C, NSB, 2}\left(\bm{z}; n\right)\mu_{C, NSB, 3+}\left(\bm{z}; n\right),\label{si:eq:non_spin_boson_measure}\\
    \mu_{C, NSB, 2}\left(\bm{z}; n\right) & := \exp\left(-\frac{n}{4}\sum_{t, u \in \mathcal{T}_{p - 1}}\Gamma_t\Gamma_u\xi''\left(G_{t, u}\right)\left(\frac{1}{n}\left\langle \bm{z}^{[t]}, \bm{z}^{[u]} \right\rangle - G_{t, u}\right)^2\right),\label{si:eq:non_spin_boson_measure_quadratic}\\
    \mu_{C, NSB, 3+}\left(\bm{z}; n\right) & := \exp\left(-\frac{n}{2}\sum_{t, u \in \mathcal{T}_{p - 1}}\Gamma_t\Gamma_u\sum_{d \geq 3}\frac{\xi^{(d)}\left(G_{t, u}\right)}{d!}\left(\frac{1}{n}\left\langle \bm{z}^{[t]}, \bm{z}^{[u]} \right\rangle - G_{t, u}\right)^d\right)\label{si:eq:non_spin_boson_measure_superquadratic}
\end{align}
We define the Gaussian part $\mu_2\left(\bm{z}; n\right)$ of the full measure by discarding higher-order interactions in the non-spin-boson part:
\begin{align}
    \mu_2\left(\bm{z}; n\right) & := \mu_{C, 2}\left(\bm{z}; n\right)\mu_B\left(\bm{z}; n\right),\\
    \mu_{C, 2}\left(\bm{z}; n\right) & := \mu_{C, SB}\left(\bm{z}; n\right)\mu_{C, NSB, 2}\left(\bm{z}; n\right).
\end{align}
The full path integral measure can be expressed from the Gaussian one as:
\begin{align}
    \mu\left(\bm{z}; n\right) & = \mu_2\left(\bm{z}; n\right)\mu_{C, NSB, 3+}\left(\bm{z}; n\right),
\end{align}
for a quadratic spin glass ($c_3 = c_4 = \ldots = 0$), $\mu_2 = \mu$ is a path integral measure. In general, $\mu_2$ needs not be a path integral measure realized by a quantum circuit. However, we will still call it the Gaussian part of the path integral measure, or more simply the Gaussian or path integral measure, and will denote
\begin{align}
    \left\langle \varphi\left(\bm{z}\right) \right\rangle_{\mu_{2}\left(\bm{z}; n\right)} & := \sum_{\bm{z} \in \{1, -1\}^{n \times \mathcal{T}_p}}\mu_2\left(\bm{z}; n\right)\varphi\left(\bm{z}\right)
\end{align}
``expectations" taken with respect to this pseudo-measure. We will further refer to $\mu_{C, NSB, 3+}\left(\bm{z}; n\right)$ as the non-Gaussian part of the measure. The main proof idea is to interpret expectations under the full measure as expectations under the Gaussian measure, i.e.
\begin{align}
    \left\langle \varphi\left(\bm{z}\right) \right\rangle_{\mu\left(\bm{z}; n\right)} & = \left\langle \varphi\left(\bm{z}\right)\mu_{C, NSB, 3+}\left(\bm{z}; n\right) \right\rangle_{\mu_2\left(\bm{z}; n\right)},
\end{align}
with $\varphi$ an appropriate test function. To handle the right-hand side, the exponential defining $\mu_{C, NSB,3+}\left(\bm{z}\right)$ is Taylor-expanded. This will be based on the heuristic (rigorously justified later in a specific sense in the small total angle regime) that under the Gaussian path integral measure $\mu_G$, the normalized centered overlaps
\begin{align}
    \delta R_{t, u}\left(\bm{z}\right) & := \sqrt{n}\left(\frac{1}{n}\left\langle \bm{z}^{[t]}, \bm{z}^{[u]} \right\rangle - G_{t, u}\right)
\end{align}
are of order $1$. Recall from the cavity analysis of QAOA in Ref.~\cite{companion_kspin} that in the thermodynamic limit, QAOA concentrates normalized overlaps around the corresponding $\bm{G}$ matrix entries:
\begin{align}
    \frac{1}{n}\left\langle \bm{z}^{[t]}, \bm{z}^{[u]} \right\rangle & \underset{n \to \infty}{\approx} G_{t, u},
\end{align}
so the above magnitude claim on normalized centered overlaps can be regarded as a central limit theorem. Under this magnitude assumption, scaling overlaps appropriately in the expression of the non-Gaussian part of the measure:
\begin{align}
    \mu_{C, NSB, 3+}\left(\bm{z}; n\right) & := \exp\left(-\frac{1}{2}\sum_{t, u \in \mathcal{T}_{p - 1}}\Gamma_t\Gamma_u\sum_{d \geq 3}\frac{\xi^{(d)}\left(G_{t, u}\right)}{d!}n^{1 - d/2}\delta R_{t, u}\left(\bm{z}\right)^d\right)
\end{align}
Due to restriction $d \geq 3$, we see all sum terms in the exponential are irrelevant in the infinite-size limit. More specifically, all terms are of order at most $n^{-1/2}$, and a constant-order Taylor expansion of $\mu_{C, NSB, 3+}\left(\bm{z}\right)$ suffices to estimate expectation $\left\langle \varphi\left(\bm{z}\right)\mu_{C, NSB, 3+}\left(\bm{z}; n\right) \right\rangle_{\mu_2\left(\bm{z}; n\right)}$ to a given constant order in $1/n$. 

\subsection{Reduction to Gaussian measure moments: rigorous estimates}
\label{si:sec:gaussian_measure_reduction_rigorous}

In this section, we rigorously establish the reduction to Gaussian measure moments (up to constant-order finite-size error) claimed in Eq.~\ref{si:eq:full_measure_moment_gaussian_moments_reduction}. Given an arbitrary moment of centered, scaled overlaps under the full measure:
\begin{align}
    \left\langle \prod_{t, u \in \mathcal{T}_p}\delta R_{t, u}\left(\bm{z}\right)^{r_{{t, u}}} \right\rangle_{\mu\left(\bm{z}; n\right)}
\end{align}
under the full measure, we will bound this moment by expressing it in terms of moments under the spin-boson measure $\mu_{SB}\left(\bm{z}; n\right) := \mu_B\left(\bm{z}; n\right)\mu_{C, SB}\left(\bm{z}; n\right)$. This expression is obtained by Taylor-expanding the non-spin-boson part of the path integral measure, defined in Eq.~\ref{si:eq:non_spin_boson_measure}:
\begin{align}
    \mu_{C,\,NSB}\left(\bm{z}; n\right) & = \mu_{C, NSB, 2}\left(\bm{z}; n\right)\mu_{C, NSB, 3+}\left(\bm{z}; n\right)\nonumber\\
    & = \exp\left(-\frac{1}{2}\sum_{t, u \in \mathcal{T}_{p - 1}}\Gamma_t\Gamma_u\sum_{2 \leq d \leq \mathrm{deg}(\xi)}\frac{\xi^{(d)}\left(G_{t, u}\right)}{d!}n^{1 - d/2}\delta R_{t, u}\left(\bm{z}\right)^d\right).
\end{align}
We will then bound a generic centered, scaled moment under spin-boson path integral measure. The following Lemma states the Taylor expansion of the non-spin-boson part of the path integral measure:

\begin{lemma}[Taylor expanding non-spin-boson part of path integral measure]
\label{si:lemma:non_spin_boson_measure_taylor_expansion}
The non-spin-boson part of the cost contribution to the path integral measure has the following absolutely convergent expansion for every $n \geq 1$ and every spin-path matrix $\bm{z}$:
\begin{align}
    \mu_{C,\,NSB}\left(\bm{z}; n\right) & = \sum_{\bm{m} \in \mathbb{Z}_{\geq0}^{\mathcal{I}}}\mu_{C,\,NSB;\,\bm{m}}\left(n\right)\prod_{(d, t, u) \in \mathcal{I}}\delta R_{t, u}\left(\bm{z}\right)^{dm_{d, t, u}},
\end{align}
where the summation tuple is indexed by $\xi$ derivative orders and QAOA layers:
\begin{align}
    \mathcal{I} & := \left\{(d, t, u)\,:\,2 \leq d \leq \mathrm{deg}(\xi), t, u \in \mathcal{T}_{p - 1}\right\},
\end{align}
and
\begin{align}
    \mu_{C,\,NSB;\,\bm{m}}\left(n\right) & := \prod_{(d, t, u) \in \mathcal{I}}\frac{1}{m_{d, t, u}!}\left(-\frac{1}{2}\Gamma_t\Gamma_u\frac{\xi^{(d)}\left(G_{t, u}\right)}{d!}\right)^{m_{d, t, u}}n^{(1 - d/2)m_{d, t, u}}.
\end{align}
\begin{proof}
Write the exponential as the finite product of scalar exponentials indexed by $\mathcal{I}$, expand each factor in its absolutely convergent Taylor series, and multiply the finitely many series. The coefficient and monomial associated with each multi-index are exactly the displayed quantities. If $\mathrm{deg}(\xi)<2$, the index set is empty and both sides equal $1$.
\end{proof}
\end{lemma}

We are interested in bounding centered, scaled, overlap expectations under the spin-boson measure. For that purpose, it is convenient to introduce the generating function for these overlaps:

\begin{definition}[Generating function for expectations of centered, scaled, overlaps under the spin-boson measure]
\label{si:def:spin_boson_moment_generating_function}
The generating function for the expectation of centered, scaled, overlaps under the spin-boson measure is defined as:
\begin{align}
    \psi\left(\bm{\lambda}; n\right) & := \left\langle \exp\left(\sum_{t, u \in \mathcal{T}_p}\lambda_{t, u}\delta R_{t, u}\left(\bm{z}\right)\right) \right\rangle_{\mu_{SB}\left(\bm{z}; n\right)},\\
    \bm{\lambda} & = \left(\lambda_{t, u}\right)_{t, u \in \mathcal{T}_p} \in \mathbb{C}^{\mathcal{T}_p \times \mathcal{T}_p}.
\end{align}
Hence, for all moment degrees $\bm{k} = \left(k_{t, u}\right)_{t, u \in \mathcal{T}_p}$,
\begin{align}
    \left\langle \prod_{t, u \in \mathcal{T}_p}\delta R_{t, u}\left(\bm{z}\right)^{k_{t, u}} \right\rangle_{\mu_{SB}\left(\bm{z}; n\right)} & = \partial_{\bm{k}}\psi\left(\bm{0}_{\mathcal{T}_p \times \mathcal{T}_p}\right),
\end{align}
with $\partial_{\bm{k}}$ the derivative of order $k_{t, u}$ with respect to variable $\lambda_{t, u}$ for all $t, u \in \mathcal{T}_p$.
\end{definition}

The following Proposition computes the moment-generating function of the spin-boson measure and deduces bounds on the moments:

\begin{proposition}[Bounding moments under the spin-boson measure]
\label{si:prop:spin_boson_measure_moments_bound}
The moment-generating function of centered, scaled, overlaps under the spin-boson measure (Definition~\ref{si:def:spin_boson_moment_generating_function}) can be explicitly expressed as:
\begin{align}
    \psi\left(\bm{\lambda}; n\right) & = \left\langle \exp\left(\sum_{t, u \in \mathcal{T}_p}\frac{\lambda_{t, u}}{\sqrt{n}}\left(a_ta_u - G_{t, u}\right)\right) \right\rangle_{\mu_{SB}\left(\bm{a}\right)}^n, \qquad \forall \bm{\lambda} \in \mathbb{C}^{\mathcal{T}_p \times \mathcal{T}_p},
\end{align}
with $\mu_{SB}\left(\bm{a}\right)$ the single-spin spin-boson measure. As a result, any moment characterized by degrees $\bm{k} = \left(k_{t, u}\right)_{t, u \in \mathcal{T}_p}$, with
\begin{align}
    |\bm{k}| & \leq n,
\end{align}
can be bounded as:
\begin{align}
    \left|\left\langle \prod_{t, u \in \mathcal{T}_p}\delta R_{t, u}\left(\bm{z}\right)^{k_{t, u}} \right\rangle_{\mu_{SB}\left(\bm{z}; n\right)}\right| & \leq \prod_{t, u \in \mathcal{T}_p}\left((p + 1)e^{15}\right)^{k_{t, u}}k_{t, u}^{k_{t, u}/2}.\label{si:eq:spin_boson_measure_moment_bound_low_degree}
\end{align}
For arbitrary degrees $\bm{k}$, the following size-dependent bound still holds:
\begin{align}
    \left|\left\langle \prod_{t, u \in \mathcal{T}_p}\delta R_{t, u}\left(\bm{z}\right)^{k_{t, u}} \right\rangle_{\mu_{SB}\left(\bm{z}; n\right)}\right| & \leq 2^{|\bm{k}|}n^{|\bm{k}|/2}.\label{si:eq:spin_boson_measure_bound_arbitrary_degree}
\end{align}
\begin{proof}
The proof proceeds in three steps: first, we derive the expression of the moment-generating function; next, we bound moments with $|\bm{k}| \leq n$ by a degree-adapted Cauchy estimate; finally, we bound arbitrary-degree moments by coefficientwise majorization.

\textbf{Computation of moment-generating function}\mbox{}

The expression in terms of the single-spin measure follows from independence of spins under the spin-boson measure and straightforward algebra:
\begin{align}
    \psi\left(\bm{\lambda}; n\right) & = \left\langle \exp\left(\sum_{t, u \in \mathcal{T}_p}\lambda_{t, u}\delta R_{t, u}\left(\bm{z}\right)\right) \right\rangle_{\mu_{SB}\left(\bm{z}; n\right)}\nonumber\\
    & = \left\langle \exp\left(\sum_{t, u \in \mathcal{T}_p}\lambda_{t, u}\sqrt{n}\left(\frac{1}{n}\left\langle \bm{z}^{[t]}, \bm{z}^{[u]} \right\rangle - G_{t, u}\right)\right) \right\rangle_{\mu_{SB}\left(\bm{z}; n\right)}\nonumber\\
    & = \left\langle \exp\left(\sum_{t, u \in \mathcal{T}_p}\frac{\lambda_{t, u}}{\sqrt{n}}\left(\left\langle \bm{z}^{[t]}, \bm{z}^{[u]} \right\rangle - nG_{t, u}\right)\right) \right\rangle_{\mu_{SB}\left(\bm{z}; n\right)}\nonumber\\
    & = \left\langle \exp\left(\sum_{t, u \in \mathcal{T}_p}\frac{\lambda_{t, u}}{\sqrt{n}}\sum_{j \in [n]}\left(z_j^{[t]}z_j^{[u]} - G_{t, u}\right)\right) \right\rangle_{\mu_{SB}\left(\bm{z}; n\right)}\nonumber\\
    & = \left\langle \prod_{j \in [n]}\exp\left(\sum_{t, u \in \mathcal{T}_p}\frac{\lambda_{t, u}}{\sqrt{n}}\left(z_j^{[t]}z_j^{[u]} - G_{t, u}\right)\right) \right\rangle_{\mu_{SB}\left(\bm{z}; n\right)}\nonumber\\
    & = \left\langle \exp\left(\sum_{t, u \in \mathcal{T}_p}\frac{\lambda_{t, u}}{\sqrt{n}}\left(a_ta_u - G_{t, u}\right)\right) \right\rangle_{\mu_{SB}\left(\bm{a}\right)}^n.
\end{align}

\textbf{Bounding low-degree moments}\mbox{}

From this moment-generating function, a moment can be bounded by Cauchy's inequality for multivariate analytic functions on a polydisk:
\begin{align}
    \left|\left\langle\prod_{t, u \in \mathcal{T}_p}\delta R_{t, u}\left(\bm{z}\right)^{k_{t, u}}\right\rangle_{\mu_{SB}\left(\bm{z}; n\right)}\right| & = \left|\partial_{\bm{k}}\psi\left(\bm{0}; n\right)\right|\nonumber\\
    & \leq \sup_{\left|\lambda_{t, u}\right| \leq r_{t, u} \, \forall t, u \in \mathcal{T}_p}\left|\psi\left(\bm{\lambda}; n\right)\right|\prod_{t, u \in \mathcal{T}_p}\frac{k_{t, u}!}{r_{t, u}^{k_{t, u}}},
\end{align}
for arbitrary positive radii in coordinates with $k_{t,u}>0$; coordinates with $k_{t,u}=0$ may be held at zero. If $|\bm{k}|=0$, the claimed bound is the normalization identity $\langle1\rangle_{\mu_{SB}}=1$, so below assume $|\bm{k}|>0$. To control the supremum, rewrite the moment-generating function in vector form:
\begin{align}
    \psi\left(\bm{\lambda}; n\right) & = \left\langle \exp\left(\sum_{t, u \in \mathcal{T}_p}\frac{\lambda_{t, u}}{\sqrt{n}}\left(a_ta_u - G_{t, u}\right)\right) \right\rangle_{\mu_{SB}\left(\bm{a}\right)}^n\nonumber\\
    & = \left\langle \exp\left(\sum_{t, u \in \mathcal{T}_p}\frac{\lambda_{t, u}}{\sqrt{n}}\delta R_{t, u}\left(\bm{a}\right)\right) \right\rangle_{\mu_{SB}\left(\bm{a}\right)}^n\nonumber\\
    & = \left\langle \exp\left(\frac{1}{\sqrt{n}}\left\langle \bm{\lambda}, \bm{\delta R}\left(\bm{a}\right) \right\rangle\right) \right\rangle_{\mu_{SB}\left(\bm{a}\right)}^n,
\end{align}
where
\begin{align}
    \delta R_{t, u}\left(\bm{a}\right) & = a_ta_u - G_{t, u},
\end{align}
consistent with general definition of centered, scaled, overlaps applied to a single spin,
\begin{align}
    \bm{\delta R}\left(\bm{a}\right) & := \left(\delta R_{t, u}\left(\bm{a}\right)\right)_{t, u \in \mathcal{T}_p},
\end{align}
and $\left\langle\,\cdot\,,\,\cdot\,\right\rangle$ denotes the Euclidean vector (more generally, tensor) dot product. Taylor-expanding the exponential,
\begin{align}
    \psi\left(\bm{\lambda}; n\right) & = \left\langle \sum_{m \geq 0}\frac{n^{-m/2}}{m!}\left\langle \bm{\lambda}, \bm{\delta R}\left(\bm{a}\right) \right\rangle^m \right\rangle_{\mu_{SB}\left(\bm{a}\right)}^n\nonumber\\
    & = \left\langle \sum_{m \geq 0}\frac{n^{-m/2}}{m!}\left\langle \bm{\lambda}^{\otimes m}, \bm{\delta R}\left(\bm{a}\right)^{\otimes m} \right\rangle \right\rangle_{\mu_{SB}\left(\bm{a}\right)}^n\nonumber\\
    & = \left(\sum_{m \geq 0}\frac{n^{-m/2}}{m!}\left\langle \bm{\lambda}^{\otimes m}, \left\langle \bm{\delta R}\left(\bm{a}\right)^{\otimes m} \right\rangle_{\mu_{SB}\left(\bm{a}\right)} \right\rangle\right)^n\nonumber\\
    & = \left(\sum_{m \geq 0}\frac{n^{-m/2}}{m!}\left\langle \bm{\lambda}^{\otimes m}, \bm{\delta G}^{(2m)} \right\rangle\right)^n,
\end{align}
where in the final line, we introduced the centered correlation tensors
\begin{align}
    \bm{\delta G}^{(2m)} & := \left\langle \bm{\delta R}(\bm{a})^{\otimes m} \right\rangle_{\mu_{SB}\left(\bm{a}\right)}.
\end{align}
In index notation,
\begin{align}
    \delta G^{(2m)}_{t_1, t_2, \ldots, t_{2m - 1}, t_{2m}} & := \left\langle \prod_{1 \leq r \leq m}\left(a_{t_{2r - 1}}a_{t_{2r}} - G_{t_{2r - 1}, t_{2r}}\right) \right\rangle_{\mu_{SB}\left(\bm{a}\right)}
\end{align}
We note the vacuous case $m = 0$:
\begin{align}
    \delta G^{(0)} & = 1,
\end{align}
as well as case $m = 1$:
\begin{align}
    \bm{\delta G}^{(2)} & = \bm{0}_{\mathcal{T}_p \times \mathcal{T}_p},
\end{align}
where the vanishing follows from the $\bm{G}$ fixed-point equation. For general $m$, expand the product of the $m$ centered factors. Each of the resulting $2^m$ terms is a product of entries of $\bm{G}$, of modulus at most $1$, and an expectation of a bit monomial under the spin-boson path measure, also of modulus at most $1$ by its unitary path-integral representation. The triangle inequality therefore gives
\begin{align}
    \left\lVert \bm{\delta G}^{(2m)} \right\rVert_{\infty} & \leq 2^m,
\end{align}
where the infinite tensor norm denotes the largest absolute value of an entry. Let $D:=|\mathcal{T}_p \times \mathcal{T}_p|=4(p+1)^2$ and set $x:=\|\bm{\lambda}\|_1/\sqrt{n}$. Plugging the tensor bound into the expansion of $\psi$ and using $\sum_{m\geq2}y^m/m!\leq y^2e^y/2$ gives
\begin{align}
    \left|\psi\left(\bm{\lambda}; n\right)\right| & \leq \left(1 + \sum_{m \geq 2}\frac{n^{-m/2}}{m!}\left|\left\langle \bm{\lambda}^{\otimes m}, \bm{\delta G}^{(2m)} \right\rangle\right|\right)^n\nonumber\\
    & \leq \left(1 + \sum_{m \geq 2}\frac{n^{-m/2}}{m!}\left\lVert \bm{\lambda} \right\rVert_1^m\left\lVert \bm{\delta G}^{(2m)} \right\rVert_{\infty}\right)^n\nonumber\\
    & \leq \left(1 + \sum_{m \geq 2}\frac{(2x)^m}{m!}\right)^n\nonumber\\
    & \leq \left(1 + 2x^2e^{2x}\right)^n.\label{si:eq:spin_boson_mgf_centered_bound}
\end{align}
For every active coordinate $k_{t,u}>0$, choose the polydisk radius
\begin{align}
    r_{t,u} & := \frac{\sqrt{k_{t,u}}}{2\sqrt D}.
\end{align}

On this polydisk, inactive source coordinates are held at zero. Cauchy--Schwarz and $|\bm{k}|\leq n$ give
\begin{align}
    \|\bm{\lambda}\|_1
    & = \sum_{\substack{t,u\in\mathcal T_p\\k_{t,u}>0}}|\lambda_{t,u}|
    \leq \frac{1}{2\sqrt D}\sum_{t,u\in\mathcal T_p}\sqrt{k_{t,u}}\nonumber\\
    & \leq \frac{\sqrt{D|\bm{k}|}}{2\sqrt D}
    = \frac{\sqrt{|\bm{k}|}}{2},\nonumber\\
    x & = \frac{\|\bm\lambda\|_1}{\sqrt n}
    \leq \frac12\sqrt{\frac{|\bm k|}{n}}
    \leq \frac12.
\end{align}

Consequently, Eq.~\ref{si:eq:spin_boson_mgf_centered_bound} and $1+u\leq e^u$ give
\begin{align}
    |\psi(\bm{\lambda};n)| & \leq \exp\left(2e\|\bm{\lambda}\|_1^2\right)
    \leq \exp\left(\frac{e}{2}|\bm{k}|\right).
\end{align}
Cauchy's inequality, $k!\leq k^k$, $\sqrt D=2(p+1)$, and $4e^{e/2}\leq e^{15}$ now yield
\begin{align}
    \left|\partial_{\bm{k}}\psi\left(\bm{0}; n\right)\right|
    & \leq \exp\left(\frac{e}{2}|\bm{k}|\right)
    \prod_{k_{t,u}>0}k_{t,u}!\left(\frac{2\sqrt D}{\sqrt{k_{t,u}}}\right)^{k_{t,u}}\nonumber\\
    & \leq \prod_{t,u\in\mathcal T_p}
    \left((p+1)e^{15}\right)^{k_{t,u}}k_{t,u}^{k_{t,u}/2}.
\end{align}

with the convention $0^0=1$. This proves Eq.~\ref{si:eq:spin_boson_measure_moment_bound_low_degree}.

\textbf{Bounding arbitrary degree moments}\mbox{}

We now provide a looser bound without any restriction on $|\bm{k}|$. Extend the centered overlaps to a complex matrix $\bm w\in\mathbb C^{n\times\mathcal T_p}$. Coefficientwise in the entries of $\bm w$,
\begin{align}
    \prod_{t,u\in\mathcal T_p}\delta R_{t,u}(\bm w)^{k_{t,u}}
    & = \prod_{t,u\in\mathcal T_p}n^{k_{t,u}/2}
    \left(\frac{1}{n}\left\langle\bm w^{[t]},\bm w^{[u]}\right\rangle-G_{t,u}\right)^{k_{t,u}}\nonumber\\
    & \preceq \prod_{t,u\in\mathcal T_p}n^{k_{t,u}/2}
    \left(\frac{1}{n}\left\langle\bm w^{[t]},\bm w^{[u]}\right\rangle+1\right)^{k_{t,u}}.
    \label{si:eq:arbitrary_degree_overlap_majorization}
\end{align}
Here the right-hand side has nonnegative coefficients and majorizes the absolute value of every coefficient on the left because $|G_{t,u}|\leq1$. Every bit-monomial expectation under the $n$-spin product spin-boson path measure has modulus at most $1$. Therefore coefficientwise majorization and the triangle inequality give
\begin{align}
    \left|\left\langle \prod_{t,u\in\mathcal T_p}\delta R_{t,u}(\bm z)^{k_{t,u}}\right\rangle_{\mu_{SB}(\bm z;n)}\right|
    & \leq \prod_{t,u\in\mathcal T_p}n^{k_{t,u}/2}
    \left(\frac{1}{n}\left\langle\bm1_n,\bm1_n\right\rangle+1\right)^{k_{t,u}}\nonumber\\
    & = 2^{|\bm k|}n^{|\bm k|/2}
    = (2\sqrt n)^{|\bm k|},
\end{align}
which is Eq.~\ref{si:eq:spin_boson_measure_bound_arbitrary_degree}.

\end{proof}
\end{proposition}

We now reorganize the Taylor expansion on the non-spin-boson part of the path integral measure derived in Lemma~\ref{si:lemma:non_spin_boson_measure_taylor_expansion} according to the degree of centered overlaps moment. Given a target finite-size expansion order $\ell$, we further partition the corresponding coefficients into a ``relevant" (to the given finite size order) and ``irrelevant" contribution:

\begin{definition}[Moment coefficients and relevant-irrelevant decomposition]
\label{si:def:non_spin_boson_moment_coefficients_relevant_irrelevant_decomposition}
Given the Taylor expansion of the non-spin-boson path integral measure derived in Lemma~\ref{si:lemma:non_spin_boson_measure_taylor_expansion}, and degrees $\bm{k} = \left(k_{t, u}\right)_{t, u \in \mathcal{T}_p}$ for indeterminates $\bm{\delta R}\left(\bm{z}\right) = \left(\delta R_{t, u}\left(\bm{z}\right)\right)_{t, u \in \mathcal{T}_p}$, we let
\begin{align}
    \mu^{\delta R}_{C,\,NSB;\,\bm{k}}\left(n\right) & := \sum_{\substack{\bm{m} \in \mathbb{Z}_{\geq0}^{\mathcal{I}},\,\bm{\overline{m}} = \bm{k}}}\mu_{C,\,NSB;\,\bm{m}}\left(n\right),
\end{align}
where we recall:
\begin{align}
    \bm{\overline{m}} & := \left(\overline{m}_{t, u}\right)_{t, u \in \mathcal{T}_p},\\
    \overline{m}_{t, u} & := \sum_{2 \leq d \leq \mathrm{deg}(\xi)}dm_{d, t, u}.
\end{align}
It follows:
\begin{align}
    \mu_{C,\,NSB}\left(\bm{z}; n\right) & = \sum_{\bm{k} \in \mathbb{N}^{\mathcal{T}_p \times \mathcal{T}_p}}\mu^{\delta R}_{C,\,NSB;\,\bm{k}}\left(n\right)\prod_{t, u \in \mathcal{T}_p}\delta R_{t, u}\left(\bm{z}\right)^{k_{t, u}}.\label{si:eq:non_spin_boson_moment_coefficient}
\end{align}
Given a target finite size expansion order $\ell$, we define the \textit{relevant part} of the above coefficients as:
\begin{align}
    \mu^{\delta R,\,\mathrm{rel},\,\ell}_{C,\,NSB;\,\bm{k}}\left(n\right) & := \sum_{\substack{\bm{m} \in \mathbb{N}^{\mathcal{I}},\,\bm{\overline{m}} = \bm{k}\\\forall (d, t, u) \in \mathcal{I},\,(d/2 - 1)m_{d, t, u} < \ell}}\mu_{C,\,NSB;\,\bm{m}}\left(n\right).\label{si:eq:non_spin_boson_moment_coefficient_relevant_part}
\end{align}
We define the irrelevant part as the remainder to the coefficient:
\begin{align}
    \mu^{\delta R,\,\mathrm{irrel},\,\ell}_{C,\,NSB;\,\bm{k}}\left(n\right) & := \mu^{\delta R}_{C,\,NSB;\,\bm{k}}\left(n\right) - \mu^{\delta R,\,\mathrm{rel},\,\ell}_{C,\,NSB;\,\bm{k}}\left(n\right)\\
    & = \sum_{\substack{\bm{m} \in \mathbb{N}^{\mathcal{I}},\,\bm{\overline{m}} = \bm{k}\\\exists (d, t, u) \in \mathcal{I},\,(d/2 - 1)m_{d, t, u} \geq \ell}}\mu_{C,\,NSB;\,\bm{m}}\left(n\right).\label{si:eq:non_spin_boson_moment_coefficient_irrelevant_part}
\end{align}
Here $m_{d,t,u}:=0$ when $(t,u)\notin\mathcal{T}_{p-1}\times\mathcal{T}_{p-1}$, so all three coefficients vanish unless $k_{t,u}=0$ at such endpoint pairs. For $d\geq3$, the relevance constraint gives the finite bound
\begin{align}
    0 \leq m_{d,t,u} < \frac{\ell}{d/2-1}.
\end{align}
Thus only the quadratic multiplicities remain unbounded in the relevant part.
By linearity, we define the relevant and irrelevant parts of the non-spin-boson measure as:
\begin{align}
    \mu^{\mathrm{rel},\,\ell}_{C,\,NSB}\left(\bm{z}; n\right) & := \sum_{\bm{k} \in \mathbb{N}^{\mathcal{T}_p \times \mathcal{T}_p}}\mu^{\delta R,\,\mathrm{rel},\,\ell}_{C,\,NSB;\,\bm{k}}\left(n\right)\prod_{t, u \in \mathcal{T}_p}\delta R_{t, u}\left(\bm{z}\right)^{k_{t, u}},\label{si:eq:non_spin_boson_measure_relevant_part}\\
    \mu^{\mathrm{irrel},\,\ell}_{C,\,NSB}\left(\bm{z}; n\right) & := \sum_{\bm{k} \in \mathbb{N}^{\mathcal{T}_p \times \mathcal{T}_p}}\mu^{\delta R,\,\mathrm{irrel},\,\ell}_{C,\,NSB;\,\bm{k}}\left(n\right)\prod_{t, u \in \mathcal{T}_p}\delta R_{t, u}\left(\bm{z}\right)^{k_{t, u}}.\label{si:eq:non_spin_boson_measure_irrelevant_part}
\end{align}
\end{definition}

The following Lemma and Proposition bound the irrelevant part of a coefficient when $\|\bm{k}\|_{\infty}\leq n$. The Lemma first enforces the irrelevant-tail constraint for one fixed superquadratic coordinate; the Proposition then takes a finite union bound over such coordinates.

\begin{lemma}[Bounding single $(d, t, u)$ contribution to irrelevant moment coefficient, low degree case]
\label{si:lemma:non_spin_boson_moment_coefficient_irrelevant_contribution_bound}
Let $\left(d_0, t_0, u_0\right) \in \mathcal{I}$ with $d_0\geq3$, and let $l_{d_0, t_0, u_0} \geq 1$ be an integer. Let $R > 0$ and let $\bm{k} \in \mathbb{Z}_{\geq0}^{\mathcal{T}_p \times \mathcal{T}_p}$ satisfy
\begin{align}
    \left\lVert \bm{k} \right\rVert_{\infty} & \leq n.
\end{align}
Then, the following estimate holds on a sum related to the definition of the irrelevant part of the moment coefficient (Eq.~\ref{si:eq:non_spin_boson_moment_coefficient_irrelevant_part}):
\begin{align}
    \sum_{\substack{\bm{m} \in \mathbb{N}^{\mathcal{I}}\\\bm{\overline{m}} = \bm{k},\,m_{d_0, t_0, u_0} \geq l_{d_0, t_0, u_0}}}\left|\mu_{C,\,NSB;\,\bm{m}}\left(n\right)\right| & \leq C\left(\xi, \gamma, R, d_0, l_{d_0, t_0, u_0}\right)n^{(1 - d_0/2)l_{d_0, t_0, u_0}}k_{t_0, u_0}^{d_0 l_{d_0, t_0, u_0}/2}\nonumber\\
    & \hspace*{15px} \times 2^{-|\bm{k}|}R^{-|\bm{k}|}\exp\left(\gamma^2R^2\xi''\left(1 + 2R\right)|\bm{k}|\right)\prod_{t, u \in \mathcal{T}_p}k_{t, u}^{-k_{t, u}/2},
\end{align}
where
\begin{align}
    C\left(\xi, \gamma, R, \delta, l_{\delta}\right) & := \frac{1}{l_{\delta}!}\left(\frac{\gamma^2}{2}\frac{\xi^{(\delta)}(1)}{\delta!}(2R)^{\delta}\right)^{l_{\delta}}
\end{align}
does not depend on $k$ or $n$.
\begin{proof}
From explicit expressions given in Lemma~\ref{si:lemma:non_spin_boson_measure_taylor_expansion},
\begin{align}
    \sum_{\substack{\bm{m} \in \mathbb{Z}_{\geq0}^{\mathcal{I}},\,\bm{\overline{m}} = \bm{k}\\m_{d_0, t_0, u_0} \geq l_{d_0, t_0, u_0}}}\left|\mu_{C,\,NSB;\,\bm{m}}\left(n\right)\right| & \leq \sum_{\substack{\bm{m} \in \mathbb{Z}_{\geq0}^{\mathcal{I}},\,\bm{\overline{m}} = \bm{k}\\m_{d_0, t_0, u_0} \geq l_{d_0, t_0, u_0}}}\prod_{(d, t, u) \in \mathcal{I}}\frac{1}{m_{d, t, u}!}\left|\left(-\frac{1}{2}\Gamma_t\Gamma_u\frac{\xi^{(d)}\left(G_{t, u}\right)}{d!}\right)^{m_{d, t, u}}\right|n^{(1 - d/2)m_{d, t, u}}\nonumber\\
    & \leq \sum_{\substack{\bm{m} \in \mathbb{Z}_{\geq0}^{\mathcal{I}},\,\bm{\overline{m}} = \bm{k}\\m_{d_0, t_0, u_0} \geq l_{d_0, t_0, u_0}}}\prod_{(d, t, u) \in \mathcal{I}}\frac{1}{m_{d, t, u}!}\left(\frac{\gamma^2}{2}\frac{\xi^{(d)}(1)}{d!}\right)^{m_{d, t, u}}n^{(1 - d/2)m_{d, t, u}}\nonumber\\
    & = \prod_{\substack{(t, u) \in \mathcal{T}_{p-1} \times \mathcal{T}_{p-1}\\(t, u) \neq (t_0, u_0)}}\sum_{\substack{\bm{m} \in \mathbb{Z}_{\geq0}^{\left\{2, \ldots, \mathrm{deg}(\xi)\right\}}\\\overline{m} = k_{t, u}}}\prod_{2 \leq d \leq \mathrm{deg}(\xi)}\frac{1}{m_d!}\left(\frac{\gamma^2}{2}\frac{\xi^{(d)}(1)}{d!}\right)^{m_d}n^{(1 - d/2)m_d}\nonumber\\
    & \hspace*{30px} \times \sum_{\substack{\bm{m} \in \mathbb{Z}_{\geq0}^{\left\{2, \ldots, \mathrm{deg}(\xi)\right\}},\,\overline{m} = k_{t_0, u_0}\\m_{d_0} \geq l_{d_0, t_0, u_0}}}\prod_{2 \leq d \leq \mathrm{deg}(\xi)}\frac{1}{m_d!}\left(\frac{\gamma^2}{2}\frac{\xi^{(d)}(1)}{d!}\right)^{m_d}n^{(1 - d/2)m_d}\nonumber\\
    & = g_{k_{t_0, u_0},\,d_0,\,l_{d_0, t_0, u_0}}\prod_{\substack{t, u \in \mathcal{T}_{p-1}\\(t, u) \neq (t_0, u_0)}}g_{k_{t, u},\,2,\,0}.\label{si:eq:non_spin_boson_moment_coefficient_irrelevant_contribution_bound_factorized_sum_expression}
\end{align}
where
\begin{align}
    g_{k,\,\delta,\,l_{\delta}} & := \sum_{\substack{\bm{m} \in \mathbb{Z}_{\geq0}^{\left\{2, \ldots, \mathrm{deg}(\xi)\right\}},\,\overline{m} = k\\m_{\delta} \geq l_{\delta}}}\prod_{2 \leq d \leq \mathrm{deg}(\xi)}\frac{1}{m_d!}\left(\frac{\gamma^2}{2}\frac{\xi^{(d)}(1)}{d!}\right)^{m_d}n^{(1 - d/2)m_d},
\end{align}
for $k,l_\delta \in \mathbb{Z}_{\geq0}$ and $2 \leq \delta \leq \mathrm{deg}(\xi)$. We introduce its generating function in $k$:
\begin{align}
    g_{\delta,\,l_{\delta}}\left(w\right) & := \sum_{k \geq 0}w^kg_{k,\,\delta,\,l_{\delta}}.
\end{align}
The generating function can be computed as:
\begin{align}
    g_{\delta,\,l_{\delta}}\left(w\right) & = \sum_{k \geq 0}w^k\sum_{\substack{\bm{m} \in \mathbb{N}^{\left\{2, \ldots, \mathrm{deg}(\xi)\right\}}\\\overline{m} = k,\,m_{\delta} \geq l_{\delta}}}\prod_{2 \leq d \leq \mathrm{deg}(\xi)}\frac{1}{m_d!}\left(\frac{\gamma^2}{2}\frac{\xi^{(d)}(1)}{d!}\right)^{m_d}n^{(1 - d/2)m_d}\nonumber\\
    & = \sum_{k \geq 0}\sum_{\substack{\bm{m} \in \mathbb{N}^{\left\{2, \ldots, \mathrm{deg}(\xi)\right\}}\\\overline{m} = k,\,m_{\delta} \geq l_{\delta}}}\prod_{2 \leq d \leq \mathrm{deg}(\xi)}\frac{1}{m_d!}\left(\frac{\gamma^2}{2}\frac{\xi^{(d)}(1)}{d!}\right)^{m_d}n^{(1 - d/2)m_d}w^{dm_d}\nonumber\\
    & = \sum_{\substack{\bm{m} \in \mathbb{N}^{\left\{2, \ldots, \mathrm{deg}(\xi)\right\}}\\m_{\delta} \geq l_{\delta}}}\prod_{2 \leq d \leq \mathrm{deg}(\xi)}\frac{1}{m_d!}\left(\frac{\gamma^2}{2}\frac{\xi^{(d)}(1)}{d!}\right)^{m_d}n^{(1 - d/2)m_d}w^{dm_d}\nonumber\\
    & = \left(\sum_{m \geq l_{\delta}}\frac{1}{m!}\left(\frac{\gamma^2}{2}\frac{\xi^{(\delta)}(1)}{\delta!}\right)^mn^{(1 - \delta/2)m}w^{\delta m}\right)\prod_{\substack{2 \leq d \leq \mathrm{deg}(\xi)\\d \neq \delta}}\sum_{m \geq 0}\frac{1}{m!}\left(\frac{\gamma^2}{2}\frac{\xi^{(d)}(1)}{d!}\right)^mn^{(1 - d/2)m}w^{dm}\nonumber\\
    & = \exp_{\geq l_{\delta}}\left(\frac{\gamma^2}{2}\frac{\xi^{(\delta)}(1)}{\delta!}n^{1 - \delta/2}w^{\delta}\right)\prod_{\substack{2 \leq d \leq \mathrm{deg}(\xi)\\d\neq\delta}}\exp\left(\frac{\gamma^2}{2}\frac{\xi^{(d)}(1)}{d!}n^{1 - d/2}w^d\right).
\end{align}
From the above expression, we extract a bound on $g_{k, \delta, l_{\delta}}$ for arbitrary $k \geq 0$ via Cauchy's inequality:
\begin{align}
    \left|g_{k,\,\delta,\,l_{\delta}}\right| & = \left|\frac{g_{\delta,\,l_{\delta}}^{(k)}\left(0\right)}{k!}\right|\nonumber\\
    & \leq r^{-k}\sup_{w \in \mathbb{C},\,|w| \leq r}\left|g_{\delta,\,l_{\delta}}\left(w\right)\right|,
\end{align}
for arbitrary radius $r > 0$. For every $L\geq0$ and $x\in\mathbb C$, direct reindexing of the exponential series gives
\begin{align}
    \left|\exp_{\geq L}(x)\right|
    & = \left|\sum_{m\geq L}\frac{x^m}{m!}\right|\nonumber\\
    & \leq \frac{|x|^L}{L!}\sum_{j\geq0}\frac{|x|^j}{j!}\frac{j!L!}{(j+L)!}
    \leq\frac{|x|^L}{L!}e^{|x|}.
\end{align}

Applying this bound to the distinguished factor controls $g_{\delta,l_\delta}$ on the disk of radius $r$:
\begin{align}
    \left|g_{\delta,\,l_{\delta}}\left(w\right)\right| & \leq \frac{1}{l_{\delta}!}\left(\frac{\gamma^2}{2}\frac{\xi^{(\delta)}(1)}{\delta!}n^{1 - \delta/2}r^{\delta}\right)^{l_{\delta}}\exp\left(\frac{\gamma^2}{2}\sum_{2 \leq d \leq \mathrm{deg}(\xi)}\frac{\xi^{(d)}(1)}{d!}n^{1 - d/2}r^d\right).
\end{align}
If $k=0$, then $g_{0,\delta,l_\delta}=0$ because $l_\delta\geq1$, and the claimed bound is immediate. For $1\leq k\leq n$, evaluate the above on the disk of radius $r := 2Rk^{1/2} \leq 2Rn^{1/2}$:
\begin{align}
    \left|g_{\delta,\,l_{\delta}}\left(w\right)\right| & \leq \frac{1}{l_{\delta}!}\left(\frac{\gamma^2}{2}\frac{\xi^{(\delta)}(1)}{\delta!}n^{1 - \delta/2}(2R)^{\delta}k^{\delta/2}\right)^{l_{\delta}}\exp\left(\frac{\gamma^2}{2}\sum_{2 \leq d \leq \mathrm{deg}(\xi)}\frac{\xi^{(d)}(1)}{d!}n(2R)^d\left(\frac{k}{n}\right)^{d/2}\right)\nonumber\\
    & \leq \frac{1}{l_{\delta}!}\left(\frac{\gamma^2}{2}\frac{\xi^{(\delta)}(1)}{\delta!}n^{1 - \delta/2}(2R)^{\delta}k^{\delta/2}\right)^{l_{\delta}}\exp\left(\frac{\gamma^2}{2}\sum_{2 \leq d \leq \mathrm{deg}(\xi)}\frac{\xi^{(d)}(1)}{d!}n(2R)^d\frac{k}{n}\right)\nonumber\\
    & \leq \frac{1}{l_{\delta}!}\left(\frac{\gamma^2}{2}\frac{\xi^{(\delta)}(1)}{\delta!}n^{1 - \delta/2}(2R)^{\delta}k^{\delta/2}\right)^{l_{\delta}}\exp\left(\frac{\gamma^2}{2}k\sum_{2 \leq d \leq \mathrm{deg}(\xi)}\frac{\xi^{(d)}(1)}{d!}(2R)^d\right)\nonumber\\
    & \leq \frac{1}{l_{\delta}!}\left(\frac{\gamma^2}{2}\frac{\xi^{(\delta)}(1)}{\delta!}n^{1 - \delta/2}(2R)^{\delta}k^{\delta/2}\right)^{l_{\delta}}\exp\left(\gamma^2R^2\xi''\left(1 + 2R\right)k\right),
\end{align}
hence
\begin{align}
    \left|g_{k,\,\delta,\,l_{\delta}}\right| & \leq \frac{1}{l_{\delta}!}\left(\frac{\gamma^2}{2}\frac{\xi^{(\delta)}(1)}{\delta!}\left(2R\right)^{\delta}\right)^{l_{\delta}}n^{\left(1 - \delta/2\right)l_{\delta}}k^{\delta l_{\delta}/2}2^{-k}R^{-k}k^{-k/2}\exp\left(\gamma^2R^2\xi''\left(1 + 2R\right)k\right).
\end{align}
The same calculation with $\delta=2$ and $l_\delta=0$ bounds an unrestricted layer-pair factor $g_{k,2,0}$; the prefactor before $2^{-k}$ then equals $1$. With the conventions $0^0=1$ and $0^{-0}=1$, the bound also covers its $k=0$ coefficient.
Plugging this final bound into Eq.~\ref{si:eq:non_spin_boson_moment_coefficient_irrelevant_contribution_bound_factorized_sum_expression} yields
\begin{align}
    \sum_{\substack{\bm{m} \in \mathbb{N}^{\mathcal{I}}\\\bm{\overline{m}} = \bm{k},\,m_{d_0, t_0, u_0} \geq l_{d_0, t_0, u_0}}}\left|\mu_{C,\,NSB;\,\bm{m}}\left(n\right)\right| & \leq C\left(\xi, \gamma, R, d_0, l_{d_0, t_0, u_0}\right)n^{(1 - d_0/2)l_{d_0, t_0, u_0}}k_{t_0, u_0}^{d_0 l_{d_0, t_0, u_0}/2}\nonumber\\
    & \hspace*{15px} \times 2^{-|\bm{k}|}R^{-|\bm{k}|}\exp\left(\gamma^2R^2\xi''\left(1 + 2R\right)|\bm{k}|\right)\prod_{t, u \in \mathcal{T}_p}k_{t, u}^{-k_{t, u}/2},
\end{align}
where
\begin{align}
    C\left(\xi, \gamma, R, \delta, l_{\delta}\right) & := \frac{1}{l_{\delta}!}\left(\frac{\gamma^2}{2}\frac{\xi^{(\delta)}(1)}{\delta!}(2R)^{\delta}\right)^{l_{\delta}}.
\end{align}
\end{proof}
\end{lemma}

From Lemma~\ref{si:lemma:non_spin_boson_moment_coefficient_irrelevant_contribution_bound}'s bound on a sum related to irrelevant moment coefficients (defined in Eq.~\ref{si:eq:non_spin_boson_moment_coefficient_irrelevant_part}), the following Proposition infers a bound on irrelevant coefficients themselves:

\begin{proposition}[Bounding irrelevant moment coefficient, low degree case]
\label{si:prop:non_spin_boson_moment_coefficient_irrelevant_bound_low_degree}
Let $\ell \geq 1$ a given expansion order and $\bm{k}$ moment orders satisfying
\begin{align}
    \left\lVert \bm{k} \right\rVert_{\infty} & \leq n.
\end{align}
Let $R > 0$. For $3\leq d\leq\deg(\xi)$, define
\begin{align}
    l_d & := \left\lceil\frac{\ell}{d/2-1}\right\rceil.
\end{align}
Then the irrelevant coefficient satisfies
\begin{align}
    \left|\mu_{C,\,NSB;\,\bm{k}}^{\delta R,\,\mathrm{irrel},\,\ell}\left(n\right)\right| & \leq n^{-\ell}Q_{\xi,\gamma,R,\ell}(\bm{k})2^{-|\bm{k}|}R^{-|\bm{k}|}\exp\left(\gamma^2R^2\xi''(1+2R)|\bm{k}|\right)\prod_{t,u\in\mathcal T_p}k_{t,u}^{-k_{t,u}/2},\label{si:eq:non_spin_boson_irrelevant_coefficient_bound_moderate}
\end{align}
where
\begin{align}
    Q_{\xi,\gamma,R,\ell}(\bm{k}) & := \sum_{\substack{(d,t,u)\in\mathcal I\\d\geq3}}C(\xi,\gamma,R,d,l_d)k_{t,u}^{dl_d/2}
\end{align}
is a fixed polynomial-growth function of $\bm{k}$, independent of $n$. Moreover, for a finite constant $C(\xi,\gamma,R,p,\ell)$,
\begin{align}
    Q_{\xi,\gamma,R,\ell}(\bm{k})
    & \leq C(\xi,\gamma,R,p,\ell)
    \sum_{t,u\in\mathcal T_p}k_{t,u}^{3\ell+\deg(\xi)/2}.
    \label{si:eq:c13_polynomial_growth_coarse_bound}
\end{align}
If $\deg(\xi)\leq2$, the sum defining $Q$ is empty and the irrelevant coefficient is zero. If $\deg(\xi)\geq3$ and
\begin{align}
    \gamma & \leq \frac{\sqrt{\log 2}}{R\sqrt{\xi''(1+2R)}},\label{si:eq:c13_corrected_small_gamma_condition}
\end{align}
then the bound simplifies to
\begin{align}
    \left|\mu_{C,\,NSB;\,\bm{k}}^{\delta R,\,\mathrm{irrel},\,\ell}\left(n\right)\right|
    & \leq n^{-\ell}Q_{\xi,\gamma,R,\ell}(\bm{k})R^{-|\bm{k}|}
    \prod_{t,u\in\mathcal T_p}k_{t,u}^{-k_{t,u}/2}\nonumber\\
    & \leq C(\xi,\gamma,R,p,\ell)n^{-\ell}
    \left(\sum_{t,u\in\mathcal T_p}k_{t,u}^{3\ell+\deg(\xi)/2}\right)
    R^{-|\bm{k}|}\prod_{t,u\in\mathcal T_p}k_{t,u}^{-k_{t,u}/2}.
    \label{si:eq:non_spin_boson_irrelevant_coefficient_bound_moderate_simplified}
\end{align}
\begin{proof}
If $\deg(\xi)\leq2$, the relevance condition is vacuous and the result follows. Otherwise, the irrelevant event is the finite union over $(d,t,u)\in\mathcal I$ with $d\geq3$ of the events $m_{d,t,u}\geq l_d$. The triangle inequality and a union bound therefore give
\begin{align}
    \left|\mu^{\delta R,\,\mathrm{irrel},\,\ell}_{C,\,NSB;\,\bm{k}}\left(n\right)\right| & \leq \sum_{\substack{(d,t,u)\in\mathcal I\\d\geq3}}\sum_{\substack{\bm m\in\mathbb Z_{\geq0}^{\mathcal I},\,\overline{\bm m}=\bm k\\m_{d,t,u}\geq l_d}}\left|\mu_{C,NSB;\bm m}(n)\right|.
\end{align}
Apply Lemma~\ref{si:lemma:non_spin_boson_moment_coefficient_irrelevant_contribution_bound} to every inner sum. Since $(d/2-1)l_d\geq\ell$, one has $n^{(1-d/2)l_d}\leq n^{-\ell}$, and summing the resulting bounds gives
\begin{align}
    \left|\mu^{\delta R,\,\mathrm{irrel},\,\ell}_{C,\,NSB;\,\bm{k}}\left(n\right)\right| & \leq n^{-\ell}Q_{\xi,\gamma,R,\ell}(\bm k)2^{-|\bm{k}|}R^{-|\bm{k}|}\exp\left(\gamma^2R^2\xi''\left(1 + 2R\right)|\bm{k}|\right)\prod_{t,u\in\mathcal T_p}k_{t,u}^{-k_{t,u}/2},
\end{align}
which is Eq.~\ref{si:eq:non_spin_boson_irrelevant_coefficient_bound_moderate}. Under condition~\eqref{si:eq:c13_corrected_small_gamma_condition},
\begin{align}
    2^{-|\bm{k}|}\exp\left(\gamma^2R^2\xi''(1+2R)|\bm{k}|\right)
    & = \exp\left(\left(\gamma^2R^2\xi''(1+2R)-\log2\right)|\bm{k}|\right)
    \leq 1.
\end{align}
Finally, $\lceil x\rceil\leq x+1$ and $d/(d-2)\leq3$ for $d\geq3$ imply
\begin{align}
    \frac{d l_d}{2}
    & \leq \frac{d\ell}{d-2}+\frac d2
    \leq 3\ell+\frac{\deg(\xi)}{2}.
\end{align}
Since the index set is finite, this proves Eq.~\ref{si:eq:c13_polynomial_growth_coarse_bound}. Combining that estimate with the preceding factor bound proves Eq.~\ref{si:eq:non_spin_boson_irrelevant_coefficient_bound_moderate_simplified}.
\end{proof}
\end{proposition}

Proposition~\ref{si:prop:non_spin_boson_moment_coefficient_irrelevant_bound_low_degree} bounds the irrelevant part of a moment coefficient under a small degree assumption $\left\lVert \bm{k} \right\rVert_{\infty} \leq n$, in which case the bound is suppressed in side by $n^{-\ell}$. For a generic degree, our methods cannot prove this size suppression, and we will have to do with the bound from the following Proposition.

\begin{proposition}[Bounding moment coefficients, arbitrary degree case]
\label{si:prop:non_spin_boson_moment_coefficient_irrelevant_bound_arbitrary_degree}
The moment coefficients introduced in Definition~\ref{si:def:non_spin_boson_moment_coefficients_relevant_irrelevant_decomposition}, including their relevant and irrelevant parts, satisfy the following bounds for all moment degrees $\bm{k} = \left(k_{t, u}\right)_{t, u \in \mathcal{T}_p}$:
\begin{align}
    \left|\mu^{\delta R}_{C,\,NSB;\,\bm{k}}\left(n\right)\right|, \left|\mu^{\delta R,\,\mathrm{rel},\,\ell}_{C,\,NSB;\,\bm{k}}\left(n\right)\right|, \left|\mu^{\delta R,\,\mathrm{irrel},\,\ell}_{C,\,NSB;\,\bm{k}}\left(n\right)\right| & \leq n^{-|\bm{k}|/2}R^{-|\bm{k}|}\exp\left(\gamma^2p^2R^2\xi''(1 + R)n\right),\label{si:eq:non_spin_boson_coefficient_bound_arbitrary_degree}
\end{align}
where $R > 0$ is an arbitrary positive parameter.
\begin{proof}
Let $\mathcal A_0:=\mathcal T_{p-1}\times\mathcal T_{p-1}$. Endpoint coordinates outside $\mathcal A_0$ vanish unless their degree is zero, so it suffices to consider $\bm k\in\mathbb Z_{\geq0}^{\mathcal A_0}$. Define the nonnegative majorant coefficient
\begin{align}
    A_{\bm k}(n)
    & := \sum_{\substack{\bm m\in\mathbb Z_{\geq0}^{\mathcal I}\\\overline{\bm m}=\bm k}}
    \prod_{(d,t,u)\in\mathcal I}\frac{1}{m_{d,t,u}!}
    \left(\frac{\gamma^2}{2}\frac{\xi^{(d)}(1)}{d!}n^{1-d/2}\right)^{m_{d,t,u}}.
    \label{si:eq:non_spin_boson_absolute_coefficient_majorant}
\end{align}
By the triangle inequality, $|\Gamma_t\Gamma_u|\leq\gamma^2$, and the nonnegative coefficients of $\xi$,
\begin{align}
    \left|\mu^{\delta R}_{C,\,NSB;\,\bm k}(n)\right|,
    \left|\mu^{\delta R,\,\mathrm{rel},\,\ell}_{C,\,NSB;\,\bm k}(n)\right|,
    \left|\mu^{\delta R,\,\mathrm{irrel},\,\ell}_{C,\,NSB;\,\bm k}(n)\right|
    & \leq A_{\bm k}(n).
\end{align}
The multivariate generating function of the majorant coefficients can now be computed:
\begin{align}
    H_n(\bm w)
    & := \sum_{\bm k\in\mathbb Z_{\geq0}^{\mathcal A_0}}A_{\bm k}(n)
    \prod_{(t,u)\in\mathcal A_0}w_{t,u}^{k_{t,u}}\nonumber\\
    & = \sum_{\bm k\in\mathbb Z_{\geq0}^{\mathcal A_0}}
    \sum_{\substack{\bm m\in\mathbb Z_{\geq0}^{\mathcal I}\\\overline{\bm m}=\bm k}}
    \prod_{(d,t,u)\in\mathcal I}\frac{1}{m_{d,t,u}!}
    \left(\frac{\gamma^2}{2}\frac{\xi^{(d)}(1)}{d!}n^{1-d/2}
    w_{t,u}^{d}\right)^{m_{d,t,u}}\nonumber\\
    & = \sum_{\bm m\in\mathbb Z_{\geq0}^{\mathcal I}}
    \prod_{(d,t,u)\in\mathcal I}\frac{1}{m_{d,t,u}!}
    \left(\frac{\gamma^2}{2}\frac{\xi^{(d)}(1)}{d!}n^{1-d/2}
    w_{t,u}^{d}\right)^{m_{d,t,u}}\nonumber\\
    & = \prod_{(t,u)\in\mathcal A_0}\prod_{d=2}^{\deg\xi}
    \sum_{m\geq0}\frac{1}{m!}
    \left(\frac{\gamma^2}{2}\frac{\xi^{(d)}(1)}{d!}n^{1-d/2}
    w_{t,u}^{d}\right)^m\nonumber\\
    & = \prod_{(t,u)\in\mathcal A_0}
    \exp\left(\frac{\gamma^2}{2}\sum_{d=2}^{\deg\xi}
    \frac{\xi^{(d)}(1)}{d!}n^{1-d/2}w_{t,u}^{d}\right).
    \label{si:eq:non_spin_boson_absolute_coefficient_generating_function}
\end{align}
The rearrangement is valid because $\mathcal I$ is finite and the scalar exponential series are absolutely convergent.

Apply the multivariate Cauchy estimate on the polydisk $|w_{t,u}|\leq R\sqrt n$. Since $\xi$ has nonnegative coefficients,
\begin{align}
    \sum_{d=2}^{\deg\xi}\frac{\xi^{(d)}(1)}{d!}R^d & = \xi(1+R)-\xi(1)-R\xi'(1)\nonumber\\
    & \leq \frac{R^2}{2}\xi''(1+R).
\end{align}
There are $|\mathcal T_{p-1}\times\mathcal T_{p-1}|=4p^2$ active layer pairs. Hence
\begin{align}
    \sup_{|w_{t,u}|\leq R\sqrt n}|H_n(\bm w)| & \leq \exp\left(\gamma^2p^2R^2\xi''(1+R)n\right).
\end{align}
Multiplying this supremum by the Cauchy radii to the powers $-k_{t,u}$ gives Eq.~\ref{si:eq:non_spin_boson_coefficient_bound_arbitrary_degree}. Endpoint coordinates outside $\mathcal T_{p-1}^2$ are zero by Definition~\ref{si:def:non_spin_boson_moment_coefficients_relevant_irrelevant_decomposition} and contribute the factor $1$.
\end{proof}
\end{proposition}

At this stage, Proposition~\ref{si:prop:spin_boson_measure_moments_bound} controls spin-boson moments, while Propositions~\ref{si:prop:non_spin_boson_moment_coefficient_irrelevant_bound_low_degree} and \ref{si:prop:non_spin_boson_moment_coefficient_irrelevant_bound_arbitrary_degree} control the Taylor coefficients. We use the total degree $|\bm{k}|$ throughout and split at $n/2$. For a fixed target moment degree $\bm r$ and $n\geq2|\bm r|$, the low-degree region then satisfies $|\bm{k}+\bm r|\leq n$, exactly the domain of the moderate-moment bound. From Definition~\ref{si:def:non_spin_boson_moment_coefficients_relevant_irrelevant_decomposition},
\begin{align}
    \mu_{C,\,NSB}\left(\bm{z}; n\right) & = \sum_{\bm{k} \in \mathbb{Z}_{\geq0}^{\mathcal{T}_p \times \mathcal{T}_p}}\mu^{\delta R}_{C,\,NSB;\,\bm{k}}\left(n\right)\prod_{t, u \in \mathcal{T}_p}\delta R_{t, u}\left(\bm{z}\right)^{k_{t, u}},
\end{align}
we make the following auxiliary low/high-degree split.

\begin{definition}[Low and high-degree components of non-spin-boson measure]
\label{si:def:non_spin_boson_measure_low_high_degree_decomposition}
We define the decomposition of the non-spin-boson measure into low and high degree components as:
\begin{align}
    \mu_{C,\,NSB}\left(\bm{z}; n\right) & = \mu_{C,\,NSB}^{\mathrm{ld}}\left(\bm{z}; n\right) + \mu_{C,\,NSB}^{\mathrm{hd}}\left(\bm{z}; n\right),
\end{align}
where the low-degree part is defined by restricting $|\bm{k}| < n/2$:
\begin{align}
    \mu^{\mathrm{ld}}_{C,\,NSB}\left(\bm{z}; n\right) & := \sum_{\substack{\bm{k} \in \mathbb{Z}_{\geq0}^{\mathcal{T}_p \times \mathcal{T}_p}\\|\bm{k}| < n/2}}\mu^{\delta R}_{C,\,NSB;\,\bm{k}}\left(n\right)\prod_{t, u \in \mathcal{T}_p}\delta R_{t, u}\left(\bm{z}\right)^{k_{t, u}},\label{si:eq:non_spin_boson_measure_low_degree_part}
\end{align}
and the high-degree part by restricting $|\bm{k}| \geq n/2$:
\begin{align}
    \mu^{\mathrm{hd}}_{C,\,NSB}\left(\bm{z}; n\right) & := \sum_{\substack{\bm{k} \in \mathbb{Z}_{\geq0}^{\mathcal{T}_p \times \mathcal{T}_p}\\|\bm{k}| \geq n/2}}\mu^{\delta R}_{C,\,NSB;\,\bm{k}}\left(n\right)\prod_{t, u \in \mathcal{T}_p}\delta R_{t, u}\left(\bm{z}\right)^{k_{t, u}}.
\end{align}
Given a target finite-size expansion order $\ell$, we further introduce a decomposition between relevant and irrelevant parts for the low and high-degree contributions, consistent with decomposition Eqns.~\ref{si:eq:non_spin_boson_moment_coefficient_relevant_part}, \ref{si:eq:non_spin_boson_moment_coefficient_irrelevant_part} of moment coefficients:
\begin{align}
    \mu_{C,\,NSB}^{\mathrm{ld}}\left(\bm{z}; n\right) & = \mu_{C,\,NSB}^{\mathrm{ld},\,\mathrm{rel},\,\ell}\left(\bm{z}; n\right) + \mu_{C,\,NSB}^{\mathrm{ld},\,\mathrm{irrel},\,\ell}\left(\bm{z}; n\right),\label{si:eq:non_spin_boson_measure_low_degree_relevant_irrelevant_decomposition}\\
    \mu_{C,\,NSB}^{\mathrm{hd}}\left(\bm{z}; n\right) & = \mu_{C,\,NSB}^{\mathrm{hd},\,\mathrm{rel},\,\ell}\left(\bm{z}; n\right) + \mu_{C,\,NSB}^{\mathrm{hd},\,\mathrm{irrel},\,\ell}\left(\bm{z}; n\right),\label{si:eq:non_spin_boson_measure_high_degree_part}
\end{align}
with
\begin{align}
    \mu^{\mathrm{ld},\,\mathrm{rel},\,\ell}_{C,\,NSB}\left(\bm{z}; n\right) & := \sum_{\substack{\bm{k} \in \mathbb{Z}_{\geq0}^{\mathcal{T}_p \times \mathcal{T}_p}\\|\bm{k}| < n/2}}\mu^{\delta R,\,\mathrm{rel},\,\ell}_{C,\,NSB;\,\bm{k}}\left(n\right)\prod_{t, u \in \mathcal{T}_p}\delta R_{t, u}\left(\bm{z}\right)^{k_{t, u}},\\
    \mu^{\mathrm{ld},\,\mathrm{irrel},\,\ell}_{C,\,NSB}\left(\bm{z}; n\right) & := \sum_{\substack{\bm{k} \in \mathbb{Z}_{\geq0}^{\mathcal{T}_p \times \mathcal{T}_p}\\|\bm{k}| < n/2}}\mu^{\delta R,\,\mathrm{irrel},\,\ell}_{C,\,NSB;\,\bm{k}}\left(n\right)\prod_{t, u \in \mathcal{T}_p}\delta R_{t, u}\left(\bm{z}\right)^{k_{t, u}},\\
    \mu^{\mathrm{hd},\,\mathrm{rel},\,\ell}_{C,\,NSB}\left(\bm{z}; n\right) & := \sum_{\substack{\bm{k} \in \mathbb{Z}_{\geq0}^{\mathcal{T}_p \times \mathcal{T}_p}\\|\bm{k}| \geq n/2}}\mu^{\delta R,\,\mathrm{rel},\,\ell}_{C,\,NSB;\,\bm{k}}\left(n\right)\prod_{t, u \in \mathcal{T}_p}\delta R_{t, u}\left(\bm{z}\right)^{k_{t, u}},\\
    \mu^{\mathrm{hd},\,\mathrm{irrel},\,\ell}_{C,\,NSB}\left(\bm{z}; n\right) & := \sum_{\substack{\bm{k} \in \mathbb{Z}_{\geq0}^{\mathcal{T}_p \times \mathcal{T}_p}\\|\bm{k}| \geq n/2}}\mu^{\delta R,\,\mathrm{irrel},\,\ell}_{C,\,NSB;\,\bm{k}}\left(n\right)\prod_{t, u \in \mathcal{T}_p}\delta R_{t, u}\left(\bm{z}\right)^{k_{t, u}}.
\end{align}
The relevant-irrelevant decomposition from Eqns.~\ref{si:eq:non_spin_boson_measure_relevant_part}, \ref{si:eq:non_spin_boson_measure_irrelevant_part} can be related to the above 4-way decomposition by:
\begin{align}
    \mu_{C,\,NSB}^{\mathrm{rel},\,\ell}\left(\bm{z}; n\right) & = \mu_{C,\,NSB}^{\mathrm{ld},\,\mathrm{rel},\,\ell}\left(\bm{z}; n\right) + \mu_{C,\,NSB}^{\mathrm{hd},\,\mathrm{rel},\,\ell}\left(\bm{z}; n\right),\label{si:eq:non_spin_boson_measure_relevant_part_low_high_degree_decomposition}\\
    \mu_{C,\,NSB}^{\mathrm{irrel},\,\ell}\left(\bm{z}; n\right) & = \mu_{C,\,NSB}^{\mathrm{ld},\,\mathrm{irrel},\,\ell}\left(\bm{z}; n\right) + \mu_{C,\,NSB}^{\mathrm{hd},\,\mathrm{irrel},\,\ell}\left(\bm{z}; n\right).\label{si:eq:non_spin_boson_measure_irrelevant_part_low_high_degree_decomposition}
\end{align}
\end{definition}

By combining the low-high degree decomposition of non-spin-boson path integral measure introduced in Definition~\ref{si:def:non_spin_boson_measure_low_high_degree_decomposition}, previous estimates on spin-boson measure moments and moment coefficients of the non-spin-boson measure, we arrive at the following estimate for a moment under the full path integral measure:

\begin{proposition}[Low-high degree, relevant-irrelevant decomposition of moment under full path integral]
\label{si:prop:moment_decomposition_full_path_integral}
Let $p,n,\ell\geq1$, let $\bm{r} = \left(r_{t, u}\right)_{t, u \in \mathcal{T}_p}\in\mathbb Z_{\geq0}^{\mathcal T_p\times\mathcal T_p}$, and assume $n\geq2|\bm r|$. Define $\gamma:=\max_{1\leq t\leq p}|\gamma_t|$ and $R_0:=e^{16}(p+1)$, and assume
\begin{align}
    \gamma^2R_0^2\xi''(1+2R_0) & \leq 1.\label{si:eq:moment_decomposition_small_angle_condition}
\end{align}
Consider the scaled, centered moment under the full path integral measure:
\begin{align}
    M_{\bm{r}} & := \left\langle \prod_{t, u \in \mathcal{T}_p}\delta R_{t, u}\left(\bm{z}\right)^{r_{t, u}} \right\rangle_{\mu\left(\bm{z}; n\right)}\\
    & = \left\langle \mu_{C,\,NSB}\left(\bm{z}; n\right)\prod_{t, u \in \mathcal{T}_p}\delta R_{t, u}\left(\bm{z}\right)^{r_{t, u}} \right\rangle_{\mu_{SB}\left(\bm{z}; n\right)}.
\end{align}
By the additive low-high degree decomposition of the non-spin-boson path integral measure (Definition~\ref{si:def:non_spin_boson_measure_low_high_degree_decomposition}), the moment can be decomposed
\begin{align}
    M_{\bm{r}} & = M^{\mathrm{ld},\,\mathrm{rel},\,\ell}_{\bm{r}} + M^{\mathrm{ld},\,\mathrm{irrel},\,\ell}_{\bm{r}} + M^{\mathrm{hd},\,\mathrm{rel},\,\ell}_{\bm{r}} + M^{\mathrm{hd},\,\mathrm{irrel},\,\ell}_{\bm{r}},
\end{align}
where
\begin{align}
    M^{\mathrm{ld},\,\mathrm{rel},\,\ell}_{\bm{r}} & := \left\langle \mu_{C,\,NSB}^{\mathrm{ld},\,\mathrm{rel},\,\ell}\left(\bm{z}; n\right)\prod_{t, u \in \mathcal{T}_p}\delta R_{t, u}\left(\bm{z}\right)^{r_{t, u}} \right\rangle_{\mu_{SB}\left(\bm{z}; n\right)},\\
    M^{\mathrm{ld},\,\mathrm{irrel},\,\ell}_{\bm{r}} & := \left\langle \mu_{C,\,NSB}^{\mathrm{ld},\,\mathrm{irrel},\,\ell}\left(\bm{z}; n\right)\prod_{t, u \in \mathcal{T}_p}\delta R_{t, u}\left(\bm{z}\right)^{r_{t, u}} \right\rangle_{\mu_{SB}\left(\bm{z}; n\right)},\\
    M^{\mathrm{hd},\,\mathrm{rel},\,\ell}_{\bm{r}} & := \left\langle \mu_{C,\,NSB}^{\mathrm{hd},\,\mathrm{rel},\,\ell}\left(\bm{z}; n\right)\prod_{t, u \in \mathcal{T}_p}\delta R_{t, u}\left(\bm{z}\right)^{r_{t, u}} \right\rangle_{\mu_{SB}\left(\bm{z}; n\right)},\\
    M^{\mathrm{hd},\,\mathrm{irrel},\,\ell}_{\bm{r}} & := \left\langle \mu_{C,\,NSB}^{\mathrm{hd},\,\mathrm{irrel},\,\ell}\left(\bm{z}; n\right)\prod_{t, u \in \mathcal{T}_p}\delta R_{t, u}\left(\bm{z}\right)^{r_{t, u}} \right\rangle_{\mu_{SB}\left(\bm{z}; n\right)}.
\end{align}
Then the low-degree irrelevant contribution is suppressed at the target finite-size order:
\begin{align}
    \left|M^{\mathrm{ld},\,\mathrm{irrel},\,\ell}_{\bm{r}}\right| & \leq C\left(\xi, \gamma, p, \bm{r},\ell\right)n^{-\ell},
\end{align}
and the high-degree contributions are suppressed exponentially in size:
\begin{align}
    \left|M^{\mathrm{hd},\,\mathrm{rel},\,\ell}_{\bm{r}}\right|, \left|M^{\mathrm{hd},\,\mathrm{irrel},\,\ell}_{\bm{r}}\right| & \leq P_{p,\bm r}\left(n\right)2^{-n}.
\end{align}
Here $C\left(\xi, \gamma, p, \bm{r},\ell\right)$ is independent of $n$, and $P_{p,\bm r}$ is a polynomial independent of $n$ except through its argument.
\begin{proof}
The coefficient series is absolutely convergent at every spin-path matrix by Lemma~\ref{si:lemma:non_spin_boson_measure_taylor_expansion}. Since the path-integral expectation is a finite sum over spin paths, the expectation may be interchanged with the coefficient series and split into the four indicated subseries. We first bound the low-degree irrelevant contribution, then the high-degree contributions.

\textbf{Bounding low-degree irrelevant contribution}\mbox{}

By linearity of path integral expectation and the triangle inequality:
\begin{align}
    \left|M^{\mathrm{ld},\,\mathrm{irrel},\,\ell}_{\bm{r}}\right| & = \left|\left\langle \mu_{C,\,NSB}^{\mathrm{ld},\,\mathrm{irrel},\,\ell}\left(\bm{z}; n\right)\prod_{t, u \in \mathcal{T}_p}\delta R_{t, u}\left(\bm{z}\right)^{r_{t, u}} \right\rangle_{\mu_{SB}\left(\bm{z}; n\right)}\right|\nonumber\\
    & = \left|\left\langle \sum_{\substack{\bm{k} \in \mathbb{Z}_{\geq0}^{\mathcal{T}_p \times \mathcal{T}_p}\\|\bm{k}| < n/2}}\mu_{C,\,NSB;\,\bm{k}}^{\delta R,\,\mathrm{irrel},\,\ell}\left(n\right)\prod_{t, u \in \mathcal{T}_p}\delta R_{t, u}\left(\bm{z}\right)^{r_{t, u} + k_{t, u}} \right\rangle_{\mu_{SB}\left(\bm{z}; n\right)}\right|\nonumber\\
    & = \left|\sum_{\substack{\bm{k} \in \mathbb{Z}_{\geq0}^{\mathcal{T}_p \times \mathcal{T}_p}\\|\bm{k}| < n/2}}\mu_{C,\,NSB;\,\bm{k}}^{\delta R,\,\mathrm{irrel},\,\ell}\left(n\right)\left\langle \prod_{t, u \in \mathcal{T}_p}\delta R_{t, u}\left(\bm{z}\right)^{r_{t, u} + k_{t, u}} \right\rangle_{\mu_{SB}\left(\bm{z}; n\right)}\right|\nonumber\\
    & \leq \sum_{\substack{\bm{k} \in \mathbb{Z}_{\geq0}^{\mathcal{T}_p \times \mathcal{T}_p}\\|\bm{k}| < n/2}}\left|\mu_{C,\,NSB;\,\bm{k}}^{\delta R,\,\mathrm{irrel},\,\ell}\left(n\right)\right|\left|\left\langle \prod_{t, u \in \mathcal{T}_p}\delta R_{t, u}\left(\bm{z}\right)^{r_{t, u} + k_{t, u}} \right\rangle_{\mu_{SB}\left(\bm{z}; n\right)}\right|.
\end{align}
Apply Proposition~\ref{si:prop:non_spin_boson_moment_coefficient_irrelevant_bound_low_degree} with $R=R_0$. The irrelevant coefficient is bounded by
\begin{align}
    \left|\mu_{C,\,NSB;\,\bm{k}}^{\delta R,\,\mathrm{irrel},\,\ell}\left(n\right)\right| & \leq n^{-\ell}Q_{\xi,\gamma,R_0,\ell}(\bm k)2^{-|\bm k|}R_0^{-|\bm k|}\exp\left(\gamma^2R_0^2\xi''(1+2R_0)|\bm k|\right)\prod_{t,u\in\mathcal T_p}k_{t,u}^{-k_{t,u}/2},
\end{align}
where for fixed parameters $\xi, \gamma, R_0, \ell$, $Q_{\xi, \gamma, R_0, \ell}$ is of polynomial growth in $\left|\bm{k}\right|$. Because $|\bm k|<n/2$ and $|\bm r|\leq n/2$, Proposition~\ref{si:prop:spin_boson_measure_moments_bound} applies to the moment of degree $\bm k+\bm r$ and gives
\begin{align}
    \left|\left\langle \prod_{t, u \in \mathcal{T}_p}\delta R_{t, u}\left(\bm{z}\right)^{r_{t, u} + k_{t, u}} \right\rangle_{\mu_{SB}\left(\bm{z}; n\right)}\right| & \leq \prod_{t, u \in \mathcal{T}_p}\left((p + 1)e^{15}\right)^{k_{t, u} + r_{t, u}}\left(k_{t, u} + r_{t, u}\right)^{k_{t, u}/2 + r_{t, u}/2},
\end{align}
Set
\begin{align}
    C_0 & := (p+1)e^{15}, & K & := |\bm k|, & a_0 & := \gamma^2R_0^2\xi''(1+2R_0).
\end{align}
Thus $R_0=eC_0$, while Eq.~\ref{si:eq:moment_decomposition_small_angle_condition} gives $a_0\leq1$, with $K\geq0$. Also, coordinatewise,
\begin{align}
    k^{-k/2}\left(k + r\right)^{k/2 + r/2} & \leq e^{r/2}\left(k + r\right)^{r/2}, \qquad \forall k, r \geq 0.
\end{align}
Define the fixed polynomial-growth function
\begin{align}
    P_{\xi,\gamma,p,\bm r,\ell}(\bm k)
    & := C_0^{|\bm r|}e^{|\bm r|/2}Q_{\xi,\gamma,R_0,\ell}(\bm k)
    \prod_{t,u\in\mathcal T_p}(k_{t,u}+r_{t,u})^{r_{t,u}/2}.
    \label{si:eq:low_degree_irrelevant_polynomial_factor}
\end{align}
Multiplying the preceding coefficient and moment bounds, and writing their right-hand sides separately before any simplification, gives
\begin{align}
    &\left|\mu_{C,\,NSB;\,\bm{k}}^{\delta R,\,\mathrm{irrel},\,\ell}\left(n\right)\right|
    \left|\left\langle \prod_{t, u \in \mathcal{T}_p}\delta R_{t, u}\left(\bm{z}\right)^{r_{t, u} + k_{t, u}} \right\rangle_{\mu_{SB}\left(\bm{z}; n\right)}\right|\nonumber\\
    &\quad\leq
    \Biggl[n^{-\ell}Q_{\xi,\gamma,R_0,\ell}(\bm k)2^{-|\bm k|}R_0^{-|\bm k|}
    \exp\left(\gamma^2R_0^2\xi''(1+2R_0)|\bm k|\right)
    \prod_{t,u\in\mathcal T_p}k_{t,u}^{-k_{t,u}/2}\Biggr]\nonumber\\
    &\qquad\quad\times
    \Biggl[\prod_{t, u \in \mathcal{T}_p}\left((p + 1)e^{15}\right)^{k_{t, u} + r_{t, u}}
    \left(k_{t, u} + r_{t, u}\right)^{k_{t, u}/2 + r_{t, u}/2}\Biggr]\nonumber\\
    &\quad\leq n^{-\ell}Q_{\xi,\gamma,R_0,\ell}(\bm k)2^{-K}R_0^{-K}e^{a_0K}
    C_0^{K+|\bm r|}e^{|\bm r|/2}
    \prod_{t,u\in\mathcal T_p}(k_{t,u}+r_{t,u})^{r_{t,u}/2}\nonumber\\
    &\quad= P_{\xi,\gamma,p,\bm r,\ell}(\bm k)n^{-\ell}2^{-K}
    \left(\frac{C_0}{R_0}\right)^Ke^{a_0K}\nonumber\\
    &\quad= P_{\xi,\gamma,p,\bm r,\ell}(\bm k)n^{-\ell}2^{-K}e^{(a_0-1)K}.
    \label{si:eq:low_degree_irrelevant_exponential_cancellation}\\
    &\quad\leq P_{\xi,\gamma,p,\bm r,\ell}(\bm k)n^{-\ell}2^{-|\bm k|}.
    \label{si:eq:low_degree_irrelevant_summand_bound}
\end{align}

 where for fixed parameters $\xi, \gamma, p, \bm{r}, \ell$, $P_{\xi, \gamma, p, r, \ell}\left(\bm{k}\right)$ is of polynomial growth in $\left|\bm{k}\right|$. Summing over all nonnegative multi-indices after dropping the restriction $|\bm{k}|<n/2$ yields
\begin{align}
    \left|M^{\mathrm{ld},\,\mathrm{irrel},\,\ell}_{\bm{r}}\right| & \leq C\left(\xi, \gamma, p, \bm{r},\ell\right)n^{-\ell},
\end{align}
for some size-independent constant $C\left(\xi, \gamma, p, \bm{r},\ell\right)$.

\textbf{Bounding high-degree contributions}\mbox{}

The relevant and irrelevant high-degree coefficients satisfy the same arbitrary-degree bound, so let $\star\in\{\mathrm{rel},\mathrm{irrel}\}$. Propositions~\ref{si:prop:non_spin_boson_moment_coefficient_irrelevant_bound_arbitrary_degree} and \ref{si:prop:spin_boson_measure_moments_bound}, applied with coefficient radius parameter $R=16$, give
\begin{align}
    \left|M^{\mathrm{hd},\,\star,\,\ell}_{\bm{r}}\right| & \leq 2^{|\bm r|}n^{|\bm r|/2}\exp\left(256\gamma^2p^2\xi''(17)n\right)\sum_{\substack{\bm{k} \in \mathbb{Z}_{\geq0}^{\mathcal{T}_p \times \mathcal{T}_p}\\|\bm{k}| \geq n/2}}8^{-|\bm{k}|}.\label{si:eq:high_degree_moment_bound_before_summation}
\end{align}
Because $\xi$ has nonnegative coefficients, $\xi''$ is nondecreasing on the positive real axis. Equation~\ref{si:eq:moment_decomposition_small_angle_condition} and $17\leq1+2R_0$ imply
\begin{align}
    256\gamma^2p^2\xi''(17) & \leq \frac{256p^2}{R_0^2}\leq256e^{-32}<\frac{\log2}{2}.
\end{align}
Thus the exponential in Eq.~\ref{si:eq:high_degree_moment_bound_before_summation} is at most $2^{n/2}$. With $D:=|\mathcal T_p\times\mathcal T_p|=4(p+1)^2$, the number of multi-indices of total degree $K$ is $\binom{K+D-1}{D-1}$. Since $D$ is fixed,
\begin{align}
    \sum_{|\bm{k}|\geq n/2}8^{-|\bm{k}|} & = \sum_{K\geq\lceil n/2\rceil}\binom{K+D-1}{D-1}8^{-K}\leq P_D(n)8^{-n/2}
\end{align}
for a polynomial $P_D$: the binomial coefficient has degree $D-1$ in $K$, and a fixed geometric tail times such a polynomial is bounded by a constant multiple of its first term times a polynomial in the lower cutoff. Substitution into Eq.~\ref{si:eq:high_degree_moment_bound_before_summation}, and the bound $n^{|\bm r|/2}\leq n^{\lceil|\bm r|/2\rceil}$ for $n\geq1$, yields
\begin{align}
    \left|M^{\mathrm{hd},\,\star,\,\ell}_{\bm r}\right| & \leq P_{p,\bm r}(n)2^{-n}.
\end{align}
\end{proof}
\end{proposition}

\begin{corollary}[Polynomial truncation of non-Gaussian measure]
\label{si:cor:superquadratic_truncation_quadratic_pseudomeasure}
Under the hypotheses of Proposition~\ref{si:prop:moment_decomposition_full_path_integral}, define
\begin{align}
    \mathcal I_{3+} & := \left\{(d,t,u)\,:\,3\leq d\leq\deg(\xi),\ t,u\in\mathcal T_{p-1}\right\},\\
    P_{3+}^{(\ell)}(\bm z;n) & := \sum_{\substack{\bm m\in\mathbb Z_{\geq0}^{\mathcal I_{3+}}\\
    (d/2-1)m_{d,t,u}<\ell\ \forall(d,t,u)\in\mathcal I_{3+}}}
    \prod_{(d,t,u)\in\mathcal I_{3+}}\frac{1}{m_{d,t,u}!}
    \left(-\frac{\Gamma_t\Gamma_u}{2}\frac{\xi^{(d)}(G_{t,u})}{d!}n^{1-d/2}\right)^{m_{d,t,u}}
    \delta R_{t,u}(\bm z)^{dm_{d,t,u}}.\label{si:eq:finite_superquadratic_polynomial}
\end{align}
This is a polynomial of degree at most
\begin{align}
    D_{p,\xi,\ell} & := 4p^2\sum_{d=3}^{\deg\xi}d\left(\left\lceil\frac{\ell}{d/2-1}\right\rceil-1\right),\label{si:eq:finite_superquadratic_polynomial_degree}
\end{align}
Define the quadratic pseudo-measure
\begin{align}
    \mu_2(\bm z;n) & := \mu_{SB}(\bm z;n)\exp\left(-\frac14\sum_{t,u\in\mathcal T_{p-1}}\Gamma_t\Gamma_u\xi''(G_{t,u})\delta R_{t,u}(\bm z)^2\right)\nonumber\\
    & = \mu_B(\bm z;n)\exp\left(-\frac12\sum_{t,u\in\mathcal T_{p-1}}\Gamma_t\Gamma_u\xi'(G_{t,u})\langle\bm z^{[t]},\bm z^{[u]}\rangle
    -\frac14\sum_{t,u\in\mathcal T_{p-1}}\Gamma_t\Gamma_u\xi''(G_{t,u})\delta R_{t,u}(\bm z)^2\right).\label{si:eq:quadratic_overlap_pseudomeasure}
\end{align}
The displayed cost exponent is a polynomial of degree at most two in the overlaps. There exist a constant $C=C(\xi,\gamma,p,\bm r,\ell)$ and a polynomial $P_{p,\bm r}$ such that
\begin{align}
    \left|\left\langle\prod_{t,u\in\mathcal T_p}\delta R_{t,u}(\bm z)^{r_{t,u}}\right\rangle_{\mu(\bm z;n)}
    -\left\langle P_{3+}^{(\ell)}(\bm z;n)\prod_{t,u\in\mathcal T_p}\delta R_{t,u}(\bm z)^{r_{t,u}}\right\rangle_{\mu_2(\bm z;n)}\right| & \leq Cn^{-\ell}+P_{p,\bm r}(n)2^{-n}.\label{si:eq:superquadratic_truncation_error}
\end{align}
In particular, for fixed parameters and moment degree, the error is $O(n^{-\ell})$. If $\deg\xi\leq2$, then $P_{3+}^{(\ell)}=1$ and $\mu_2=\mu$ exactly.
\begin{proof}
The relevance constraint in Definition~\ref{si:def:non_spin_boson_moment_coefficients_relevant_irrelevant_decomposition} is vacuous for $d=2$ and bounds every multiplicity with $d\geq3$ by
\begin{align}
    0\leq m_{d,t,u}\leq\left\lceil\frac{\ell}{d/2-1}\right\rceil-1.
\end{align}
Thus the superquadratic sum is finite and has the degree bound in Eq.~\ref{si:eq:finite_superquadratic_polynomial_degree}. The unrestricted quadratic scalar exponential series is absolutely convergent, so it can be summed before the finite superquadratic sum. Using the coefficient formula from Lemma~\ref{si:lemma:non_spin_boson_measure_taylor_expansion} gives the exact factorization
\begin{align}
    \mu_{C,NSB}^{\mathrm{rel},\ell}(\bm z;n) & = \exp\left(-\frac14\sum_{t,u\in\mathcal T_{p-1}}\Gamma_t\Gamma_u\xi''(G_{t,u})\delta R_{t,u}(\bm z)^2\right)P_{3+}^{(\ell)}(\bm z;n).
\end{align}
Combining the exponential factor with $\mu_{SB}$ gives Eq.~\ref{si:eq:quadratic_overlap_pseudomeasure}. The relevant contribution to the moment is therefore the second expectation in Eq.~\ref{si:eq:superquadratic_truncation_error}. The difference from the full moment is the sum of the low-degree and high-degree irrelevant contributions, bounded by Proposition~\ref{si:prop:moment_decomposition_full_path_integral}. This proves the error estimate. When $\mathcal I_{3+}$ is empty, its unique empty multi-index contributes $1$, and the definitions give $\mu_2=\mu$.
\end{proof}
\end{corollary}

\subsection{The generating function of Gaussian measure moments}
\label{si:sec:centered_overlap_moments_generating_function}

Section~\ref{si:sec:gaussian_measure_reduction_rigorous} reduced a moment under the full path integral measure to moments under the Gaussian integral measure. In this section, we analyze such a moment:
\begin{align}
    \left\langle \prod_{t, u \in \mathcal{T}_p}\delta R_{t, u}\left(\bm{z}\right)^{m_{t, u}} \right\rangle_{\mu_2\left(\bm{z}; n\right)}
\end{align}
by reasoning over the integral representation of the moment-generating function of this pseudo-measure. The following Proposition defines the corresponding moment-generating function and provides an integral representation based on the Hubbard-Stratonovitch trick:

\begin{proposition}[Moment-generating function of quadratic pseudo-measure]
\label{si:prop:gaussian_mgf_integral_representation}
The moment-generating function of pseudo-measure $\mu_2$ is defined as generating the moments of weighted, centered, scaled overlaps $\mathcal{G}_{t, u}\delta R_{t, u}\left(\bm{z}\right)$ under $\mu_2\left(\bm{z}\right)$:
\begin{align}
    S_n\left(\bm{\lambda}\right) & := \left\langle \exp\left(\sum_{t, u \in \mathcal{T}_p}\lambda_{t, u}\mathcal{G}_{t, u}\delta R_{t, u}\left(\bm{z}\right)\right) \right\rangle_{\mu_2\left(\bm{z}; n\right)}, \qquad \bm{\lambda} = \left(\lambda_{t, u}\right)_{t, u \in \mathcal{T}_p}.
\end{align}
It admits the following integral representation:
\begin{align}
    S_n\left(\bm{\lambda}\right) & = \frac{1}{\left(2\pi\right)^{\left|\mathcal{A}_p\right|/2}}\int_{\mathbb{R}^{\mathcal{A}_p}}\!\mathrm{d}\bm{\chi}\,\exp\left(-\frac{1}{2}\left(\bm{\chi} - \bm{\lambda}\right)^T\left(\bm{\chi} - \bm{\lambda}\right)\right)\varphi_1\left(\frac{\bm{\chi}}{\sqrt{n}}\right)^n\\
    & = \frac{1}{\left(2\pi\right)^{\left|\mathcal{A}_p\right|/2}}\int_{\mathbb{R}^{\mathcal{A}_p}}\!\mathrm{d}\bm{\chi}\,\exp\left(-\frac{1}{2}\left(\bm{\chi} - \bm{\lambda}\right)^T\left(\bm{\chi} - \bm{\lambda}\right) + \frac{1}{2}\bm{\chi}^T\bm{C}^{(2,\,\mathrm{conn})}\bm{\chi}\right)\varphi_2\left(\frac{\bm{\chi}}{\sqrt{n}}\right)^n.
\end{align}
The moment of degrees $\bm{m} = \left(m_{t, u}\right)_{t, u \in \mathcal{T}_p} = \left(m_{\alpha}\right)_{\alpha \in \mathcal{A}_p}$ correspondingly admits integral representation
\begin{align}
    \left\langle \prod_{t, u \in \mathcal{T}_p}\delta R_{t, u}\left(\bm{z}\right)^{m_{t, u}} \right\rangle_{\mu_2\left(\bm{z}; n\right)} & = \frac{\partial_{\bm{m}}S_n\left(\bm{0}\right)}{\prod_{t, u \in \mathcal{T}_p}\mathcal{G}_{t, u}^{m_{t, u}}}\nonumber\\
    & = \frac{1}{\left(2\pi\right)^{\left|\mathcal{A}_p\right|/2}}\int\limits_{\mathbb{R}^{\mathcal{A}_p}}\!\mathrm{d}\bm{\chi}\,\exp\left(-\frac{1}{2}\bm{\chi}^T\bm{\chi}\right)\varphi_1\left(\frac{\bm{\chi}}{\sqrt{n}}\right)^n\prod_{t, u \in \mathcal{T}_p}\frac{\He_{m_{t, u}}\left(\chi_{t, u}\right)}{\mathcal{G}_{t, u}^{m_{t, u}}}\\
    & = \frac{1}{\left(2\pi\right)^{\left|\mathcal{A}_p\right|/2}}\int\limits_{\mathbb{R}^{\mathcal{A}_p}}\!\mathrm{d}\bm{\chi}\,\exp\left(-\frac{1}{2}\bm{\chi}^T\left(\bm{I} - \bm{C}^{(2,\,\mathrm{conn})}\right)\bm{\chi}\right)\varphi_2\left(\frac{\bm{\chi}}{\sqrt{n}}\right)^n\prod_{t, u \in \mathcal{T}_p}\frac{\He_{m_{t, u}}\left(\chi_{t, u}\right)}{\mathcal{G}_{t, u}^{m_{t, u}}}.\label{si:eq:gaussian_moment_integral_representation}
\end{align}
If a pair weight vanishes, the corresponding normalized moment identity is understood by continuous extension.

In the above formulae,
\begin{align}
    \mathcal{A}_p & := \mathcal{T}_p \times \mathcal{T}_p
\end{align}
is a shorthand for the set of layer  pairs. We define auxiliary $\mathcal{A}_p$-indexed tensor $\bm{\mathcal{G}} \in \mathbb{C}^{\mathcal{A}_p}$, where
\begin{align}
    \mathcal{G}_{r, s} & := \sqrt{-\frac{1}{2}\Gamma_r\Gamma_s\xi^{(2)}\left(G_{r, s}\right)},
\end{align}
where the square root is to be chosen once and for all. We further define a matrix $\bm{L} \in \mathbb{C}^{\mathcal{A}_p \times \mathcal{S}_p}$ indexed by $\mathcal{A}_p \times \mathcal{S}_p$, with 
\begin{align}
    \mathcal{S}_p & := \{1, -1\}^{\mathcal{T}_p}
\end{align}
the set of spin paths. Entries of $\bm{L}$ are given by:
\begin{align}
    L_{(r, s),\,\bm{a}} & := \mathcal{G}_{r, s}a_ra_s.
\end{align}
$\bm{C}^{(1)} \in \mathbb{C}^{\mathcal{A}_p}$ is the correlations tensor of order $1$, defined as the elementwise product of $\bm{G}$ and $\mathcal{G}$:
\begin{align}
    C^{(1)}_{r, s} & := \mathcal{G}_{r, s}G_{r, s}.
\end{align}
$\bm{C}^{(2,\,\mathrm{conn})} \in \mathbb{C}^{\mathcal{A}_p \times \mathcal{A}_p}$ is the connected correlations tensor of order $2$, defined by:
\begin{align}
    C^{(2,\,\mathrm{conn})}_{(r, s),\,(t, u)} & := \mathcal{G}_{r, s}\mathcal{G}_{t, u}G^{(4,\,\mathrm{conn})}_{r, s, t, u}\\
    G^{(4,\,\mathrm{conn})}_{r, s, t, u} & := \left(G^{(4)}_{r, s, t, u} - G_{r, s}G_{t, u}\right).
\end{align}
From these definitions, we define auxiliary function of an $\mathcal{A}_p$-indexed complex vector:
\begin{align}
    \varphi\left(\bm{\zeta}\right) & := \left\langle \exp\left(\bm{\zeta}^T\bm{L}_{:,\,\bm{a}}\right) \right\rangle_{\mu_{SB}\left(\bm{a}\right)},\label{si:eq:spin_boson_source_expectation}\\
    \varphi_1\left(\bm{\zeta}\right) & := \exp\left(-\bm{\zeta}^T\bm{C}^{(1)}\right)\varphi\left(\bm{\zeta}\right),\label{si:eq:spin_boson_centered_source_expectation}\\
    \varphi_2\left(\bm{\zeta}\right) & := \exp\left(-\frac{1}{2}\bm{\zeta}^T\bm{C}^{(2,\,\mathrm{conn})}\bm{\zeta}\right)\varphi_1\left(\bm{\zeta}\right).\label{si:eq:spin_boson_nongaussian_source_expectation}
\end{align}
\begin{proof}
By Definition of the quadratic pseudomeasure $\mu_2$ (Eq.~\ref{si:eq:quadratic_overlap_pseudomeasure}),
\begin{align}
    S\left(\bm{\lambda}\right) & := \left\langle \exp\left(\sum_{t, u \in \mathcal{T}_p}\lambda_{t, u}\mathcal{G}_{t, u}\delta R_{t, u}\left(\bm{z}\right)\right) \right\rangle_{\mu_2\left(\bm{z}; n\right)}\nonumber\\
    & = \left\langle \exp\left(\sum_{t, u \in \mathcal{T}_p}\lambda_{t, u}\mathcal{G}_{t, u}\delta R_{t, u}\left(\bm{z}\right) - \frac{1}{4}\sum_{t, u \in \mathcal{T}_p}\Gamma_t\Gamma_u\xi''\left(G_{t, u}\right)\delta R_{t, u}\left(\bm{z}\right)^2\right) \right\rangle_{\mu_{SB}\left(\bm{z}; n\right)}\nonumber\\
    & = \left\langle \exp\left(\sum_{t, u \in \mathcal{T}_p}\lambda_{t, u}\mathcal{G}_{t, u}\delta R_{t, u}\left(\bm{z}\right) + \frac{1}{2}\sum_{t, u \in \mathcal{T}_p}\mathcal{G}_{t, u}^2\delta R_{t, u}\left(\bm{z}\right)^2\right) \right\rangle_{\mu_{SB}\left(\bm{z}; n\right)}.
\end{align}

To proceed further with the term quadratic in overlaps, we apply the Hubbard-Stratonovitch transform:
\begin{align}
    \exp\left(\frac{1}{2}\sum_{t, u \in \mathcal{T}_p}\mathcal{G}_{t, u}^2\delta R_{t, u}\left(\bm{z}\right)^2\right) & = \frac{1}{\left(2\pi\right)^{\left|\mathcal{A}_p\right|/2}}\int\limits_{\mathbb{R}^{\mathcal{A}_p}}\!\mathrm{d}\bm{\chi}\,\exp\left(-\frac{1}{2}\bm{\chi}^T\bm{\chi} + \sum_{t, u \in \mathcal{T}_p}\chi_{t, u}\mathcal{G}_{t, u}\delta R_{t, u}\left(\bm{z}\right)\right).
\end{align}
Plugging into the moment-generating function and by linearity of expectation under the spin-boson measure,
\begin{align}
    S\left(\bm{\lambda}\right) & = \frac{1}{\left(2\pi\right)^{\left|\mathcal{A}_p\right|/2}}\int\limits_{\mathbb{R}^{\mathcal{A}_p}}\!\mathrm{d}\bm{\chi}\,\exp\left(-\frac{1}{2}\bm{\chi}^T\bm{\chi}\right)\left\langle \exp\left(\sum_{t, u \in \mathcal{T}_p}\left(\chi_{t, u} + \lambda_{t, u}\right)\mathcal{G}_{t, u}\delta R_{t, u}\left(\bm{z}\right)\right) \right\rangle_{\mu_{SB}\left(\bm{z}; n\right)}.
\end{align}
Expanding the centered, scaled, overlaps as a summation over spins $j \in [n]$:
\begin{align}
    \delta R_{t, u}\left(\bm{z}\right) & = \sqrt{n}\left(\frac{1}{n}\left\langle \bm{z}^{[t]}, \bm{z}^{[u]} \right\rangle - G_{t, u}\right)\nonumber\\
    & = \frac{1}{\sqrt{n}}\left(\left\langle \bm{z}^{[t]}, \bm{z}^{[u]} \right\rangle - nG_{t, u}\right)\nonumber\\
    & = \frac{1}{\sqrt{n}}\sum_{j \in [n]}\left(z_j^{[t]}z_j^{[u]} - G_{t, u}\right),
\end{align}
the exponential of overlaps factorizes across spin indices:
\begin{align}
    \exp\left(\sum_{t, u \in \mathcal{T}_p}\left(\chi_{t, u} + \lambda_{t, u}\right)\mathcal{G}_{t, u}\delta R_{t, u}\left(\bm{z}\right)\right) & = \prod_{j \in [n]}\exp\left(\frac{1}{\sqrt{n}}\left(\chi_{t, u} + \lambda_{t, u}\right)\mathcal{G}_{t, u}\left(z_j^{[t]}z_j^{[u]} - G_{t, u}\right)\right).
\end{align}
The spin-boson measure also factorizes across independent spins, so that
\begin{align}
    \left\langle \exp\left(\sum_{t, u \in \mathcal{T}_p}\left(\chi_{t, u} + \lambda_{t, u}\right)\mathcal{G}_{t, u}\delta R_{t, u}\left(\bm{z}\right)\right) \right\rangle_{\mu_{SB}\left(\bm{z}; n\right)} & = \left\langle \exp\left(\frac{1}{\sqrt{n}}\sum_{t, u \in \mathcal{T}_p}\left(\chi_{t, u} + \lambda_{t, u}\right)\mathcal{G}_{t, u}\left(a_ta_u - G_{t, u}\right)\right) \right\rangle_{\mu_{SB}\left(\bm{a}\right)}^n\nonumber\\
    & = \left\langle \exp\left(\frac{1}{\sqrt{n}}\sum_{\alpha \in \mathcal{A}_p}\left(\chi_{\alpha} + \lambda_{\alpha}\right)\left(L_{\alpha,\,\bm{a}} - C^{(1)}_{\alpha}\right)\right) \right\rangle_{\mu_{SB}\left(\bm{a}\right)}^n\nonumber\\
    & = \exp\left(-\sqrt{n}\left(\bm{\chi} + \bm{\lambda}\right)^T\bm{C}^{(1)}\right)\varphi\left(\frac{1}{\sqrt{n}}\left(\bm{\chi} + \bm{\lambda}\right)\right)^n\nonumber\\
    & = \varphi_1\left(\frac{1}{\sqrt{n}}\left(\bm{\chi} + \bm{\lambda}\right)\right)^n\nonumber\\
    & = \exp\left(\frac{1}{2}\left(\bm{\chi} + \bm{\lambda}\right)^T\bm{C}^{(2,\,\mathrm{conn})}\left(\bm{\chi} + \bm{\lambda}\right)\right)\varphi_2\left(\frac{1}{\sqrt{n}}\left(\bm{\chi} + \bm{\lambda}\right)\right)^n.
\end{align}
By majorization identity
\begin{align}
    \exp\left(\sum_{t, u \in \mathcal{T}_p}\zeta_{t, u}\mathcal{G}_{t, u}w_tw_u\right) & \preceq \exp\left(\sum_{t, u \in \mathcal{T}_p}\left|\zeta_{t, u}\right|\left|\mathcal{G}_{t, u}\right|w_tw_u\right)
\end{align}
(extending bitstring $\bm{a} \in \{1, -1\}^{\mathcal{T}_p}$ to complex vector $\bm{w} \in \mathbb{C}^{\mathcal{T}_p}$), the growth of $\varphi$ is at most exponential: 
\begin{align}
    \left|\varphi\left(\bm{\zeta}\right)\right| & \leq \exp\left(\sum_{t, u \in \mathcal{T}_p}\left|\mathcal{G}_{t, u}\right|\left|\zeta_{t, u}\right|\right).
\end{align}
By translation change of variable $\bm{\chi} \longleftarrow \bm{\chi} - \bm{\lambda}$, the source $\bm{\lambda}$ may be displaced from $\varphi_1$ into the Gaussian prefactor:
\begin{align}
    S\left(\bm{\lambda}\right) & = \frac{1}{\left(2\pi\right)^{\left|\mathcal{A}_p\right|/2}}\int\limits_{\mathbb{R}^{\mathcal{A}_p}}\!\mathrm{d}\bm{\chi}\,\exp\left(-\frac{1}{2}\bm{\chi}^T\bm{\chi}\right)\varphi_1\left(\frac{1}{\sqrt{n}}\left(\bm{\chi} + \bm{\lambda}\right)\right)^n\nonumber\\
    & = \frac{1}{\left(2\pi\right)^{\left|\mathcal{A}_p\right|/2}}\int\limits_{\mathbb{R}^{\mathcal{A}_p}}\!\mathrm{d}\bm{\chi}\,\exp\left(-\frac{1}{2}\left(\bm{\chi} - \bm{\lambda}\right)^T\left(\bm{\chi} - \bm{\lambda}\right)\right)\varphi_1\left(\frac{1}{\sqrt{n}}\bm{\chi}\right)^n\nonumber\\
    & = \frac{1}{\left(2\pi\right)^{\left|\mathcal{A}_p\right|/2}}\int\limits_{\mathbb{R}^{\mathcal{A}_p}}\!\mathrm{d}\bm{\chi}\,\exp\left(-\frac{1}{2}\left(\bm{\chi} - \bm{\lambda}\right)^T\left(\bm{\chi} - \bm{\lambda}\right) + \frac{1}{2}\bm{\chi}^T\bm{C}^{(2,\,\mathrm{conn})}\bm{\chi}\right)\varphi_2\left(\frac{1}{\sqrt{n}}\bm{\chi}\right)^n.
\end{align}
This establishes the integral representation of the moment-generating function. The integral representation of moments is deduced by differentiating in $\bm{\lambda}$ under the integral sign sign (licit by exponential growth of $\varphi_1$), recalling the well-known formula for the probabilist's Hermite polynomial:
\begin{align}
    \frac{\mathrm{d}^me^{-\left(x - y\right)^2/2}}{\mathrm{d}y^m}\bigg|_{y = 0} & = e^{-x^2/2}\He_m\left(x\right).
\end{align}
\end{proof}
\end{proposition}

\begin{proposition}[Lowest-order derivatives of $\varphi$ at $0$]
\label{si:prop:correlation_tensors_nongaussian_mgf_lowest_order_derivatives}
The lowest-order derivatives of $\varphi_2$ at $0$ are given by:
\begin{align}
    \varphi_2\left(0\right) & = 1,\label{si:eq:correlation_tensors_nongaussian_mgf_0_value}\\
    \bm{\nabla}\varphi_2\left(\bm{0}\right) & = \bm{0}_{\mathcal{A}},\label{si:eq:correlation_tensors_nongaussian_mgf_diff_0_value}\\
    \bm{\nabla}^2\varphi_2\left(\bm{0}\right) & = \bm{0}_{\mathcal{A} \times \mathcal{A}}.\label{si:eq:correlation_tensors_nongaussian_mgf_diff_diff_0_value}
\end{align}
\begin{proof}
For the first-order derivative,
\begin{align}
    \partial_{(t, u)}\varphi_2\left(\bm{0}\right) & = \left\langle L_{(t, u),\,\bm{a}} - C^{(1)}_{t, u} \right\rangle_{\mu_{SB}\left(\bm{a}\right)}\nonumber\\
    & = \left\langle \mathcal{G}_{t, u}\left(a_ta_u - G_{t, u}\right) \right\rangle_{\mu_{SB}\left(\bm{a}\right)}\nonumber\\
    & = \mathcal{G}_{t, u}\left(\left\langle a_ta_u \right\rangle_{\mu_{SB}\left(\bm{a}\right)} - G_{t, u}\right)\nonumber\\
    & = \mathcal{G}_{t, u}\left(G_{t, u} - G_{t, u}\right)\nonumber\\
    & = 0.
\end{align}
For the second-order derivative,
\begin{align}
    \partial_{(t, u)}\partial_{(v, w)}\varphi_2\left(\bm{0}\right) & = \left\langle \left(L_{(t, u),\,\bm{a}} - C^{(1)}_{t, u}\right)\left(L_{(v, w),\,\bm{a}} - C^{(1)}_{v, w}\right) - C^{(2,\,\mathrm{conn})}_{(t, u),\,(v, w)} \right\rangle_{\mu_{SB}\left(\bm{a}\right)}\nonumber\\
    & = \mathcal{G}_{t, u}\mathcal{G}_{v, w}\left\langle \left(a_ta_u - G_{t, u}\right)\left(a_va_w - G_{v, w}\right) - G^{(4,\,\mathrm{conn})}_{t, u, v, w} \right\rangle_{\mu_{SB}\left(\bm{a}\right)}
\end{align}
The above vanishes since
\begin{align}
    \left\langle \left(a_ta_u - G_{t, u}\right)\left(a_va_w - G_{v, w}\right) \right\rangle_{\mu_{SB}\left(\bm{a}\right)} & = \left\langle a_ta_ua_va_w \right\rangle_{\mu_{SB}\left(\bm{a}\right)} - G_{t, u}\left\langle a_va_w \right\rangle_{\mu_{SB}\left(\bm{a}\right)} - G_{v, w}\left\langle a_ta_u \right\rangle_{\mu_{SB}\left(\bm{a}\right)} + G_{t, u}G_{v, w}\nonumber\\
    & = G^{(4)}_{t, u, v, w} - G_{t, u}G_{v, w} - G_{v, w}G_{t, u} + G_{t, u}G_{v, w}\nonumber\\
    & = G^{(4)}_{t, u, v, w} - G_{t, u}G_{v, w}\nonumber\\
    & = G^{(4,\,\mathrm{conn})}_{t, u, v, w}.
\end{align}
\end{proof}
\end{proposition}

Proposition~\ref{si:prop:gaussian_mgf_integral_representation} provides an integral representation of overlap moments under Gaussian pseudomeasure $\mu_2$. The integral involves a function $\varphi_2\left(\bm{\zeta}\right)$, $\bm{\zeta} \in \mathbb{C}^{\mathcal{A}_p}$, integrated against a Gaussian pseudo-distribution. To estimate this integral, we will derive a series of estimate on the growth of $\varphi_2$ and its derivatives. These will be conveniently expressed in terms of a \textit{effective total angle}, which we now define:

\begin{definition}[Effective total angle]
\label{si:def:effective_total_angle}
The effective total angle is defined as:
\begin{align}
    \tau & := \sqrt{2\xi^{(2)}(1)}(p + 1)\gamma.
\end{align}
\end{definition}

\begin{lemma}[Bound on second-order connected correlations]
\label{si:lemma:second_order_connected_correlation_tensor_entrywise_bound}
The following elementwise bound holds on the second-order connected correlations tensor:
\begin{align}
    \left\lVert \bm{C}^{(2,\,\mathrm{conn})} \right\rVert_{\infty} & \leq \gamma^2\xi^{(2)}(1).
\end{align}
\begin{proof}
We seek to bound a generic entry $(t, u), (v, w)$ of the connected correlations tensor. The bound follows on time autocorrelation tensors $\bm{G}, \bm{G}^{(4)}$ being bounded by $1$:
\begin{align}
    \left|C^{(2,\,\mathrm{conn})}_{(t, u), (v, w)}\right| & = \left|\mathcal{G}_{t, u}\mathcal{G}_{v, w}\left(G^{(4)}_{t, u, v, w} - G_{t, u}G_{v, w}\right)\right|\nonumber\\
    & \leq \sqrt{\frac{1}{2}\left|\Gamma_t\right|\left|\Gamma_u\right|\left|\xi^{(2)}\left(G_{t, u}\right)\right|}\sqrt{\frac{1}{2}\left|\Gamma_v\right|\left|\Gamma_w\right|\left|\xi^{(2)}\left(G_{v, w}\right)\right|}\left(\left|G^{(4)}_{t, u, v, w}\right| + \left|G_{t, u}\right|\left|G_{v, w}\right|\right)\nonumber\\
    & \leq \sqrt{\frac{\gamma^2}{2}\xi^{(2)}(1)}\sqrt{\frac{\gamma^2}{2}\xi^{(2)}(1)}2\nonumber\\
    & \leq \gamma^2\xi^{(2)}(1),
\end{align}
where in the third line, we recalled the spin glass mixture polynomial has non-negative coefficients to bound its value at any $\bm{G}$ entry (bounded by $1$) by its value at $1$.
\end{proof}
\end{lemma}

\begin{corollary}[Existence of covariance and bound on inverse covariance]
\label{si:cor:complex_gaussian_integral_existence}
Assume the following upper bound on the effective total angle (Definition~\ref{si:def:effective_total_angle}):
\begin{align}
    \tau \leq \frac{1}{2}.
\end{align}
Then, the following operator lower bound holds:
\begin{align}
    \Re\left\{\bm{I}_{\mathcal{A}} - \bm{C}^{(2,\,\mathrm{conn})}\right\} & \succeq \frac{1}{2}\bm{I}_{\mathcal{A}}.
\end{align}
As a result, pseudo-covariance
\begin{align}
    \bm{\Sigma} & := \left(\bm{I}_{\mathcal{A}} - \bm{C}^{(2,\,\mathrm{conn})}\right)^{-1}
\end{align}
is well-defined, satisfies operator inequality
\begin{align}
    \Re\left(\bm{\Sigma}^{-1}\right) & \succeq \frac{1}{2}\bm{I}_{\mathcal{A}},
\end{align}
and Wick's theorem for Gaussian integration of polynomial holds. Namely, for any moment degree $k \geq 0$ and moment coordinates $\alpha_1, \ldots, \alpha_k \in \mathcal{A}$,
\begin{align}
    \int_{\mathbb{R}^{\mathcal{A}}}\!\mathrm{d}\bm{\chi}\,\exp\left(-\frac{1}{2}\bm{\chi}^T\bm{\Sigma}^{-1}\bm{\chi}\right)\prod_{1 \leq j \leq k}\chi_{\alpha_j} & = (2\pi)^{d/2}\det\left(\bm{\Sigma}\right)^{1/2}\sum_{\mathcal{M}\mathrm{\,matching\,of\,}[k]}\prod_{\{u, v\} \in \mathcal{M}}\Sigma_{\alpha_u, \alpha_v}.
\end{align}
\begin{proof}
We show 
\begin{align}
    \Re\left\{\bm{I}_{\mathcal{A}} - \bm{C}^{(2,\,\mathrm{conn})}\right\} & \succeq \frac{1}{2}\bm{I}_{\mathcal{A}},
\end{align}
equivalently
\begin{align}
    \Re \bm{C}^{(2,\,\mathrm{conn})} & \preceq \frac{1}{2}\bm{I}_{\mathcal{A}}.
\end{align}
Let $\bm{x} \in \mathbb{R}^{\mathcal{A}}$. We bound:
\begin{align}
    \left|\bm{x}^T\left(\Re C^{(2,\,\mathrm{conn})}\right)\bm{x}\right| & \leq \left\lVert \bm{x} \right\rVert_1^2\left\lVert \Re\bm{C}^{(2,\,\mathrm{conn})} \right\rVert_{\infty}\nonumber\\
    & \leq \left|\mathcal{A}\right|\left\lVert \bm{x} \right\rVert_2^2\left\lVert \bm{C}^{(2,\,\mathrm{conn})} \right\rVert_{\infty}\nonumber\\
    & \leq 4(p + 1)^2\gamma^2\xi^{(2)}(1)\left\lVert \bm{x} \right\rVert_2^2\nonumber\\
    & = 2\tau^2\left\lVert \bm{x} \right\rVert_2^2.
\end{align}
where the first equality is Cauchy-Schwarz. Assuming $\tau \leq 1/2$, this is $\leq \left\lVert \bm{x} \right\rVert_2^2/2$, hence the desired operator inequality. From
\begin{align}
    \Re\left\{\bm{I}_{\mathcal{A}} - \bm{C}^{(2,\,\mathrm{conn})}\right\} & \succeq \frac{1}{2}\bm{I}_{\mathcal{A}},
\end{align}
Lemma~\ref{si:lemma:inverse_existence_positive_real_part} implies that
\begin{align}
    \bm{\Sigma} & := \left(\bm{I}_{\mathcal{A}} - \bm{C}^{(2,\,\mathrm{conn})}\right)^{-1}
\end{align}
exists, and Proposition~\ref{si:prop:complex_gaussian_integral} gives Wick's theorem holds for this complex pseudocovariance.
\end{proof}
\end{corollary}

\begin{definition}[Correlation tensors]
\label{si:def:correlation_tensors}
The correlation tensor of order $d$, denoted by $\bm{C}^{(d)} \in \left(\mathbb{C}^{\mathcal{A}}\right)^{\otimes d}$, is defined as:
\begin{align}
    \bm{C}^{(d)} & := \left\langle \bm{L}_{:,\,\bm{a}}^{\otimes d} \right\rangle_{\mu_{SB}(\bm{a})}.
\end{align}
Entrywise,
\begin{align}
    C^{(d)}_{(t_1, u_1), \ldots, (t_d, u_d)} & := \left\langle \mathcal{G}_{t_1, u_1} \ldots \mathcal{G}_{t_d, u_d} a_{t_1}a_{u_1} \ldots a_{t_d}a_{u_d} \right\rangle_{\mu_{SB}(\bm{a})}\nonumber\\
    & = \mathcal{G}_{t_1, u_1} \ldots \mathcal{G}_{t_d, u_d}G^{(2d)}_{t_1, u_1, \ldots, t_d, u_d}.
\end{align}
\end{definition}

From the bound on $\bm{G}$ tensors, follows the below bound on correlation tensors:
\begin{lemma}[Bounding correlation tensors]
\label{si:lemma:correlation_tensors_bound}
The following elementwise bound holds on correlation tensors:
\begin{align}
    \left\lVert \bm{C}^{(d)} \right\rVert_{\infty} & \leq \left(\frac{\gamma^2\xi^{(2)}(1)}{2}\right)^{d/2}.
\end{align}
\end{lemma}

By the bounds on correlations tensors established in Lemma~\ref{si:lemma:correlation_tensors_bound}, function $\varphi_1$ can be shown to be entire:

\begin{proposition}[Functions $\varphi$, $\varphi_1$ and $\varphi_2$ are entire]
\label{si:prop:analyticity_correlation_tensors_generating_function}
Function $\varphi$ introduced in Eq.~\ref{si:eq:spin_boson_source_expectation} is entire over $\mathbb{C}^{\mathcal{A}}$, with power series expansion:
\begin{align}
    \varphi\left(\bm{\zeta}\right) & = \sum_{d \geq 0}\frac{1}{d!}\left\langle \bm{\zeta}^{\otimes d}, \bm{C}^{(d)} \right\rangle.
\end{align}
$\varphi$ is the generating function of correlation tensors, i.e.
\begin{align}
    \partial_{\alpha_1, \ldots, \alpha_d}\varphi\left(\bm{0}\right) & = C^{(d)}_{\alpha_1,\,\ldots,\,\alpha_d}, \qquad \forall d \geq 1, \quad \forall \alpha_1, \ldots, \alpha_d \in \mathcal{A}_p.
\end{align}
Since $\varphi_1$ and $\varphi_2$ are related to $\varphi$ by exponential or Gaussian factors, they enjoy the same analytic properties.
\begin{proof}
We derive an expansion of $\varphi\left(\bm{\zeta}\right)$ as an entire power series in $\bm{\zeta}$. This results from expanding the exponential inside the path integral expectation as a power series. Exchange between series and path integral is licit as the exponential power series is absolutely convergent and path integrals are finite sums.
\begin{align}
    \varphi\left(\bm{\zeta}\right) & = \left\langle \exp\left(\bm{\zeta}^T\bm{L}_{:,\,\bm{a}}\right) \right\rangle_{\mu_{SB}\left(\bm{a}\right)}\nonumber\\
    & = \left\langle \sum_{d \geq 0}\frac{1}{d!}\left(\bm{\zeta}^T\bm{L}_{:,\,\bm{a}}\right)^d \right\rangle_{\mu_{SB}\left(\bm{a}\right)}\nonumber\\
    & = \left\langle \sum_{d \geq 0}\frac{1}{d!}\left\langle \bm{\zeta}^{\otimes d}, \bm{L}_{:,\,\bm{a}}^{\otimes d} \right\rangle \right\rangle_{\mu_{SB}\left(\bm{a}\right)}\nonumber\\
    & = \sum_{d \geq 0}\frac{1}{d!}\left\langle \bm{\zeta}^{\otimes d}, \left\langle \bm{L}_{:,\,\bm{a}}^{\otimes d} \right\rangle_{\mu_{SB}\left(\bm{a}\right)} \right\rangle\nonumber\\
    & = \sum_{d \geq 0}\frac{1}{d!}\left\langle \bm{\zeta}^{\otimes d}, \bm{C}^{(d)} \right\rangle.
\end{align}
The above defines an absolutely convergent series on an arbitrarily large polydisk of $\mathbb{C}^{\mathcal{A}}$, since for all polydisk $R > 0$,
\begin{align}
    \sum_{d \geq 0}\frac{1}{d!}R^d\left\lVert \bm{C}^{(d)} \right\rVert_1 & \leq \sum_{d \geq 0}\frac{1}{d!}R^d\left|\mathcal{A}^d\right|\left\lVert \bm{C}^{(d)} \right\rVert_{\infty}\nonumber\\
    & \leq \sum_{d \geq 0}\frac{1}{d!}R^d\left|\mathcal{A}\right|^d\left(\frac{\gamma^2\xi^{(2)}(1)}{2}\right)^{d/2}\nonumber\\
    & \leq \exp\left(R\left|\mathcal{A}\right|\left(\frac{\gamma^2\xi^{(2)}(1)}{2}\right)^{1/2}\right).
\end{align}
\end{proof}
\end{proposition}

Similarly, the bound on correlation tensors stated in Lemma~\ref{si:lemma:correlation_tensors_bound} allows to bound $\varphi_2$ at every complex argument:

\begin{lemma}[Bound on non-Gaussian generating function]
\label{si:lemma:nongaussian_mgf_bound}
$\varphi_2$, occurring in the path integral representation of the nongaussian moment generating function and defined in Eq.~\ref{si:eq:spin_boson_nongaussian_source_expectation},  admits the following bound for arbitrary complex variable:
\begin{align}
    \left|\varphi_2\left(\bm{\zeta}\right)\right| & \leq \exp\left(2\tau\left\lVert \bm{\zeta} \right\rVert_2 + \tau^2\left\lVert \bm{\zeta} \right\rVert_2^2\right), \qquad \forall \bm{\zeta} \in \mathbb{C}^{\mathcal{A}},
\end{align}
where the effective total angle $\tau$ was introduced in Definition~\ref{si:def:effective_total_angle}
\begin{proof}
By Definition of $\varphi_2$ (Eq.~\ref{si:eq:spin_boson_nongaussian_source_expectation}):
\begin{align}
    \varphi_2\left(\bm{\zeta}\right) & := \exp\left(-\bm{\zeta}^T\bm{C}^{(1)} - \frac{1}{2}\bm{\zeta}^T\bm{C}^{(2,\,\mathrm{conn})}\bm{\zeta}\right)\varphi\left(\bm{\zeta}\right).
\end{align}
We separately bound these two multiplicative contributions. For the $\varphi$ contribution, starting with the entire series expansion of $\varphi$ derived in Proposition~\ref{si:prop:analyticity_correlation_tensors_generating_function},
\begin{align}
    \left|\varphi\left(\bm{\zeta}\right)\right| & = \left|\sum_{d \geq 0}\frac{1}{d!}\left\langle \bm{\zeta}^{\otimes d}, \bm{C}^{(d)} \right\rangle\right|\nonumber\\
    & \leq \sum_{d \geq 0}\frac{1}{d!}\left\lVert \bm{\zeta}^{\otimes d} \right\rVert_1 \left\lVert \bm{C}^{(d)} \right\rVert_{\infty}\nonumber\\
    & \leq \sum_{d \geq 0}\frac{1}{d!}\left\lVert \bm{\zeta} \right\rVert_1^d\left(\frac{\gamma^2\xi^{(2)}(1)}{2}\right)^{d/2}\nonumber\\
    & \leq \sum_{d \geq 0}\frac{1}{d!}\left\lVert \bm{\zeta} \right\rVert_2^d\left|\mathcal{A}\right|^{d/2}\left(\frac{\gamma^2\xi^{(2)}(1)}{2}\right)^{d/2}\nonumber\\
    & \leq \exp\left(\frac{\gamma\xi^{(2)}(1)^{1/2}\left|\mathcal{A}\right|^{1/2}\left\lVert \bm{\zeta} \right\rVert_2}{2^{1/2}}\right)\nonumber\\
    & = \exp\left(2^{1/2}\xi^{(2)}(1)^{1/2}(p + 1)\gamma\left\lVert \bm{\zeta} \right\rVert_2\right)\nonumber\\
    & = \exp\left(\tau\left\lVert \bm{\zeta} \right\rVert_2\right),
\end{align}
where in the sixth line, we used the elementwise bound on correlation tensors Lemma~\ref{si:lemma:correlation_tensors_bound}.

For the exponential factor,
\begin{align}
    \left|\exp\left(-\bm{\zeta}^T\bm{C}^{(1)}\right)\right| & \leq \exp\left(\left|\bm{\zeta}^T\bm{C}^{(1)}\right|\right)\nonumber\\
    & \leq \exp\left(\left\lVert \bm{\zeta} \right\rVert_1\left\lVert \bm{C}^{(1)} \right\rVert_{\infty}\right)\nonumber\\
    & \leq \exp\left(\left\lVert \bm{\zeta} \right\rVert_2\left|\mathcal{A}\right|^{1/2}\left\lVert \bm{C}^{(1)} \right\rVert_{\infty}\right)\nonumber\\
    & \leq \exp\left(\left\lVert \bm{\zeta} \right\rVert_2\left|\mathcal{A}\right|^{1/2}\left(\frac{\gamma^2\xi^{(2)}(1)}{2}\right)^{1/2}\right)\nonumber\\
    & \leq \exp\left(2^{1/2}(p + 1)\gamma\xi^{(2)}(1)^{1/2}\left\lVert \bm{\zeta} \right\rVert_2\right)\nonumber\\
    & = \exp\left(\tau\left\lVert \bm{\zeta} \right\rVert_2\right),
\end{align}
where in the fourth inequality, we used bound on $\bm{C}^{(1)}$ from Lemma~\ref{si:lemma:correlation_tensors_bound}.

For the Gaussian factor,
\begin{align}
    \left|\exp\left(-\frac{1}{2}\bm{\zeta}^T\bm{C}^{(2,\,\mathrm{conn})}\bm{\zeta}\right)\right| & \leq \exp\left(\frac{1}{2}\left|\bm{\zeta}^T\bm{C}^{(2,\,\mathrm{conn})}\bm{\zeta}\right|\right)\nonumber\\
    & \leq \exp\left(\frac{1}{2}\left\lVert \bm{\zeta} \right\rVert_1^2\left\lVert \bm{C}^{(2,\,\mathrm{conn})} \right\rVert_{\infty}\right)\nonumber\\
    & \leq \exp\left(\frac{1}{2}\left\lVert \bm{\zeta} \right\rVert_2^2\left|\mathcal{A}\right|\left\lVert \bm{C}^{(2,\,\mathrm{conn})} \right\rVert_{\infty}\right)\nonumber\\
    & \leq \exp\left(\frac{1}{2}\left\lVert \bm{\zeta} \right\rVert_2^2\left|\mathcal{A}\right|\gamma^2\xi^{(2)}(1)\right)\nonumber\\
    & = \exp\left(2\left\lVert \bm{\zeta} \right\rVert_2^2(p + 1)^2\gamma^2\xi^{(2)}(1)\right)\nonumber\\
    & = \exp\left(\tau^2\left\lVert \bm{\zeta} \right\rVert_2^2\right),
\end{align}
where in the fourth line, we used elementwise bound on the connected second order correlation tensors Lemma~\ref{si:lemma:second_order_connected_correlation_tensor_entrywise_bound}. Combining bounds on $\varphi_1$ and the Gaussian prefactor yields
\begin{align}
    \left|\varphi_2\left(\bm{\zeta}\right)\right| & \leq \exp\left(2\tau\left\lVert \bm{\zeta} \right\rVert_2 + \tau^2\left\lVert \bm{\zeta} \right\rVert_2^2\right).
\end{align}
\end{proof}
\end{lemma}

In the following, we boost bound Lemma~\ref{si:lemma:correlation_tensors_bound} to a stronger bound, depending on a parameter $R$, by exploiting cancellation of first and second order derivatives:

\begin{lemma}[Parametric bound on non-Gaussian moment-generating function]
\label{si:lemma:nongaussian_mgf_parametric_bound}
Consider the restriction of $\varphi_2$ to a complex ray, raised to the power $n$:
\begin{align}
    \varphi_{n, \bm{\chi}}\left(z\right) & := \varphi_2\left(\frac{z\bm{\chi}}{\sqrt{n}}\right)^n.
\end{align}
Then, the above defines an entire function of a single complex variable $z$, and the following family of bounds holds for this function over the complex plane:
\begin{align}
    \left|\varphi_{n, \bm{\chi}}\left(z\right)\right| & \leq \exp\left(\frac{8n}{R^3}\exp\left(\frac{2\tau R\left\lVert \bm{\chi} \right\rVert_2}{\sqrt{n}} + \frac{\tau^2R^2\left\lVert \bm{\chi} \right\rVert_2^2}{n}\right)\right), \qquad \forall R \geq 2|z|.
\end{align}
\begin{proof}
Denote temporarily
\begin{align}
    f_{n, \bm{\chi}}\left(z\right) & := \varphi_2\left(\frac{z\bm{\chi}}{\sqrt{n}}\right),
\end{align}
so that
\begin{align}
    \varphi_{n, \bm{\chi}}\left(z\right) & = f_{n, \bm{\chi}}\left(z\right)^n.
\end{align}
By Taylor expansion of $f_{n, \bm{\chi}}$ to order 2:
\begin{align}
    f_{n, \bm{\chi}}\left(z\right) & = 1 + \int_0^1\!\mathrm{d}t\,\frac{(1 - t)^2}{2}f^{(3)}(tz)
\end{align}
We then bound $\varphi^{(3)}_{n, \bm{\chi}}$ pointwise in the above integral using Cauchy's inequality for derivatives of entire functions Lemma~\ref{si:lemma:cauchy_estimate_analytic_function_derivatives}. From the Lemma's assumption $R \geq 2|z|$, parameter $R$ is applicable at all points $tz$ in the above integral, and we obtain:
\begin{align}
    \left|f^{(3)}_{n, \bm{\chi}}\left(tz\right)\right| & \leq \frac{2^33!}{R^3}\sup_{|w| \leq R}\left|f_{n, \bm{\chi}}\left(w\right)\right|\nonumber\\
    & \leq \frac{48}{R^3}\sup_{\substack{\bm{\zeta} \in \mathbb{C}^{\mathcal{A}}\\\left\lVert \bm{\zeta} \right\rVert_2 \leq R\left\lVert \bm{\chi} \right\rVert_2/\sqrt{n}}}\left|\varphi\left(\bm{\zeta}\right)\right|\nonumber\\
    & \leq \frac{48}{R^3}\sup_{\substack{\bm{\zeta} \in \mathbb{C}^{\mathcal{A}}\\\left\lVert \bm{\zeta} \right\rVert_2 \leq R\left\lVert \bm{\chi} \right\rVert_2/\sqrt{n}}}\exp\left(2\tau\left\lVert \bm{\zeta} \right\rVert_2 + \tau^2\left\lVert \bm{\zeta} \right\rVert_2^2\right)\nonumber\\
    & \leq \frac{48}{R^3}\exp\left(\frac{2\tau R\left\lVert \bm{\chi} \right\rVert_2}{\sqrt{n}} + \frac{\tau^2R^2\left\lVert \bm{\chi} \right\rVert_2^2}{n}\right).
\end{align}
Plugging this bound into the Taylor expansion,
\begin{align}
    \left|f_{n, \bm{\chi}}\left(z\right)\right| & \leq 1 + \frac{1}{6}\frac{48}{R^3}\exp\left(\frac{2\tau R\left\lVert \bm{\chi} \right\rVert_2}{\sqrt{n}} + \frac{\tau^2R^2\left\lVert \bm{\chi} \right\rVert_2^2}{n}\right)\nonumber\\
    & \leq 1 + \frac{8}{R^3}\exp\left(\frac{2\tau R\left\lVert \bm{\chi} \right\rVert_2}{\sqrt{n}} + \frac{\tau^2R^2\left\lVert \bm{\chi} \right\rVert_2^2}{n}\right)\nonumber\\
    & \leq \exp\left(\frac{8}{R^3}\exp\left(\frac{2\tau R\left\lVert \bm{\chi} \right\rVert_2}{\sqrt{n}} + \frac{\tau^2R^2\left\lVert \bm{\chi} \right\rVert_2^2}{n}\right)\right).
\end{align}
The results follows:
\begin{align}
    \left|\varphi_{n, \bm{\chi}}\left(z\right)\right| & = \left|f_{n, \bm{\chi}}\left(z\right)^n\right|\nonumber\\
    & \leq \exp\left(\frac{8n}{R^3}\exp\left(\frac{2\tau R\left\lVert \bm{\chi} \right\rVert_2}{\sqrt{n}} + \frac{\tau^2R^2\left\lVert \bm{\chi} \right\rVert_2^2}{n}\right)\right).
\end{align}
\end{proof}
\end{lemma}

From Lemma~\ref{si:lemma:nongaussian_mgf_parametric_bound}, we deduce the following estimate on the scaled non-Gaussian generating function, restricted to domain $\left\lVert \bm{\chi} \right\rVert_2 = \mathcal{O}\left(\sqrt{n}\right)$:

\begin{lemma}[Bounding generating function derivatives in integrand at $\mathcal{O}\left(\sqrt{n}\right)$ arguments]
\label{si:lemma:moment_generating_function_integrand_bound}
For any differentiation order $k$, the following bound holds on the scaled non-Gaussian moment-generating function:
\begin{align}
    \left|\varphi^{(k)}_{n, \bm{\chi}}\left(z\right)\right| & = \left|\frac{\mathrm{d}^k}{\mathrm{d}z^k}\varphi_2\left(\frac{z\bm{\chi}}{\sqrt{n}}\right)^n\right|\nonumber\\
    & \leq \frac{k!\tau^k\left\lVert \bm{\chi} \right\rVert_2^k}{n^{k/2}}\exp\left(\frac{e^{24}\tau^2\left\lVert \bm{\chi} \right\rVert_2^2}{8}\right),
\end{align}
provided
\begin{align}
    \frac{\left\lVert \bm{\chi} \right\rVert_2}{\sqrt{n}} & \leq \frac{1}{\tau\left|z\right|},
\end{align}
where $\tau$ is the effective total angle introduced in Definition~\ref{si:def:effective_total_angle}. In particular, the condition is satisfied for 
\begin{align}
    \frac{\left\lVert \bm{\chi} \right\rVert_2}{\sqrt{n}} & \leq \frac{1}{\tau},\\
    |z| & \leq 1,
\end{align}
and for
\begin{align}
    z & = 0.
\end{align}
\begin{proof}
Since $\varphi_{n, \bm{\chi}}$ is an entire function, Cauchy's inequality for derivatives (Lemma~\ref{si:lemma:cauchy_estimate_analytic_function_derivatives}) invoked with parameter $R = 2n^{1/2}\tau^{-1}\left\lVert \bm{\chi} \right\rVert_2^{-1} \geq 2|z|$ gives:
\begin{align}
    \left|\varphi^{(k)}_{n, \bm{\chi}}\left(z\right)\right| & \leq \frac{k!\tau^k\left\lVert \bm{\chi} \right\rVert_2^k}{n^{k/2}}\sup_{|w| \leq 2n^{1/2}\tau^{-1}\left\lVert \bm{\chi} \right\rVert_2^{-1}}\left|\varphi_{n, \bm{\chi}}\left(w\right)\right|
\end{align}
The supremum over $w$ can now be bounded using Lemma~\ref{si:lemma:nongaussian_mgf_parametric_bound}'s parametric bound on $\varphi_{n, \bm{\chi}}$, invoked with parameter $R = 4n^{1/2}\tau^{-1}\left\lVert \bm{\chi} \right\rVert_2^{-1} \geq 2|w|$, yielding,
\begin{align}
    \left|\varphi_{n, \bm{\chi}}\left(w\right)\right| & \leq \exp\left(\frac{8n}{\left(4n^{1/2}\tau^{-1}\left\lVert \bm{\chi} \right\rVert_2^{-1}\right)^3}\exp\left(\frac{2\tau\left(4n^{1/2}\tau^{-1}\left\lVert \bm{\chi} \right\rVert_2^{-1}\right)\left\lVert \bm{\chi} \right\rVert_2}{\sqrt{n}} + \frac{\tau^2\left(4n^{1/2}\tau^{-1}\left\lVert \bm{\chi} \right\rVert_2^{-1}\right)^2\left\lVert \bm{\chi} \right\rVert_2^2}{n}\right)\right)^n\nonumber\\
    & \leq \exp\left(\frac{\tau^3\left\lVert \bm{\chi} \right\rVert_2^3}{8n^{1/2}}e^{24}\right)\nonumber\\
    & \leq \exp\left(\frac{e^{24}\tau^2\left\lVert \bm{\chi} \right\rVert_2^2}{8}\right).
\end{align}
All in all,
\begin{align}
    \left|\varphi_{n, \bm{\chi}}^{(k)}\left(z\right)\right| & \leq \frac{k!\tau^k\left\lVert \bm{\chi} \right\rVert_2^k}{n^{k/2}}\exp\left(\frac{e^{24}\tau^2\left\lVert \bm{\chi} \right\rVert_2^2}{8}\right).
\end{align}
\end{proof}
\end{lemma}

After controlling derivatives of of $\varphi_{n, \bm{\chi}}$, uniformly in $|z| \leq 1$, in Lemma~\ref{si:lemma:moment_generating_function_integrand_bound}, we provide an operational expression for its derivatives at $z = 0$. Since $\varphi_{n, \bm{\chi}}\left(z\right) = \varphi_2\left(zn^{-1/2}\bm{\chi}\right)^n$, this follows in turn from the zero derivatives of $\varphi_2\left(\bm{\zeta}\right)^n$. These are conveniently expressed in terms of \textit{connected correlations tensors}. Regarding correlation tensors $\left(\bm{C}^{(d)}\right)_{d \geq 1}$ as a graduated tensor family (Definition~\ref{si:def:graduated_tensor_family_connected_components}), connected correlation tensors $\left(\bm{C}^{(d,\,\mathrm{conn})}\right)_{d \geq 1}$ are defined as the connected components of correlation tensors. Their entries are explicitly given by:
\begin{align}
    C^{(d,\,\mathrm{conn})}_{\bm{\alpha}} & = \sum_{\Pi\mathrm{\,partition\,of\,}[d]}(-1)^{\left|\Pi\right| - 1}\left(\left|\Pi\right| - 1\right)!\prod_{P \in \Pi}C^{\left(\left|P\right|\right)}_{\bm{\alpha}_P}, \qquad d \geq 0, \quad \bm{\alpha} \in \mathcal{A}_p^d.\label{si:eq:connected_correlation_tensor_definition}
\end{align}
Note special cases:
\begin{align}
    \bm{C}^{(0,\,\mathrm{conn})} & = 1,\\
    \bm{C}^{(1,\,\mathrm{conn})} & = \bm{C}^{(1)} \in \mathbb{C}^{\mathcal{A}},\\
    \bm{C}^{(2,\,\mathrm{conn})} & = \bm{C}^{(2)} - \bm{C}^{(1)} \otimes \bm{C}^{(1)} \in \left(\mathbb{C}^{\mathcal{A}}\right)^{\otimes 2},
\end{align}
where the degree $2$ connected correlation tensor coincides with previous ad-hoc definition from Proposition~\ref{si:prop:gaussian_mgf_integral_representation}. By Proposition~\ref{si:prop:connected_components_generating_function}, connected correlation tensors are generated by the logarithm $\log\varphi\left(\bm{\zeta}\right)$ of the generating function of correlation tensors. The factorial growth required of correlation tensors (Eq.~\ref{si:eq:graduated_tensor_growth_condition}) follows from Lemma~\ref{si:lemma:correlation_tensors_bound}. More specifically, since the growth is only exponential in $d$, Proposition~\ref{si:prop:connected_components_generating_function} (generalizing Proposition~\ref{si:prop:analyticity_correlation_tensors_generating_function}) implies $\varphi\left(\bm{\zeta}\right)$ is entire. However, the Proposition does not imply $\log\varphi\left(\bm{\zeta}\right)$ is entire, but only analytic in some neighbourhood of $\bm{0}_{\mathcal{A}}$. This local analyticity will suffice to express zero derivatives of $\varphi_2\left(\bm{\zeta}\right)^n$ in terms of zero derivatives of $\log\varphi\left(\bm{\zeta}\right)$.

\begin{proposition}[Zero derivatives of $\varphi_{n, \bm{\chi}}$]
\label{si:prop:scaled_moment_generating_function_zero_derivatives}
For all direction $\bm{\chi} \in \mathbb{R}^{\mathcal{A}}$ and size $n \geq 1$, the derivatives of scaled generating function $\varphi_{n, \bm{\chi}}$ at $0$ are given by:
\begin{align}
    \varphi_{n, \bm{\chi}}^{(D)}\left(0\right) & = D!\sum_{\substack{\bm{m} \in \mathbb{N}^{\{3, \ldots, \mathrm{deg}(\xi)\}}\\\left|\bm{\overline{m}}\right| = D}}\left\langle \bm{\chi}^{\otimes D}, \bigotimes_{d \geq 3}\bm{C}^{(d,\,\mathrm{conn})\otimes m_d} \right\rangle\frac{n^{\left|\bm{m}\right| - \left|\bm{\overline{m}}\right|/2}}{\prod\limits_{d \geq 3}m_d!d!^{m_d}},
\end{align}
where
\begin{align}
    \bm{\overline{m}} & := \left(dm_d\right)_{d \geq 3},\\
    \left|\bm{m}\right| & := \sum_{d \geq 3}m_d,\\
    \left|\bm{\overline{m}}\right| & := \sum_{d \geq 3}\overline{m}_d = \sum_{d \geq 3}dm_d.
\end{align}
\begin{proof}
By Proposition~\ref{si:prop:connected_components_generating_function}, $\log\varphi\left(\bm{\zeta}\right)$ is analytic in a neighbourhood of $\bm{0}_{\mathcal{A}_p}$, with power series
\begin{align}
    \log\varphi\left(\bm{\zeta}\right) & = \sum_{d \geq 1}\frac{1}{d!}\left\langle \bm{\zeta}^{\otimes d}, \bm{C}^{(d,\,\mathrm{conn})} \right\rangle.
\end{align}
By local analyticity, composition with analytic functions, absolute convergence, composition of absolutely convergent series and series-derivative inversion always play well in a neighbourhood of $\bm{0}_{\mathcal{A}}$. In the rest of the proof, all operations will be meant in such a local neighbourhood. Exponentiating the above series expansion,
\begin{align}
    \varphi\left(\bm{\zeta}\right) & = \exp\left(\sum_{d \geq 1}\frac{1}{d!}\left\langle \bm{\zeta}^{\otimes d}, \bm{C}^{(d,\,\mathrm{conn})} \right\rangle\right)\nonumber\\
    & = \exp\left(\bm{\zeta}^T\bm{C}^{(1)} + \frac{1}{2}\left\langle \bm{\zeta}^{\otimes 2}, \bm{C}^{(2,\,\mathrm{conn})} \right\rangle\right)\exp\left(\sum_{d \geq 3}\frac{1}{d!}\left\langle \bm{\zeta}^{\otimes d}, \bm{C}^{(d,\,\mathrm{conn})}.\right\rangle\right).
\end{align}
By definition of $\varphi_2$ (Eq.~\ref{si:eq:spin_boson_nongaussian_source_expectation}),
\begin{align}
    \varphi_2\left(\bm{\zeta}\right) & = \exp\left(\sum_{d \geq 3}\frac{1}{d!}\left\langle \bm{\zeta}^{\otimes d}, \bm{C}^{(d,\,\mathrm{conn})}\right\rangle\right),
\end{align}
and finally
\begin{align}
    \varphi_{n, \bm{\chi}}\left(z\right) & = \varphi_2\left(\frac{z\bm{\chi}}{\sqrt{n}}\right)^n\nonumber\\
    & = \exp\left(\sum_{d \geq 3}\frac{z^dn^{1 - d/2}}{d!}\left\langle \bm{\chi}^{\otimes d}, \bm{C}^{(d,\,\mathrm{conn})}\right\rangle\right).
\end{align}
Expanding the above as a power series from the Taylor series of the exponential,
\begin{align}
    \varphi_{n, \bm{\chi}}\left(z\right) & = \prod_{d \geq 3}\sum_{m_d \geq 0}\frac{1}{m_d!}\left(z^dn^{1 - d/2}\frac{\left\langle \bm{\chi}^{\otimes d}, \bm{C}^{(d,\,\mathrm{conn})} \right\rangle}{d!}\right)^{m_d}\nonumber\\
    & = \sum_{\left(m_d\right)_{d \geq 3} \in \mathbb{N}^{\{3, \ldots, \mathrm{deg}(\xi)\}}}\prod_{d \geq 3}\frac{z^{dm_d}n^{(1 - d/2)m_d}\left\langle \bm{\chi}^{\otimes d}, \bm{C}^{(d,\,\mathrm{conn})} \right\rangle^{m_d}}{m_d!d!^{m_d}}\nonumber\\
    & =  \sum_{\left(m_d\right)_{d \geq 3} \in \mathbb{N}^{\{3, \ldots, \mathrm{deg}(\xi)\}}}\left\langle \bm{\chi}^{\otimes \sum\limits_{d \geq 3}dm_d}, \bigotimes_{d \geq 3}\bm{C}^{(d,\,\mathrm{conn})\otimes m_d} \right\rangle z^{\sum\limits_{d \geq 3}dm_d}\prod_{d \geq 3}\frac{n^{(1 - d/2)m_d}}{m_d!d!^{m_d}}.
\end{align}
Zero derivatives of $\varphi_{n, \bm{\chi}}$ can then be read off this series:
\begin{align}
    \varphi^{\left(D\right)}_{n, \bm{\chi}}(0) & = D!\sum_{\substack{\left(m_d\right)_{d \geq 3} \in \mathbb{N}^{\{3, \ldots, \mathrm{deg}(\xi)\}}\\\sum\limits_{d \geq 3}dm_d = D}}\left\langle \bm{\chi}^{\otimes D}, \bigotimes_{d \geq 3}\bm{C}^{(d,\,\mathrm{conn})\otimes m_d} \right\rangle\prod\limits_{d \geq 3}\frac{n^{(1 - d/2)m_d}}{m_d!d!^{m_d}}.
\end{align}
\end{proof}
\end{proposition}

\subsection{Asymptotic expansion of Gaussian measure moments}
\label{si:sec:centered_overlap_moments_asymptotic_expansion}

Proposition~\ref{si:prop:scaled_moment_generating_function_zero_derivatives} clarifies the interest of working with $\varphi_2$ when organizing finite-size corrections. Namely, since $\bm{m} = \left(m_d\right)_{d \geq 3}$ is indexed by integers $\geq 3$, it holds $n^{\left|\bm{m}\right| - \left|\bm{\overline{m}}\right|/2} \leq n^{\left|\bm{m}\right| -3\left|\bm{m}\right|/2} = n^{-\left|\bm{m}\right|/2}$. Hence, for all target finite size expansion order, only vectors $\bm{m}$ with bounded total weight $\left|\bm{m}\right|$ contribute to the truncated finite size estimate. Also, letting $d_{\mathrm{max}} \geq 3$ the maximum degree $d$ such that $m_d \neq 0$, $n^{\left|\bm{m}\right| - \left|\bm{\overline{m}}\right|/2} \leq n^{-\left(d_{\mathrm{max}} - 1\right)/2}$, so $d_{\mathrm{max}}$ is bounded in terms of the finite-size correction order. All in all, only a finite number of $\bm{m}$ in the expansion of derivative $\varphi_{n, \bm{\chi}}^{\left(D\right)}\left(0\right)$ from Proposition~\ref{si:prop:scaled_moment_generating_function_zero_derivatives} contribute to the finite-size estimate.

Combining Taylor remainder estimate Lemma~\ref{si:lemma:moment_generating_function_integrand_bound} for $\varphi_{n, \bm{\chi}}$, its zero derivatives from Proposition~\ref{si:prop:scaled_moment_generating_function_zero_derivatives}, together with unconditional bound Lemma~\ref{si:lemma:nongaussian_mgf_bound} on $\varphi_2$, we will obtain an asymptotic expansion in $n$ of a moment-encoding integral derived in Proposition~\ref{si:prop:gaussian_mgf_integral_representation}:
\begin{align}
    \left\langle \prod_{t, u \in \mathcal{T}_p}\delta R_{t, u}\left(\bm{z}\right)^{m_{t, u}} \right\rangle_{\mu_2\left(\bm{z}; n\right)} & = \frac{1}{\left(2\pi\right)^{\left|\mathcal{A}_p\right|/2}}\int_{\mathbb{R}^{\mathcal{A}_p}}\!\mathrm{d}\bm{\chi}\,\exp\left(-\frac{1}{2}\bm{\chi}^T\bm{\Sigma}^{-1}\bm{\chi}\right)\varphi_2\left(\frac{\bm{\chi}}{\sqrt{n}}\right)^n\prod_{t, u \in \mathcal{T}_p}\frac{\He_{m_{t, u}}\left(\chi_{t, u}\right)}{\mathcal{G}_{t, u}^{m_{t, u}}}.\label{si:eq:gaussian_measure_moment_integral_representation_concise}
\end{align}

When working with the integral representation of these moments, working the canonical polynomial basis will prove more convenient than working with the Hermite polynomial basis. This motivates the following definition of the \textit{integral moments tensor}:

\begin{definition}[Integral moments tensor]
\label{si:def:integral_moments_tensor}
For all integer $k \geq 0$, the integral moments tensor of order $k$ is defined as:
\begin{align}
    \bm{S}^{(k)}_n & := \frac{1}{\left(2\pi\right)^{\left|\mathcal{A}_p\right|/2}}\int_{\mathbb{R}^{\mathcal{A}_p}}\!\mathrm{d}\bm{\chi}\,\bm{\chi}^{\otimes k}\exp\left(-\frac{1}{2}\bm{\chi}^T\bm{\Sigma}^{-1}\bm{\chi}\right)\varphi_2\left(\frac{\bm{\chi}}{\sqrt{n}}\right)^n \in \left(\mathbb{C}^{\mathcal{A}_p}\right)^{\otimes k},
\end{align}
with $\bm{\Sigma} := \left(\bm{I} - \bm{C}^{(2,\,\mathrm{conn})}\right)^{-1}$ pseudo-covariance introduced in Corollary~\ref{si:cor:complex_gaussian_integral_existence}.
\end{definition}

\begin{proposition}[Asymptotic expansion of integral moments tensor]
\label{si:prop:asymptotic_expansion_integral_moments_tensor}
Fix a finite size correction order $\ell$ and integral moments tensor degree $k$. Assume total angle satisfies $\tau \leq e^{-12}$. Then, asymptotically as $n \to \infty$, the following approximation holds for the integral moments tensor of order $k$:
\begin{align}
    \bm{S}^{(k)}_n & = \frac{1}{\left(2\pi\right)^{\left|\mathcal{A}_p\right|/2}}\int_{\mathbb{R}^{\mathcal{A}_p}}\mathrm{d}\bm{\chi}\,\bm{\chi}^{\otimes k}\exp\left(-\frac{1}{2}\bm{\chi}^T\bm{\Sigma}^{-1}\bm{\chi}\right)\sum_{0 \leq r \leq 2\ell}\frac{1}{r!}\varphi^{(r)}_{n, \bm{\chi}}\left(0\right) + \mathcal{O}_{\left|\mathcal{A}_p\right|,\,k,\,\ell}(1)\tau^{2\ell + 1}n^{-\ell - 1/2}.
\end{align}
Landau notation $\mathcal{O}_{\left|\mathcal{A}_p\right|,\,k,\,\ell}(1)$ refers to a constant-order quantity as $n \to \infty$, with the constant depending on (fixed) $p$, $k$ and $\ell$.
\begin{proof}
Decompose:
\begin{align}
    \bm{S}_n^{(k)} & = \bm{S}_n^{(k,\,\mathrm{core})} + \bm{S}_n^{(k,\,\mathrm{tail})},
\end{align}
where
\begin{align}
    \bm{S}_n^{(k,\,\mathrm{core})} & := \frac{1}{\left(2\pi\right)^{\left|\mathcal{A}_p\right|/2}}\int_{\mathbb{R}^{\mathcal{A}_p}}\!\mathrm{d}\bm{\chi}\,\bm{1}\left[\left\lVert \bm{\chi} \right\rVert_2 \leq n^{1/2}\tau^{-1}\right]\bm{\chi}^{\otimes k}\exp\left(-\frac{1}{2}\bm{\chi}^T\bm{\Sigma}^{-1}\bm{\chi}\right)\varphi_2\left(\frac{\bm{\chi}}{\sqrt{n}}\right)^n \in \left(\mathbb{C}^{\mathcal{A}_p}\right)^{\otimes k}
\end{align}
is the integral restricted to small radius, and
\begin{align}
    \bm{S}_n^{(k,\,\mathrm{tail})} & := \frac{1}{\left(2\pi\right)^{\left|\mathcal{A}_p\right|/2}}\int_{\mathbb{R}^{\mathcal{A}_p}}\!\mathrm{d}\bm{\chi}\,\bm{1}\left[\left\lVert \bm{\chi} \right\rVert_2 > n^{1/2}\tau^{-1}\right]\bm{\chi}^{\otimes k}\exp\left(-\frac{1}{2}\bm{\chi}^T\bm{\Sigma}^{-1}\bm{\chi}\right)\varphi_2\left(\frac{\bm{\chi}}{\sqrt{n}}\right)^n \in \left(\mathbb{C}^{\mathcal{A}_p}\right)^{\otimes k}
\end{align}
is the large-radius tail of the integral. The main contribution will be estimated by a truncated Taylor expansion of $\bm{\chi} \longmapsto\varphi_2\left(n^{-1/2}\bm{\chi}\right)$ around $\bm{\chi} = \bm{0}$. The tail contribution will be shown exponentially small in $n$ thanks to a Gaussian integral tail bound.

\paragraph{Core contribution}\mbox{}

Write
\begin{align}
    \varphi_2\left(\frac{\bm{\chi}}{\sqrt{n}}\right)^n & = \varphi_{n, \bm{\chi}}\left(1\right),
\end{align}
and estimate the latter from Taylor expansion of $\varphi_{n, \bm{\chi}}$ around $0$ to order $2\ell$:
\begin{align}
    \varphi_{n, \bm{\chi}}\left(1\right) & = \sum_{0 \leq r \leq 2\ell}\frac{1}{r!}\varphi^{(r)}_{n, \bm{\chi}}(0) + \int_0^1\!\mathrm{d}t\,\frac{t^{2\ell}}{\left(2\ell\right)!}\varphi^{(2\ell + 1)}_{n, \bm{\chi}}(t).
\end{align}
By linearity, the small-radius integral then decomposes into the integral of the main Taylor term and the integral of the Taylor remainder:
\begin{align}
    \bm{S}_n^{(k,\,\mathrm{core})} & = \bm{S}_n^{(k,\,\mathrm{core},\,\mathrm{main})} + \bm{S}_n^{(k,\,\mathrm{core},\,\mathrm{rem})},
\end{align}
where
\begin{align}
    \bm{S}_n^{(k,\,\mathrm{core},\,\mathrm{main})} & := \frac{1}{\left(2\pi\right)^{\left|\mathcal{A}_p\right|/2}}\int_{\mathbb{R}^{\mathcal{A}_p}}\!\mathrm{d}\bm{\chi}\,\bm{1}\left[\left\lVert \bm{\chi} \right\rVert_2 \leq n^{1/2}\tau^{-1}\right]\bm{\chi}^{\otimes k}\exp\left(-\frac{1}{2}\bm{\chi}^T\bm{\Sigma}^{-1}\bm{\chi}\right)\sum_{0 \leq r \leq 2\ell}\frac{1}{r!}\varphi^{(r)}_{n, \bm{\chi}}\left(0\right),\label{si:eq:integral_moments_tensor_core_main_contribution}\\
    \bm{S}_n^{(k,\,\mathrm{core},\,\mathrm{rem})} & := \frac{1}{\left(2\pi\right)^{\left|\mathcal{A}_p\right|/2}}\int_{\mathbb{R}^{\mathcal{A}_p}}\!\mathrm{d}\bm{\chi}\,\bm{1}\left[\left\lVert \bm{\chi} \right\rVert_2 \leq n^{1/2}\tau^{-1}\right]\bm{\chi}^{\otimes k}\exp\left(-\frac{1}{2}\bm{\chi}^T\bm{\Sigma}^{-1}\bm{\chi}\right)\int_0^1\!\mathrm{d}t\,\frac{t^{2\ell}}{(2\ell)!}\varphi_{n, \bm{\chi}}^{(2\ell + 1)}\left(t\right).
\end{align}

We first consider the integral of the Taylor remainder. By Lemma~\ref{si:lemma:moment_generating_function_integrand_bound}, the integral remainder is bounded as:
\begin{align}
    \left|\int_0^1\!\mathrm{d}t\,\frac{t^{2\ell}}{\left(2\ell\right)!}\varphi^{(2\ell + 1)}_{n, \bm{\chi}}\left(t\right)\right| & \leq \frac{\tau^{2\ell + 1}}{n^{\ell + 1/2}}\left\lVert \bm{\chi} \right\rVert_2^{2\ell + 1}\exp\left(\frac{e^{24}\tau^2\left\lVert \bm{\chi} \right\rVert_2^2}{8}\right).
\end{align}
The small-radius integral of the Taylor remainder is bounded by the full space integral:
\begin{align}
    \left\lVert \bm{S}_n^{\left(k,\,\mathrm{core},\,\mathrm{rem}\right)} \right\rVert_{\infty} & \leq \frac{\tau^{2\ell + 1}n^{-\ell - 1/2}}{\left(2\pi\right)^{\left|\mathcal{A}_p\right|/2}}\int_{\mathbb{R}^{\mathcal{A}_p}}\!\mathrm{d}\bm{\chi}\,\left\lVert \bm{\chi} \right\rVert_{\infty}^k\exp\left(-\frac{1}{2}\bm{\chi}^T\Re\left(\bm{\Sigma}^{-1}\right)\bm{\chi}\right)\exp\left(\frac{e^{24}\tau^2\left\lVert \bm{\chi} \right\rVert_2^2}{8}\right)\left\lVert \bm{\chi} \right\rVert_2^{2\ell + 1}\nonumber\\
    & \leq \frac{\tau^{2\ell + 1}n^{-\ell - 1/2}}{\left(2\pi\right)^{\left|\mathcal{A}_p\right|/2}}\int_{\mathbb{R}^{\mathcal{A}_p}}\!\mathrm{d}\bm{\chi}\,\left\lVert \bm{\chi} \right\rVert_2^{k + 2\ell + 1}\exp\left(-\frac{1}{2}\bm{\chi}^T\Re\left(\bm{\Sigma}^{-1}\right)\bm{\chi}\right)\exp\left(\frac{e^{24}\tau^2\left\lVert \bm{\chi} \right\rVert_2^2}{8}\right).
\end{align}
From $\tau \leq e^{-12} \leq 1/2$, Corollary~\ref{si:cor:complex_gaussian_integral_existence} upper-bounds the complex Gaussian weight as:
\begin{align}
    \left|\exp\left(-\frac{1}{2}\bm{\chi}^{T}\Re\left(\bm{\Sigma}^{-1}\right)\bm{\chi}\right)\right| & \leq \exp\left(-\frac{1}{4}\left\lVert \bm{\chi} \right\rVert_2^2\right).
\end{align}
By the same assumption on $\tau$, the Gaussian factor in Tayor remainder can be estimated:
\begin{align}
    \exp\left(\frac{e^{24}\tau^2\left\lVert \bm{\chi} \right\rVert_2^2}{8}\right) & \leq \exp\left(\frac{1}{8}\left\lVert \bm{\chi} \right\rVert_2^2\right).
\end{align}
Putting these Gaussian bounds together,
\begin{align}
    \left\lVert \bm{S}^{\left(k,\,\mathrm{core},\,\mathrm{rem}\right)}_n \right\rVert_{\infty} & \leq \frac{\tau^{2\ell + 1}n^{-\ell - 1/2}}{\left(2\pi\right)^{\left|\mathcal{A}_p\right|/2}}\int_{\mathbb{R}^{\mathcal{A}_p}}\!\mathrm{d}\bm{\chi}\,\exp\left(-\frac{1}{8}\left\lVert \bm{\chi} \right\rVert_2^2\right)\left\lVert \bm{\chi} \right\rVert_2^{k + 2\ell + 1}\nonumber\\
    & = \mathcal{O}_{\left|\mathcal{A}_p\right|,\,k,\,\ell}\left(1\right)\tau^{2\ell + 1}n^{-\ell - 1/2},
\end{align}
where we used Lemma~\ref{si:lemma:gaussian_polynomial_integral_bound} to bound the Gaussian integral of a monomial, and gathered all constants depending on $\left|\mathcal{A}_p\right| = 4(p + 1)^2$, moment degree $k$ and finite-size correction order $\ell$.

Next, we estimate the main Taylor term part of the core contribution (Eq.~\ref{si:eq:integral_moments_tensor_core_main_contribution}). We show restriction $\left\lVert \bm{\chi} \right\rVert_2 \leq n^{1/2}\tau^{-1}$ can be formally removed at the cost of an exponentially small error in $n$. Specifically, we write
\begin{align}
    \bm{S}_n^{\left(k,\,\mathrm{core},\,\mathrm{main}\right)} & = \bm{S}_n^{\left(k,\,\mathrm{core},\,\mathrm{main},\,\mathrm{full}\right)} - \bm{S}_n^{\left(k,\,\mathrm{core},\,\mathrm{main},\,\mathrm{tail}\right)},
\end{align}
with
\begin{align}
    \bm{S}_n^{\left(k,\,\mathrm{core},\,\mathrm{main},\,\mathrm{full}\right)} & := \frac{1}{\left(2\pi\right)^{\left|\mathcal{A}_p\right|/2}}\int_{\mathbb{R}^{\mathcal{A}_p}}\mathrm{d}\bm{\chi}\,\bm{\chi}^{\otimes k}\exp\left(-\frac{1}{2}\bm{\chi}^T\bm{\Sigma}^{-1}\bm{\chi}\right)\sum_{0 \leq r \leq 2\ell}\frac{1}{r!}\varphi^{(r)}_{n, \bm{\chi}}\left(0\right),\\
    \bm{S}_n^{\left(k,\,\mathrm{core},\,\mathrm{main},\,\mathrm{tail}\right)} & := \frac{1}{\left(2\pi\right)^{\left|\mathcal{A}_p\right|/2}}\int_{\mathbb{R}^{\mathcal{A}_p}}\mathrm{d}\bm{\chi}\,\bm{1}\left[\left\lVert \bm{\chi} \right\rVert_2 > n^{1/2}\tau^{-1}\right]\bm{\chi}^{\otimes k}\exp\left(-\frac{1}{2}\bm{\chi}^T\bm{\Sigma}^{-1}\bm{\chi}\right)\sum_{0 \leq r \leq 2\ell}\frac{1}{r!}\varphi^{(r)}_{n, \bm{\chi}}\left(0\right),
\end{align}
and bound $\bm{S}_n^{\left(k,\,\mathrm{core},\,\mathrm{main},\,\mathrm{tail}\right)}$ from a Gaussian integral tail. To do so, we start with a pointwise bound of main Taylor term. Lemma~\ref{si:lemma:moment_generating_function_integrand_bound} implies
\begin{align}
    \left|\varphi_{n, \bm{\chi}}^{(r)}(0)\right| & \leq \frac{r!\tau^r\left\lVert \bm{\chi} \right\rVert_2^r}{n^{r/2}}\exp\left(\frac{e^{24}\tau^2\left\lVert \bm{\chi} \right\rVert_2^2}{8}\right),
\end{align}
hence
\begin{align}
    \left|\sum_{0 \leq r \leq 2\ell}\frac{1}{r!}\varphi^{(r)}\left(0\right)\right| & \sum_{0 \leq r \leq 2\ell}\frac{1}{r!}\left|\varphi^{(r)}\left(0\right)\right|\nonumber\\
    & \leq \sum_{0 \leq r \leq 2\ell}\frac{\tau^r\left\lVert \bm{\chi} \right\rVert_2^r}{n^{r/2}}\exp\left(\frac{e^{24}\tau^2\left\lVert \bm{\chi} \right\rVert_2^2}{8}\right)\nonumber\\
    & \leq P_{\ell}\left(\left\lVert \bm{\chi} \right\rVert_2\right)\exp\left(\frac{1}{8}\left\lVert \bm{\chi} \right\rVert_2^2\right),
\end{align}
where $P_{\ell}$ is a polynomial function with coefficients dependent on $\ell$ and of degree bounded by $2\ell$. We further upper-bounded the Gaussian factor using the same assumptions as in the treatment of the Taylor remainder. Note the above bound holds unconditionally on $\left\lVert \bm{\chi} \right\rVert_2$ as we invoke Lemma~\ref{si:lemma:moment_generating_function_integrand_bound} to bound derivatives at zero. Integrating the above estimate,
\begin{align}
    \left\lVert \bm{S}^{\left(k,\,\mathrm{core},\,\mathrm{main},\,\mathrm{tail}\right)} \right\rVert_{\infty} & \leq \frac{1}{\left(2\pi\right)^{\left|\mathcal{A}_p\right|}}\int_{\mathbb{R}^{\mathcal{A}_p}}\!\mathrm{d}\bm{\chi}\,\bm{1}\left[\left\lVert \bm{\chi} \right\rVert_2 > n^{1/2}\tau^{-1}\right]\exp\left(-\frac{1}{8}\left\lVert \bm{\chi} \right\rVert_2^2\right)P_{\gamma,p , \ell}\left(\left\lVert \bm{\chi} \right\rVert_2\right)\left\lVert \bm{\chi} \right\rVert_2^k\nonumber\\
    & \leq \mathcal{O}_{\left|\mathcal{A}_p\right|,\,k,\,\ell}(1)\left(\frac{n}{\tau^2}\right)^{\left|\mathcal{A}_p\right|/2 + \ell + k/2 - 1}\exp\left(-\frac{n}{\tau^2}\right),
\end{align}
where in the final line, we used Lemma~\ref{si:lemma:gaussian_polynomial_integral_tail_bound} bounding the tail of a multidimensional Gaussian-monomial integral, with parameter $R := n^{1/2}\tau^{-1}$. To apply the Lemma, we assumed
\begin{align}
    \frac{n}{\tau^2} & \geq \left|\mathcal{A}_p\right| + 2\ell + k - 2.
\end{align}
In simplifying the Lemma's bound, we assumed
\begin{align}
    \left|\mathcal{A}_p\right| + 2\ell + k - 2 & \geq 1,
\end{align}
hence
\begin{align}
    \frac{n}{\tau^2} & \geq 1,
\end{align}
allowing us to bound the polynomial part of the bound from maximum total polynomial degree $2\ell + k$. All in all, the tail contribution from the main Taylor term is exponentially decaying in $n$, and 
\begin{align}
    \bm{S}^{(k,\,\mathrm{core},\,\mathrm{main})} & = \bm{S}^{\left(k,\,\mathrm{core},\,\mathrm{main},\,\mathrm{full}\right)} - \bm{S}^{\left(k,\,\mathrm{core},\,\mathrm{main},\,\mathrm{tail}\right)}\nonumber\\
    & = \bm{S}^{\left(k,\,\mathrm{core},\,\mathrm{main},\,\mathrm{full}\right)} + \mathcal{O}_{\left|\mathcal{A}_p\right|,\,k,\,l}\left(1\right)\left(\frac{n}{\tau^2}\right)^{\left|\mathcal{A}_p\right|/2 + \ell + k/2 - 1}\exp\left(-\frac{n^2}{\tau}\right)\nonumber\\
    & = \frac{1}{\left(2\pi\right)^{\left|\mathcal{A}_p\right|/2}}\int_{\mathbb{R}^{\mathcal{A}_p}}\mathrm{d}\bm{\chi}\,\bm{\chi}^{\otimes k}\exp\left(-\frac{1}{2}\bm{\chi}^T\bm{\Sigma}^{-1}\bm{\chi}\right)\sum_{0 \leq r \leq 2\ell}\frac{1}{r!}\varphi^{(r)}_{n, \bm{\chi}}\left(0\right)\nonumber\\
    & \hspace*{30px} + \mathcal{O}_{\left|\mathcal{A}_p\right|,\,k,\,\ell}\left(1\right)\left(\frac{n}{\tau^2}\right)^{\left|\mathcal{A}_p\right|/2 + \ell + k/2 - 1}\exp\left(-\frac{n}{\tau^2}\right).
\end{align}
Combining with the estimate of the Taylor remainder contribution,
\begin{align}
    \bm{S}^{\left(k,\,\mathrm{core}\right)} & = \bm{S}^{\left(k,\,\mathrm{core},\,\mathrm{main}\right)} + \bm{S}^{\left(k,\,\mathrm{core},\,\mathrm{rem}\right)}\nonumber\\
    & = \bm{S}^{\left(k,\,\mathrm{core},\,\mathrm{main}\right)} + \mathcal{O}_{\left|\mathcal{A}_p\right|,\,k,\,\ell}(1)\tau^{2\ell + 1}n^{-\ell - 1/2}\nonumber\\
    & =  \bm{S}^{\left(k,\,\mathrm{core},\,\mathrm{main},\,\mathrm{full}\right)} + \mathcal{O}_{\left|\mathcal{A}_p\right|,\,k,\,\ell}\left(1\right)\left(\frac{n}{\tau^2}\right)^{\left|\mathcal{A}_p\right|/2 + \ell + k/2 - 1}\exp\left(-\frac{n}{\tau^2}\right) + \mathcal{O}_{\left|\mathcal{A}_p\right|,\,k,\,\ell}(1)\tau^{2\ell + 1}n^{-\ell - 1/2}\nonumber\\
    & = \frac{1}{\left(2\pi\right)^{\left|\mathcal{A}_p\right|/2}}\int_{\mathbb{R}^{\mathcal{A}_p}}\mathrm{d}\bm{\chi}\,\bm{\chi}^{\otimes k}\exp\left(-\frac{1}{2}\bm{\chi}^T\bm{\Sigma}^{-1}\bm{\chi}\right)\sum_{0 \leq r \leq 2\ell}\frac{1}{r!}\varphi^{(r)}_{n, \bm{\chi}}\left(0\right) + \mathcal{O}_{\left|\mathcal{A}_p\right|,\,k,\,\ell}(1)\tau^{2\ell + 1}n^{-\ell - 1/2}.\label{si:eq:integral_moments_tensor_core_contribution_estimate}
\end{align}

\paragraph{Tail contribution}\mbox{}

We now turn to bounding
\begin{align}
    \bm{S}_n^{(k,\,\mathrm{tail})} & := \frac{1}{\left(2\pi\right)^{\left|\mathcal{A}_p\right|/2}}\int_{\mathbb{R}^{\mathcal{A}_p}}\!\mathrm{d}\bm{\chi}\,\bm{1}\left[\left\lVert \bm{\chi} \right\rVert_2 > n^{1/2}\tau^{-1}\right]\exp\left(-\frac{1}{2}\bm{\chi}^T\bm{\Sigma}^{-1}\bm{\chi}\right)\varphi_2\left(\frac{\bm{\chi}}{\sqrt{n}}\right)^n\bm{\chi}^{\otimes k} \in \left(\mathbb{C}^{\mathcal{A}_p}\right)^{\otimes k}.
\end{align}
By the $\varphi_2$ bound from Lemma~\ref{si:lemma:nongaussian_mgf_bound}, and plugging in $1 \leq \tau n^{-1/2}\left\lVert \bm{\chi} \right\rVert_2$ enforced by the indicator function, the $\varphi_2$ factor can be bounded as:
\begin{align}
    \left|\varphi_2\left(\frac{\bm{\chi}}{\sqrt{n}}\right)\right| & \leq \exp\left(\frac{2\tau}{\sqrt{n}}\left\lVert \bm{\chi} \right\rVert_2 + \frac{\tau^2}{n}\left\lVert \bm{\chi} \right\rVert_2^2\right)\nonumber\\
    & \leq \exp\left(\frac{2\tau^2}{n}\left\lVert \bm{\chi} \right\rVert_2^2 + \frac{\tau^2}{n}\left\lVert \bm{\chi} \right\rVert_2^2\right)\nonumber\\
    & \leq \exp\left(\frac{3\tau^2}{n}\left\lVert \bm{\chi} \right\rVert_2^2\right),\\
    \left|\varphi_2\left(\frac{\bm{\chi}}{\sqrt{n}}\right)^n\right| & \leq \exp\left(3\tau^2\left\lVert \bm{\chi} \right\rVert_2^2\right).
\end{align}
Next, as in the analysis of the core contribution,
\begin{align}
    \left|\exp\left(-\frac{1}{2}\bm{\chi}^T\bm{\Sigma}^{-1}\bm{\chi}\right)\right| & \leq \exp\left(-\frac{1}{4}\left\lVert \bm{\chi} \right\rVert_2^2\right).
\end{align}
Using assumption $\tau \leq e^{-12} \leq 24^{-1/2}$, the above two bounds combine into:
\begin{align}
    \left|\exp\left(-\frac{1}{2}\bm{\chi}^T\bm{\Sigma}^{-1}\bm{\chi}\right)\varphi_2\left(\frac{\bm{\chi}}{\sqrt{n}}\right)^n\right| & \leq \exp\left(-\frac{1}{8}\left\lVert \bm{\chi} \right\rVert_2^2\right),
\end{align}
yielding the following integral bound
\begin{align}
    \left\lVert \bm{S}_n^{(k,\,\mathrm{tail})} \right\rVert_{\infty} & \leq \frac{1}{\left(2\pi\right)^{\left|\mathcal{A}_p\right|/2}}\int_{\mathbb{R}^{\mathcal{A}_p}}\!\mathrm{d}\bm{\chi}\,\bm{1}\left[\left\lVert \bm{\chi} \right\rVert_2 \geq n^{1/2}\tau^{-1}\right]\left\lVert \bm{\chi} \right\rVert_2^k\exp\left(-\frac{1}{8}\left\lVert \bm{\chi} \right\rVert_2^2\right)\nonumber\\
    & \leq \mathcal{O}_{\left|\mathcal{A}_p\right|,\,k}\left(1\right)\left(\frac{n}{\tau^2}\right)^{\left|\mathcal{A}_p\right|/2 + k/2}\exp\left(-\frac{n}{\tau^2}\right),
\end{align}
where we used Lemma~\ref{si:lemma:gaussian_polynomial_integral_tail_bound} to bound the tail of a multidimensional Gaussian integral. By assumption, condition
\begin{align}
    \frac{n}{\tau^2} & \geq \left|\mathcal{A}_p\right| + k - 2
\end{align}
is satisfied. Adding this negligible contribution to estimate Eq.~\ref{si:eq:integral_moments_tensor_core_contribution_estimate} of the core contribution yields the final estimate:
\begin{align}
    \bm{S}_n^{(k)} & = \bm{S}_n^{(k,\,\mathrm{core})} + \bm{S}_n^{(k,\,\mathrm{tail})}\nonumber\\
    & = \frac{1}{\left(2\pi\right)^{\left|\mathcal{A}_p\right|/2}}\int_{\mathbb{R}^{\mathcal{A}_p}}\mathrm{d}\bm{\chi}\,\bm{\chi}^{\otimes k}\exp\left(-\frac{1}{2}\bm{\chi}^T\bm{\Sigma}^{-1}\bm{\chi}\right)\sum_{0 \leq r \leq 2\ell}\frac{1}{r!}\varphi^{(r)}_{n, \bm{\chi}}\left(0\right) + \mathcal{O}_{\left|\mathcal{A}_p\right|,\,k,\,l}(1)\tau^{2\ell + 1}n^{-\ell - 1/2}\nonumber\\
    & \hspace*{30px} + \mathcal{O}_{\left|\mathcal{A}_p\right|,\,k}\left(1\right)\left(\frac{n}{\tau^2}\right)^{\left|\mathcal{A}_p\right|/2 + k/2}\exp\left(-\frac{n}{\tau^2}\right)\nonumber\\
    & = \frac{1}{\left(2\pi\right)^{\left|\mathcal{A}_p\right|/2}}\int_{\mathbb{R}^{\mathcal{A}_p}}\mathrm{d}\bm{\chi}\,\bm{\chi}^{\otimes k}\exp\left(-\frac{1}{2}\bm{\chi}^T\bm{\Sigma}^{-1}\bm{\chi}\right)\sum_{0 \leq r \leq 2\ell}\frac{1}{r!}\varphi^{(r)}_{n, \bm{\chi}}\left(0\right) + \mathcal{O}_{\left|\mathcal{A}_p\right|,\,k,\,l}(1)\tau^{2\ell + 1}n^{-\ell - 1/2}.
\end{align}
\end{proof}
\end{proposition}

Proposition~\ref{si:prop:asymptotic_expansion_integral_moments_tensor} reduces the asymptotic expansion of integral moments to evaluating integrals of the form:
\begin{align}
    \frac{1}{\left(2\pi\right)^{\left|\mathcal{A}_p\right|/2}}\int_{\mathbb{R}^{\mathcal{A}_p}}\!\mathrm{d}\bm{\chi}\,\exp\left(-\frac{1}{2}\bm{\chi}^T\bm{\Sigma}^{-1}\bm{\chi}\right)\bm{\chi}^{\otimes k}\frac{1}{r!}\varphi^{(r)}_{n, \bm{\chi}}\left(0\right).
\end{align}
Recalling the expression of zero derivatives of scaled moment-generating function (Proposition~\ref{si:prop:scaled_moment_generating_function_zero_derivatives}), $\varphi^{(r)}_{n, \bm{\chi}}\left(0\right)$:
\begin{align}
    \frac{1}{r!}\varphi^{(r)}_{n, \bm{\chi}}\left(0\right) & = \sum_{\substack{\bm{m} \in \mathbb{N}^{\{3, \ldots, \mathrm{deg}(\xi)\}}\\|\bm{\overline{m}}| = r}}\left\langle \bm{\chi}^{\otimes r}, \bigotimes_{d \geq 3}\bm{C}^{(d,\,\mathrm{conn})\otimes m_d} \right\rangle\prod_{d \geq 3}\frac{n^{|\bm{m}| - |\bm{\overline{m}}|/2}}{m_d!d!^{m_d}},
\end{align}
the problem amounts to computing Gaussian integrals such as
\begin{align}
    & \frac{1}{\left(2\pi\right)^{\left|\mathcal{A}_p\right|/2}}\int_{\mathbb{R}^{\mathcal{A}_p}}\mathrm{d}\bm{\chi}\,\exp\left(-\frac{1}{2}\bm{\chi}^T\bm{\Sigma}^{-1}\bm{\chi}\right)\bm{\chi}^{\otimes k}\left\langle \bm{\chi}^{\otimes r}, \bigotimes_{d \geq 3}\bm{C}^{(d,\,\mathrm{conn})\otimes m_d} \right\rangle\nonumber\\
    & = \frac{1}{\left(2\pi\right)^{\left|\mathcal{A}_p\right|/2}}\int_{\mathbb{R}^{\mathcal{A}_p}}\mathrm{d}\bm{\chi}\,\exp\left(-\frac{1}{2}\bm{\chi}^T\bm{\Sigma}^{-1}\bm{\chi}\right)\left\langle \bm{\chi}^{\otimes (k + r)}, \bigotimes_{d \geq 3}\bm{C}^{(d,\,\mathrm{conn})\otimes m_d} \right\rangle,
\end{align}
where the final line, we extended the dot product notation to also denote matrix-vector products after partially flattening tensor indices, i.e.:
\begin{align}
    \left\langle \bm{S}, \bm{T} \right\rangle := \bm{U}, && U_{\alpha_1, \ldots, \alpha_k} := \sum_{\alpha_{k + 1}, \ldots, \alpha_{k + r} \in \mathcal{A}}S_{\alpha_1, \ldots, \alpha_k, \alpha_{k + 1}, \ldots, \alpha_{k + r}}T_{\alpha_{k + 1}, \ldots, \alpha_{k + r}},\label{si:eq:generalized_dot_product}
\end{align}
where $\bm{S} \in \left(\mathbb{C}^{\mathcal{A}}\right)^{\otimes (k + r)}$, $\bm{T} \in \left(\mathbb{C}^{\mathcal{A}}\right)^{\otimes r}$, $\bm{U} \in \left(\mathbb{C}^{\mathcal{A}}\right)^{k}$. Since for sufficiently small effective total evolution time $\tau$, $\bm{\Sigma}$ is a valid covariance matrix (Corollary~\ref{si:cor:complex_gaussian_integral_existence}) of determinant $1$ (Proposition~\ref{si:prop:pseudo_covriance_powers_and_determinant}), the above integral can be computed from Wick's theorem. The combinatorial procedure for asymptotic expansion of integral moment is summarized in the following Corollary:

\begin{corollary}[Asymptotic expansion of integral moments, combinatorial procedure]
\label{si:cor:asymptotic_expansion_integral_moments_tensor_combinatorial_form}
Assume a sufficiently small effective evolution time $\tau$ (as per Proposition~\ref{si:prop:asymptotic_expansion_integral_moments_tensor}). Then, the following asymptotic expansion up to order $n^{-\ell}$ holds for the integral moment tensor of order $k$:
\begin{align}
    \bm{S}^{(k)}_n & = \sum_{0 \leq D \leq 2\ell}S^{(k,\,D)}_n + \mathcal{O}_{\left|\mathcal{A}_p\right|, k, \ell}(1)\tau^{2\ell + 1}n^{-\ell - 1/2},\label{si:eq:asymptotic_expansion}\\
    \bm{S}^{(k, D)}_n & := \sum_{\substack{\bm{m} \in \mathbb{N}^{\{3, \ldots, \mathrm{deg}(\xi)\}}\\\left|\bm{\overline{m}}\right| = D}}\frac{n^{|\bm{m}| - D/2}}{\prod\limits_{d \geq 3}m_d!d!^{m_d}}\bm{I}^{(k, \bm{m})},\label{si:eq:asymptotic_expansion_derivative_order_contribution}\\
    \bm{I}^{(k, \bm{m})} & := \left\langle \bm{\Sigma}^{\left(k + \left|\bm{\overline{m}}\right|\right)}, \bigotimes_{d \geq 3}\bm{C}^{(d,\,\mathrm{conn})\otimes m_d} \right\rangle \in \left(\mathbb{C}^{\mathcal{A}_p}\right)^{\otimes k}.\label{si:eq:asymptotic_expansion_multiplicities_contribution}
\end{align}
where $\bm{\overline{m}}= \left(dm_d\right)_{d \geq 3}$, $\left|\bm{\overline{m}}\right| = \sum_{d \geq 3}\overline{m}_d = \sum_{d \geq 3}dm_d$, $|\bm{m}| = \sum_{d \geq 3}m_d$, and for all order $D \geq 0$, we defined $\bm{\Sigma}^{(D)}$, the matching tensor of order $D$ associated to $\bm{\Sigma}$, by entries
\begin{align}
    \Sigma^{(D)}_{\alpha_1, \ldots, \alpha_D} & := \sum_{\mathrm{matchings}\,\,\mathrm{of}\,\,[D]}\prod_{\{u, v\} \in \mathcal{M}}\Sigma_{\alpha_u, \alpha_v}.\label{si:eq:matching_tensor_definition}
\end{align}
In particular,
\begin{align}
    \bm{\Sigma}^{(0)} = 1, && \bm{\Sigma}^{(2)} = \bm{\Sigma}, && \bm{\Sigma}^{(D)} = \bm{0}_{\left(\mathbb{C}^{\mathcal{A}_p}\right)^{\otimes D}} \textrm{ for odd $D$}.
\end{align}
In definition of $\bm{I}^{(k, \bm{m})}$, we used generalized dot product notation introduced in Eq.~\ref{si:eq:generalized_dot_product}. Explicitly, for all entry $\left(\alpha_1, \ldots, \alpha_k\right) \in \mathcal{A}_p$ of $\bm{I}^{(k, \bm{m})}$, and letting $D := |\bm{\overline{m}}|$, $\bm{C}^{(\bm{m},\,\mathrm{conn})} := \bigotimes_{d \geq 3}\bm{C}^{(d,\,\mathrm{conn})\otimes m_d}$,
\begin{align}
    I^{(k, \bm{m})}_{\alpha_1, \ldots, \alpha_k} & = \sum_{\mathcal{M}\,\,\mathrm{matching}\,\,\mathrm{of}\,\,[k + D] }\hspace*{5px}\sum_{\alpha_{k + 1}, \ldots, \alpha_{k + D} \in \mathcal{A}_p}C^{(\bm{m},\,\mathrm{conn})}_{\alpha_{k + 1}, \ldots, \alpha_{k + D}}\prod_{\{u, v\} \in \mathcal{M}}\Sigma_{\alpha_u, \alpha_v}.\label{si:eq:asymptotic_expansion_multiplicities_contribution_explicit}
\end{align}
\end{corollary}

Corollary~\ref{si:cor:asymptotic_expansion_integral_moments_tensor_combinatorial_form} provides an explicit combinatorial procedure for evaluating integral moment tensors. For target finite size order $\ell$, the procedure involves enumeration of differentiation orders $r \in \{0, \ldots, 2\ell\}$, multiplicity vectors $\bm{m}$ satisfying $\left|\bm{\overline{m}}\right| = r$, and finally matchings of $(k + r)$ elements for computation of tensor contraction $\bm{I}^{(k, \bm{m})}$. The enumeration is finite. Fig.~\ref{si:fig:matching_example} illustrates an example of contribution to $\bm{S}^{(1)}_n$, corresponding to derivative $r = 11$ in Eq.~\ref{si:eq:asymptotic_expansion}, multiplicities $\bm{m} = \left(m_3, m_4, m_5, m_6, \ldots\right) = (1, 2, 2, 0, 0, \ldots)$ in Eq.~\ref{si:eq:asymptotic_expansion_derivative_order_contribution}, and a particular choice of matching $\mathcal{M}$ for matching tensor $\bm{\Sigma}^{(12)}$ occurring in the definition of $\bm{I}^{(k, \bm{m})}$. That is, referring to explicit definition of this tensor from Eq.~\ref{si:eq:asymptotic_expansion_multiplicities_contribution_explicit}, we represent the inner sum of this equation,
\begin{align}
    \sum_{\alpha_{k + 1}, \ldots, \alpha_{k + r} \in \mathcal{A}_p}C^{(\bm{m},\,\mathrm{conn})}_{\alpha_1, \ldots, \alpha_r}\prod_{\{u, v\} \in \mathcal{M}}\Sigma_{\alpha_u, \alpha_v}.
\end{align}
for some fixed matching $\mathcal{M}$. For definiteness, we label indices of tensor product $\bm{C}^{(\bm{m},\,\mathrm{conn})}$ by tuples, whereby indices of copy $\Delta_d$ of $\bm{C}^{(d,\,\mathrm{conn})}$ ($1 \leq \Delta_d \leq m_d$) are denoted $(d, \Delta_d, 1), \ldots, (d, \Delta_d, d)$, and external indices (the first $k$ indices of $\bm{\Sigma}^{(k + r)}$) are denoted by $(-1, 1), \ldots, (-k, 1)$.
\begin{figure}[!htbp]
    \centering
    \includegraphics[width=0.6\linewidth]{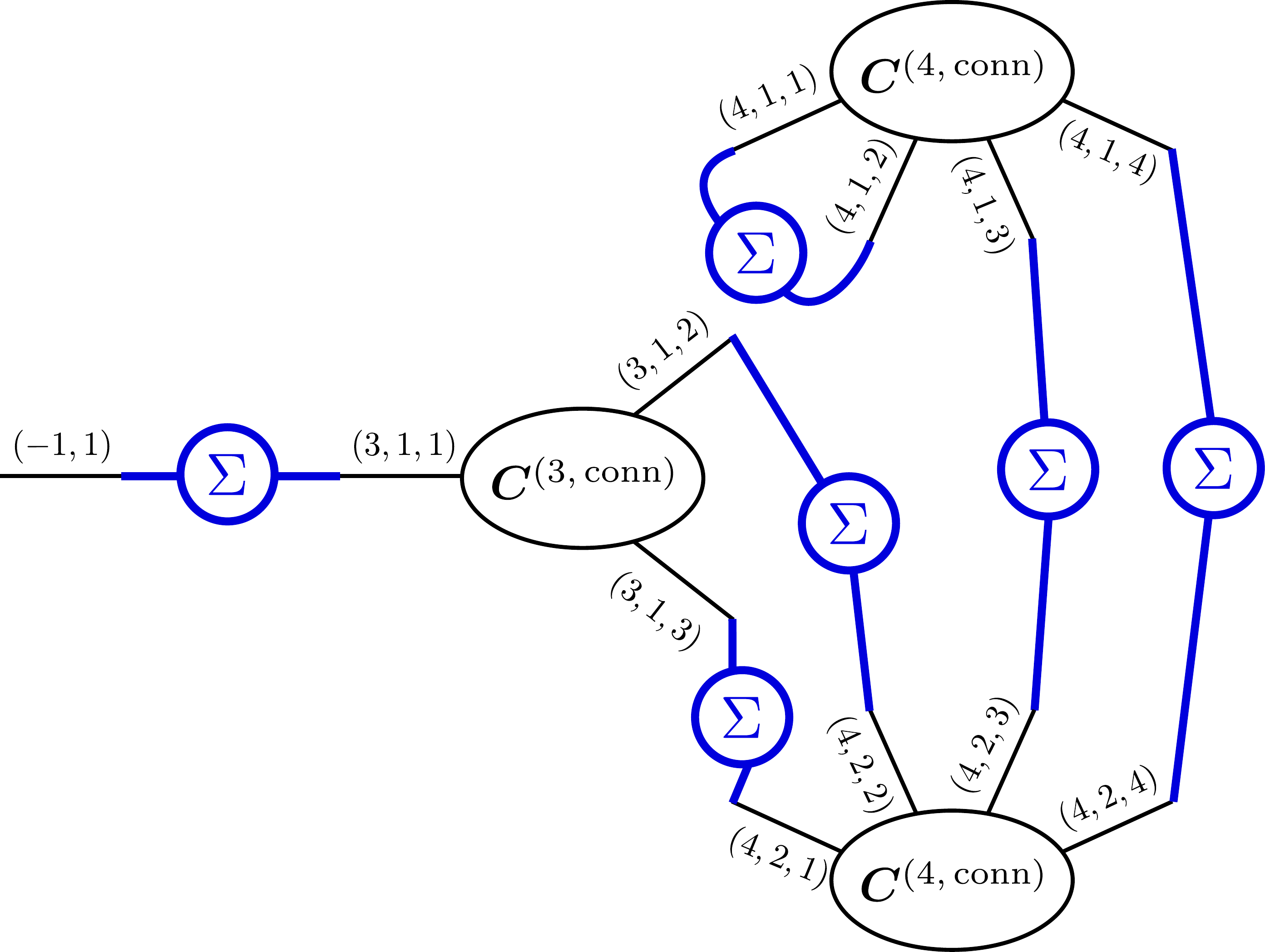}
    \caption{An additive contribution to tensor network $\bm{I}^{(k, \bm{m})}$ defined in Eq.~\ref{si:eq:asymptotic_expansion_multiplicities_contribution}, corresponding to matching choice $\mathcal{M} = \bigl\{\{(-1, 1), (3, 1, 1)\},\allowbreak
\{(3, 1, 2), (4, 2, 2)\},\allowbreak
\{(3, 1, 3), (4, 2, 1)\},\allowbreak
\{(4, 1, 1), (4, 1, 2)\},\allowbreak
\{(4, 1, 3), (4, 2, 3)\},\allowbreak
\{(4, 1, 4), (4, 2, 4)\}\bigr\}$
in definition of $\bm{\Sigma}^{(10)}$.}
    \label{si:fig:matching_example}
\end{figure}

On a more general level, Corollary~\ref{si:cor:asymptotic_expansion_integral_moments_tensor_combinatorial_form} confirms that integral moments tensor entries are of constant order as a function of $n$. Since moments of centered, scaled overlaps are linearly related to integral moments (Eq.~\ref{si:eq:gaussian_measure_moment_integral_representation_concise}), centered, scaled overlaps also have constant order moments under the Gaussian measure. The statement is nontrivial, as centered scaled overlaps were initially defined (Eq.~\ref{si:eq:centered_scaled_moments_definition}) by rescaling centered overlaps by $\sqrt{n}$:
\begin{align}
    \delta R_{t, u}\left(\bm{z}\right) & := \sqrt{n}\left(\frac{1}{n}\left\langle \bm{z}^{[t]}, \bm{z}^{[u]} \right\rangle - G_{t, u}\right),
\end{align}
and overlap moments under any path integral weight, as well as $\bm{G}$ entries, are bounded by $1$. These naive estimates only imply a bound $\mathcal{O}\left(n^{k/2}\right)$ on a centered, scaled moment of order $k$. In contrast, Corollary~\ref{si:cor:asymptotic_expansion_integral_moments_tensor_combinatorial_form} asserts a constant-order scaling analogous to the classical central limit theorem. From there, the following refinement of Corollary~\ref{si:cor:superquadratic_truncation_quadratic_pseudomeasure}, reducing full measure moments to Gaussian measure ones, can be inferred:

\begin{corollary}[Polynomial truncation of non-Gaussian measured, strengthened]
\label{si:cor:superquadratic_truncation_quadratic_pseudomeasure_strengthened}
Recall the hypotheses and notation of Corollary~\ref{si:cor:superquadratic_truncation_quadratic_pseudomeasure}. Then, for any moments degrees $\bm{r} = \left(r_{t, u}\right)_{t, u \in \mathcal{T}_p}$ and target finite-size expansion order $\ell$, a moment under the full path integral measure admits the following approximation under the Gaussian path integral measure:
\begin{align}
    \left\langle \prod_{t, u \in \mathcal{T}_p}\delta R_{t, u}\left(\bm{z}\right)^{r_{t, u}} \right\rangle_{\mu\left(\bm{z}; n\right)} & = \left\langle \widetilde{P}^{(\ell)}_{3+}\left(\bm{z}; n\right)\prod_{t, u \in \mathcal{T}_p}\delta R_{t, u}\left(\bm{z}\right)^{r_{t, u}} \right\rangle_{\mu_2\left(\bm{z}; n\right)} + \mathcal{O}_{\xi, \gamma, p, \bm{r}, \ell}\left(n^{-\ell}\right),
\end{align}
where we defined polynomial in centered, scaled overlaps
\begin{align}
    \widetilde{P}^{(\ell)}_{3+}\left(\bm{z}; n\right) & := \sum_{\substack{\bm{m} \in \mathbb{Z}_{\geq 0}^{\{3, \ldots, \mathrm{deg}(\xi)\}}\\\left|\bm{\overline{m}}\right|/2 - \left|\bm{m}\right| < \ell}}\prod_{d \geq 3}\frac{1}{m_d!}\left(-\frac{1}{2}\sum_{t, u \in \mathcal{T}_p}\Gamma_t\Gamma_u\frac{\xi^{(d)}\left(G_{t, u}\right)}{d!}\delta R_{t, u}\left(\bm{z}\right)^dn^{1 - d/2}\right)^{m_d}.
\end{align}
\begin{proof}
By Corollary~\ref{si:cor:superquadratic_truncation_quadratic_pseudomeasure},
\begin{align}
    & \left\langle \prod_{t, u \in \mathcal{T}_p}\delta R_{t, u}\left(\bm{z}\right)^{r_{t, u}} \right\rangle_{\mu(\bm{z}; n)}\nonumber\\
    & = \left\langle P_{3+}^{(\ell)}\left(\bm{z}; n\right)\prod_{t, u \in \mathcal{T}_p}\delta R_{t, u}\left(\bm{z}\right)^{r_{t, u}} \right\rangle_{\mu_2\left(\bm{z}; n\right)} + \mathcal{O}_{\xi, \gamma, p, \bm{r}, \ell}\left(n^{-\ell}\right)\nonumber\\
    & = \sum_{\substack{\bm{m} \in \mathbb{Z}_{\geq 0}^{\mathcal{I}_{3+}}\\(d/2 - 1)m_{d, t, u} < \ell}}\left\langle \prod_{t, u \in \mathcal{T}_p}\delta R_{t, u}\left(\bm{z}\right)^{r_{t, u}}\prod_{d \geq 3}\delta R_{t, u}\left(\bm{z}\right)^{dm_{d, t, u}} \right\rangle_{\mu_2\left(\bm{z}; n\right)} n^{\left|\bm{m}\right| - \left|\bm{\overline{m}}\right|/2}\prod_{\substack{(d, t, u) \in \mathcal{I}_{3+}}}\frac{P^{(\ell)m_{d, t, u}}_{3+, d, t, u}}{m_{d, t, u}!} + \mathcal{O}_{\xi, \gamma, p, \bm{r}, \ell}\left(n^{-\ell}\right)\nonumber\\
    & = \sum_{\substack{\bm{m} \in \mathbb{Z}_{\geq 0}^{\mathcal{I}_{3+}}\\(d/2 - 1)m_{d, t, u} < \ell}}\left\langle \prod_{t, u \in \mathcal{T}_p}\delta R_{t, u}\left(\bm{z}\right)^{r_{t, u} + \sum\limits_{d \geq 3}dm_{d, t, u}} \right\rangle_{\mu_2\left(\bm{z}; n\right)}n^{\left|\bm{m}\right| - \left|\bm{\overline{m}}\right|/2}\prod_{\substack{(d, t, u) \in \mathcal{I}_{3+}}}\frac{P^{(\ell)m_{d, t, u}}_{3+, d, t, u}}{m_{d, t, u}!} + \mathcal{O}_{\xi, \gamma, p, \bm{r}, \ell}\left(n^{-\ell}\right),\label{si:eq:full_measure_moment_gaussian_moments_decomposition_explicit}
\end{align}
where we singled out size-dependent contribution in $P_{3+}^{(\ell)}$ coefficients:
\begin{align}
    P_{3+}^{(\ell)}\left(\bm{z}\right) & = \sum_{\substack{\bm{m} \in \mathbb{Z}_{\geq 0}^{\mathcal{I}_{3+}}\\(d/2 - 1)m_{d, t, u} < \ell}}n^{\left|\bm{m}\right| - \left|\bm{\overline{m}}\right|/2}\prod_{(d, t, u) \in \mathcal{I}_{3+}}\frac{P_{3+, d, t, u}^{(\ell)m_{d, t, u}}}{m_{d, t, u}!}\delta R_{t, u}\left(\bm{z}\right)^{dm_{d, t, u}},\\
    P_{3+, d, t, u}^{(\ell)} & := -\frac{\Gamma_t\Gamma_u}{2}\frac{\xi^{(d)}\left(G_{t, u}\right)}{d!},
\end{align}
and defined for all $\bm{m} \in \mathbb{Z}_{\geq 0}^{\mathcal{I}_{3+}}$, $\bm{\overline{m}} := \left(dm_{d, t, u}\right)_{(d, t, u) \in \mathcal{I}_{3+}}$, $\left|\bm{\overline{m}}\right| := \sum_{d, t, u}\overline{m}_{d, t, u} = \sum_{d, t, u \in \mathcal{I}_{3+}}dm_{d, t, u}$. We now recall Gaussian moments are of constant order:
\begin{align}
    \left\langle \prod_{t, u \in \mathcal{I}_{3+}}\delta R_{t, u}\left(\bm{z}\right)^{r_{t, u} + \sum\limits_{d \geq 3}dm_{d, t, u}} \right\rangle_{\mu_2\left(\bm{z}; n\right)} & = \mathcal{O}_{\xi, \gamma, p, \bm{r}, \bm{m}}\left(1\right).
\end{align}
The above constant can further be made uniform in all $\bm{m}$ occurring in summation Eq.~\ref{si:eq:full_measure_moment_gaussian_moments_decomposition_explicit}, since degrees of moment monomials are bounded as follows from the sum constraints:
\begin{align}
    r_{t, u} + \sum_{3 \leq d \leq \mathrm{deg}(\xi)}dm_{d, t, u} & \leq r_{t, u} + \sum_{3 \leq d \leq \mathrm{deg}(\xi)}\frac{d\ell}{d/2 - 1}
\end{align}
Hence,
\begin{align}
    \left\langle \prod_{t, u \in \mathcal{I}_{3+}}\delta R_{t, u}\left(\bm{z}\right)^{r_{t, u} + \sum\limits_{d \geq 3}dm_{d, t, u}} \right\rangle_{\mu_2\left(\bm{z}; n\right)} & = \mathcal{O}_{\xi, \gamma, p, \bm{r}, \ell}\left(1\right), \qquad \forall \bm{m} \textrm{ ocurring in Eq.~\ref{si:eq:full_measure_moment_gaussian_moments_decomposition_explicit}},
\end{align}
and one may therefore omit from Eq.~\ref{si:eq:full_measure_moment_gaussian_moments_decomposition_explicit}  tuples $\bm{m} \in \mathbb{Z}_{\geq 0}^{\mathcal{I}_{3+}}$ such that
\begin{align}
    n^{\left|\bm{m}\right| - \left|\bm{m}\right|/2} & = \mathcal{O}\left(n^{-\ell}\right).
\end{align}
This yields:
\begin{align}
    \left\langle P_{3+}^{(\ell)}\left(\bm{z}; n\right)\prod_{t, u \in \mathcal{T}_p}\delta R_{t, u}\left(\bm{z}\right)^{r_{t, u}} \right\rangle_{\mu_2\left(\bm{z}; n\right)} & = \left\langle \widetilde{P}^{(\ell)}_{3+}\left(\bm{z}; n\right)\prod_{t, u \in \mathcal{T}_p}\delta R_{t, u}\left(\bm{z}\right)^{r_{t, u}} \right\rangle_{\mu_2\left(\bm{z}; n\right)} + \mathcal{O}_{\xi, \gamma, p, \bm{r}, \ell}(1),
\end{align}
where
\begin{align}
    \widetilde{P}_{3+}^{(\ell)}\left(\bm{z}; n\right) & := \sum_{\substack{\bm{m} \in \mathbb{Z}^{\mathcal{I}_{3+}}_{\geq 0}\\\left|\bm{\overline{m}}\right|/2 - \left|\bm{m}\right| < \ell}}n^{\left|\bm{m}\right| - \left|\bm{\overline{m}}\right|/2}\prod_{(d, t, u) \in \mathcal{I}_{3+}}\frac{P_{3+}^{(\ell)m_{d, t, u}}}{m_{d, t, u}!}\delta R_{t, u}\left(\bm{z}\right)^{dm_{d, t, u}}.\label{si:eq:superquadratic_polynomial_truncated_derivation_step_1}
\end{align}
The above can be further reduced by introducing variables
\begin{align}
    m_d & := \sum_{t, u \in \mathcal{T}_p}m_{d, t, u} \qquad \forall 3 \leq d \leq \mathrm{deg}(\xi).
\end{align}
The summation constraint then becomes $\sum_{3 \leq d \leq \mathrm{deg}(\xi)}(d/2 - 1)m_d < \ell$. Eq.~\ref{si:eq:superquadratic_polynomial_truncated_derivation_step_1} can then be summed independently on each $m_d$ from the standard multinomial theorem:
\begin{align}
    & \sum_{\substack{\left(m_{d, t, u}\right)_{t, u \in \mathcal{T}_p} \in \mathbb{Z}_{\geq 0}^{\mathcal{T}_p \times \mathcal{T}_p}\\\sum\limits_{t, u \in \mathcal{T}_p}m_{d, t, u} = m_d}}\prod_{t, u \in \mathcal{T}_p}n^{\left(1 - d/2\right)m_{d, t, u}}\frac{P_{3+, d, t, u}^{(\ell)m_{d, t, u}}}{m_{d, t, u}!}\delta R_{t, u}\left(\bm{z}\right)^{dm_{d, t, u}}\nonumber\\
    & = \frac{1}{m_d!}\left(n^{1 - d/2}\sum_{t, u \in \mathcal{T}_p}P^{(\ell)}_{3+, d, t, u}\delta R_{t, u}\left(\bm{z}\right)^d\right)^{m_d}\nonumber\\
    & = \frac{1}{m_d!}\left(-\frac{1}{2}\sum_{t, u \in \mathcal{T}_p}\Gamma_t\Gamma_u\frac{\xi^{(d)}\left(G_{t, u}\right)}{d!}\delta R_{t, u}\left(\bm{z}\right)^dn^{1 - d/2}\right)^{m_d}.
\end{align}
This gives the desired final form for $\widetilde{P}^{(\ell)}_{3+}\left(\bm{z}; n\right)$:
\begin{align}
    \widetilde{P}^{(\ell)}_{3+}\left(\bm{z}; n\right) & = \sum_{\substack{\bm{m} \in \mathbb{Z}_{\geq 0}^{\{3, \ldots, \mathrm{deg}(\xi)\}}\\\left|\bm{\overline{m}}\right|/2 - \left|\bm{m}\right| < \ell}}\prod_{d \geq 3}\frac{1}{m_d!}\left(-\frac{1}{2}\sum_{t, u \in \mathcal{T}_p}\Gamma_t\Gamma_u\frac{\xi^{(d)}\left(G_{t, u}\right)}{d!}\delta R_{t, u}\left(\bm{z}\right)^dn^{1 - d/2}\right)^{m_d}.
\end{align}
\end{proof}
\end{corollary}

\section{Computation of finite-size corrections}

In Section~\ref{si:sec:centered_overlap_moments_asymptotic_expansion}, we provided an asymptotic expansion of integral moments (Definition~\ref{si:def:integral_moments_tensor}) as of tensor networks. By linearity, this yields an asymptotic expansion of Gaussian measure moments, hence in turn (by the reduction of Section~\ref{si:sec:gaussian_measure_reduction_rigorous}) an asymptotic expansion of full path integral measure moments and ultimately of the energy density (Eq.~\ref{si:eq:energy_density_from_normalized_overlaps}). Tensor networks making the integral moments tensor asymptotic contributions are enumerated in Corollary~\ref{si:cor:asymptotic_expansion_integral_moments_tensor_combinatorial_form}, 

\subsection{Symmetries of correlation tensors}
\label{si:sec:symmetries_correlation_tensors}

In this section, we consider the symmetries of $\bm{C}$ tensors, allowing us to simplify enumeration and evaluation of these tensor networks; in particular, these symmetries imply vanishing of a large number of these tensor networks.

Symmetries of tensor networks in $\bm{C}^{(d)}$ essentially follow from those of the $\bm{G}$ tensors and the bilateral $\bm{\Gamma}$ angles. The symmetries of the $\bm{G}$ tensors are recalled in the following Proposition:

\begin{proposition}[Symmetries of $\bm{G}$ tensors]
\label{si:prop:g_tensors_symmetries}
For all order $d \geq1$, the $\bm{G}$ tensor of order $2d$ admits the following symmetries:
\begin{itemize}
    \item It is completely symmetric:
    \begin{align}
        G^{(2d)}_{t_1, \ldots, t_{2d}} & = G^{(2d)}_{t_{\sigma(1)}, \ldots, t_{\sigma(2d)}}, \qquad \forall \sigma \in \mathfrak{S}_d.
    \end{align}
    \item Negating all indices conjugates the tensor entry:
    \begin{align}
        G^{(2d)}_{-t_1, \ldots, -t_{2d}} & = \overline{G^{(2d)}_{t_1, \ldots, t_{2d}}}.\label{si:eq:g_tensor_indices_flip_conjugation}
    \end{align}
    \item Negating an index of largest absolute value leaves the entry unchanged. Assuming without loss of generality (by complete symmetry) the first index to be of largest absolute value, and denoting the index value by $\ell$,
    \begin{align}
        G^{(2d)}_{-\ell, t_2, \ldots, t_{2d}} & = G^{(2d)}_{\ell, t_2, \ldots, t_{2d}}.\label{si:eq:g_tensor_maximum_index_flip_invariance}
    \end{align}
\end{itemize}
\begin{proof}
Complete symmetry follows by definition, since
\begin{align}
    G^{(2d)}_{t_1, \ldots, t_{2d}} & = \sum_{\bm{a} \in \{1, -1\}^{\mathcal{T}_p}}a_{t_1} \ldots a_{t_{2d}}f\left(\bm{a}\right)\exp\left(-\frac{1}{2}\sum_{t, u \in \mathcal{T}_{p - 1}}\Gamma_t\Gamma_u\xi'\left(G_{t, u}\right)a_ta_u\right).
\end{align}

For the conjugation under negation statement, partition tensor indices into negative: $-t^-_1, \ldots, -t^-_{d_-}$ and positive: $t^+_1, \ldots, t^+_{d_+}$ indices ($d_- + d_+ = 2d$), and assume indices ordered as:
\begin{align}
    & t^-_1 \leq t^-_2 \leq \ldots \leq t^-_{d_- - 1} \leq t^-_{d_-},\\
    & t^+_1 \leq t^+_2 \leq \ldots \leq t^+_{d_+ - 1} \leq t^+_{d_+}.
\end{align}
Introduce the spin-boson evolution $U_p \ldots U_1$ associated to the spin glass, $Z$-inserted states:
\begin{align}
    \left|\Psi^{(p)}_{t^-_1,\,\ldots,\,t^-_{d_-}}\right\rangle & := \overleftarrow{\prod_{t = t^-_{d_-}}^p}U_t\overleftarrow{\prod_{1 \leq j \leq d_-}}\left(Z\overleftarrow{\prod_{t = t^-_{j - 1}}^{t^-_{j} - 1}}U_t\right)\ket{+}_{\mathrm{spin}}\ket{\overline{0}}_{\mathrm{bosons}},\\
    \left|\Psi^{(p)}_{t^+_1,\,\ldots,\,t^+_{d_+}}\right\rangle & := \overleftarrow{\prod_{t =t^+_{d_+}}^p}U_t\overleftarrow{\prod_{1 \leq j \leq d_+}}\left(Z\overleftarrow{\prod_{t = t^+_{j - 1}}^{t^+_{j} - 1}}U_t\right)\ket{+}_{\mathrm{spin}}\ket{\overline{0}}_{\mathrm{bosons}},
\end{align}
with $t^-_0 := t^+_0 := 1$ by convention. Then, one can see
\begin{align}
    G^{(2d)}_{t^+_1, \ldots, t^+_{d^+}, -t^-_1, \ldots, -t^-_{d_-}} & = \left\langle \Psi_{t^+_1,\,\ldots,\,t^+_{d_+}} \bigg| \Psi_{t^-_1,\,\ldots,\,t^-_{d_-}} \right\rangle\\
    & = \overline{\left\langle  \Psi_{t^-_1,\,\ldots,\,t^-_{d_-}} \bigg| \Psi_{t^+_1,\,\ldots,\,t^+_{d_+}} \right\rangle}\nonumber\\
    & = \overline{G^{(2d)}_{t^-_1, \ldots, t^-_{d_+}, -t^+_1, \ldots, -t^+_{d_-}}}.
\end{align}

For the symmetry under flip of a largest absolute value index, assume without loss of generality the first index satisfies this property and is positive; denote its value by $\ell$. Partition the remaining indices into negative: $-t^-_1, \ldots, -t^-_{d_-}$ and positive: $t^+_1, \ldots, t^+_{d_+}$ values, where $1 + d_- + d^+ = 2d$, assuming ordering
\begin{align}
    & t^+_1 \leq t^+_2 \leq \ldots \leq t^+_{d_+ - 1} \leq t^+_{d_+} \leq \ell,\\
    & t^-_1 \leq t^-_2 \leq \ldots \leq t^-_{d_- - 1} \leq t^-_{d_-} \leq \ell.
\end{align}
Defining states
\begin{align}
    \left|\Psi^{(p)}_{t^+_1, \ldots, t^+_{d_+}, \ell}\right\rangle & := \left(\overleftarrow{\prod_{t = \ell}^p}U_t\right)Z\left(\overleftarrow{\prod_{t = t^+_{d_+}}^{\ell - 1}}U_t\right)\overleftarrow{\prod_{j = 1}^{d_+}}\left(Z\overleftarrow{\prod_{t = t^+_{j - 1}}^{t^+_j - 1}}U_t\right)\ket{+}_{\mathrm{spin}}\ket{\overline{0}}_{\mathrm{bosons}},\\
    \left|\Psi^{(p)}_{t^-_1, \ldots, t^-_{d_+}}\right\rangle & := \left(\overleftarrow{\prod_{t = t^-_{d_-}}^{p}}U_t\right)\overleftarrow{\prod_{j = 1}^{d_-}}\left(Z\overleftarrow{\prod_{t = t^-_{j - 1}}^{t^-_j - 1}}U_t\right)\ket{+}_{\mathrm{spin}}\ket{\overline{0}}_{\mathrm{bosons}},
\end{align}
the matrix entry can be expressed as dot product
\begin{align}
    G_{t^+_1, \ldots, t^+_{d_+}, \ell, -t^-_1, \ldots, -t^-_{d_-}} & = \left\langle \Psi^{(p)}_{t^+_1, \ldots, t^+_{d_+}, \ell} \bigg| \Psi^{(p)}_{t^-_1, \ldots, t^-_{d_-}} \right\rangle\\
    & = \left\langle \Psi^{(\ell)}_{t^+_1, \ldots, t^+_{d_+}, \ell} \right| \left(\overleftarrow{\prod_{t = 1}^p}U_t\right)^{\dagger}\left(\overleftarrow{\prod_{t = 1}^p}U_t\right) \left| \Psi^{(\ell)}_{t^-_1, \ldots, t^-_{d_-}} \right\rangle,
\end{align}
where
\begin{align}
    \left|\Psi^{(\ell - 1)}_{t^+_1, \ldots, t^+_{d_+}, \ell}\right\rangle & := Z\left(\overleftarrow{\prod_{t = t^+_{d_+}}^{\ell - 1}}U_t\right)\overleftarrow{\prod_{j = 1}^{d_+}}\left(Z\overleftarrow{\prod_{t = t^+_{j - 1}}^{t^+_j - 1}}U_t\right)\ket{+}_{\mathrm{spin}}\ket{\overline{0}}_{\mathrm{bosons}},\\
    \left| \Psi^{(\ell - 1)}_{t^-_1, \ldots, t^-_{d_-}} \right\rangle & := \left(\overleftarrow{\prod_{t = t^-_{d_-}}^{\ell - 1}}U_t\right)\overleftarrow{\prod_{j = 1}^{d_-}}\left(Z\overleftarrow{\prod_{t = t^-_{j - 1}}^{t^-_j - 1}}U_t\right)\ket{+}_{\mathrm{spin}}\ket{\overline{0}}_{\mathrm{bosons}}
\end{align}
are $Z$-inserted states of the spin-boson evolution restricted up to layer $\ell - 1$. Using identities
\begin{align}
    Z\left|\Psi^{(\ell - 1)}_{t^+_1, \ldots, t^+_{d_+}}\right\rangle & = \left|\Psi^{(\ell - 1)}_{t^+_1, \ldots, t^+_{d_+}, \ell}\right\rangle,\\
    Z\left|\Psi^{(\ell - 1)}_{t^-_1, \ldots, t^-_{d_+}}\right\rangle & = \left|\Psi^{(\ell - 1)}_{t^-_1, \ldots, t^-_{d_-}, \ell}\right\rangle,
\end{align}
we compute the $\bm{G}$ entry as
\begin{align}
    G^{(2d)}_{t^+_1, \ldots, t^+_{d_+}, \ell, -t^-_1, \ldots, -t^-_{d_-}} & = \left\langle \Psi^{(\ell - 1)}_{t^+_1, \ldots, t^+_{d_+}, \ell} \bigg| \Psi^{(\ell - 1)}_{t^-_1, \ldots, t^-_{d_-}} \right\rangle\\
    & = \left\langle \Psi^{(\ell - 1)}_{t^+_1, \ldots, t^+_{d_+}} \right|Z\left|\Psi^{(\ell - 1)}_{t^-_1, \ldots, t^-_{d_-}} \right\rangle\\
    & = \left\langle \Psi^{(\ell - 1)}_{t^+_1, \ldots, t^+_{d_+}} \bigg| \Psi^{(\ell - 1)}_{t^-_1, \ldots, t^-_{d_-}} \right\rangle\\
    & = \left\langle \Psi^{(\ell - 1)}_{t^+_1, \ldots, t^+_{d_+}} \bigg| \Psi^{(\ell - 1)}_{t^-_1, \ldots, t^-_{d_-}, \ell} \right\rangle\\
    & = G^{(2d)}_{t^+_1, \ldots, t^+_{d_+}, -\ell, -t^-_1, \ldots, -t^-_{d_-}}.
\end{align}
\end{proof}
\end{proposition}

By Definition~\ref{si:def:correlation_tensors}, correlation tensors $\bm{C}^{(d)} \in \left(\mathbb{C}^{\mathcal{A}_p}\right)^{\otimes d} \simeq \left(\mathbb{C}^{\mathcal{T}_p}\right)^{\otimes 2d}$ can be expressed as entrywise multiplication of $\bm{G}$ tensors $\bm{G}^{(2d)} \in \left(\mathbb{C}^{\mathcal{T}_p}\right)^{\otimes 2d}$ and a simple vector $\bm{\mathcal{G}}^{\otimes d} \in \left(\mathbb{C}^{\mathcal{A}_p}\right)^{\otimes d}$. Transferring this decomposition to a network in tensors $\bm{C}^{(d)}$ converts into a network in tensors $\bm{G}^{(2d)}$ and vectors $\bm{\mathcal{G}}$. A pictorial illustration is given on Fig.~\ref{si:fig:c_from_g_example}. Using Einstein's convention for tensor contraction (repeated indices are summed over), the corresponding algebra is:
\begin{align}
    C^{(5)}_{\alpha,\,\alpha_1,\,\alpha_1,\,\alpha_2,\,\alpha_3}C^{(3)}_{\alpha_2,\,\alpha_4,\,\alpha_4}C^{(2)}_{\alpha_3,\,\alpha_5}C^{(1)}_{\alpha_5} & = C^{(5)}_{\left(j, j'\right),\,\left(j_1, j'_1\right),\,\left(j_1, j'_1\right),\,\left(j_2, j'_2\right),\,\left(j_3, j'_3\right)}C^{(3)}_{\left(j_2, j'_2\right),\,\left(j_4, j'_4\right),\,\left(j_4,\,j'_4\right)}C^{(2)}_{\left(j_3, j'_3\right),\,\left(j_5, j'_5\right)}C^{(1)}_{\left(j_5, j'_5\right)}\nonumber\\
    & = G^{(10)}_{j, j', j_1, j'_1, j_1, j'_1, j_2, j'_2, j_3, j'_3}\mathcal{G}_{j, j'}\mathcal{G}_{\left(j_1, j'_1\right)}\mathcal{G}_{j_1, j'_1}\mathcal{G}_{j_2, j'_2}\mathcal{G}_{j_3, j'_3}\nonumber\\
    & \hspace*{15px} \times G^{(6)}_{j_2, j'_2, j_4, j'_4, j_4, j'_4}\mathcal{G}_{j_2, j'_2}\mathcal{G}_{j_4, j'_4}\mathcal{G}_{j_4, j'_4}\nonumber\\
    & \hspace*{15px} \times G^{(4)}_{j_3, j'_3, j_5, j'_5}\mathcal{G}_{j_3, j'_3}\mathcal{G}_{j_5, j'_5}\nonumber\\
    & \hspace*{15px} \times G^{(2)}_{j_5, j'_5}\mathcal{G}_{j_5, j'_5}\nonumber\\
    & = G^{(10)}_{j, j', j_1, j'_1, j_1, j'_1, j_2, j'_2, j_3, j'_3}G^{(6)}_{j_2, j'_2, j_4, j'_4, j_4, j'_4}G^{(4)}_{j_3, j'_3, j_5, j'_5}G^{(2)}_{j_5, j'_5}\nonumber\\
    & \hspace*{15px} \times \mathcal{G}_{j, j'}\mathcal{G}_{j_1, j'_1}^2\mathcal{G}_{j_2, j'_2}^2\mathcal{G}_{j_3, j'_3}^2\mathcal{G}_{j_4, j'_4}^2\mathcal{G}_{j_5, j'_5}^2\nonumber\\
    & = G^{(10)}_{j, j', j_1, j'_1, j_1, j'_1, j_2, j'_2, j_3, j'_3}G^{(6)}_{j_2, j'_2, j_4, j'_4, j_4, j'_4}G^{(4)}_{j_3, j'_3, j_5, j'_5}G^{(2)}_{j_5, j'_5}\nonumber\\
    & \hspace*{15px} \times \mathcal{G}_{j, j'}\left[\bm{\mathcal{G}}^{\odot 2}\right]_{j_1, j'_1}\left[\bm{\mathcal{G}}^{\odot 2}\right]_{j_2, j'_2}\left[\bm{\mathcal{G}}^{\odot 2}\right]_{j_3, j'_3}\left[\bm{\mathcal{G}}^{\odot 2}\right]_{j_4, j'_4}\left[\bm{\mathcal{G}}^{\odot 2}\right]_{j_5, j'_5}
\end{align}

\begin{figure}[!htbp]
    \centering
    \includegraphics[width=\linewidth]{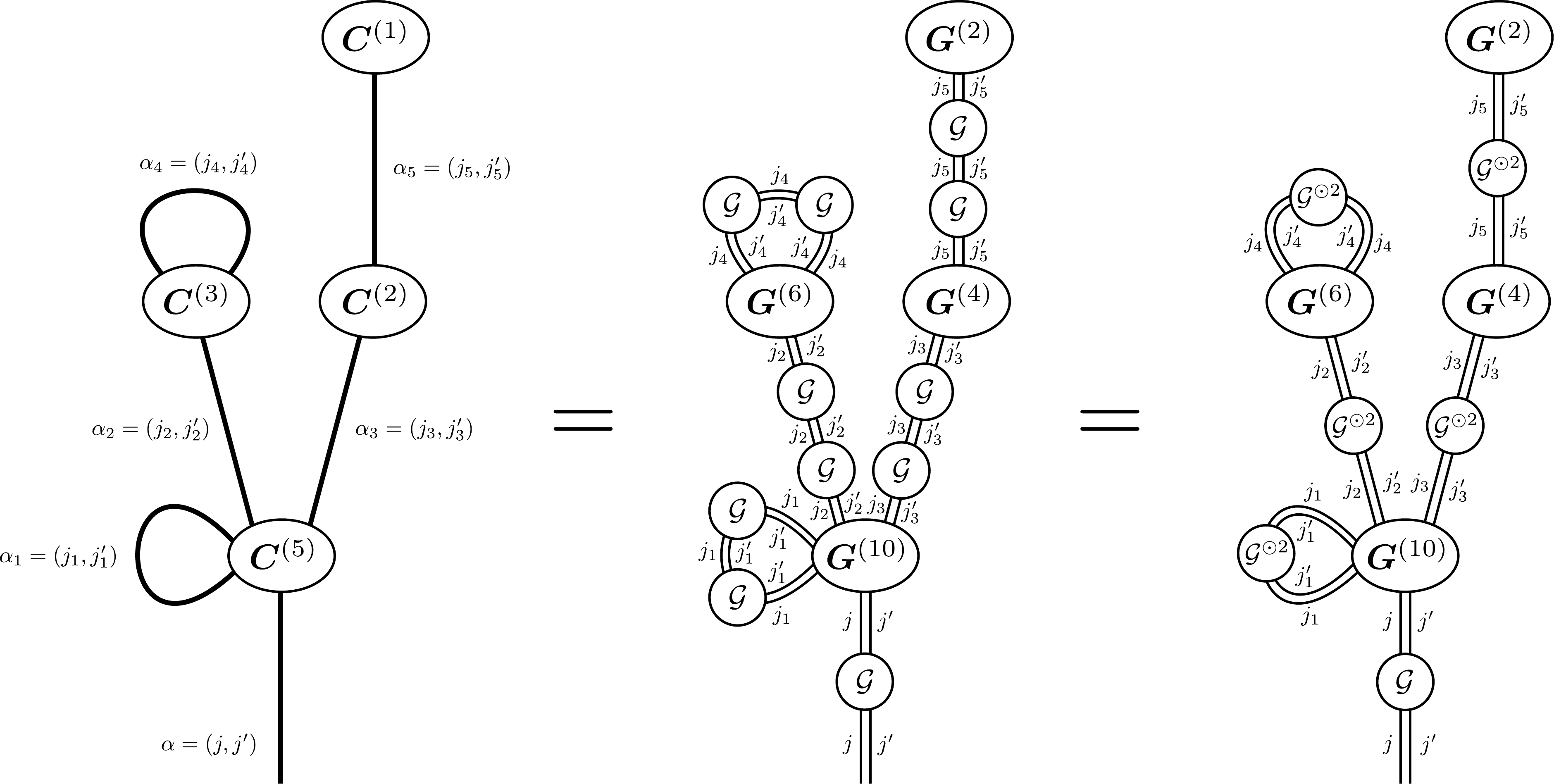}
    \caption{Expanding tensor network in $\bm{C}^{(d)}$ tensors as a network in $\bm{G}^{(2d)}$ tensors and $\bm{\mathcal{G}}$. By a mild abuse of notation, vectors $\bm{\mathcal{G}} \in \mathbb{C}^{\mathcal{A}_p}$ are represented as the diagonal matrices associated to these vectors.}
    \label{si:fig:c_from_g_example}
\end{figure}

From Fig.~\ref{si:fig:c_from_g_example}, we note that contracted indices of $\bm{C}^{(d)}$ tensors produce an element-wise squared $\bm{\mathcal{G}}$ tensor $\bm{\mathcal{G}}^{\odot 2}$. This tensor satisfies a symmetry similar to that of $\bm{G}$ tensors under flipping of a largest absolute value index (Eq.~\ref{si:eq:g_tensor_maximum_index_flip_invariance}), i.e.

\begin{proposition}[Antisymmetry of $\bm{\mathcal{G}}$ tensor]
\label{si:prop:curvy_g_tensor_antisymmmetry}
For $t, u \in \mathcal{T}_p$ and $|t| \leq |u|$, it holds
\begin{align}
    \left[\bm{\mathcal{G}}^{\odot 2}\right]_{t, -u} & = -\left[\bm{\mathcal{G}}^{\odot 2}\right]_{t, u}.
\end{align}
\begin{proof}
We compute:
\begin{align}
    \left[\bm{\mathcal{G}}^{\odot 2}\right]_{t, -u} & = \mathcal{G}_{t, -u}^2\nonumber\\
    & = -\frac{1}{2}\Gamma_t\Gamma_{-u}\xi^{(2)}\left(G_{t, u}\right)\nonumber\\
    & = \frac{1}{2}\Gamma_t\Gamma_u\xi^{(2)}\left(G_{t, u}\right)\nonumber\\
    & = -\left[\bm{\mathcal{G}}^{\odot 2}\right]_{t, u}.
\end{align}
where in the third line, we used antisymmetry of the bilateral $\bm{\gamma}$ angles $\bm{\Gamma}$ under layer index flip, and symmetry of $\bm{G}$ tensors (Proposition~\ref{si:prop:g_tensors_symmetries}, Eq.~\ref{si:eq:g_tensor_maximum_index_flip_invariance}) under flipping of an index of maximum absolute value.
\end{proof}
\end{proposition}

Expanding tensor networks in $\bm{C}^{(d)}$ as tensor networks in $\bm{G}^{(2d)}$ and $\bm{\mathcal{G}}^{\odot 2}$, and exploiting symmetries of this family of tensors (Propositions~\ref{si:prop:g_tensors_symmetries} and \ref{si:prop:curvy_g_tensor_antisymmmetry}) reduces the iteration set of internal indices. To reason in terms of $\mathcal{A}_p$ indices rather than $\mathcal{T}_p$ indices, it will be convenient to introduce a preorder on this index set:

\begin{definition}[Preorder on $\mathcal{A}_p$ indices]
\label{si:def:index_pairs_ordering}
The order between two indices $\alpha_1 := \left(j_1, j'_1\right), \alpha_2 := \left(j_2, j'_2\right) \in \mathcal{A}_p$, where $j_1, j'_1, j_2, j'_2 \in \mathcal{T}_p$, is defined by the order of the pairs' absolute maxima:
\begin{align}
    \alpha_1 \leq \alpha_2 & \iff \max\{\left|j_1\right|, \left|j'_1\right|\} \leq \max\{\left|j_2\right|, \left|j'_2\right|\}.
\end{align}
\end{definition}

The relation introduced in Definition~\ref{si:def:index_pairs_ordering} is only a preorder rather than an order as symmetry fails: $\alpha_1 \leq \alpha_2, \alpha_2 \leq \alpha_1 \nRightarrow \alpha_1 = \alpha_2$. This relation is nonetheless a total preorder, namely $\alpha_1 \leq \alpha_2$ or $\alpha_2 \leq \alpha_1$ must hold. Based on this preorder, we define a locally maximal index within a tensor network in $\bm{C}$ tensors:

\begin{definition}[Locally maximal index in $\bm{C}$ tensor network]
\label{si:def:locally_maximal_index_c_tensor_network}
Consider a tensor network in $\bm{C}$ tensors, see e.g. Fig.~\ref{si:fig:c_from_g_example}, involving $m$ external and internal indices. Given an assignment $\left(\alpha_1, \ldots, \alpha_m\right) \in \mathcal{A}_p^m$ of these indices, and $j \in [m]$, we say index $j$ is locally maximal in this assignment if all $\bm{C}$ tensors involving index $j$ have their other assigned indices $\leq \alpha_j$.
\end{definition}

We also define a flip operation on $\mathcal{A}_p$ indices; this simply negates the largest index of the pair:

\begin{definition}[Flip operation on $\mathcal{A}_p$ indices]
\label{si:def:index_pair_flip_operation}
Given an index $\alpha = \left(j, j'\right) \in \mathcal{A}_p$, with $j, j' \in \mathcal{T}_p$, we define the negation of $\alpha$, denoted $\overline{\alpha}$, as:
\begin{align}
    \overline{\alpha} & := \left\{\begin{array}{cc}
         \left(-j, j'\right) & \textrm{if } |j| \geq \left|j'\right|\\
         \left(j, -j'\right) & \textrm{otherwise}
    \end{array}\right..
\end{align}
\end{definition}

The following Lemma, considering the effect of flipping a locally maximal index, underlines all the results from the section:

\begin{lemma}[Antisymmetry of tensor network under flip of locally maximal index]
\label{si:lemma:c_tensor_network_antisymmetry_locally_maximal_index_flip}
Consider a tensor network in $\bm{C}$ tensors with $m$ external and internal indices. Consider an assignment $\left(\alpha_1, \ldots, \alpha_m\right) \in \mathcal{A}_p^m$ of these indices such that index $j \in [m]$ is locally maximal (Definition~\ref{si:def:locally_maximal_index_c_tensor_network}). Then, negating locally maximal index $j$, i.e. replacing index assignment as:
\begin{align}
    \left(\alpha_1, \ldots, \alpha_{j - 1}, \alpha_j, \alpha_{j + 1}, \ldots, \alpha_m\right) & \longrightarrow \left(\alpha_1, \ldots, \alpha_{j - 1}, -\alpha_j, \alpha_{j + 1}, \ldots, \alpha_m\right),
\end{align}
negates the value of the tensor network evaluated at the index assignment.
\end{lemma}

Fig.~\ref{si:fig:locally_maximal_internal_index_cancellation} illustrates Lemma~\ref{si:lemma:c_tensor_network_antisymmetry_locally_maximal_index_flip} on a specific tensor network in $\bm{C}$. Note we only represented a fragment of the tensor network as the symmetry from Lemma~\ref{si:lemma:c_tensor_network_antisymmetry_locally_maximal_index_flip} is local, only depending on the neighbourhood of the flipped index.

\begin{figure}[!htbp]
    \centering
    \includegraphics[width=0.5\linewidth]{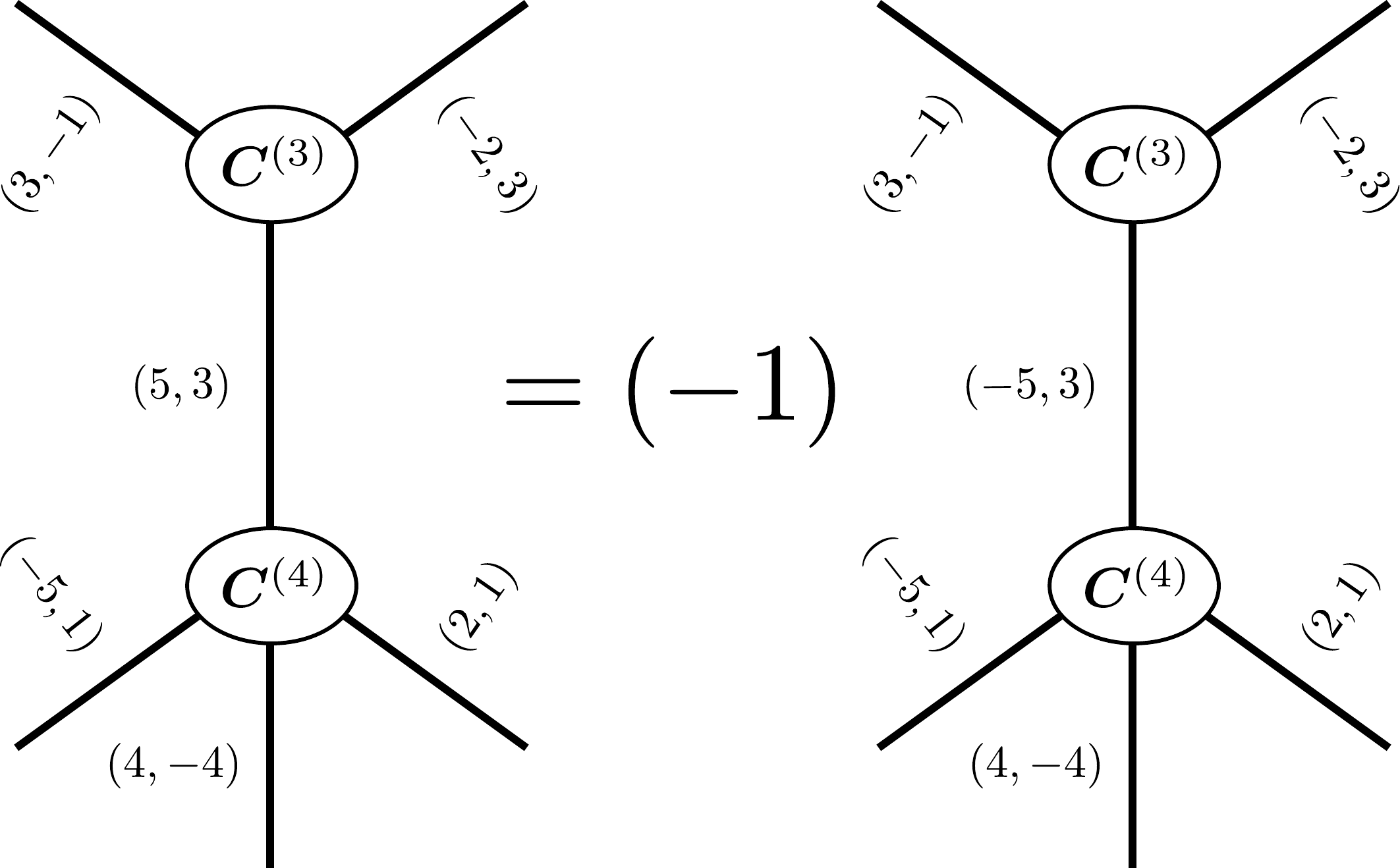}
    \caption{Antisymmetry of a tensor network in $\bm{C}$ under flip of a locally maximal index. For the index assignment of the left-hand side figure, the internal index represented by the leg between $\bm{C}^{(3)}$ and $\bm{C}^{(5)}$ is locally maximal: $(5, 3) \geq (3, -1), (-2, 3), (-5, 1), (4, -4), (2, 1)$. Flipping the value of this index (right-hand side figure) negates the value of the tensor network.}
    \label{si:fig:locally_maximal_internal_index_cancellation}
\end{figure}

A graphical proof of the flip identity Lemma~\ref{si:lemma:c_tensor_network_antisymmetry_locally_maximal_index_flip} is given on Fig.~\ref{si:fig:locally_maximal_internal_index_cancellation_expanded}.

\begin{figure}[!htbp]
    \centering
    \subfloat[{Main identity proof}]{
\begin{minipage}[b]{\linewidth}
        \includegraphics[width=\linewidth]{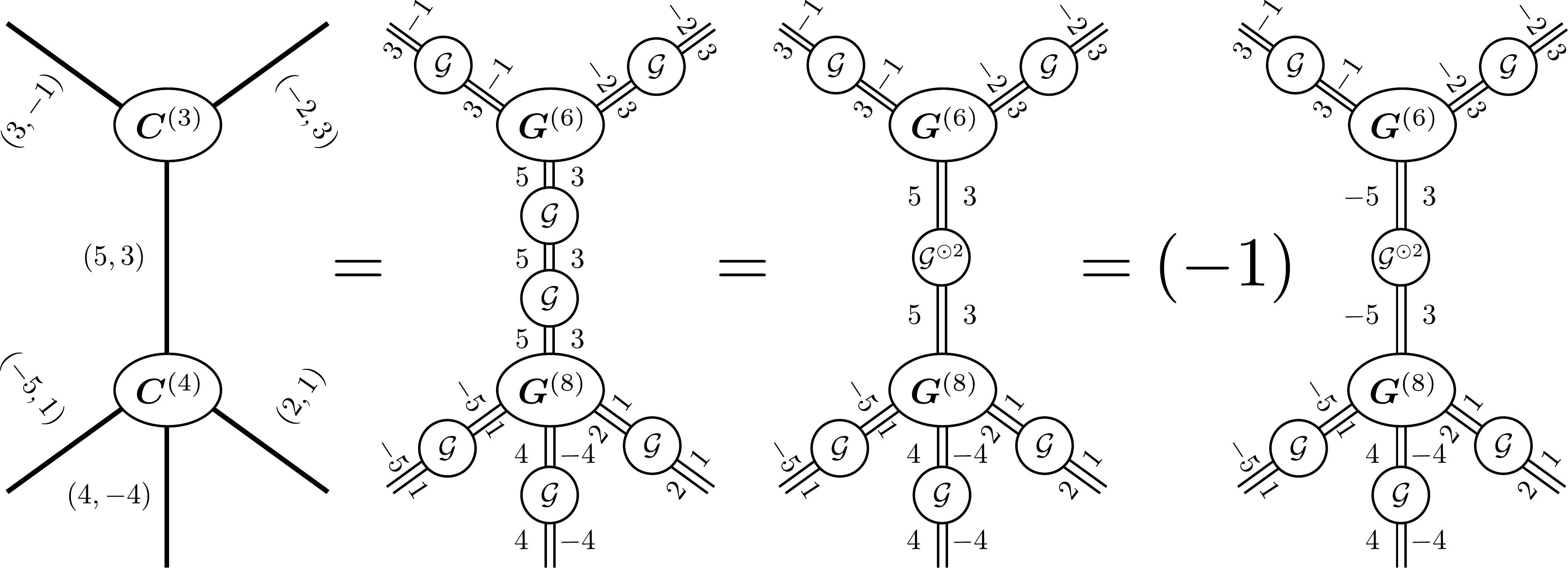}
        
    \end{minipage}}\\
    \subfloat[{Intermediate identity 1 (Proposition~\ref{si:prop:g_tensors_symmetries})}]{
\begin{minipage}[b]{0.45\linewidth}
        \includegraphics[width=\linewidth]{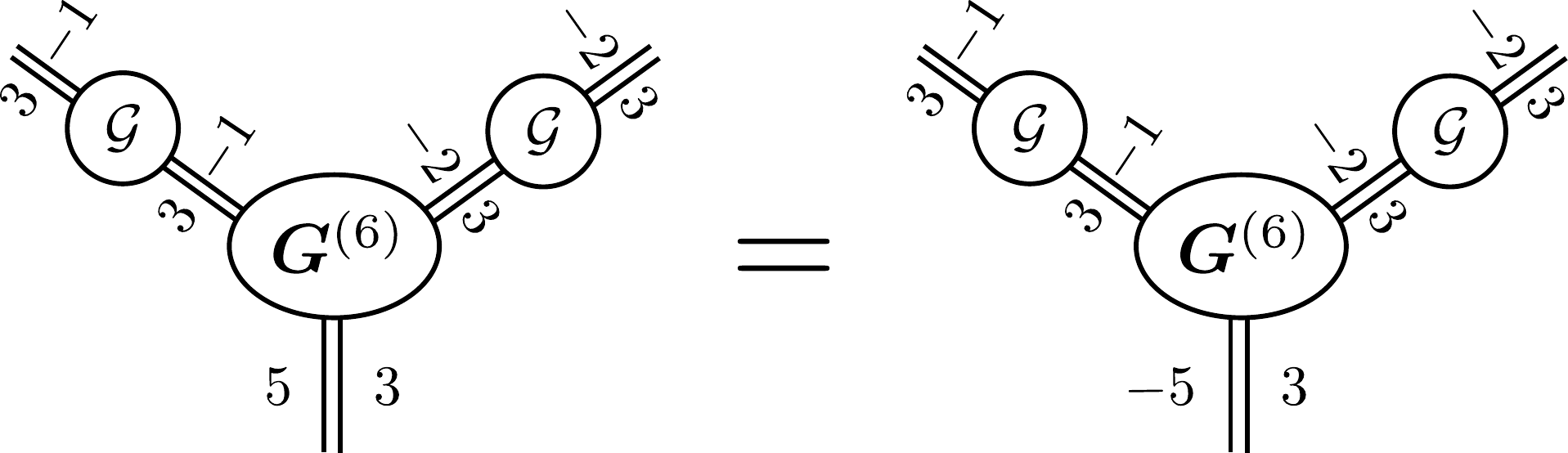}
        
    \end{minipage}}
    \hfill
    \subfloat[{Intermediate identity 2 (Proposition~\ref{si:prop:g_tensors_symmetries})}]{
\begin{minipage}[b]{0.45\linewidth}
        \includegraphics[width=\linewidth]{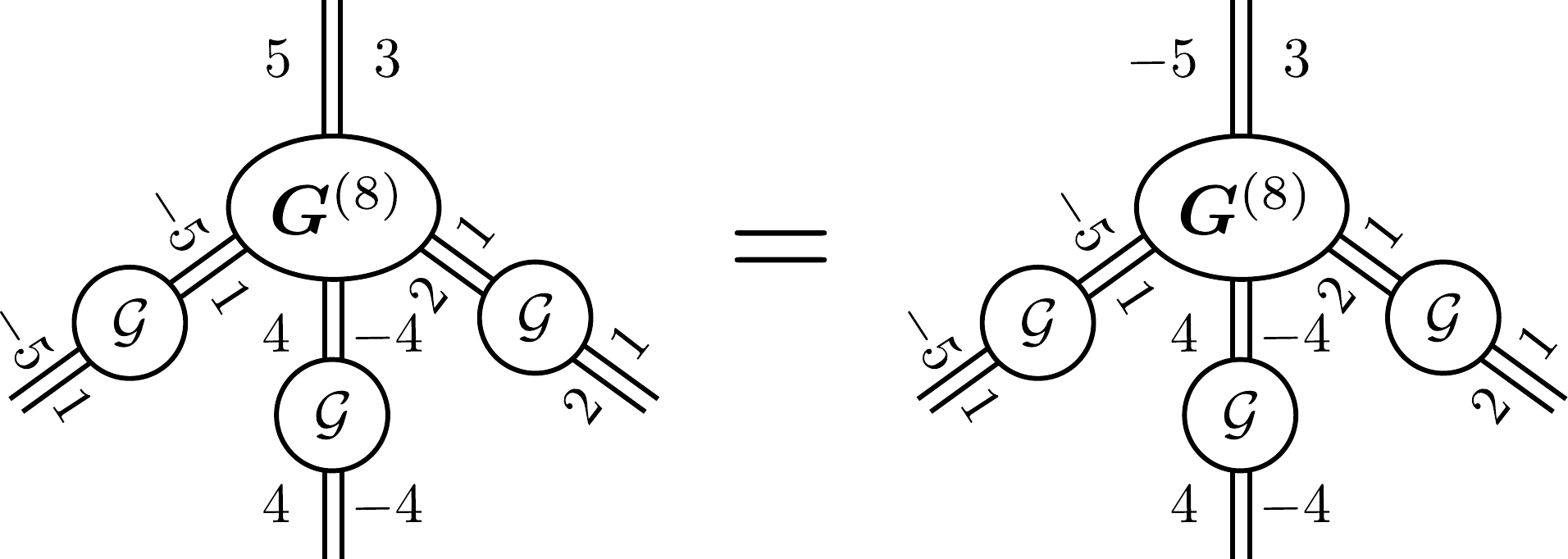}
        
    \end{minipage}}\\
    \subfloat[{Intermediate identity 3 (Proposition~\ref{si:prop:curvy_g_tensor_antisymmmetry})}]{
\begin{minipage}[b]{\linewidth}
        \centering
        \includegraphics[width=0.3\linewidth]{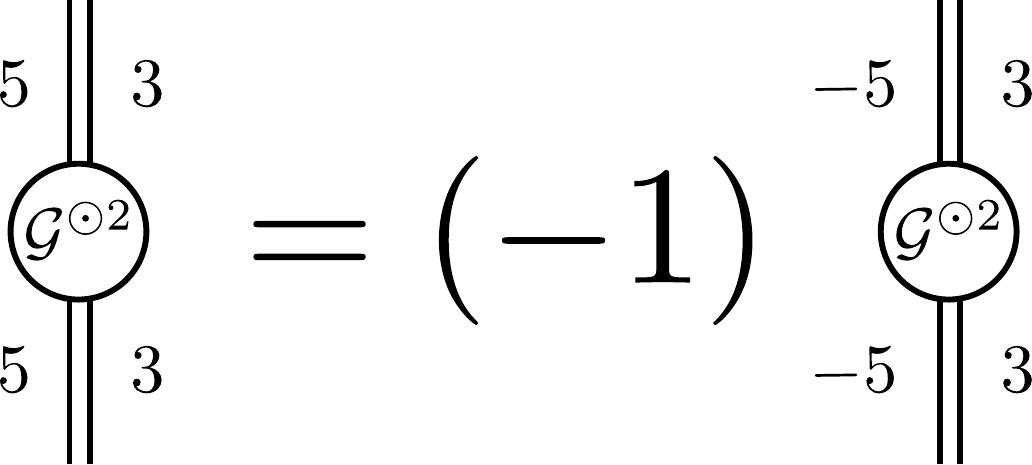}
        
    \end{minipage}}
    \caption{Graphical proof of flip identity stated on Fig.~\ref{si:fig:locally_maximal_internal_index_cancellation}.}
    \label{si:fig:locally_maximal_internal_index_cancellation_expanded}
\end{figure}

As a first consequence of Lemma~\ref{si:lemma:c_tensor_network_antisymmetry_locally_maximal_index_flip}, internal indices can be restricted to values stricly smaller than external indices (according to preorder relation over $\mathcal{A}_p$ introduced in Definition~\ref{si:def:index_pairs_ordering}):

\begin{proposition}[Bounding internal indices by external ones in $\bm{C}$ tensors contraction]
\label{si:prop:c_tensor_network_internal_indices_restriction}
Consider a network in $\bm{C}$ tensors with $m_{\mathrm{ext}}$ external indices assuming values $\eta_1, \ldots, \eta_{m_{\mathrm{ext}}} \in \mathcal{A}_p$ and $m_{\mathrm{int}}$ internal indices. Then, the network evaluated at external indices $\left(\eta_1, \ldots, \eta_{m_{\mathrm{ext}}}\right)$ may be contracted by restricting summation to internal index values $\alpha_1, \ldots, \alpha_{m_{\mathrm{int}}} < \eta_1, \ldots, \eta_{m_{\mathrm{ext}}}$. Equivalently, if $\eta_1, \ldots, \eta_{m_{\mathrm{ext}}} \in \mathcal{A}_q$, internal index summation may be restricted to $\alpha_1, \ldots, \alpha_{m_{\mathrm{int}}} \in \mathcal{A}_{q - 1}$.
\begin{proof}
Fix external index values $\eta_1, \ldots, \eta_{m_{\mathrm{ext}}} \in \mathcal{A}_q$; that is, assume all pairs $\eta_j$ have their largest absolute element bounded by $(q + 1)$. Denote by $T\left(\alpha_1, \ldots, \alpha_{m_{\mathrm{int}}}\right)$ the value of the tensor network evaluated at external indices $\left(\eta_1, \ldots, \eta_{m_{\mathrm{ext}}}\right)$ and internal indices $\left(\alpha_1, \ldots, \alpha_{m_{\mathrm{int}}}\right) \in \mathcal{A}_p^{m_{\mathrm{int}}}$.

We define an involution $\varphi$ over the set of internal index values $\left(\alpha_1, \ldots, \alpha_{m_{\mathrm{int}}}\right) \in \mathcal{A}_p$. The definition distinguishes two cases.

If $\alpha_1, \ldots, \alpha_q$ have their largest absolute element bounded by $(q - 1)$, the involution leaves the internal indices assignment unchanged:
\begin{align}
    \varphi\left(\alpha_1, \ldots, \alpha_{m_{\mathrm{int}}}\right) & := \left(\alpha_1, \ldots, \alpha_{m_{\mathrm{int}}}\right).
\end{align}

If at least one internal index has largest absolute element at least $q$, then there exists a locally largest index which is internal. We choose one such index $j$ canonically (for instance, by considering a string description of the tensor network), and map the assignment to the same assignment with index $j$ flipped (Definition~\ref{si:def:index_pair_flip_operation}):
\begin{align}
    \varphi\left(\alpha_1, \ldots, \alpha_{j - 1}, \alpha_j, \alpha_{j + 1}, \ldots, \alpha_{m_{\mathrm{int}}}\right) & := \left(\alpha_1, \ldots, \alpha_{j - 1}, \overline{\alpha_j}, \alpha_{j + 1}, \ldots, \alpha_{m_{\mathrm{int}}}\right).
\end{align}

This construction and flip antisymmetry Lemma~\ref{si:lemma:c_tensor_network_antisymmetry_locally_maximal_index_flip} ensure
\begin{align}
    T\left(\varphi\left(\bm{\alpha}\right)\right) & = \left\{\begin{array}{cc}
         T\left(\bm{\alpha}\right) & \bm{\alpha} \in \mathcal{A}_{q - 1}^{m_{\mathrm{int}}}\\
         -T\left(\bm{\alpha}\right) & \bm{\alpha} \in \mathcal{A}_p^{m_{\mathrm{int}}} - \mathcal{A}_{q - 1}^{m_{\mathrm{int}}}
    \end{array}\right.
\end{align}
Since $\varphi$ is an involution,
\begin{align}
    \sum_{\bm{\alpha} \in \mathcal{A}_p^{m_{\mathrm{int}}}}T\left(\bm{\alpha}\right) & = \sum_{\bm{\alpha} \in \mathcal{A}_p^{m_{\mathrm{int}}}}T\left(\varphi\left(\bm{\alpha}\right)\right).
\end{align}
The contracted tensor network at the given external indices then reduces to:
\begin{align}
    \sum_{\bm{\alpha} \in \mathcal{A}_p^{m_{\mathrm{int}}}}T\left(\bm{\alpha}\right) & = \frac{1}{2}\sum_{\bm{\alpha} \in \mathcal{A}_p^{m_{\mathrm{int}}}}\left(T\left(\bm{\alpha}\right) + T\left(\varphi\left(\bm{\alpha}\right)\right)\right)\nonumber\\
    & = \frac{1}{2}\sum_{\bm{\alpha} \in \mathcal{A}_{q - 1}^{m_{\mathrm{int}}}}\left(T\left(\bm{\alpha}\right) + T\left(\varphi\left(\bm{\alpha}\right)\right)\right) + \frac{1}{2}\sum_{\bm{\alpha} \in \mathcal{A}_{p}^{m_{\mathrm{int}}} - \mathcal{A}_{q - 1}^{m_{\mathrm{int}}}}\left(T\left(\bm{\alpha}\right) + T\left(\varphi\left(\bm{\alpha}\right)\right)\right)\nonumber\\
    & = \frac{1}{2}\sum_{\bm{\alpha} \in \mathcal{A}_{q - 1}^{m_{\mathrm{int}}}}\left(T\left(\bm{\alpha}\right) + T\left(\bm{\alpha}\right)\right) + \frac{1}{2}\sum_{\bm{\alpha} \in \mathcal{A}_{p}^{m_{\mathrm{int}}} - \mathcal{A}_{q - 1}^{m_{\mathrm{int}}}}\left(T\left(\bm{\alpha}\right) - T\left(\bm{\alpha}\right)\right)\nonumber\\
    & = \sum_{\bm{\alpha} \in \mathcal{A}_{q - 1}^{m_{\mathrm{int}}}}T\left(\bm{\alpha}\right).
\end{align}
\end{proof}
\end{proposition}

Fig.~\ref{si:fig:internal_indices_restriction} illustrates Proposition~\ref{si:prop:c_tensor_network_internal_indices_restriction} on a concrete tensor network:

\begin{figure}[!htbp]
    \centering
    \includegraphics[width=\linewidth]{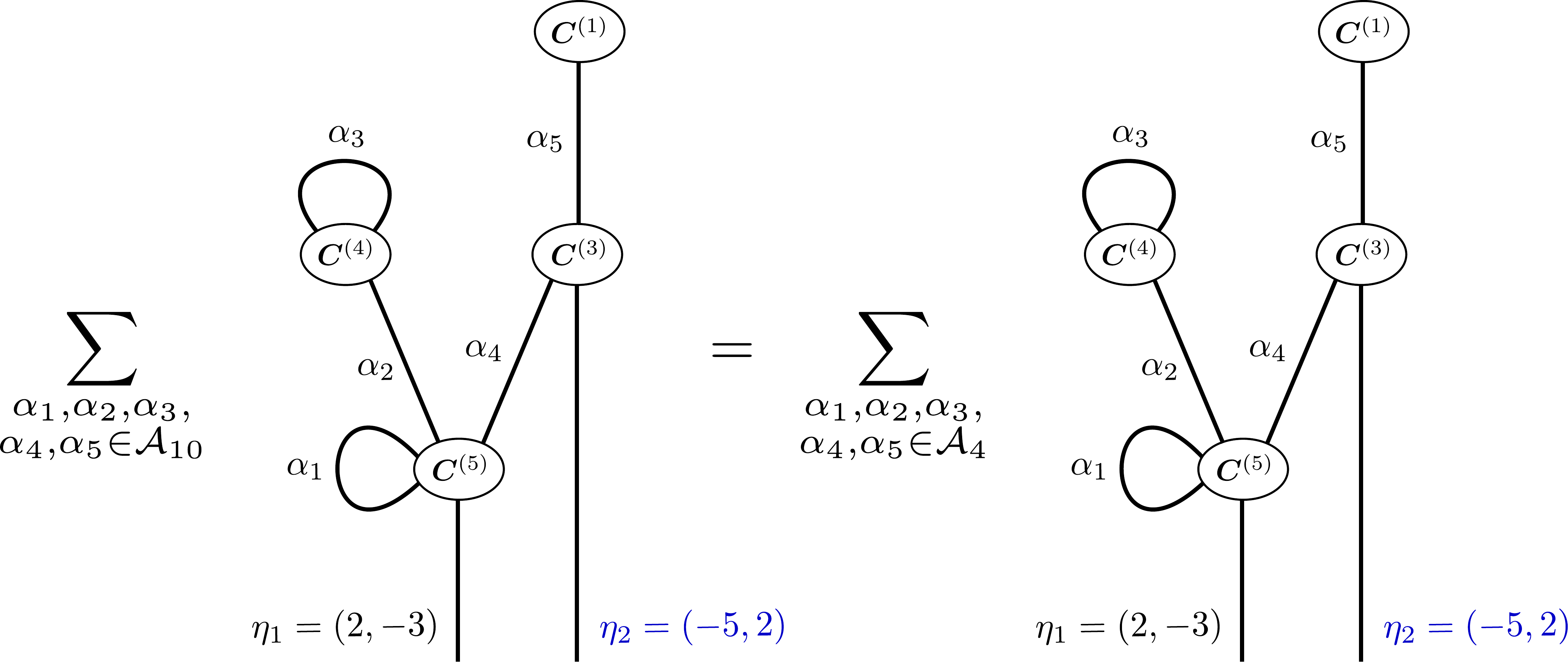}
    \caption{Restriction of internal indices summation set from external indices according to Proposition~\ref{si:prop:c_tensor_network_internal_indices_restriction}. In this case, $p = 10$ and the original index set is $\mathcal{A}_{10}$. For the represented tensor entry $\left(\eta_1, \eta_2\right)$, the largest external index has value $\eta_2 = (-5, 2)$, with largest absolute element $q = |-5| = 5$. Hence, summed internal indices can be restricted to $\mathcal{A}_{q - 1} = \mathcal{A}_4$.}
    \label{si:fig:internal_indices_restriction}
\end{figure}

Using a similar idea of cancellation from a locally maximal index, the following Proposition gives a simple criterion for a tensor network in $\bm{C}$ to vanish:

\begin{proposition}[Vanishing of $\bm{C}$ tensor network from remote-to-external edge]
\label{si:prop:c_tensor_network_remote_to_external_edge_vanishing}
Consider a tensor network in $\bm{C}$ tensors with $m_{\mathrm{ext}}$ external indices and $m_{\mathrm{int}}$ internal indices. We identify $\bm{C}^{(d)}$ tensor boxes as vertices, internal legs as edges, external legs as dangling edges, and call \textnormal{external} a vertex with one or more dangling edges. Let $\left(\eta_1, \ldots, \eta_{m_{\mathrm{ext}}}\right) \in \mathcal{A}_q^{m_{\mathrm{ext}}}$ an external index assignment where each pair $\eta_j \in \mathcal{A}_q = \mathcal{T}_q \times \mathcal{T}_q$ has its elements bounded in absolute value by $(q + 1)$. Assume that for some edge $\left(\{\{u, v\}\}, r\right)$ (where the double braces denote multisets to account for the case of self-edges, and $r$ is the multiplicity index accounting for parallel edges) of the network, both $u$ and $v$ are at least $q$ edges away from any external vertex. Then, selected tensor entry $\left(\eta_1, \ldots, \eta_{m_{\mathrm{ext}}}\right)$ vanishes.
\begin{proof}
Similar to the proof of Proposition~\ref{si:prop:c_tensor_network_internal_indices_restriction}, the idea is to decompose the tensor entry as a sum over internal index assignments
\begin{align}
    \sum_{\bm{\alpha} \in \mathcal{A}_{q - 1}^{m_{\mathrm{int}}}}T\left(\bm{\alpha}\right),
\end{align}
where the restriction of the summation to $\mathcal{A}_{q - 1}$ follows from the same Proposition and external indices assuming values in $\mathcal{A}_q$. Then, for all internal index assignment $\bm{\alpha} \in \mathcal{A}_{q - 1}^{m_{\mathrm{int}}}$, we define a partner index $\varphi\left(\bm{\alpha}\right)$ such that $\varphi\left(\varphi\left(\bm{\alpha}\right)\right) = \bm{\alpha}$ and $T\left(\varphi\left(\bm{\alpha}\right)\right) = -T\left(\bm{\alpha}\right)$. Specifically, $\varphi\left(\bm{\alpha}\right)$ is defined by flipping (Definition~\ref{si:def:index_pair_flip_operation}) a locally maximal internal index (Definition~\ref{si:def:locally_maximal_index_c_tensor_network}) in $\bm{\alpha}$. To ensure this construction is well-defined, we need to prove existence of at least one locally maximal index, and set a convention to choose it. For the latter point, one may for instance define a canonical ordering of internal legs of the $\bm{C}$ tensor network (the ordering must be common to all internal index assignments $\bm{\alpha} \in \mathcal{A}_{q - 1}^{m_{\mathrm{int}}}$) and choose the smallest internal leg carrying a locally maximal index. It remains to prove existence of a locally maximal index.

By contradiction, assume no such index exists. For simplicity of exposition, also temporarily assume $q \geq 3$; the reasoning can be easily adapted to $q \in \{1, 2\}$. Among all instances $e$ of edge $\{\{u, v\}\}$, with index assignments denoted $\alpha_e := \left(\iota_e, \iota'_e\right)$, choose an instance $e_0 := \left(\{\{u, v\}\}, r_0\right)$ maximizing $\max\left\{\left|\iota_e\right|, \left|\iota'_e\right|\right\}$. Since $e_0$ cannot be locally maximal, one of $u$ or $v$ must have an edge $e_1 = \left(\{\{v_1, v_2\}\}, r_1\right)$ with assigned index value $\alpha_{e_1} = \left(\iota_{e_1}, \iota'_{e_1}\right)$ satisfying $\max\left\{\left|\iota_{e_1}\right|, \left|\iota'_{e_1}\right|\right\} > \max\left\{\left|\iota_{e_0}\right|, \left|\iota'_{e_0}\right|\right\}$. Choose $v_1 \in \{u, v\}$ and $e_1 = \left(\{\{v_1, v_2\}\}, r_1\right)$ maximizing $\max\left\{\left|\iota_{e_1}\right|, \left|\iota'_{e_1}\right|\right\}$ among all edge choices satisfying the inequality. By the distance-to-external assumption, vertex $v_2$ is at least $(q - 1)$ steps away from any external vertex, hence non-external. Since $e_1$ cannot be locally maximal, there exists an edge $e_2$ incident to $v_1$ or $v_2$ satisfying $\max\left\{\left|\iota_{e_2}\right|, \left|\iota'_{e_2}\right|\right\} > \max\left\{\left|\iota_{e_1}\right|, \left|\iota'_{e_1}\right|\right\}$, and among all feasible choices, we choose $e_2$ maximizing the left-hand side. The case of $e_2$ incident to $v_1$ is excluded, as it would contradict optimality of $e_1$ among edges $e$ incident to $v_1$ for value function $\max\left\{\left|\iota_e\right|, \left|\iota'_e\right|\right\}$. Hence, there exists an edge $e_2 = \left(\{\{v_2, v_3\}\}, r_2\right)$ incident to $v_2$, satisfying $\max\left\{\left|\iota_{e_2}\right|, \left|\iota'_{e_2}\right|\right\} > \max\left\{\left|\iota_{e_1}\right|, \left|\iota'_{e_1}\right|\right\}$, and maximizing $\max\left\{\left|\iota_e\right|, \left|\iota'_e\right|\right\}$ among edges $e$ incident to $v_2$. By the distance-to-external assumption, $v_3$ is at least $(q - 2)$ steps away from an external vertex, hence non-external. Continuing in this way, for all $m = 1, \ldots, q$, we construct an edge $e_m = \left(\{\{v_m, v_{m + 1}\}\}, r_m\right)$ incident to $v_m$ satisfying $\max\left\{\left|\iota_{e_m}\right|, \left|\iota'_{e_m}\right|\right\} > \max\left\{\left|\iota_{e_{m - 1}}\right|, \left|\iota'_{e_{m - 1}}\right|\right\}$, and maximizing $\max\left\{\left|\iota_e\right|, \left|\iota'_e\right|\right\}$ among edges $e$ incident to $v_m$. Besides, $v_m$ is $q - m + 1$ steps away from an external vertex, hence not external, ensuring all edge choices are internal legs. To capture special case $m = 1$, we denoted by $v_0$ the endpoint of $\left(\{\{u, v\}\}, r_0\right)$ other than $v_1$ (note it may equal $v_1$ if the edge is a self-edge). However, since all internal leg values $\iota_e, \iota'_e \in \mathcal{T}_{q - 1}$ assume absolute values in $\{1, \ldots, q\}$, an increasing sequence of length $(q + 1)$:
\begin{align}
    \max\left\{\left|\iota_{e_0}\right|, \left|\iota'_{e_0}\right|\right\} < \max\left\{\left|\iota_{e_1}\right|, \left|\iota'_{e_1}\right|\right\} < \ldots < \max\left\{\left|\iota_{e_{q - 1}}\right|, \left|\iota'_{e_{q - 1}}\right|\right\} < \max\left\{\left|\iota_{e_q}\right|, \left|\iota'_{e_q}\right|\right\}
\end{align}
is impossible, and we arrive at a contradiction. Hence, there must exist a locally maximal index. This ensures construction of partner index $\varphi\left(\bm{\alpha}\right)$ is well-defined, and concludes the proof.
\end{proof}
\end{proposition}

Fig.~\ref{si:fig:c_tensor_network_remote_to_external_edge_vanishing} illustrates the vanishing criterion of Proposition~\ref{si:prop:c_tensor_network_remote_to_external_edge_vanishing}. We now derive simpler corollaries of the vanishing criterion of Proposition~\ref{si:prop:c_tensor_network_remote_to_external_edge_vanishing}, applying to special tensor network shapes.
\begin{figure}[!htbp]
    \centering
    \subfloat[{A vanishing tensor entry, with index values $\eta_1, \eta_2, \eta_3 \in \mathcal{A}_q = A_2$.}]{
\begin{minipage}[t]{0.52\textwidth}
        \centering
        \includegraphics[width=\linewidth]{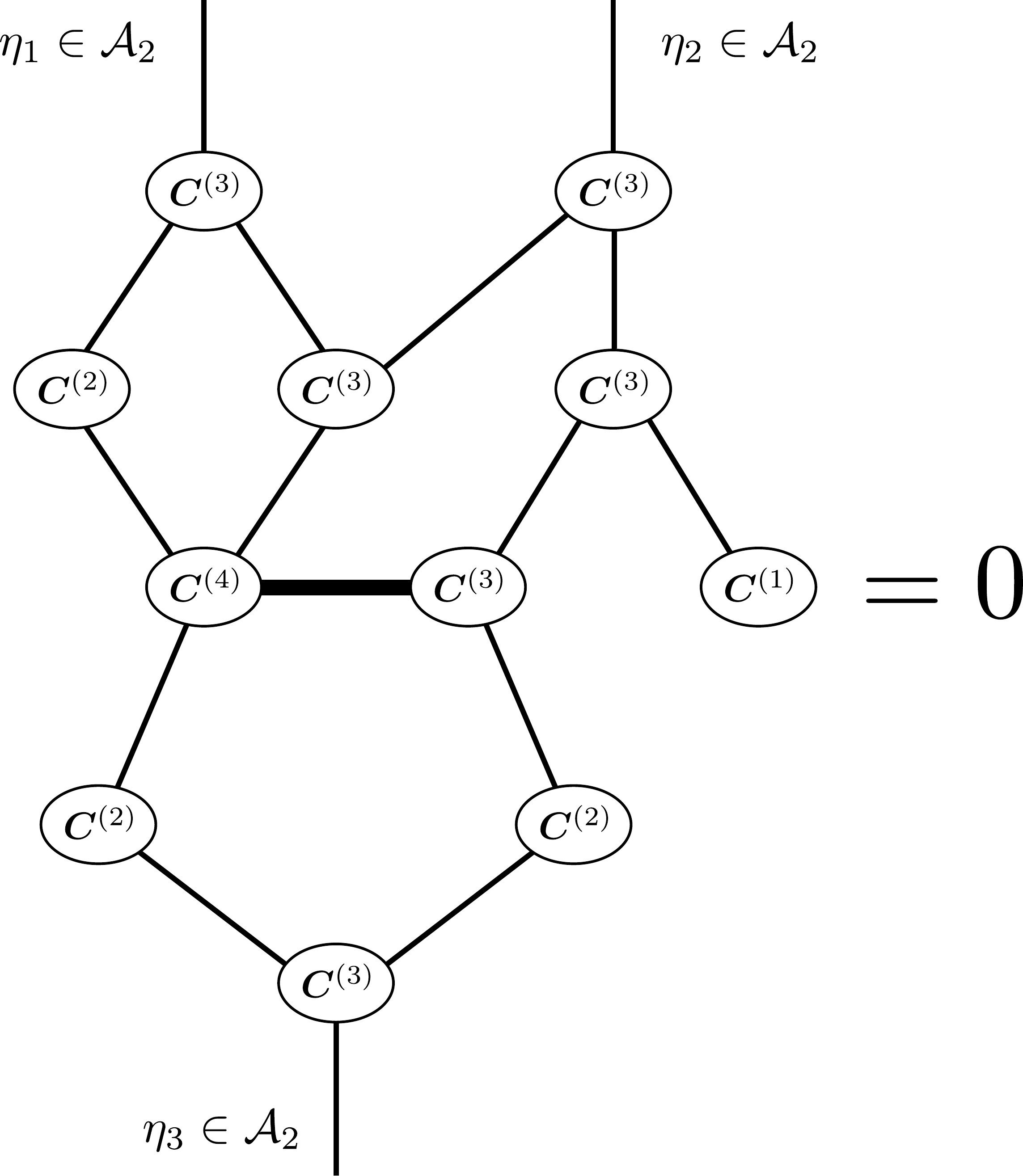}
        
    \end{minipage}}
    \hspace*{0.04\linewidth}
    \subfloat[{Multigraph associated to the tensor network. Highlighted edge $\{\{u, v\}\}$ is at a distance $q = 2$ from any external edge $e_1, e_2, e_3$.}]{
\begin{minipage}[t]{0.42\textwidth}
        \centering
        \includegraphics[width=0.8\linewidth]{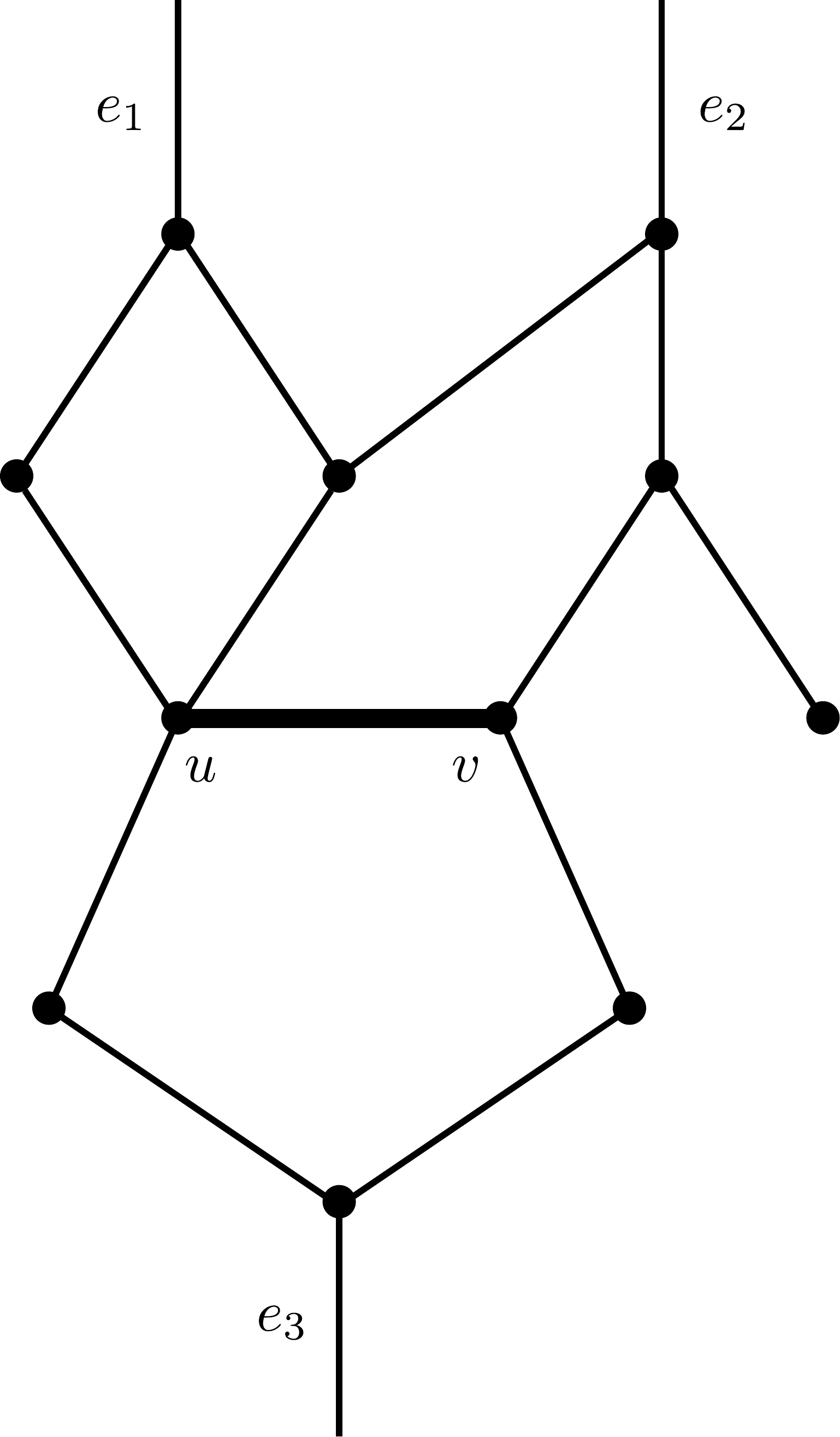}
        
    \end{minipage}}
    \caption{Vanishing of $\bm{C}$ tensor networks with a remote-to-external edge (Proposition~\ref{si:prop:c_tensor_network_remote_to_external_edge_vanishing}), given external index values. The Proposition with $q = 2$ applies to the this example.}
    \label{si:fig:c_tensor_network_remote_to_external_edge_vanishing}
\end{figure}
First, the Proposition implies vanishing of $\bm{C}$ tensor networks without external edges (``bubbles"). Indeed, in such a tensor network, for all $q \geq $1, every is at a distance at least $q$ from the empty set of external vertices:

\begin{corollary}[Vanishing of $\bm{C}$ tensor bubbles]
\label{si:cor:c_tensor_network_bubble_vanishing}
$\bm{C}$ tensor networks with no external edges (``bubbles") vanish.
\end{corollary}

As another important consequence, we obtain nilpotence of the correlations tensor $\bm{C}^{(2)}$, then of its connected version.

\begin{corollary}[Nilpotence of $\bm{C}^{(2)}$]
\label{si:cor:c2_nilpotence}
At level $p$, the correlations tensor of order $2$, regarded as a matrix $\bm{C}^{(2)} \in \mathbb{C}^{\mathcal{A}_p \times \mathcal{A}_p}$, is nilpotent of order $2p + 2$:
\begin{align}
    \left(\bm{C}^{(2)}\right)^{2p + 2} & = \bm{0}_{\mathcal{A}_p \times \mathcal{A}_p}.\label{si:eq:c2_nilpotence}
\end{align}
Besides, for all $q \in [p]$, block $\left(\mathcal{A}_q, \mathcal{A}_q\right)$ vanishes from power $(2q + 2)$:
\begin{align}
    \left[\left(\bm{C}^{(2)}\right)^{2q + 2}\right]_{\mathcal{A}_q,\,\mathcal{A}_q} & = \bm{0}_{\mathcal{A}_q \times \mathcal{A}_q}.\label{si:eq:c2_nilpotence_generalized}
\end{align}
\begin{proof}
We prove the latter, more general, statement (the former being special case $q = p$). Fix $\alpha_0, \alpha_{2q + 2} \in \mathcal{A}_q$ indices of the matrix power, and expand the matrix power as an index summation:
\begin{align}
    \left[\left(\bm{C}^{(2)}\right)^{2q + 2}\right]_{\alpha_0,\,\alpha_{2q + 2}} & = \sum_{\alpha_1,\,\ldots,\,\alpha_{2q + 1} \in \mathcal{A}_p}\prod_{1 \leq r \leq 2q + 2}C^{(2)}_{\alpha_{r - 1},\,\alpha_r}.
\end{align}
The above defines a $\bm{C}$ tensor network, with associated multigraph (by the construction in statement of Proposition~\ref{si:prop:c_tensor_network_remote_to_external_edge_vanishing}) a length $(2q + 2)$ line graph, with initial and final vertices external. Indexing vertices by $\{1, \ldots, 2q  + 2\}$, edge $\{q + 1, q + 2\}$ has its vertices $q$ steps away from external vertices. The desired vanishing then follows from Propositition~\ref{si:prop:c_tensor_network_remote_to_external_edge_vanishing}.
\end{proof}
\end{corollary}

\begin{figure}[!htbp]
    \centering
    \includegraphics[width=\linewidth]{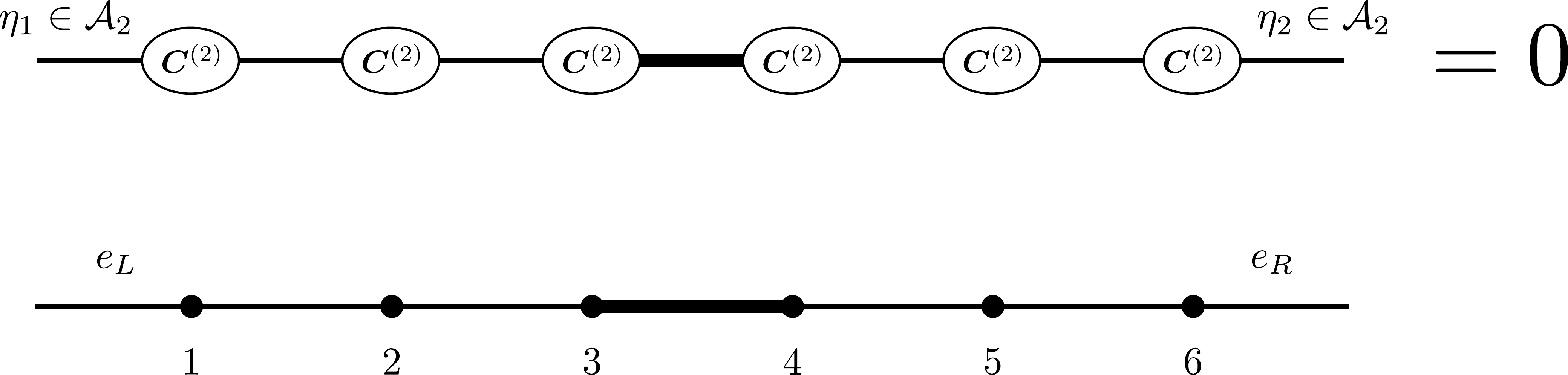}
    \caption{Applying the remote-from-external edge criterion (Proposition~\ref{si:prop:c_tensor_network_remote_to_external_edge_vanishing}) to prove nilpotence of $\bm{C}^{(2)}$ (Corollary~\ref{si:cor:c2_nilpotence}, Eq.~\ref{si:eq:c2_nilpotence_generalized}). In the illustration, $q = 2$ and highlighted edge $\{3, 4\}$ is at a distance $q = 2$ from any external edge $e_L, e_R$, implying vanishing.}
    \label{si:fig:c2_nilpotence}
\end{figure}

\begin{remark}[Restriction of power of $\bm{C}^{(2)}$ v.s. power of restriction of $\bm{C}^{(2)}$]
The more general statement Eq.~\ref{si:eq:c2_nilpotence_generalized} from Corollary~\ref{si:cor:c2_nilpotence} is formulated in terms of restriction of $(2q + 2)$-th power of $\bm{C}^{(2)}$. By the index range restriction result Proposition~\ref{si:prop:c_tensor_network_internal_indices_restriction}, for any external indices $\alpha_0, \alpha_{2q + 2} \in \mathcal{A}_{q - 1}$,
\begin{align}
    \left[\left(\bm{C}^{(2)}\right)^{2q + 2}\right]_{\alpha_0,\,\alpha_{2q + 2}} & = \sum_{\alpha_1,\,\ldots,\,\alpha_{2q + 1} \in \mathcal{A}_p}\prod_{1 \leq r \leq 2q + 1}C^{(2)}_{\alpha_{r - 1},\,\alpha_r}\nonumber\\
    & = \sum_{\alpha_1,\,\ldots,\,\alpha_{2q + 1} \in \mathcal{A}_q}\prod_{1 \leq r \leq 2q + 1}C^{(2)}_{\alpha_{r - 1},\,\alpha_r}\nonumber\\
    & = \left[\left(\bm{C}^{(2)}_{\mathcal{A}_q,\,\mathcal{A}_q}\right)^{2q + 2}\right]_{\alpha_0,\,\alpha_{2q + 2}}.
\end{align}
Namely, the $\mathcal{A}_q \times \mathcal{A}_q$ restriction of power $(2q + 2)$ (in fact, of any power) is the power of the restriction. From this observation, more general statement Eq.~\ref{si:eq:c2_nilpotence_generalized} can be recovered from specific statement Eq.~\ref{si:eq:c2_nilpotence} by letting $q \longleftarrow p$.
\end{remark}

Combining vanishing of bubbles (Corollary~\ref{si:cor:c_tensor_network_bubble_vanishing}) and nilpotence of $\bm{C}^{(2)}$ (Corollary~\ref{si:cor:c2_nilpotence}) then yields nilpotence of of the connected correlations tensor of order $2$:

\begin{corollary}[Nilpotence of $\bm{C}^{(2,\,\mathrm{conn})}$]
\label{si:cor:c2_conn_nilpotence}
At level $p$, the connected correlations tensor of order $2$, regarded as a matrix $\bm{C}^{(2,\,\mathrm{conn})} \in \mathbb{C}^{\mathcal{A}_p \times \mathcal{A}_p}$, ils nilpotent of order $(2p + 2)$:
\begin{align}
    \left(\bm{C}^{(2,\,\mathrm{conn})}\right)^{2p + 2} & = \bm{0}_{\mathcal{A}_p \times \mathcal{A}_p}.
\end{align}
Besides, for all $q \in [p]$, block $\left(\mathcal{A}_q, \mathcal{A}_q\right)$ vanishes from power $(2q + 2)$:
\begin{align}
    \left[\left(\bm{C}^{(2,\,\mathrm{conn})}\right)^{2q + 2}\right]_{\mathcal{A}_q,\,\mathcal{A}_q} & = \bm{0}_{\mathcal{A}_q \times \mathcal{A}_q}.
\end{align}
\begin{proof}
Recalling formula for the connected correlations tensor, rewritten in matrix form:
\begin{align}
    \bm{C}^{(2,\,\mathrm{conn})} & = \bm{C}^{(2)} - \bm{C}^{(1)}\bm{C}^{(1)T},
\end{align}
We expand the $\bm{C}^{(2,\,\mathrm{conn})}$ power by iterating over the number $m$ or retained rank-$1$ terms and product indices $k_1, \ldots, k_m$ of these terms:
\begin{align}
    \left(\bm{C}^{(2,\,\mathrm{conn})}\right)^{2q + 2} & = \left(\bm{C}^{(2)}\right)^{2q + 2} + \sum_{1 \leq m \leq 2q + 2}(-1)^m\sum_{1 \leq k_1 < \ldots < k_m \leq 2q + 2}\left(\overrightarrow{\prod_{r = 1}^m}\left(\bm{C}^{(2)}\right)^{k_r - k_{r - 1}}\bm{C}^{(1)}\bm{C}^{(1)T}\right)\left(\bm{C}^{(2)}\right)^{2q + 2 - k_m}\nonumber\\
    & = \left(\bm{C}^{(2)}\right)^{2q + 2} + \sum_{1 \leq m \leq 2q + 2}(-1)^m\sum_{1 \leq k_1 < \ldots < k_m \leq 2q + 2}\left(\overrightarrow{\prod_{r = 1}^m}\left(\bm{C}^{(2)}\right)^{k_r - k_{r - 1}}\bm{C}^{(1)}\bm{C}^{(1)T}\right)\left(\bm{C}^{(2)}\right)^{2q + 2 - k_m}\nonumber\\
    & = \left(\bm{C}^{(2)}\right)^{2q + 2} + \sum_{1 \leq m \leq 2q + 2}(-1)^m\sum_{1 \leq k_1 < \ldots < k_m \leq 2q + 2}\left(\bm{C}^{(2)}\right)^{k_1 - 1}\bm{C}^{(1)}\left(\prod_{r = 2}^m\bm{C}^{(1)T}\left(\bm{C}^{(2)}\right)^{k_r - k_{r - 1}}\bm{C}^{(1)}\right)\nonumber\\
    & \hspace*{225px} \bm{C}^{(1)T}\left(\bm{C}^{(2)}\right)^{2q + 2 - k_m}
\end{align}
where we let $k_0 := 1$ to simplify formulae. Since for all $k \geq 0$, $\bm{C}^{(1)T}\left(\bm{C}^{(2)}\right)^k\bm{C}^{(1)}$ is a scalar represented by a bubble $\bm{C}$ tensor network, it vanishes, and hence only the $m = 1$ term in the above sum survives, yielding:
\begin{align}
    \left(\bm{C}^{(2,\,\mathrm{conn})}\right)^{2q + 2} & = \left(\bm{C}^{(2)}\right)^{2q + 2} - \sum_{1 \leq k \leq 2q + 2}\left(\bm{C}^{(2)}\right)^{k - 1}\bm{C}^{(1)}\bm{C}^{(1)T}\left(\bm{C}^{(2)}\right)^{2q + 2 - k}.
\end{align}
Vanishing of the first term evaluated on block $\mathcal{A}_q \times \mathcal{A}_q$ follows from nilpotence of $\bm{C}^{(2)}$ (Corollary~\ref{si:cor:c2_nilpotence}). For the second term, since for $1 \leq k \leq 2q + 2$, either $k - 1 \geq q + 1$ or $2q + 2 - k \geq q + 1$, it is sufficient to show that $\left[\left(\bm{C}^{(2)}\right)^l\bm{C}^{(1)}\right]_{\mathcal{A}_q} = \bm{0}_{\mathcal{A}_q}$ for $l \geq q + 1$. Now, vector $\left(\bm{C}^{(2)}\right)^l\bm{C}^{(1)}$ is a $\bm{C}$ tensor network whose associated graph (according to the construction from Proposition~\ref{si:prop:c_tensor_network_remote_to_external_edge_vanishing}) is a line graph with $l + 1$ vertices: vertices $1, \ldots, l$ associated to tensors $\bm{C}^{(2)}$, and vertex $l + 1$ associated to $\bm{C}^{(1)}$, with vertex $1$ external. Edge $\{l, l + 1\}$ stands is exactly $l - 1 \geq q$ steps away from unique external vertex $1$, and $\left[\left(\bm{C}^{(2)}\right)^l\bm{C}^{(1)}\right]_{\mathcal{A}_q} = \bm{0}_{\mathcal{A}_q}$ follows from Proposition~\ref{si:prop:c_tensor_network_remote_to_external_edge_vanishing}.
\end{proof}
\end{corollary}

By nilpotence of $\bm{C}^{(2,\,\mathrm{conn})}$ established in Corollary~\ref{si:cor:c2_conn_nilpotence}, any power of pseudo-covariance $\bm{\Sigma}$ can be expanded as a finite power series, and its determinant must be $1$. We collect these facts in the following Proposition:

\begin{proposition}[Powers and determinant of pseudo-covariance $\bm{\Sigma}$]
\label{si:prop:pseudo_covriance_powers_and_determinant}
For any real $a \in \mathbb{R}$, the $a$-th power of $\bm{\Sigma}$ is well-defined and can be expressed as finite power series:
\begin{align}
    \bm{\Sigma}^a & = \sum_{0 \leq k \leq 2p + 1}(-1)^k\binom{-a}{k}\left(\bm{C}^{(2,\,\mathrm{conn})}\right)^k,
\end{align}
with
\begin{align}
    \binom{a}{k} & := \frac{a(a - 1) \ldots (a - k + 2)(a - k + 1)}{k!}.
\end{align}
For all $a, b \in \mathbb{R}$,
\begin{align}
    \bm{\Sigma}^a\bm{\Sigma}^b & = \bm{\Sigma}^{a + b}.
\end{align}
In particular, the covariance itself can be expressed as terminating Neumann series:
\begin{align}
    \bm{\Sigma} & = \sum_{0 \leq k \leq 2p + 1}\left(\bm{C}^{(2,\,\mathrm{conn})}\right)^k.\label{si:eq:pseudo_covariance_neumann_series}
\end{align}
Finally, for all $a \in \mathbb{R}$
\begin{align}
    \mathrm{det}\left(\bm{\Sigma}^a\right) & = 1.
\end{align}
\begin{proof}
The terminating series expansion follows from the definition of the pseudo-covariance (Corollary~\ref{si:cor:complex_gaussian_integral_existence}):
\begin{align}
    \bm{\Sigma} & = \left(\bm{I}_{\mathcal{A}} - \bm{C}^{(2,\,\mathrm{conn})}\right)^{-1}
\end{align}
and the power series of power functions of complex variable $z$:
\begin{align}
    \left(1 - z\right)^{-a} & = \sum_{k \geq 0}(-1)^k\binom{-a}{k}z^k.
\end{align}
More specifically, identity 
\begin{align}
    \left(1 + z\right)^{-a}\left(1 + z\right)^{-b} & = \left(1 + z\right)^{-a - b}
\end{align}
for complex numbers $z$ translates into purely algebraic identities between series coefficients, expressed as equalities of finite sums:
\begin{align}
    \sum_{l = 0}^k(-1)^l\binom{-a}{l}(-1)^{l - k}\binom{-b}{l - k} & = (-1)^k\binom{-a - b}{k}, \qquad \forall k \geq 0.  
\end{align}
Replacing $z$ by nilpotent matrix $\bm{C}^{(2,\,\mathrm{conn})}$ (Corollary~\ref{si:cor:c2_conn_nilpotence}) in series, defining 
\begin{align}
    \bm{\Sigma}^a & := \left(\bm{I}_{\mathcal{A}} - \bm{C}^{(2,\,\mathrm{conn})}\right)^{-a}\\
    & := \sum_{k \geq 0}(-1)^k\binom{-a}{k}\left(\bm{C}^{(2,\,\mathrm{conn})}\right)^k\\
    & = \sum_{0 \leq k \leq 2p + 1}\left(\bm{C}^{(2,\,\mathrm{conn})}\right)^k
\end{align}
and using these algebraic identities recovers
\begin{align}
    \left(\bm{I}_{\mathcal{A}} - \bm{C}^{(2,\,\mathrm{conn})}\right)^{-a}\left(\bm{I}_{\mathcal{A}} - \bm{C}^{(2,\,\mathrm{conn})}\right)^{-b} & = \left(\bm{I}_{\mathcal{A}} - \bm{C}^{(2,\,\mathrm{conn})}\right)^{-a - b},
\end{align}
for matrix indeterminate $\bm{C}^{(2,\,\mathrm{conn})}$, i.e.,
\begin{align}
    \bm{\Sigma}^a\bm{\Sigma}^b & = \bm{\Sigma}^{a + b}.
\end{align}
For $a = 1$, the above series expansion simplifies to the Neumann series for the inverse:
\begin{align}
    \bm{\Sigma} & = \left(\bm{I}_{\mathcal{A}} - \bm{C}^{(2,\,\mathrm{conn})}\right)^{-1}\\
    & = \sum_{0 \leq k \leq 2p + 1}\left(\bm{C}^{(2,\,\mathrm{conn})}\right)^k.
\end{align}
For the determinant, we note that for all power $a \in \mathbb{R}$, by the series definition $\bm{\Sigma}^a$ is of the form $\bm{I}_{\mathcal{A}} + P\left(\bm{C}^{(2,\,\mathrm{conn})}\right)$, where $P$ is a polynomial without constant term. Since a polynomial without constant term, evaluated at a nilpotent matrix, is itself a nilpotent matrix (of order bounded by the nilpotence order of the original matrix), $\bm{\Sigma}^a = \bm{I} + \bm{N}$ for some nilpotent $\bm{N}$. Since a nilpotent matrix is similar to a stricly upper-triangular matrix, $\bm{\Sigma}^a = \bm{I} + \bm{N}$ is similar to an upper triangular matrix with all-one diagonal. Hence, $\mathrm{det}\left(\bm{\Sigma}^a\right) = 1$.
\end{proof}
\end{proposition}

The vanishing criterion from Proposition~\ref{si:prop:c_tensor_network_remote_to_external_edge_vanishing}, justifying in particular vanishing of bubbles (Corollary~\ref{si:cor:c_tensor_network_bubble_vanishing}) and nilpotence of $\bm{C}^{(2)}$ (Corollary~\ref{si:cor:c2_nilpotence}), applies to tensor networks in correlation tensors $\bm{C}^{(d)}$ rather than connected correlation tensors $\bm{C}^{(d,\,\mathrm{conn})}$. However, the evaluation procedure for asymptotic expansion of Gaussian measure moments (Corollary~\ref{si:cor:asymptotic_expansion_integral_moments_tensor_combinatorial_form}), hence ultimately of QAOA observables, involves tensor network in connected correlation tensors and pseudo-covariance $\bm{\Sigma}$. By definition (Definition~\ref{si:def:graduated_tensor_family_connected_components} and Eq.~\ref{si:eq:connected_correlation_tensor_definition}), connected correlation tensors can be expanded as a sum of tensor products of ordinary correlation tensors. Plugging this decomposition into a tensor network in $\bm{C}^{(d,\,\mathrm{conn})}$ recasts it as a (finite) linear combination of tensor networks in $\bm{C}^{(d)}$ and $\bm{\Sigma}$. Decomposing $\bm{\Sigma}$ as its Neumann series (Eq.~\ref{si:eq:pseudo_covariance_neumann_series}) ultimately reduces the network to a finite combination of network in ordinary correlation tensora. Examples of $\bm{C}^{(d)}$ tensor networks generated by these two reduction steps are given on Fig.~\ref{si:fig:c_conn_expansion}.

\begin{figure}[!htbp]
    \centering
    \captionsetup[subfloat]{skip=10pt}
    \subfloat[{Examples of tensor networks occurring in expansion of connected correlation tensors into correlation tensors, followed by expansion of pseudo-covariance into its Neumann series (Eq.~\ref{si:eq:pseudo_covariance_neumann_series}). The left-hand side display is the original network in connected correlation tensors $\bm{C}^{(d,\,\mathrm{conn})}$ and pseudo-covariance $\bm{\Sigma}$. The central display illustrates a linear contribution obtained by expanding connected correlation tensors $\bm{C}^{(4,\,\mathrm{conn})}$ and $\bm{C}^{(3,\,\mathrm{conn})}$ from Eq.~\ref{si:eq:connected_correlation_tensor_definition}, retaining partitions $\Pi = \left\{\{2\}, \{1, 3, 4\}\right\}$ and $\Pi = \left\{\{5, 6, 7\}\right\}$ respectively. The right-hand side display illustrates a linear contribution from retaining a single term in the Neumann expansion of each covariance $\bm{\Sigma}$; in this case, terms $\bm{C}^{(2)}$, $\bm{C}^{(2)}$, $\bm{C}^{(2)}$, and $-\bm{C}^{(2)}\bm{C}^{(1)}\bm{C}^{(1)T}\bm{C}^{(2)}$ were respectively retained.}]{
\begin{minipage}[t]{\linewidth}
        \includegraphics[width=\linewidth]{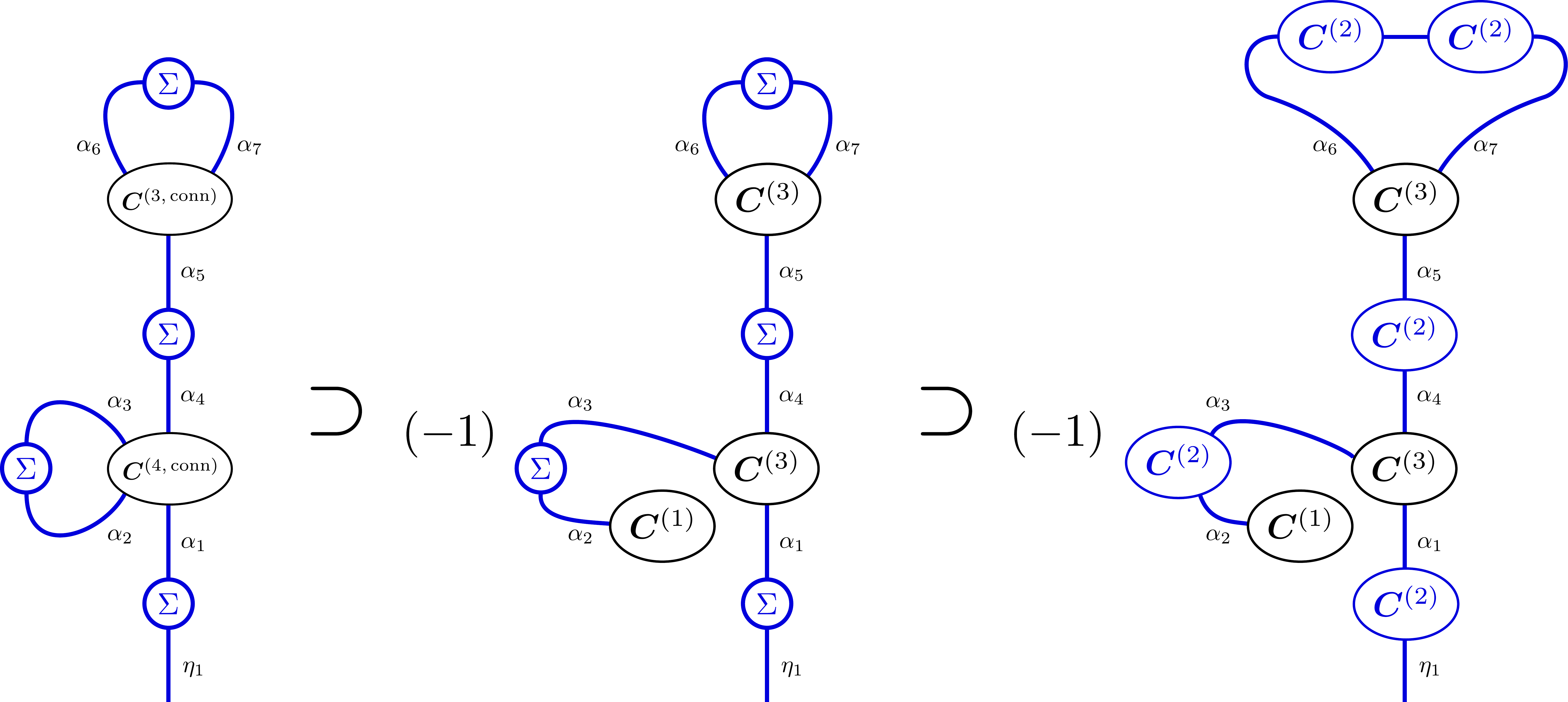}
        
    \end{minipage}}
    
    \vspace{10pt}
    
    \subfloat[{Expansion of pseudo-covariance $\bm{\Sigma}$ a linear combination of $\bm{C}^{(d)}$ tensor networks. The first expansion step is from the Neumann series of $\bm{\Sigma}$ (Eq.~\ref{si:eq:pseudo_covariance_neumann_series}), terminating at power $(2p + 1)$ for external indices in $\mathcal{A}_p$ (Corollary~\ref{si:cor:c2_conn_nilpotence}). The second expansion step is the decomposition used in the proof of Corollary~\ref{si:cor:c2_conn_nilpotence}, starting from $\bm{C}^{(2,\,\mathrm{conn})} = \bm{C}^{(2)} - \bm{C}^{(1)} \otimes \bm{C}^{(1)}$ and invoking vanishing of bubbles (Corollary~\ref{si:cor:c_tensor_network_bubble_vanishing}).}]{
\begin{minipage}[t]{\linewidth}
        \includegraphics[width=\linewidth]{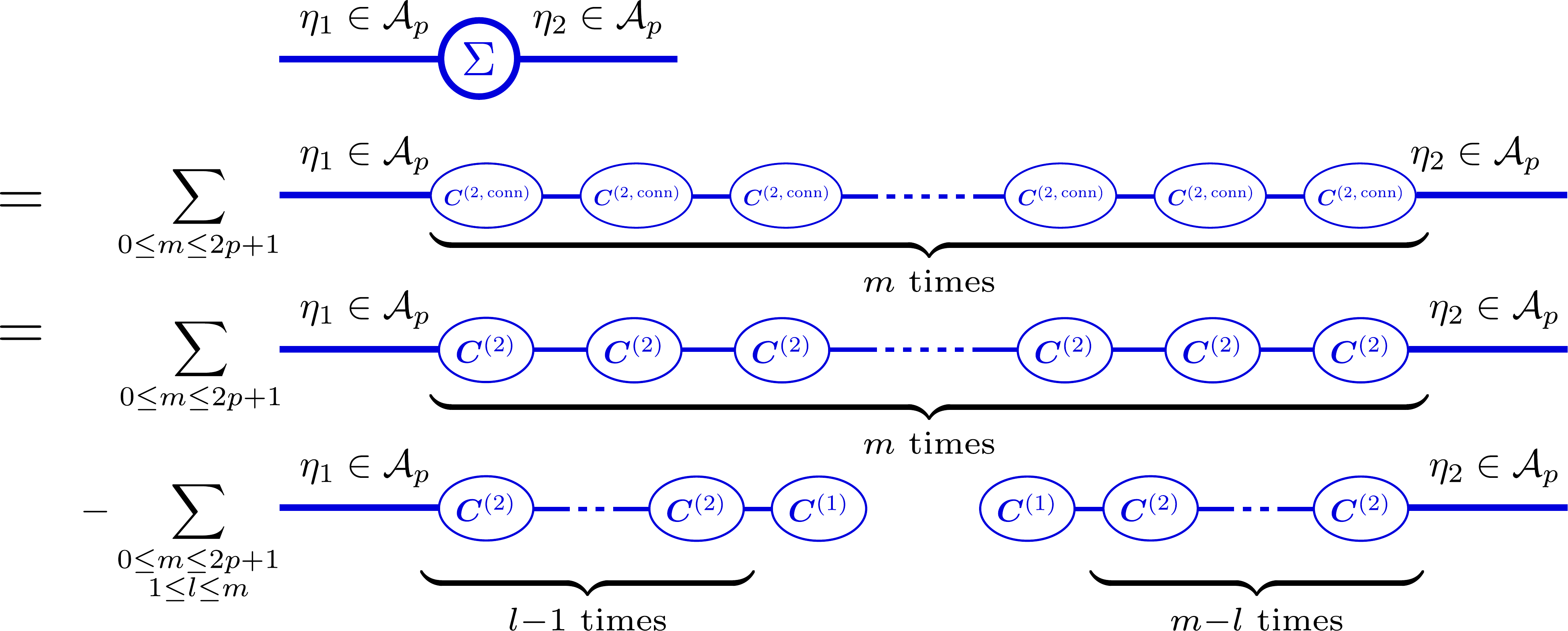}
        
    \end{minipage}}
    \caption{Expansion of tensor network in connected correlations $\bm{C}^{(d,\,\mathrm{conn})}$ and pseudo-covariance $\bm{\Sigma}$ as a linear combination of tensor networks of correlation tensors $\bm{C}^{(d)}$. Relation $\subset$ means the right-hand side term occurs in the linear combination expansion of the left-hand side term.}
    \label{si:fig:c_conn_expansion}
\end{figure}

\subsection{Computing matchings from multigraph enumeration}
\label{si:sec:multigraphs_enumeration}

In Section~\ref{si:sec:centered_overlap_moments_asymptotic_expansion}, we derived a procedure for asymptotic expansion of integral moments. By Corollary~\ref{si:cor:asymptotic_expansion_integral_moments_tensor_combinatorial_form}, the integral moments tensor of order $k$ can be expressed as a linear combination of tensors of the form
\begin{align}
    \bm{I}^{(k, \bm{m})} & = \left\langle \bm{\Sigma}^{(D + k)}, \bm{C}^{(\bm{m},\,\mathrm{conn})} \right\rangle \in \left(\mathbb{C}^{\mathcal{A}_p}\right)^{\otimes k},
\end{align}
for $\bm{m} = \left(m_d\right)_{d \geq 3}$ the vector of multiplicity of each connected tensor $\bm{C}^{(d,\,\mathrm{conn})}$ in
\begin{align}
    \bm{C}^{(\bm{m},\,\mathrm{conn})} & = \bigotimes_{d \geq 3}\bm{C}^{(d,\,\mathrm{conn})\otimes m_d}
\end{align}
with $D := \left|\bm{\overline{m}}\right| = \sum_{d \geq 3}dm_d$ the total degree of connected correlation tensors. The above tensor network can be computed by enumerating matchings of $[D + k]$, with each matching giving rise to a tensor network in connected correlation tensors. An example of such tensor network is given on Fig.~\ref{si:fig:matching_example}. There are $(D + k)!! = (D + k - 1)(D + k - 3) \ldots 3.1$ matchings (assuming $(D + k)$ even; otherwise, there is no matching and $\bm{I}^{(k, \bm{m})} = \bm{0}$), making the enumeration combinatorially costly. However, thanks to symmetries in the underlying multigraphs, a tensor network can be realized by several matchings. Fig.~\ref{si:fig:matching_example_isomorphic_and_nonisomorphic} illustrates a matching inducing a tensor network isomorphic to that of Fig.~\ref{si:fig:matching_example} and a matching generating a nonisomorphic tensor network.
\begin{figure}[!htbp]
    \centering
    \subfloat[{Matching inducing a tensor network isomorphic to Fig.~\ref{si:fig:matching_example}, obtained by crossing edges $\{(4, 1, 3), (4, 2, 3)\}$ and $\{(4, 1, 4), (4, 2, 4)\}$.}]{
\begin{minipage}[t]{0.47\linewidth}
        \includegraphics[width=\linewidth]{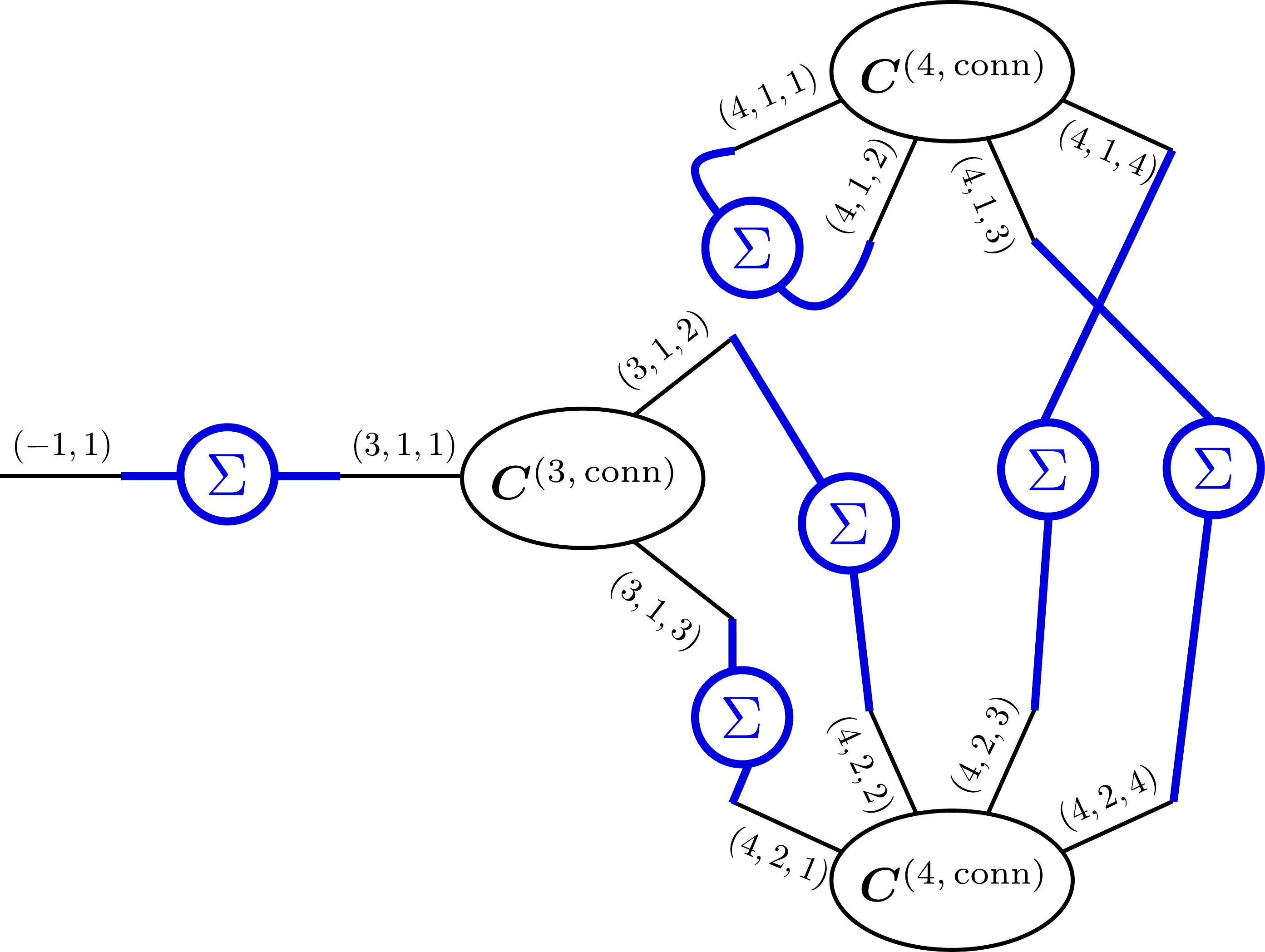}
        
    \end{minipage}}
    \hspace*{0.04\linewidth}
    \subfloat[{Matching inducing a nonisomorphic tensor network.}]{
\begin{minipage}[t]{0.47\linewidth}
        \includegraphics[width=\linewidth]{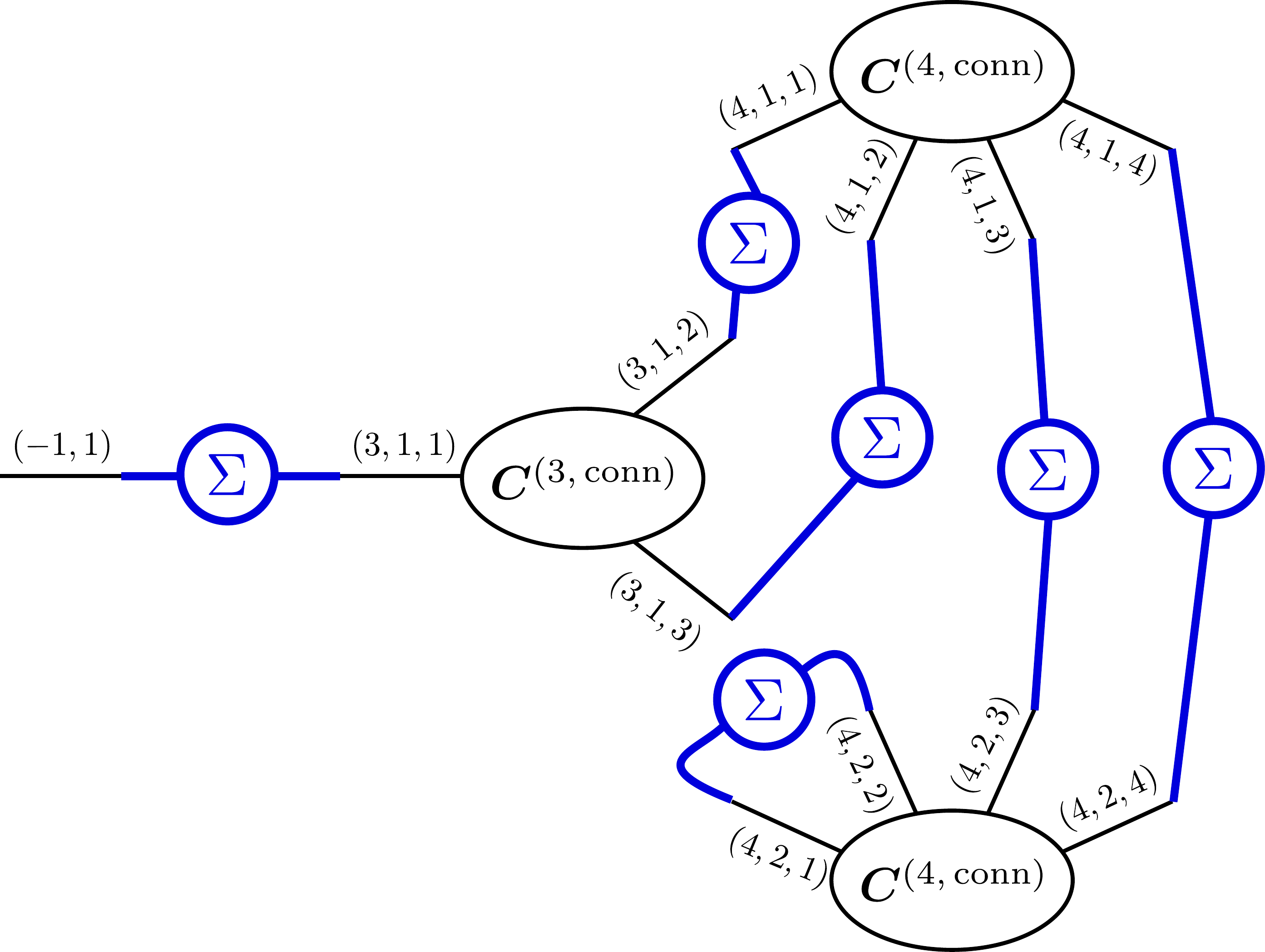}
        
    \end{minipage}}
    \caption{Alternative matchings for multiplicity contribution $\bm{m} = \left(m_3, m_4, m_5, m_6, \ldots\right) = (1, 2, 0, 0, \ldots)$ to order $1$ integral moments tensor $\bm{S}^{(1)}_n$.}
    \label{si:fig:matching_example_isomorphic_and_nonisomorphic}
\end{figure}
Next, observe that since connected correlation tensors are spanned by tensor products of correlation tensors (definition Eq.~\ref{si:eq:connected_correlation_tensor_definition}), and $\bm{\Sigma}$ can be expressed as a terminating Neumann series (Eq.~\ref{si:eq:pseudo_covariance_neumann_series}) of $\bm{C}^{(2,\,\mathrm{conn})}$ powers any tensor network in $\bm{C}^{(d,\,\mathrm{conn})}$ and $\bm{\Sigma}$ is a linear combination of tensor networks in $\bm{C}^{(d)}$. This allows us to apply vanishing criteria for such tensor networks derived in Section~\ref{si:sec:symmetries_correlation_tensors}. In particular, tensor network with bubbles vanish (Corollary~\ref{si:cor:c_tensor_network_bubble_vanishing}) at any QAOA level $p$. Matchings giving rise to such networks, as illustrated on Fig.~\ref{si:fig:matching_example_bubble} need not be enumerated.
\begin{figure}[!htbp]
    \centering
    \includegraphics[width=0.6\linewidth]{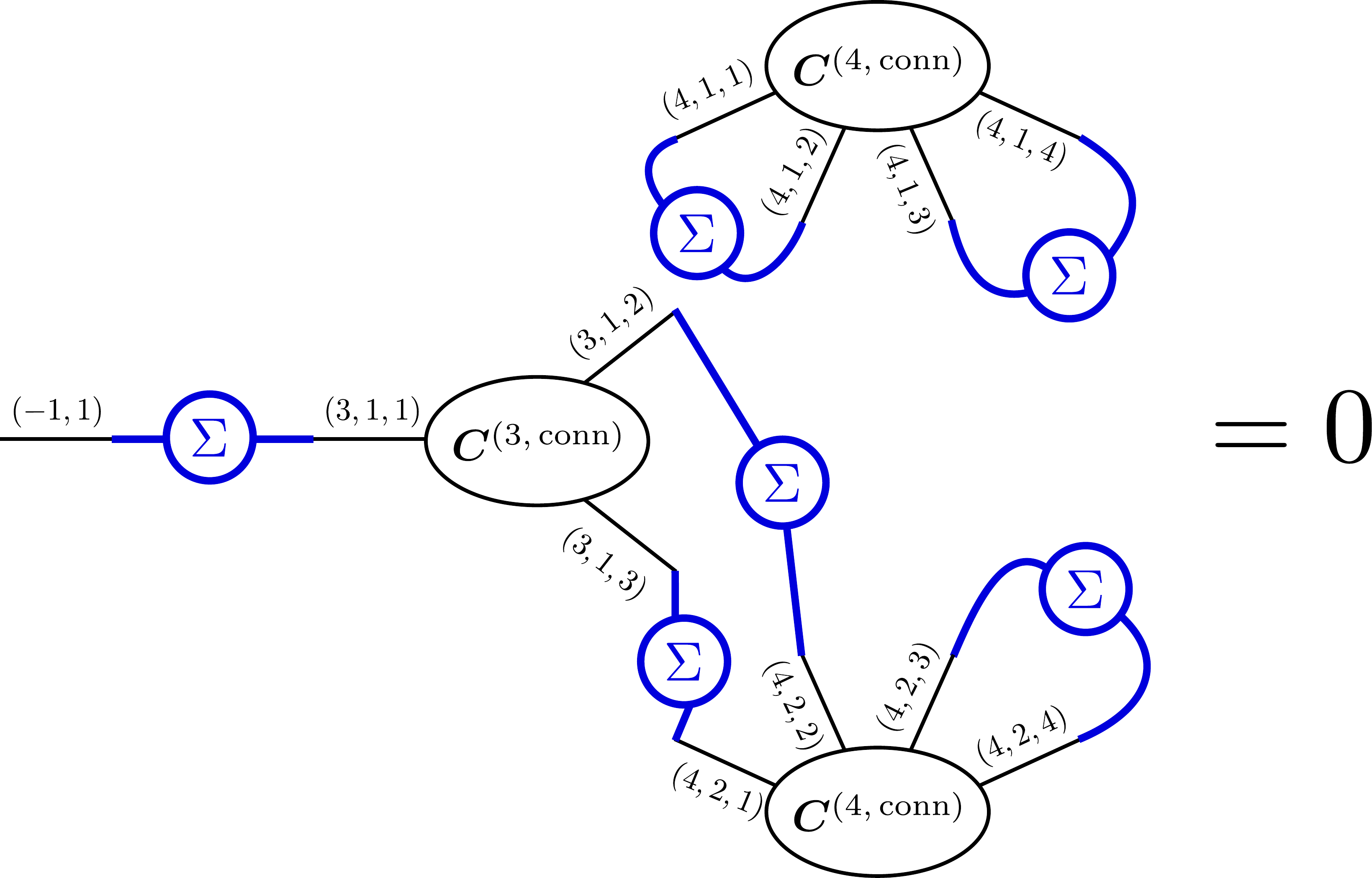}
    \caption{Other matching for multiplicity contribution $\bm{m} = \left(m_3, m_4, m_5, m_6, \ldots\right) = (1, 2, 0, 0, \ldots)$ to order $1$ integral moments tensor $\bm{S}^{(1)}_n$. The matching generates a bubble, implying vanishing of the tensor network at all QAOA level $p$ by Corollary~\ref{si:cor:c_tensor_network_bubble_vanishing}.}
    \label{si:fig:matching_example_bubble}
\end{figure}
Similarly, matchings giving rise to tensor networks with sufficiently remote external edges may in principle be omitted (Proposition~\ref{si:prop:c_tensor_network_remote_to_external_edge_vanishing}). Note that tensor networks discarded on these grounds depend on QAOA level $p$, unlike with the bubble criterion. In this study, we only discarded tensor networks including bubbles and did not enforce the level-dependent depth criterion.

The equivalence between many matchings due to tensor network symmetries, combined with the vanishing of certain tensor networks based on simple graph-theoretic criteria, suggests a more efficient approach than enumerating all matchings: enumerate admissible nonisomorphic tensor networks and count the number of matchings generating them. Recall explicit expression of $I^{(k, \bm{m})}$ in Eq.~\ref{si:eq:asymptotic_expansion_multiplicities_contribution_explicit}:
\begin{align}
    I^{(k, \bm{m})}_{\alpha_1, \ldots, \alpha_k} & = \sum_{\mathcal{M}\,\,\mathrm{matching}\,\,\mathrm{of}\,\,[k + D]}\hspace*{5px}\sum_{\alpha_{k + 1}, \ldots, \alpha_{k + D} \in \mathcal{A}_p}C^{(\bm{m},\,\mathrm{conn})}_{\alpha_{k + 1}, \ldots, \alpha_{k + D}}\prod_{\{u, v\} \in \mathcal{M}}\Sigma_{\alpha_u, \alpha_v},
\end{align}
where we used generalized dot product notation (Eq.~\ref{si:eq:generalized_dot_product}) to denote a matrix-vector product. Each inner sum of the above formula is defined by a matching $\mathcal{M}$ of indices $\{1, \ldots, k + D\}$ of $\bm{\Sigma}^{(D + k)}$. Indices $\{1, \ldots, k\}$ are external indices, while indices $\{k + 1, \ldots, k + D\}$ are contracted indices, common to $\bm{\Sigma}^{(D + k)}$ and $\bm{C}^{(\bm{m},\,\mathrm{conn})}$. It will be convenient to think of external indices as dangling legs, and of internal indices as attached to $\bm{C}^{(\bm{m},\,\mathrm{conn})}$; from this perspective, $\mathcal{M}$ may be regarded as a (not necessarily bipartite) matching between external indices $\{1, \ldots, k\}$ and connected correlation tensors indices $\{k + 1, \ldots, k + D\}$. For clarity, we relabel external indices as $(-1, 1), \ldots, (-k, 1)$ and for all correlation tensor degree $d$, we relabel $\left(d, \Delta_d, 1\right), \ldots, \left(d, \Delta_d, d\right)$ indices pertaining to copy $\Delta_d$ ($1 \leq \Delta_d \leq m_d$) of connected correlation tensor $\bm{C}^{(d,\,\mathrm{conn})}$. These labeled indices can be visually represented as half-edges attached to corresponding labeled vertices, as illustrated on Fig.~\ref{si:fig:labelled_vertices_with_half_edges}. 
\begin{figure}[!htbp]
    \centering
    \includegraphics[width=\linewidth]{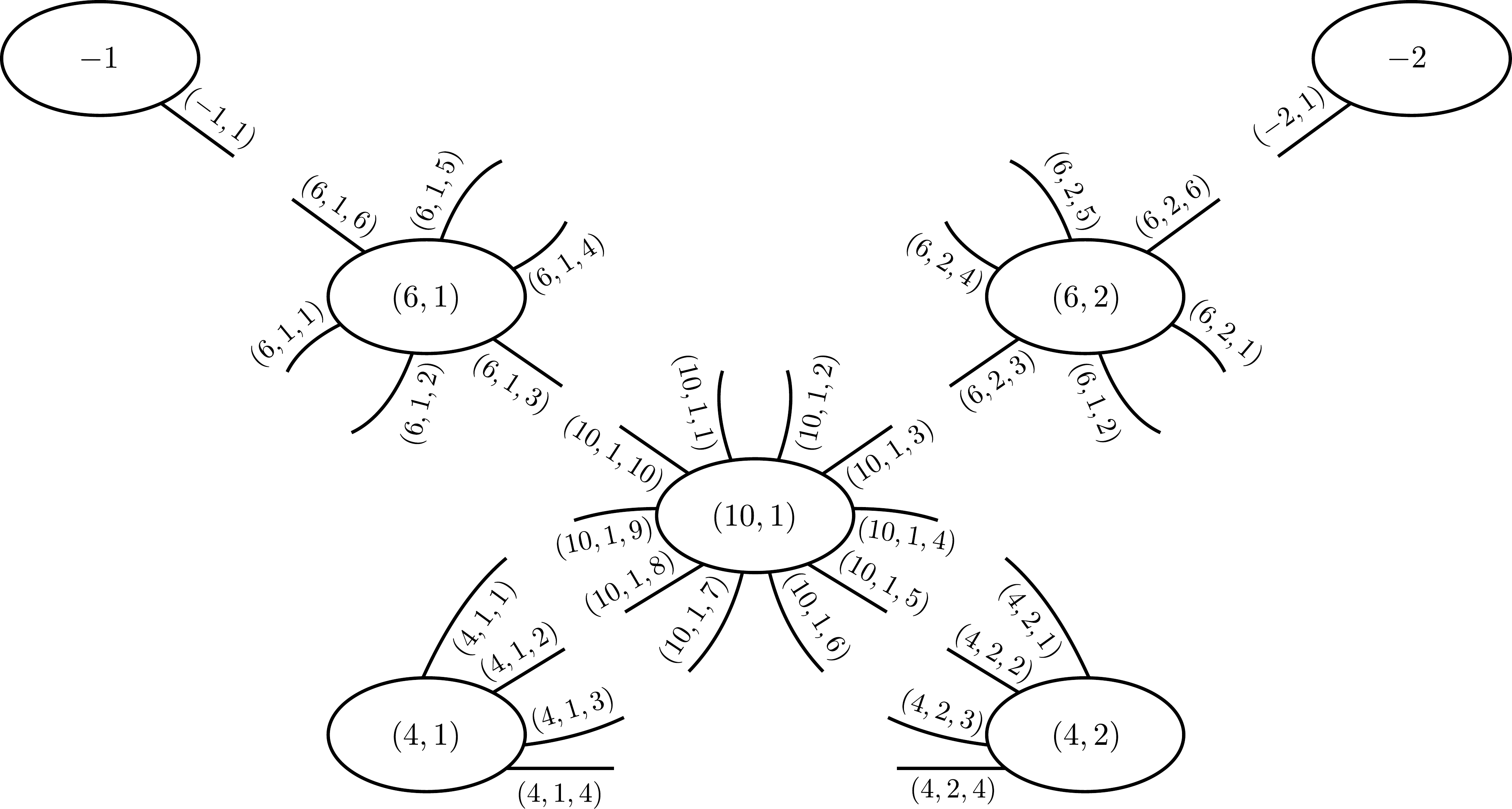}
    \caption{Labeled indices matched by matching tensors $\bm{\Sigma}^{(D)}$ for connected correlations tensor product $\bm{C}^{(\bm{m},\,\mathrm{conn})} = \bm{C}^{(4,\,\mathrm{conn})} \otimes \bm{C}^{(4,\,\mathrm{conn})} \otimes \bm{C}^{(6,\,\mathrm{conn})} \otimes \bm{C}^{(6,\,\mathrm{conn})} \otimes \bm{C}^{(10,\,\mathrm{conn})}$. Labeled indices pertaining to $\bm{C}^{(\bm{m},\,\mathrm{conn})}$ are represented as half-edges $\left(d, \Delta_d, 1\right), \ldots, \left(d, \Delta_d, d\right)$; to guide the eye, they are attached to their corresponding copy of $\bm{C}^{(d,\,\mathrm{conn})}$, represented by a labeled vertex $(d, \Delta_d)$. External indices of $\bm{\Sigma}^{(k + D)}$ are labeled $(-1, 1), \ldots, (-k, 1)$, and respectively attached to vertices labeled $-1, \ldots, -k$ to guide the eye.}
    \label{si:fig:labelled_vertices_with_half_edges}
\end{figure}

A matching between external indices and correlation tensor indices defines a multigraph with labeled vertices and labeled edges, as illustrated for a specific matching on Fig.~\ref{si:fig:labelled_vertices_default_matching}. This labeled matching then induces a tensor network with $k$ external indices, as illustrated on Fig.~\ref{si:fig:tensor_network}.
\begin{figure}[!htbp]
    \centering
    \includegraphics[width=0.9\linewidth]{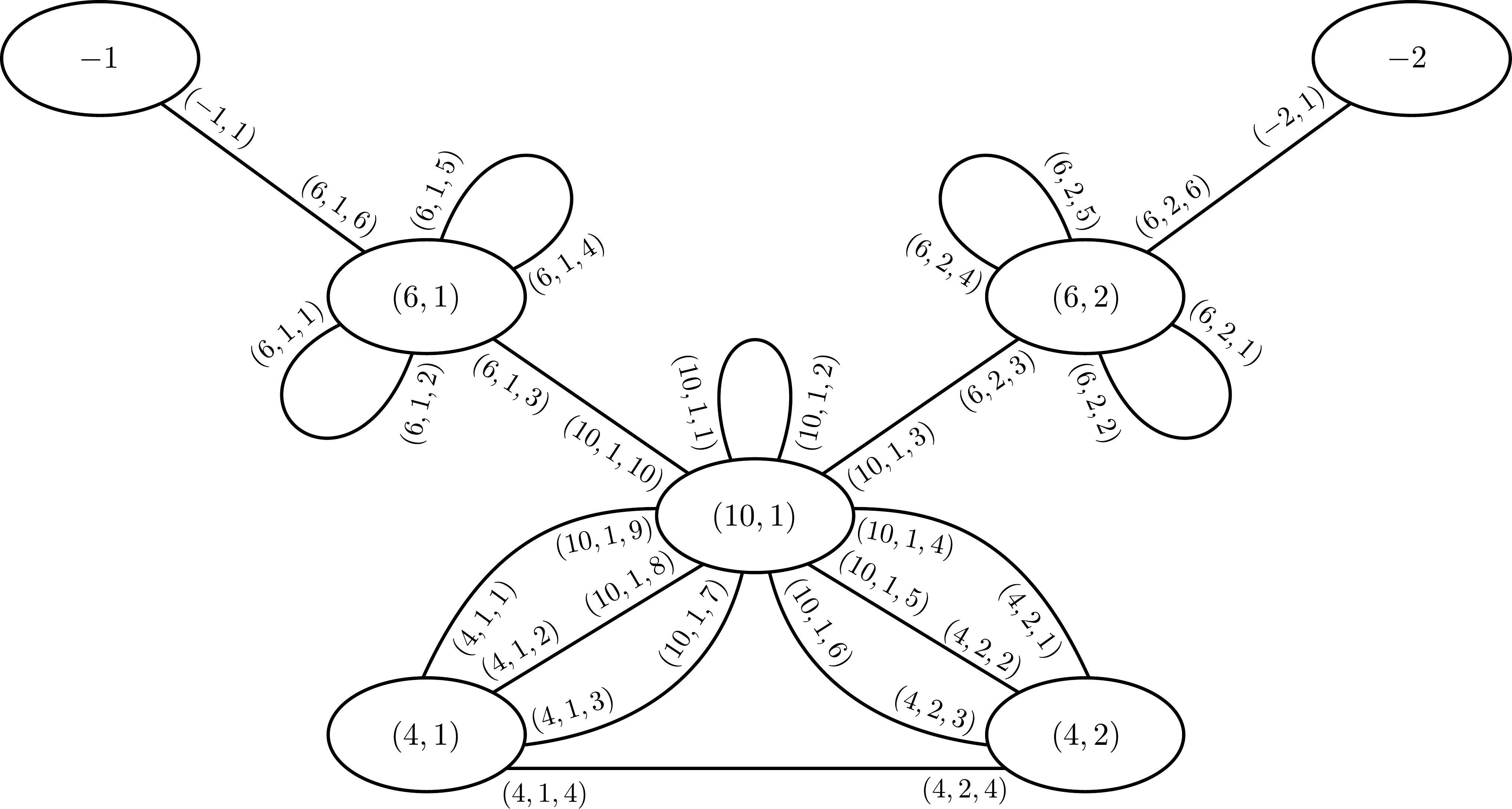}
    \caption{Example of matching $\mathcal{M} = \bigl\{\{(-1, 1), (6, 1, 6)\},\allowbreak \{(6, 1, 1), (6, 1, 2)\},\allowbreak \{(6, 1, 4), (6, 1, 5)\},\allowbreak \{(6, 1, 3), (10, 1, 10)\},\allowbreak \{(4, 1, 1), (10, 1, 9)\},\allowbreak \{(4, 1, 2), (10, 1, 8)\},\allowbreak \{(4, 1, 3), (10, 1, 7)\},\allowbreak \{(4, 1, 4), (4, 2, 4)\},\allowbreak \{(10, 1, 1), (10, 1, 2)\},\allowbreak \{(10, 1, 4), (4, 2, 1)\},\allowbreak \{(10, 1, 5), (4, 2, 2)\},\allowbreak \{(10, 1, 6, (4, 2, 3)\},\allowbreak \{(10, 1, 3), (6, 2, 3)\},\allowbreak \{(6, 2, 1), (6, 2, 2)\},\allowbreak \{(6, 2, 4), (6, 2, 5)\},\allowbreak \{(6, 2, 6), (-2, 1)\}\bigl\}$ between external indices and correlation tensors indices.}
    \label{si:fig:labelled_vertices_default_matching}
\end{figure}

\begin{figure}[!htbp]
    \centering
    \includegraphics[width=0.8\linewidth]{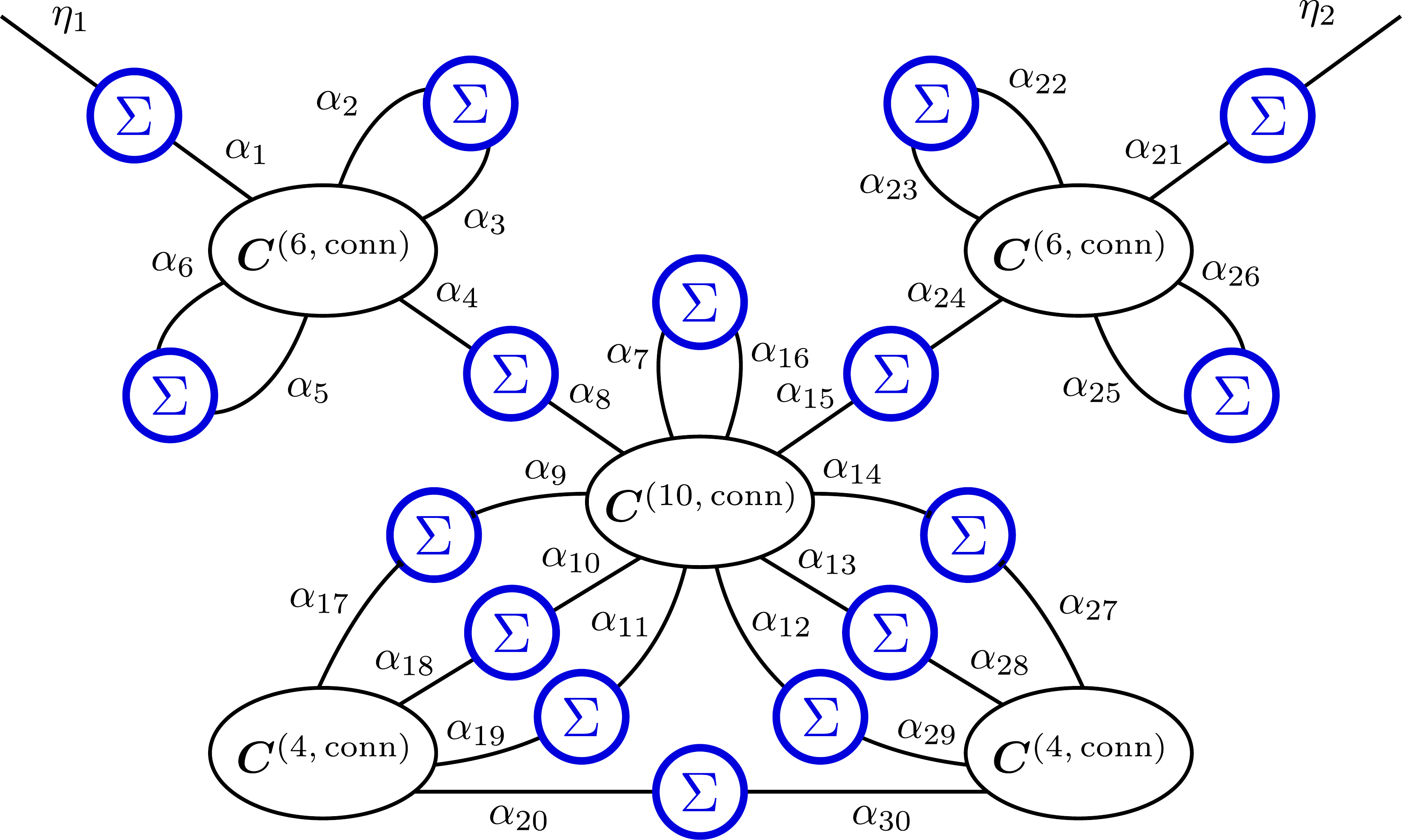}
    \caption{Tensor network induced by matching of Fig.~\ref{si:fig:labelled_vertices_default_matching}. External and internal index values are respectively denoted by $\eta_1, \eta_2 \in \mathcal{A}_p$ and $\alpha_1, \ldots, \alpha_{30} \in \mathcal{A}_p$.}
    \label{si:fig:tensor_network}
\end{figure}

Our final goal is to count the number of half-edge matchings (Fig.~\ref{si:fig:labelled_vertices_default_matching}) mapping to a given tensor network (Fig.~\ref{si:fig:tensor_network}). For that purpose, it will help to introduce two additional intermediate graph representations. Given a half-edge matching, we define the associated \textit{vertex-labeled weighted matching} by preserving vertex labels but merging parallel edges between all pair $\{u, v\}$ into a single edge annotated with the multiplicity $w(\{u, v\})$ of the parallel edge; similarly, for all vertex $u$, loops over $u$ are mapped to a single loop with the multiplicity of the loop. The vertex-labeled weighted matching associated to half-edge matching Fig.~\ref{si:fig:labelled_vertices_default_matching} is given on Fig.~\ref{si:fig:labelled_vertices_default_matching}.

\begin{figure}[!htbp]
    \centering
    \includegraphics[width=\linewidth]{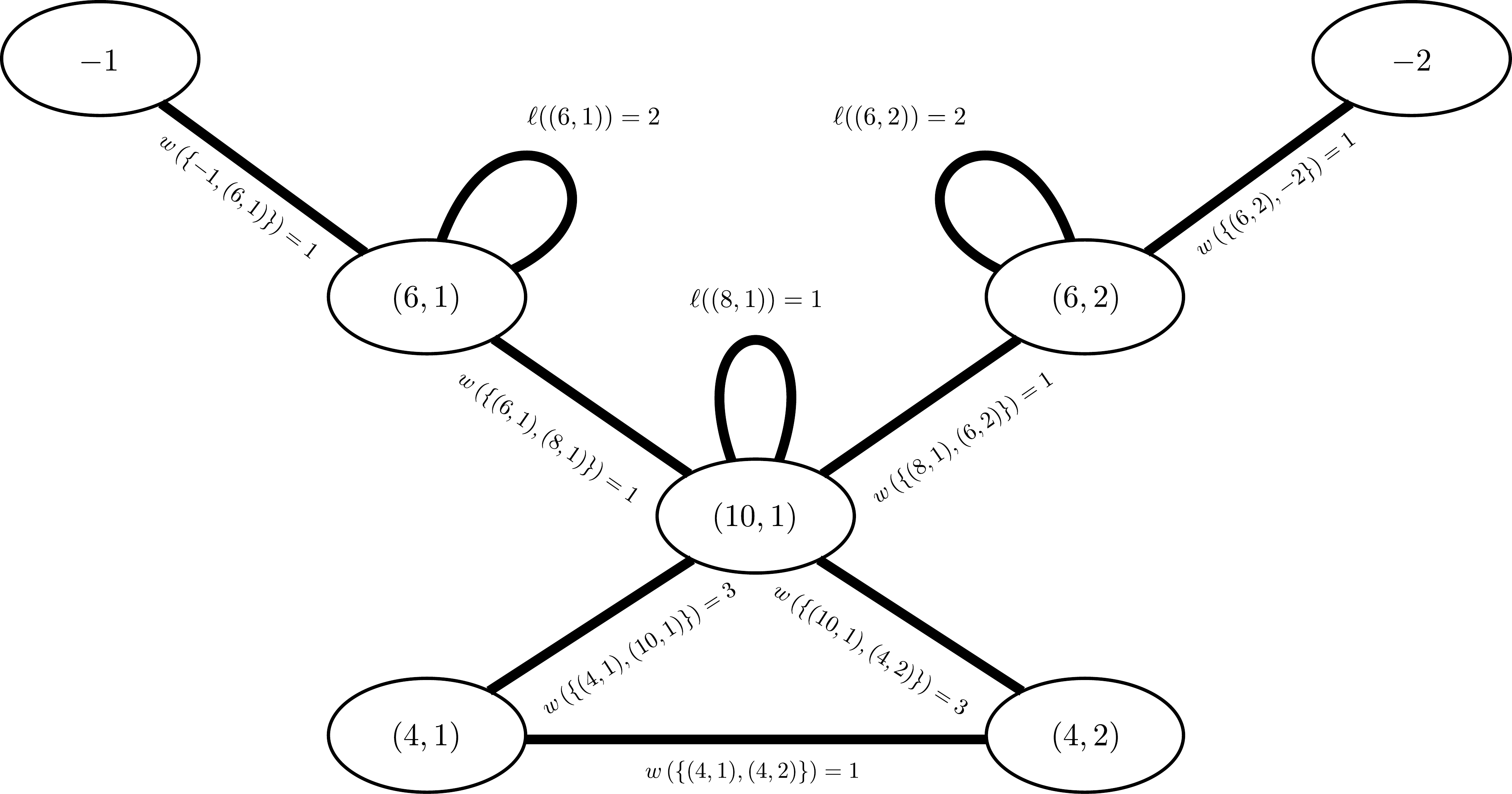}
    \caption{Vertex-labeled weighted matching associated to the half-edge matching on Fig.~\ref{si:fig:labelled_vertices_with_half_edges}.}
    \label{si:fig:labelled_vertices_weighted_matching}
\end{figure}

Finally, given a vertex-labeled weighted matching as represented on Fig.~\ref{si:fig:labelled_vertices_weighted_matching}, we define a \textit{weighted matching} by forgetting internal vertex labels; the corresponding example is represented on Fig.~\ref{si:fig:unlabelled_vertices_weighted_matching}.

\begin{figure}[!htbp]
    \centering
    \includegraphics[width=\linewidth]{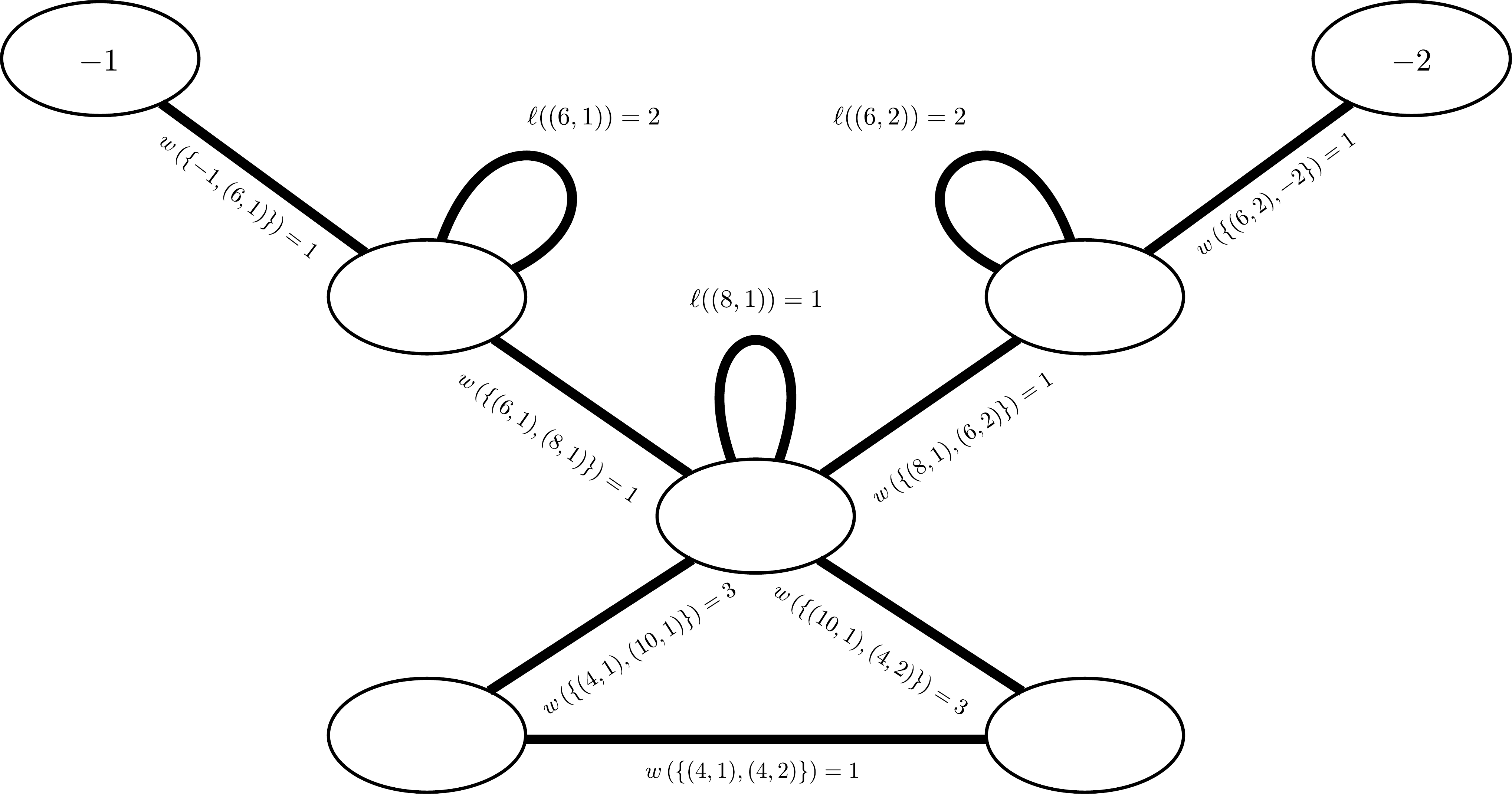}
    \caption{Weighted matching associated to the vertex-labeled weighted matching on Fig.~\ref{si:fig:labelled_vertices_weighted_matching}.}
    \label{si:fig:unlabelled_vertices_weighted_matching}
\end{figure}

A weighted matching (Fig.~\ref{si:fig:unlabelled_vertices_weighted_matching}) unambiguously defines a tensor network with labeled external indices (Fig.~\ref{si:fig:tensor_network}), and conversely, a tensor network with labeled external indices defines a unique weighted matching. However, several half-edge matchings (Fig.~\ref{si:fig:labelled_vertices_with_half_edges}) can map to the same vertex-labeled matching (Fig.~\ref{si:fig:labelled_vertices_default_matching}), and several vertex-labeled weighted matchings map to the same weighted matching (Fig.~\ref{si:fig:unlabelled_vertices_weighted_matching}). Counting these two multiplicities given a tensor network (equivalently, a weighted matching) will then yield the number of half-edge matchings mapping to the tensor network.

Let $\bm{m} = \left(m_d\right)_{d \geq 3}$ a multiplicities vector and consider a weighted matching between $k$ external vertices labeled $-1, \ldots, -k$ of degree $1$ and labeled internal vertices $(d, \Delta_d)$ ($1 \leq \Delta_d \leq m_d$). We regard the weighted matching as a multigraph $G = (V, E)$, with edges $\{u, v\}$ ($u \neq v$) carrying multiplicities $w(\{u, v\})$ and each vertex $u$ carrying a number of loops $\ell(u)$. Then, there are 
\begin{align}
    \frac{\prod\limits_{d \geq 3}d!^{m_d}}{\prod\limits_{\{u, v\} \in E}w(\{u, v\})!\prod\limits_{u \in V}2^{\ell(u)}\ell(u)!} \qquad \textrm{(half-edge matchings per vertex-labeled weighted matching)}\label{si:eq:half_edge_matchings_per_vertex_labeled_weighted_matching}
\end{align}
half-edge matching realizing this weighted matching. Indeed, consider a particular half-edge matching realizing the weighted matching. Then, all realizing half-edge matchings can be obtained by permuting, independently for each vertex, the half-edges attached to it between themselves. The number of such permutations is $\prod_{d \geq 3}d!^{m_d}$. However, for all edge $\{u, v\}$, applying a common permutation to half-edges of $u$ connected to $v$ and half-edges of $v$ connected to $u$ yields the same half-edge matching (see Fig.~\ref{si:fig:labelled_vertices_matching_multiedge_permutation}) gives the same half-edge matching. Likewise, the matching is invariant transposing a pair of half-edges involved in a loop (see Fig.~\ref{si:fig:labelled_vertices_matching_intraloop_edge_permutation}) and permuting loop-forming pairs of half-edges within a vertex (see Fig.~\ref{si:fig:labelled_vertices_matching_interloop_edge_permutation}). The preceding exactly describes the subgroup of permutations leaving any half-edge matching invariant. This subgroup has $\prod_{\{u, v\} \in E}w(\{u, v\})!\prod_{u \in V}2^{\ell(u)}\ell(u)!$ elements, where for all vertex $u$, $\ell(u)!$ counts permutations of loops, while $2^{\ell(u)}$ counts combinations of half-edge tranpositions within all loops of $u$. This establishes Eq.~\ref{si:eq:half_edge_matchings_per_vertex_labeled_weighted_matching}.
\begin{figure}[!htbp]
    \centering
    \includegraphics[width=0.9\linewidth]{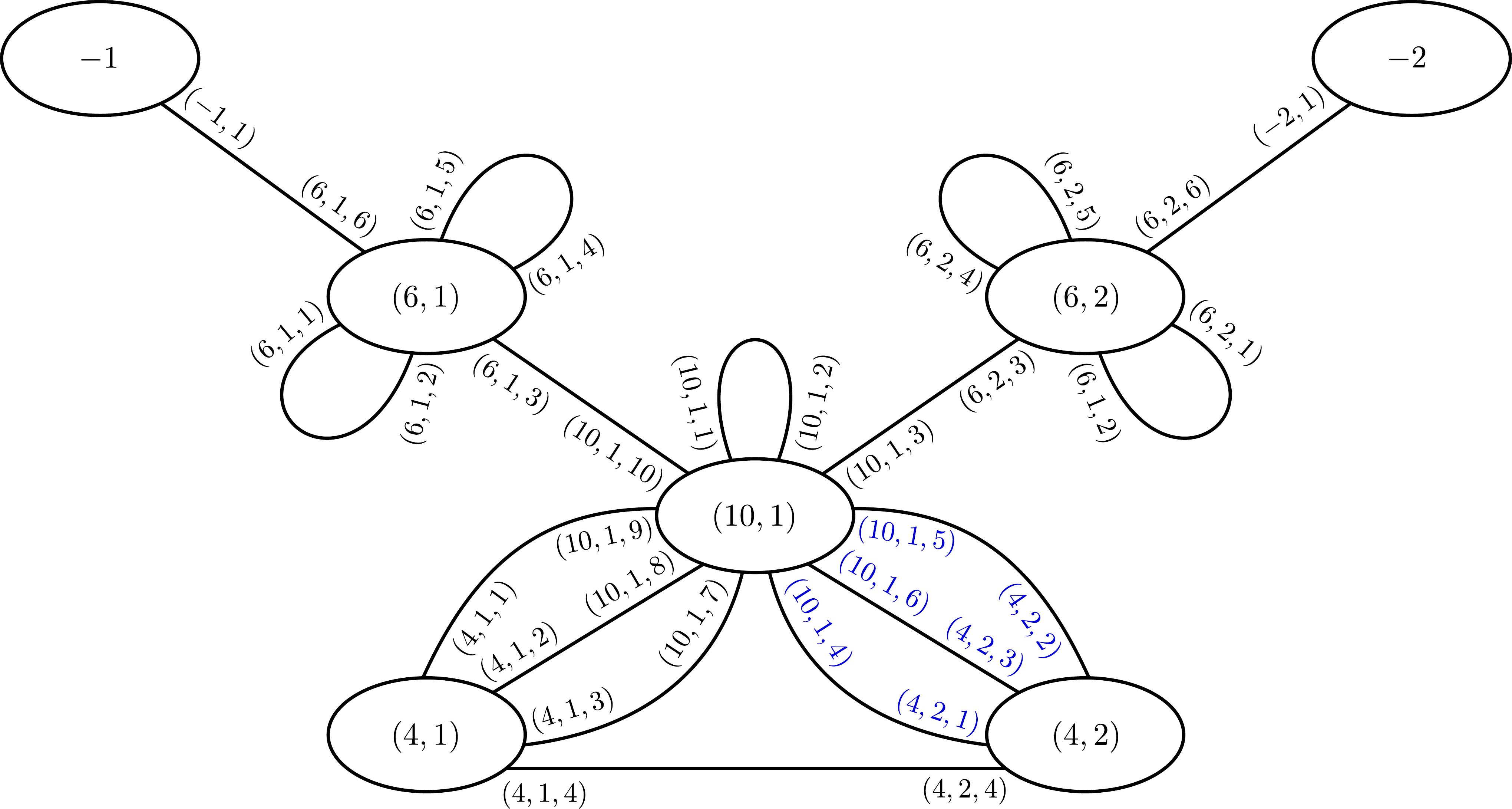}
    \caption{Applying a common permutation to half-edges connecting $u = (10, 1)$ and $v = (4, 2)$ in half-edge matching described on Fig.~\ref{si:fig:labelled_vertices_default_matching}. Specifically, the permutation permutes relevant half-edges of $(10, 1)$ as $(10, 1, 4), (10, 1, 5), (10, 1, 6) \longrightarrow (10, 1, 5), (10, 1, 6), (10, 1, 4)$ and relevant half-edges of $(4, 2)$ as $(4, 2, 2), (4, 2, 3), (4, 2, 1) \longrightarrow (4, 2, 2), (4, 2, 3), (4, 2, 1)$. These permutations leave matched half-edges $\bigl\{\{(10, 1, 4), (4, 2, 1)\}, \{(10, 1, 5), (4, 2, 2)\}, \{(10, 1, 6), (4, 2, 3)\}\bigl\}$ and the full half-edge matching unchanged.}
    \label{si:fig:labelled_vertices_matching_multiedge_permutation}
\end{figure}
\begin{figure}[!htbp]
    \centering
    \includegraphics[width=0.9\linewidth]{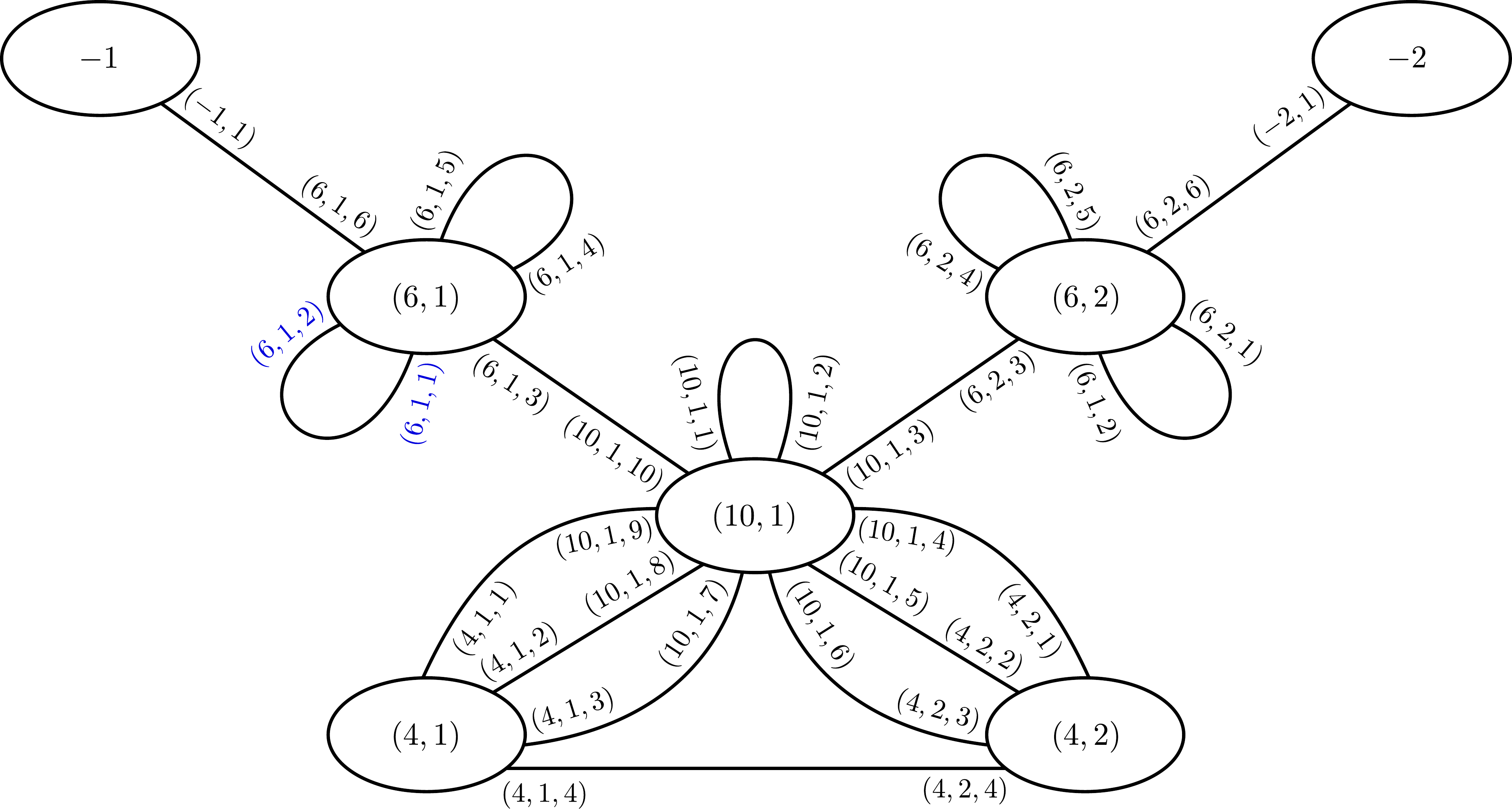}
    \caption{Applying an intraloop permutation of half-edges in half-edge matching described on Fig.~\ref{si:fig:labelled_vertices_default_matching}. Specifically, the permutation transpose half-edges $(6, 1, 1), (6, 1, 2)$ forming a loop of $(6, 1)$. This permutations leaves the loop edge $\{(6, 1, 1), (6, 1, 2)\}$ and the full half-edge matching unchanged.}
    \label{si:fig:labelled_vertices_matching_intraloop_edge_permutation}
\end{figure}
\begin{figure}[!htbp]
    \centering
    \includegraphics[width=0.9\linewidth]{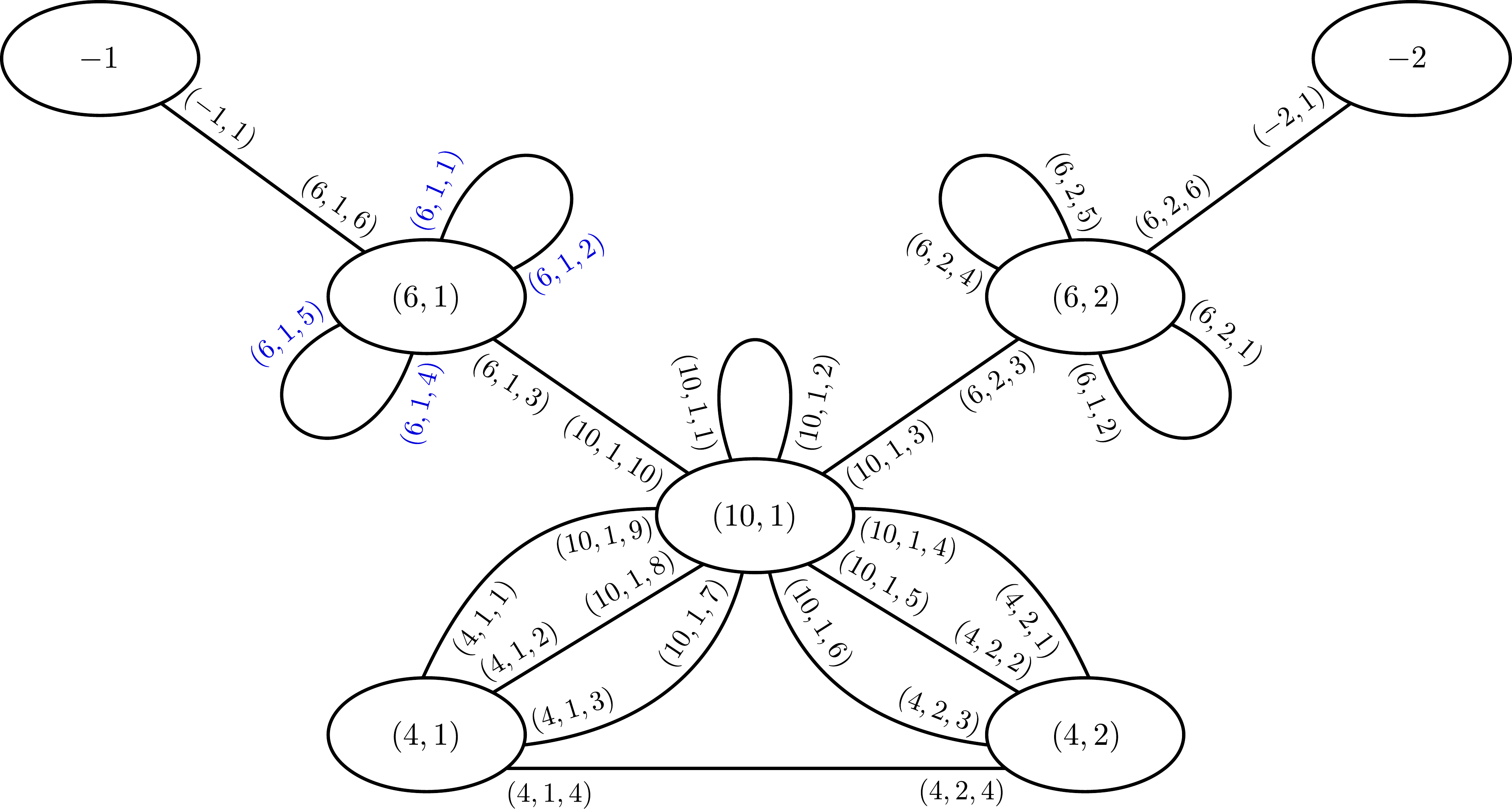}
    \caption{Applying an interloop permutation of half-edges in half-edge matching described on Fig.~\ref{si:fig:labelled_vertices_default_matching}. Specifically, the permutation permutes relevant half-edges of $(6, 1)$ as $(6, 1, 1), (6, 1, 2), (6, 1, 4), (6, 1, 5) \longrightarrow (6, 1, 5), (6, 1, 4), (6, 1, 2), (6, 1, 1)$. This permutations leaves matched loop edges $\bigl\{\{(6, 1, 1), (6, 1, 2)\}, \{(6, 1, 4), (6, 1, 5)\}\bigl\}$ and the full half-edge matching unchanged.}
    \label{si:fig:labelled_vertices_matching_interloop_edge_permutation}
\end{figure}

We now count vertex-labeled weighted matchings giving rise an unlabeled weighted matching. Given a labeled weighted matching realizing an unlabeled weighted matchings, all realizing labeled weighted matchings can be obtained by permuting labels within internal vertices of equal degrees. There are $\prod_{d \geq 3}m_d!$ such permutations. However, the labeled weighted matching is left invariant exactly by permutations belonging to the automorphism group of the vertex-labeled matching. In this setting, automorphism is understood as automorphism of multigraphs (allowing loops and parallel edges), where each external vertex is constrained to map onto itself. An admissible graph automorphism and a non-automorphic vertex label permutation are shown on Fig.~\ref{si:fig:labelled_vertices_weighted_matching_isomorphic} and Fig.~\ref{si:fig:labelled_vertices_weighted_matching_nonisomorphic} respectively. Denoting by $\mathrm{Aut}(G)$ the automorphism group, applying all $\prod_{d \geq 3}m_d!$ vertex label permutations to a fixed realizing vertex-labeled weighted matching generates each realizing vertex-labeled weighted matching $\left|\mathrm{Aut}(G)\right|$ times. Hence,
\begin{align}
    \frac{\prod\limits_{d \geq 3}m_d!}{\left|\mathrm{Aut}(G)\right|} \qquad \textrm{(vertex-labeled weighted matching per unlabeled weighted matching)}\label{si:eq:vertex_labeled_weighted_matchings_per_unlabeled_weighted_matching}
\end{align}
distinct vertex-labeled weighted matchings realize any given unlabeled weighted matching. Multiplying the number of half-edge matchings per vertex-labeled weighted matching (Eq.~\ref{si:eq:half_edge_matchings_per_vertex_labeled_weighted_matching}) and the number of vertex-labeled weighted matchings per unlabeled weighted matching (Eq.~\ref{si:eq:vertex_labeled_weighted_matchings_per_unlabeled_weighted_matching}) yields the desired number of half-edge matchings per unlabeled weighted matching:
\begin{align}
    \frac{\prod\limits_{d \geq 3}d!^{m_d}m_d!}{\left|\mathrm{Aut}(G)\right|\prod\limits_{\{u, v\} \in E}w\left(\{u, v\}\right)\prod\limits_{u \in V}2^{\ell(u)}\ell(u)!} \qquad \textrm{(half-edge matchings per unlabeled weighted matching)}.\label{si:eq:half_edge_matchings_per_unlabeled_weighted_matching}
\end{align}
\begin{figure}[!htbp]
    \centering
    \includegraphics[width=0.9\linewidth]{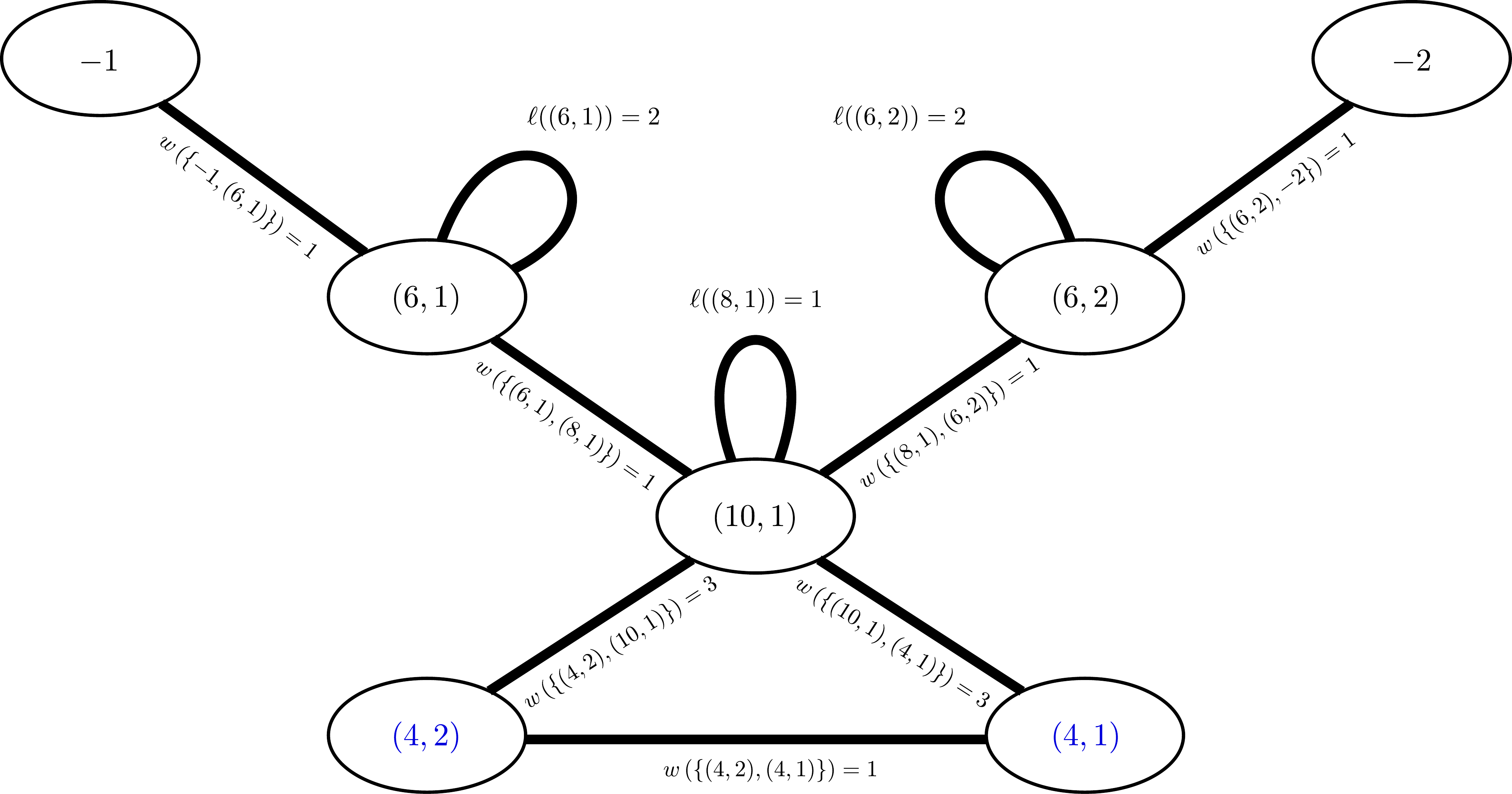}
    \caption{A permutation of vertex labels: $(4, 1), (4, 2) \longrightarrow (4, 2), (4, 1)$ leaving vertex-labeled weighted matching of Fig.~\ref{si:fig:unlabelled_vertices_weighted_matching} invariant.}
    \label{si:fig:labelled_vertices_weighted_matching_isomorphic}
\end{figure}
\begin{figure}[!htbp]
    \centering
    \includegraphics[width=0.9\linewidth]{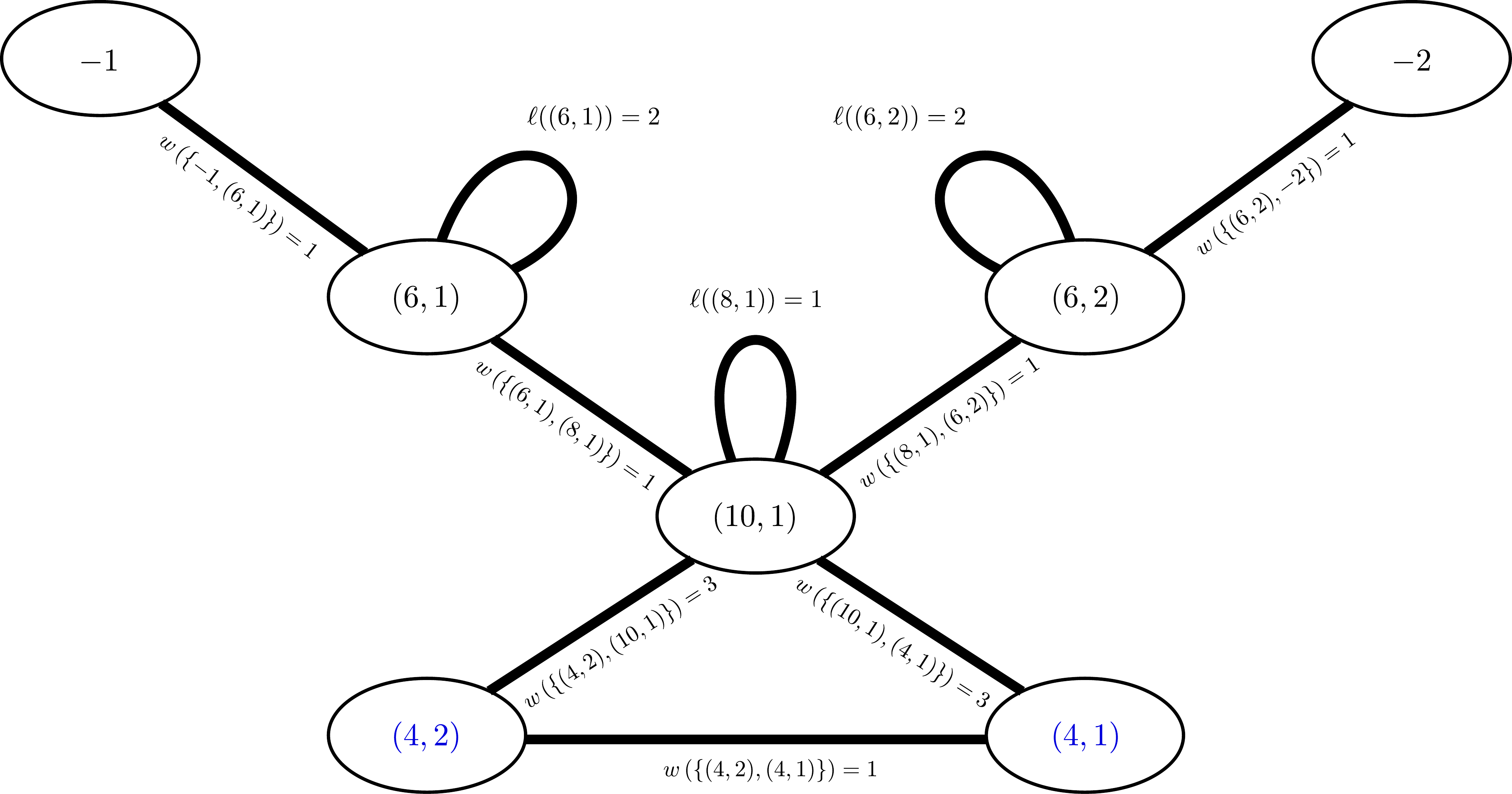}
    \caption{A permutation of vertex labels: $(6, 1), (6, 2) \longrightarrow (6, 2), (6, 1)$ giving a vertex-labeled weighted matching distinct from Fig.~\ref{si:fig:unlabelled_vertices_weighted_matching} invariant.}
    \label{si:fig:labelled_vertices_weighted_matching_nonisomorphic}
\end{figure}

\section{Application to leading-order finite-size correction}

We now fully detail the calculation of the leading-order finite-size energy correction. Beyond leading order, the enumeration of matchings is already tedious to carry out manually in the combinatorial procedure of Corollary~\ref{si:cor:asymptotic_expansion_integral_moments_tensor_combinatorial_form}. We start with the energy density in terms of the centered, scaled overlaps (Eq.~\ref{si:eq:energy_density_from_normalized_overlaps}):
\begin{align}
    \nu_n & = \sum_{t \in \mathcal{T}_{p - 1}}i\Gamma_t\sum_{0 \leq d \leq \mathrm{deg}(\xi)}\frac{\xi^{(d)}\left(G_{t, p + 1}\right)}{d!}n^{-d/2}\left\langle \delta R_{t, p + 1}\left(\bm{z}\right)^d \right\rangle_{\mu(\bm{z}; n)}.
\end{align}
From the results of Sections~\ref{si:sec:gaussian_measure_reduction_rigorous} and \ref{si:sec:centered_overlap_moments_generating_function}, centered, scaled overlaps behave as random variables of order unity in $n$ under the full path integral measure $\mu(\bm{z}; n)$. Hence, the above sum may be truncated to $d \in \{0, 1, 2\}$, leaving:
\begin{align}
    \nu_n & = \sum_{t \in \mathcal{T}_{p - 1}}i\Gamma_t\xi\left(G_{t, p + 1}\right) + \frac{1}{\sqrt{n}}\sum_{t \in \mathcal{T}_{p - 1}}i\Gamma_t\xi'\left(G_{t, p + 1}\right)\left\langle \delta R_{t, p + 1}\left(\bm{z}\right) \right\rangle_{\mu(\bm{z}; n)}\nonumber\\
    & \hspace*{20px} +  \frac{1}{2n}\sum_{t \in \mathcal{T}_{p - 1}}i\Gamma_t\xi''\left(G_{t, p + 1}\right)\left\langle \delta R_{t, p + 1}\left(\bm{z}\right)^2 \right\rangle_{\mu(\bm{z}; n)} + \mathcal{O}\left(\frac{1}{n^{3/2}}\right)\label{si:eq:energy_leading_order_finite_size_expansion}
\end{align}
To expand the above to order $1/n$, we need moment expansions under the full path integral measure of
\begin{align}
    \left\langle \delta R_{t, p + 1}\left(\bm{z}\right) \right\rangle_{\mu(\bm{z}; n)} & \textrm{ to order } n^{-1/2},\\
    \left\langle \delta R_{t, p + 1}\left(\bm{z}\right)^2 \right\rangle_{\mu\left(\bm{z}; n\right)} & \textrm{ to order }1.
\end{align}

\paragraph{The linear moment $\left\langle \delta R_{t, p + 1}\left(
\bm{z}\right) \right\rangle_{\mu(\bm{z}; n)}$}\mbox{}

We first treat moment $\left\langle \delta R_{t, p + 1}\left(\bm{z}\right) \right\rangle_{\mu(\bm{z}; n)}$, requiring an expansion to order $n^{-1/2}$. We start by approximating it from Gaussian measure moment using Corollary~\ref{si:cor:superquadratic_truncation_quadratic_pseudomeasure_strengthened}, applied with $\ell = 1$. In this case, the only tuples contributing to polynomial $\widetilde{P}_{3+}\left(\bm{z}; n\right)$ are the all-zero tuple
\begin{align}
    m_d & := 0 \qquad \forall d \in \{3, \ldots, \mathrm{deg}(\xi)\}
\end{align}
and tuple
\begin{align}
    m_d & := \left\{\begin{array}{cc}
         1 & \textrm{for } d = 3\\
         0 & \textrm{otherwise} 
    \end{array}\right..
\end{align}
This yields polynomial
\begin{align}
    \widetilde{P}^{(\ell)}_{3+}\left(\bm{z}; n\right) & = \sum_{\substack{\bm{m} \in \mathbb{Z}_{\geq 0}^{\{3, \ldots, \mathrm{deg}(\xi)\}}\\\left|\bm{\overline{m}}\right|/2 - \left|\bm{m}\right| < \ell}}\prod_{d \geq 3}\frac{1}{m_d!}\left(-\frac{1}{2}\sum_{u, v \in \mathcal{T}_p}\Gamma_u\Gamma_v\frac{\xi^{(d)}\left(G_{u, v}\right)}{d!}\delta R_{u, v}\left(\bm{z}\right)^dn^{1 - d/2}\right)^{m_d}\nonumber\\
    & = 1 - \frac{1}{2}\sum_{u, v \in \mathcal{T}_{p - 1}}\Gamma_u\Gamma_v\frac{\xi^{(3)}\left(G_{u, v}\right)}{6}\delta R_{u, v}\left(\bm{z}\right)^3n^{-1/2}.
\end{align}
Corollary~\ref{si:cor:superquadratic_truncation_quadratic_pseudomeasure_strengthened} states
\begin{align}
    \left\langle \delta R_{t, p + 1}\left(\bm{z}\right) \right\rangle_{\mu\left(\bm{z}; n\right)} & = \left\langle \delta R_{t, p + 1}\left(\bm{z}\right) \right\rangle_{\mu_2\left(\bm{z}; n\right)} - \frac{n^{-1/2}}{2}\sum_{u, v \in \mathcal{T}_{p - 1}}\Gamma_u\Gamma_v\frac{\xi^{(3)}\left(G_{u, v}\right)}{6}\left\langle \delta R_{t, p + 1}\left(\bm{z}\right)\delta R_{u, v}\left(\bm{z}\right)^3 \right\rangle_{\mu_2\left(\bm{z}; n\right)}\nonumber\\
    & \hspace*{15px} + \mathcal{O}\left(n^{-1}\right).\label{si:eq:energy_leading_order_finite_size_expansion_linear_moment_from_gaussian_moments}
\end{align}
Hence, the following Gaussian measure moments are needed:
\begin{align}
    \left\langle \delta R_{t, p + 1}\left(\bm{z}\right) \right\rangle_{\mu_2\left(\bm{z}; n\right)} & \textrm{ to order } n^{-1/2},\\
    \left\langle \delta R_{t, p + 1}\left(\bm{z}\right)\delta R_{u, v}\left(\bm{z}\right)^3 \right\rangle_{\mu_2\left(\bm{z}; n\right)} & \textrm{ to order } 1.
\end{align}
The above moments are respectively given by integral moments
\begin{align}
    \left\langle \delta R_{t, p + 1}\left(\bm{z}\right) \right\rangle_{\mu_2\left(\bm{z}; n\right)} & = \frac{\left[\bm{S}_n^{(1)}\right]_{(t, p + 1)}}{\mathcal{G}_{t, p + 1}},\\
    \left\langle \delta R_{t, p + 1}\left(\bm{z}\right)\delta R_{u, v}\left(\bm{z}\right)^3 \right\rangle_{\mu_2\left(\bm{z}; n\right)} & = \frac{\left[\bm{S}_n^{(4)}\right]_{(t, p + 1),\,(u, v),\,(u, v),\,(u, v)} - 3\left[\bm{S}_n^{(2)}\right]_{(t, p + 1),\,(u, v)}}{\mathcal{G}_{t, p + 1}\mathcal{G}_{u, v}^3}.
\end{align}
Here we used Hermite polynomials $\He_1\left(x\right) = x$ and $\He_3\left(x\right) = x^3 - 3x$, with the normalization factors from Proposition~\ref{si:prop:gaussian_mgf_integral_representation}. The pairs $(t, p + 1)$ and $(u, v)$ are distinct because $u, v \in \mathcal{T}_{p - 1}$ excludes the final slice, so the two Hermite factors apply separately. Corollary~\ref{si:cor:asymptotic_expansion_integral_moments_tensor_combinatorial_form} provides the required integral moments expansions:
\begin{align}
    \bm{S}_n^{(1)} & = \frac{n^{-1/2}}{6}\left\langle \bm{\Sigma}^{(4)}, \bm{C}^{(3,\,\mathrm{conn})} \right\rangle + \mathcal{O}\left(n^{-1}\right),\\
    \bm{S}^{(4)}_n & = \bm{\Sigma}^{(4)} + \mathcal{O}\left(n^{-1/2}\right),\\
    \bm{S}^{(2)}_n & = \bm{\Sigma} + \mathcal{O}\left(n^{-1/2}\right),
\end{align}
where we used the generalized dot product notation introduced Eq.~\ref{si:eq:generalized_dot_product} to express matrix-vector products. From there,
\begin{align}
    \left\langle \delta R_{t, p + 1}\left(\bm{z}\right) \right\rangle_{\mu_2\left(\bm{z}; n\right)} & = \frac{n^{-1/2}}{6\mathcal{G}_{t, p + 1}}\left\langle \bm{\Sigma}^{(4)}_{(t, p + 1)}, \bm{C}^{(3,\,\mathrm{conn})} \right\rangle + \mathcal{O}\left(n^{-1}\right)\nonumber\\
    & = \frac{n^{-1/2}}{2\mathcal{G}_{t, p + 1}}\left\langle \bm{\Sigma}_{(t, p + 1)} \otimes \bm{\Sigma}, \bm{C}^{(3,\,\mathrm{conn})} \right\rangle + \mathcal{O}\left(n^{-1}\right)\\
    \left\langle \delta R_{t, p + 1}\left(\bm{z}\right)\delta R_{u, v}\left(\bm{z}\right)^3 \right\rangle_{\mu_2\left(\bm{z}; n\right)} & = \frac{\Sigma^{(4)}_{(t, p + 1),\,(u, v),\,(u, v),\,(u, v)} - 3\Sigma_{(t, p + 1),\,(u, v)}}{\mathcal{G}_{t, p + 1}\mathcal{G}_{u, v}^3} + \mathcal{O}\left(n^{-1/2}\right)\nonumber\\
    & = \frac{3\Sigma_{(t, p + 1),\,(u, v)}\left(\Sigma_{(u, v),\,(u, v)} - 1\right)}{\mathcal{G}_{t, p + 1}\mathcal{G}_{u, v}^3} + \mathcal{O}\left(n^{-1/2}\right),
\end{align}
where $\bm{\Sigma}^{(4)}_{(t, p + 1)} \in \left(\mathbb{C}^{\mathcal{A}_p}\right)^{\otimes 3}$ denotes the tensor slice obtained by fixing its first index to $(t, p + 1)$. In the last equality, Wick's theorem gives $\Sigma^{(4)}_{(t, p + 1),\,(u, v),\,(u, v),\,(u, v)} = 3\Sigma_{(t, p + 1),\,(u, v)}\Sigma_{(u, v),\,(u, v)}$. Plugging into Eq.~\ref{si:eq:energy_leading_order_finite_size_expansion_linear_moment_from_gaussian_moments} yields the following moment estimate under the full path integral measure:
\begin{align}
    \left\langle \delta R_{t, p + 1}\left(\bm{z}\right) \right\rangle_{\mu(\bm{z}; n)} & = \frac{n^{-1/2}}{2\mathcal{G}_{t, p + 1}}\left\langle \bm{\Sigma}_{(t, p + 1)} \otimes \bm{\Sigma}, \bm{C}^{(3,\,\mathrm{conn})} \right\rangle\nonumber\\
    & \hspace*{15px} - \frac{n^{-1/2}}{4\mathcal{G}_{t, p + 1}}\sum_{u, v \in \mathcal{T}_{p - 1}}\frac{\Gamma_u\Gamma_v\xi^{(3)}\left(G_{u, v}\right)}{\mathcal{G}_{u, v}^3}\Sigma_{(t, p + 1),\,(u, v)}\left(\Sigma_{(u, v),\,(u, v)} - 1\right)\nonumber\\
    & \hspace*{15px} + \mathcal{O}\left(n^{-1}\right).\label{si:eq:energy_leading_order_finite_size_expansion_linear_moment}
\end{align}

\paragraph{The quadratic moment $\left\langle \delta R_{t, p + 1}\left(
\bm{z}\right)^2 \right\rangle_{\mu(\bm{z}; n)}$}\mbox{}

We now treat moment $\left\langle \delta R_{t, p + 1}\left(\bm{z}\right)^2 \right\rangle_{\mu\left(\bm{z}; n\right)}$, only requiring an expansion to order $1$. At this order, Corollary~\ref{si:cor:superquadratic_truncation_quadratic_pseudomeasure_strengthened} states the full path integral measure moment coincides with the Gaussian measure one:
\begin{align}
    \left\langle \delta R_{t, p + 1}\left(\bm{z}\right)^2 \right\rangle_{\mu(\bm{z}; n)} & = \left\langle \delta R_{t, p + 1}\left(\bm{z}\right)^2 \right\rangle_{\mu_2\left(\bm{z}; n\right)} + \mathcal{O}\left(n^{-1/2}\right).
\end{align}
Recalling Hermite polynomial $\He_2\left(x\right) = x^2 - 1$, the moment can be expressed from integral moments as 
\begin{align}
    \left\langle \delta R_{t, p + 1}\left(\bm{z}\right)^2 \right\rangle_{\mu_2\left(\bm{z}; n\right)} & = \frac{\left[\bm{S}_n^{(2)}\right]_{(t, p + 1),\,(t, p + 1)} - S_n^{(0)}}{\mathcal{G}_{t, p + 1}^2}.
\end{align}
Recalling $\bm{S}_n^{(2)} = \bm{\Sigma} + \mathcal{O}\left(n^{-1/2}\right)$ from the
linear moment analysis, and computing the leading term of $S_n^{(0)}$,
\begin{align}
    S_n^{(0)} & = \frac{1}{\left(2\pi\right)^{\left|\mathcal{A}_p\right|/2}}\int_{\mathbb{R}^{\mathcal{A}_p}}\!\mathrm{d}\bm{\chi}\,\exp\left(-\frac{1}{2}\bm{\chi}^T\bm{\Sigma}^{-1}\bm{\chi}\right) + \mathcal{O}\left(n^{-1/2}\right)\nonumber\\
    & = 1 + \mathcal{O}\left(n^{-1/2}\right),
\end{align}
where the Gaussian integral equals $(\det\bm{\Sigma})^{1/2} = 1$ by Proposition~\ref{si:prop:pseudo_covriance_powers_and_determinant}, yields final moment expansion
\begin{align}
    \left\langle \delta R_{t, p + 1}\left(\bm{z}\right)^2 \right\rangle_{\mu(\bm{z}; n)} & = \frac{\Sigma_{(t, p + 1),\,(t, p + 1)} - 1}{\mathcal{G}_{t, p + 1}^2} + \mathcal{O}\left(n^{-1/2}\right).\label{si:eq:energy_leading_order_finite_size_expansion_quadratic_moment}
\end{align}

\paragraph{Putting everything together}\mbox{}

Plugging estimates of the linear moment Eq.~\ref{si:eq:energy_leading_order_finite_size_expansion_linear_moment} and the quadratic moment Eq.~\ref{si:eq:energy_leading_order_finite_size_expansion_quadratic_moment} into expression Eq.~\ref{si:eq:energy_leading_order_finite_size_expansion} for the energy density yields its finite-size expansion to order $1/n$:
\begin{align}
    \nu_n & = \sum_{t \in \mathcal{T}_{p - 1}}i\Gamma_t\xi\left(G_{t, p + 1}\right) + \frac{1}{2n}\sum_{t \in \mathcal{T}_{p - 1}}\frac{i\Gamma_t\xi'\left(G_{t, p + 1}\right)}{\mathcal{G}_{t, p + 1}}\left\langle \bm{\Sigma}_{(t, p + 1)} \otimes \bm{\Sigma}, \bm{C}^{(3,\,\mathrm{conn})} \right\rangle\nonumber\\
    & \hspace*{15px} - \frac{1}{4n}\sum_{t \in \mathcal{T}_{p - 1}}\frac{i\Gamma_t\xi'\left(G_{t, p + 1}\right)}{\mathcal{G}_{t, p + 1}}\sum_{u, v \in \mathcal{T}_{p - 1}}\frac{\Gamma_u\Gamma_v\xi^{(3)}\left(G_{u, v}\right)}{\mathcal{G}_{u, v}^3}\Sigma_{(t, p + 1),\,(u, v)}\left(\Sigma_{(u, v),\,(u, v)} - 1\right)\nonumber\\
    & \hspace*{15px} + \frac{1}{2n}\sum_{t \in \mathcal{T}_{p - 1}}\frac{i\Gamma_t\xi''\left(G_{t, p + 1}\right)}{\mathcal{G}_{t, p + 1}^2}\left(\Sigma_{(t, p + 1),\,(t, p + 1)} - 1\right) + \mathcal{O}\left(n^{-3/2}\right).\label{si:eq:energy_leading_order_finite_size_expansion_result}
\end{align}
For the SK model, $\xi'' = 1$ and $\xi^{(3)} = 0$, so the middle correction vanishes and the result reduces to the leading-order coefficient in the main text.

\section{Finite-size energy density and asymptotic expansion at $p = 1$}
\label{si:sec:p1_formulae}

In this section, we derive formulae for the exact finite-size energy and is asymptotic $1/n$ corrections at $p = 1$. Section~\ref{si:sec:energy_density_p1_finite_size} derives the exact finite-size formula, of size-independent evaluation complexity $\mathcal{O}\left(q_{\max}^2\right)$ for a spin glass of maximum degree $q_{\max}$. From this exact formula, Section~\ref{si:sec:energy_density_p1_coefficients} extracts the finite-size correction coefficient of order $n^{-\ell}$ using $\mathcal{O}\left(q_{\max}\ell^2\right)$ arithmetic operations.

\subsection{Exact finite-size energy density}
\label{si:sec:energy_density_p1_finite_size}

In this subsection, we derive an explicit finite-size formula for the $p = 1$ disorder-averaged energy density of QAOA on any spin glass. In this setting, finite-size correction coefficients emerge transparently as the Taylor expansion terms of an entire function evaluated at inverse size $1/n$. To make this structure more manifest, this paragraph denotes the energy density and related quantities as functions of $1/n$.

At $p = 1$, the energy density formula reduces to
\begin{align}
    \nu\left(1/n\right) & = \sum_{t \in \{\pm 1\}}i\Gamma_t\left\langle \xi\left(\frac{1}{n}\left\langle \bm{z}^{[2]}, \bm{z}^{[t]} \right\rangle\right) \right\rangle_{\mu(\bm{z}; n)}\nonumber\\
    & = i\gamma_1\left\langle \xi\left(\frac{1}{n}\left\langle \bm{z}^{[2]}, \bm{z}^{[1]} \right\rangle\right) \right\rangle_{\mu(\bm{z}; n)} - i\gamma_1\left\langle \xi\left(\frac{1}{n}\left\langle \bm{z}^{[2]}, \bm{z}^{[-1]} \right\rangle\right) \right\rangle_{\mu(\bm{z}; n)}\nonumber\\
    & = -2\gamma_1\Im\left\langle\xi\left(\frac{1}{n}\left\langle \bm{z}^{[2]}, \bm{z}^{[1]} \right\rangle \right)\right\rangle_{\mu(\bm{z}; n)}\nonumber\\
    & = -2\gamma_1\Im M(1/n),\label{si:eq:energy_density_p1}
\end{align}
where we denoted
\begin{align}
    M\left(1/n\right) & := \left\langle \xi\left(\frac{1}{n}\left\langle \bm{z}^{[2]}, \bm{z}^{[1]} \right\rangle\right) \right\rangle_{\mu(\bm{z}; n)}\label{si:eq:moment_p1}
\end{align}
the single moment (up to symmetry) required for energy evaluation at $p = 1$. The cost contribution to the disorder-averaged path integral weight is
\begin{align}
    \mu_{\mathrm{C}}\left(\bm{z}; n\right) & = \exp\left(-\frac{n}{2}\sum_{t, u \in \mathcal{T}_0}\Gamma_t\Gamma_u\xi\left(\frac{1}{n}\left\langle \bm{z}^{[t]}, \bm{z}^{[u]} \right\rangle\right)\right).
\end{align}
The mixer contribution to the disorder-averaged path integral weight is:
\begin{align}
    \mu_{\mathrm{B}}\left(\bm{z}; n\right) = \prod_{j \in [n]}f\left(\bm{z}_j\right), && f\left(\bm{a}\right) := \frac{1}{2}\bm{1}\left[a_2 = a_{-2}\right]\bra{a_1}e^{i\beta_1X}\ket{a_2}\bra{a_{-2}}e^{-i\beta_1X}\ket{a_{-1}}.
\end{align}
We expand the path integral expectation as a bounded (size-independent) number of expectations over a bounded number of spins using permutation-invariance of the disorder-averaged path integral weight. The calculation holds for any $p$.
\begin{align}
    M^{[t, u]}(1/n) & = \left\langle \xi\left(\frac{1}{n}\left\langle \bm{z}^{[t]}, \bm{z}^{[u]} \right\rangle\right) \right\rangle_{\mu(\bm{z}; n)}\nonumber\\
    & = \sum_{1 \leq q \leq q_{\max}}c_q^2\left\langle \left(\frac{1}{n}\left\langle \bm{z}^{[t]}, \bm{z}^{[u]} \right\rangle\right)^q \right\rangle_{\mu(\bm{z}; n)}\nonumber\\
    & = \sum_{1 \leq q \leq q_{\max}}\frac{c_q^2}{n^q}\left\langle \left(\sum_{j \in [n]}z_j^{[t]}z_j^{[u]}\right)^q \right\rangle_{\mu(\bm{z}; n)}\nonumber\\
    & = \sum_{1 \leq q \leq q_{\max}}\frac{c_q^2}{n^q}\sum_{\substack{K \subset [n]\\1 \leq |K| \leq q}}\sum_{\substack{\bm{q} \in \mathbb{Z}_{\geq 1}^K\\|\bm{q}| = q}}\binom{q}{\bm{q}}\left\langle \prod_{j \in K}\left(z^{[t]}_jz^{[u]}_j\right)^{q_j} \right\rangle_{\mu(\bm{z}; n)}\nonumber\\
    & = \sum_{1 \leq q \leq q_{\max}}\frac{c_q^2}{n^q}\sum_{1 \leq k \leq q}\binom{n}{k}\sum_{\substack{\bm{q} \in \mathbb{Z}_{\geq 1}^k\\|\bm{q}| = q}}\binom{q}{\bm{q}}\left\langle \prod_{j \in [k]}\left(z_j^{[t]}z_j^{[u]}\right)^{q_j} \right\rangle_{\mu(\bm{z}; n)}\label{si:eq:path_integral_expectation_expansion}
\end{align}
In the fourth line, we expanded $\left(\sum_{j}z_j^{[t]}z_j^{[u]}\right)^q$ as a sum of Boolean monomials by distributivity. Each Boolean monomial involves a certain set of spins $K \subset [n]$; each spin $j \in K$ is chosen $q_j$ times, so that $\sum_jq_j = q$. Multinomial coefficient $\binom{q}{\bm{q}}$ counts the number of expanded terms having multiplicities $\bm{q}$. In the fifth line, we exploited permutation invariance of the path integral weight to replace summation over sets $K$ by summation over the size $k$ of this set.

At $p = 1$, we only need to compute moment $M^{[2, 1]}(1/n)$, and we use shorthand notation $M(1/n) := M^{[2, 1]}(1/n)$. From Eqns.~\ref{si:eq:energy_density_p1},~\ref{si:eq:path_integral_expectation_expansion} and linearity of path integral expectation, the energy density follows from evaluating constant-degree moments
\begin{align}
    M_{\bm{q}}\left(1/n\right) & := \left\langle \prod_{j \in [k]}\left(z^{[2]}_jz^{[1]}_j\right)^{q_j} \right\rangle_{\mu(\bm{z}; n)},\label{si:eq:moment_p1_definition}
\end{align}
for $1 \leq q \leq q_{\max}$, $1 \leq k \leq q$ and $\bm{q} \in \mathbb{Z}_{\geq 1}^k$ with $|\bm{q}| = q$. Partition spins into the $k$ spins occurring in the above expectation, and the remaining bulk:
\begin{align}
    [n] = S' \sqcup S'', && S' := \{1, \ldots, k\}, && S'' := \{k + 1, \ldots, n\}.
\end{align}
The path integral weight expands as
\begin{align}
    \mu\left(\bm{z}; n\right) & = \mu_{\mathrm{C}}\left(\bm{z}; n\right)\mu_{\mathrm{B}}\left(\bm{z}; n\right)\nonumber\\
    & = \exp\left[-n\gamma_1^2\left(\xi(1) - \xi\left(\frac{1}{n}\left\langle \bm{z}^{[1]}, \bm{z}^{[-1]} \right\rangle\right)\right)\right]\mu_{\mathrm{B}}\left(\bm{z}; n\right)\nonumber\\
    & = \exp\left[-n\gamma_1^2\left(\xi(1) - \xi\left(\frac{1}{n}\left\langle \bm{z}_{S'}^{[1]}, \bm{z}_{S'}^{[-1]} \right\rangle + \frac{1}{n}\left\langle \bm{z}_{S''}^{[1]}, \bm{z}_{S''}^{[-1]} \right\rangle\right)\right)\right]\mu_{\mathrm{B}}\left(\bm{z}; S'\right)\mu_{\mathrm{B}}\left(\bm{z}; S''\right),\label{si:eq:path_integral_weight_cavity_decomposition}
\end{align}
where in the final line, we separated contributions from the two disjoint spin sets;  under this split, the mixer weight factorizes:
\begin{align}
    \mu_{\mathrm{B}}\left(\bm{z}; n\right) & = \mu_{\mathrm{B}}\left(\bm{z}; S'\right)\mu_{\mathrm{B}}\left(\bm{z}; S''\right),\\
    \mu_{\mathrm{B}}\left(\bm{z}; S'\right) & = \prod_{j \in S'}f\left(\bm{z}_j\right),\label{si:eq:path_integral_measure_mixer_contribution_cavity_spins}\\
    \mu_{\mathrm{B}}\left(\bm{z}; S''\right) & = \prod_{j \in S''}f\left(\bm{z}_j\right).\label{si:eq:path_integral_measure_mixer_contribution_bulk_spins}
\end{align}
while overlaps occurring inside the mixture polynomial are additive. Since the cost path integral weight is independent of final steps $\pm 2$, summing the weighted expectand over $\bm{z}^{[2]}, \bm{z}^{[-2]}$ yields:
\begin{align}
    & \sum_{\bm{z}^{[2]}, \bm{z}^{[-2]} \in \{1, -1\}^n}\mu\left(\bm{z}; n\right)\prod_{j \in [k]}\left(z_j^{[2]}z_j^{[1]}\right)^{q_j}\nonumber\\
    & = \sum_{\bm{z}^{[2]}, \bm{z}^{[-2]} \in \{1, -1\}^n}\mu_{\mathrm{C}}\left(\bm{z}; n\right)\mu_{\mathrm{B}}\left(\bm{z}; S'\right)\mu_{\mathrm{B}}\left(\bm{z}; S''\right)\prod_{j \in [k]}\left(z_j^{[2]}z_j^{[1]}\right)^{q_j}\nonumber\\
    & = \mu_{\mathrm{C}}\left(\bm{z}; n\right)\left(\sum_{\bm{z}_{S'}^{[2]}, \bm{z}_{S'}^{[-2]} \in \{1, -1\}^{S'}}\hspace*{-15px}\mu_{\mathrm{B}}\left(\bm{z}; S'\right)\prod_{j \in [k]}\left(z_j^{[2]}z_j^{[1]}\right)^{q_j}\right)\left(\sum_{\bm{z}^{[2]}_{S''}, \bm{z}^{[-2]}_{S''} \in \{1, -1\}^{S''}}\hspace*{-15px}\mu_{\mathrm{B}}\left(\bm{z}; S''\right)\right)\nonumber\\
    & = \mu_{\mathrm{C}}\left(\bm{z}; n\right)\left(\sum_{\bm{z}_{S'}^{[2]}, \bm{z}_{S'}^{[-2]} \in \{1, -1\}^{S'}}\hspace*{-15px}\mu_{\mathrm{B}}\left(\bm{z}; S'\right)\prod_{j \in [k]\,:\,q_j\,\textrm{odd}}\hspace*{-10px}z_j^{[2]}z_j^{[1]}\right)\left(\sum_{\bm{z}^{[2]}_{S''}, \bm{z}^{[-2]}_{S''} \in \{1, -1\}^{S''}}\hspace*{-15px}\mu_{\mathrm{B}}\left(\bm{z}; S''\right)\right).\label{si:eq:moment_p1_final_step_summation_step_1}
\end{align}
By the product form of mixer path integral weights (Eqns.~\ref{si:eq:path_integral_measure_mixer_contribution_cavity_spins}, \ref{si:eq:path_integral_measure_mixer_contribution_bulk_spins}), and single-spin identities:
\begin{align}
    \sum_{a_2, a_{-2} \in \{1, -1\}}f\left(\bm{a}\right) & = \sum_{a_2, a_{-2} \in \{1, -1\}}\frac{1}{2}\bm{1}\left[a_2 = a_{-2}\right]\bra{a_1}e^{i\beta_1X}\ket{a_2}\bra{a_{-2}}e^{-i\beta_1X}\ket{a_{-1}}\nonumber\\
    & = \frac{1}{2}\bra{a_1}e^{i\beta_1X}Ie^{-i\beta_1X}\ket{a_{-1}}\nonumber\\
    & = \frac{1}{2}\bm{1}\left[a_1 = a_{-1}\right],\\
    \sum_{a_2, a_{-2} \in \{1, -1\}}f\left(\bm{a}\right)a_2 & = \sum_{a_2 \in \{1, -1\}}\frac{1}{2}\bra{a_1}e^{i\beta_1X}\ket{a_2}\bra{a_2}e^{-i\beta_1X}\ket{a_{-1}}a_2\nonumber\\
    & = \frac{1}{2}\bra{a_1}e^{i\beta_1X}Ze^{-i\beta_1X}\ket{a_{-1}}\nonumber\\
    & = \frac{1}{2}\bra{a_1}Ze^{-2i\beta_1X}\ket{a_{-1}}\nonumber\\
    & = a_1\frac{1}{2}\bra{a_1}e^{-2i\beta_1X}\ket{a_{-1}}\nonumber\\
    & = a_1\frac{1}{2}\left(\cos(2\beta_1)\bm{1}\left[a_1 = a_{-1}\right] - i\sin(2\beta_1)\bm{1}\left[a_1 = -a_{-1}\right]\right),
\end{align}
the final-layer sums in Eq.~\ref{si:eq:moment_p1_final_step_summation_step_1} evaluate to:
\begin{align}
    \sum_{\bm{z}^{[2]}_{S''}, \bm{z}^{[-2]}_{S''} \in \{1, -1\}^{S''}}\hspace*{-15px}\mu_{\mathrm{B}}\left(\bm{z}; S''\right) & = \frac{1}{2^{\left|S''\right|}}\bm{1}\left[\bm{z}^{[1]}_{S''} = \bm{z}^{[-1]}_{S''}\right]
\end{align}
for the bulk spins, and
\begin{align}
    & \sum_{\bm{z}_{S'}^{[2]}, \bm{z}_{S'}^{[-2]} \in \{1, -1\}^{S'}}\hspace*{-15px}\mu_{\mathrm{B}}\left(\bm{z}; S'\right)\prod_{j \in [k]}\left(z_j^{[2]}z_j^{[1]}\right)^{q_j}\nonumber\\
    & = \frac{1}{2^{\left|S'\right|}}\prod_{j \in [k]\,:\,q_j\,\textrm{even}}\hspace*{-10px}\bm{1}\left[z_j^{[1]} = z_j^{[-1]}\right]\prod_{j \in [k]\,:\,q_j\,\textrm{odd}}\left(\cos(2\beta_1)\bm{1}\left[z_j^{[1]} = z_j^{[-1]}\right] - i\sin(2\beta_1)\bm{1}\left[z_j^{[1]} = -z_j^{[-1]}\right]\right).
\end{align}
for the cavity spins. From there, Eq.~\ref{si:eq:moment_p1_final_step_summation_step_1} becomes
\begin{align}
    & \sum_{\bm{z}^{[2]}, \bm{z}^{[-2]} \in \{1, -1\}^{n}}\mu\left(\bm{z}; n\right)\prod_{j \in [k]}\left(z_j^{[2]}z_j^{[1]}\right)^{q_j}\nonumber\\
    & = \frac{1}{2^n}\mu_{\mathrm{C}}\left(\bm{z}; n\right)\bm{1}\left[\bm{z}^{[1]}_{J_{\mathrm{e}}(\bm{q}) \sqcup S''} = \bm{z}^{[-1]}_{J_{\mathrm{e}}(\bm{q}) \sqcup S''}\right]\prod_{j \in J_{\mathrm{o}}(\bm{q})}\left(\cos(2\beta_1)\bm{1}\left[z_j^{[1]} = z_j^{[-1]}\right] - i\sin(2\beta_1)\bm{1}\left[z_j^{[1]} = -z_j^{[-1]}\right]\right),\label{si:eq:moment_p1_final_step_summation_step_2}
\end{align}
where we introduced shorthands for cavity spins $j$ with even or odd multiplicity $q_j$:
\begin{align}
    J_{\mathrm{e}}\left(\bm{q}\right) := \left\{j \in S'\,:\,q_j\,\textrm{even}\right\}, && J_{\mathrm{o}}\left(\bm{q}\right) := \left\{j \in S'\,:\,q_j\,\textrm{odd }\right\}.
\end{align}
Distributing the product over $j \in J_{\mathrm{o}}\left(\bm{q}\right)$, the above becomes:
\begin{align}
    & \sum_{\bm{z}^{[2]}, \bm{z}^{[-2]} \in \{1, -1\}^n}\mu\left(\bm{z}; n\right)\prod_{j \in [k]}\left(z_j^{[2]}z_j^{[1]}\right)^{q_j}\nonumber\\
    & = \frac{1}{2^n}\sum_{K_{\mathrm{o}} \subset J_{\mathrm{o}}\left(\bm{q}\right)}\bm{1}\left[\bm{z}^{[1]}_{J_{\mathrm{e}}\left(\bm{q}\right) \sqcup K_{\mathrm{o}} \sqcup S''} = \bm{z}^{[-1]}_{J_{\mathrm{e}}\left(\bm{q}\right) \sqcup K_{\mathrm{o}} \sqcup S''}\right]\bm{1}\left[\bm{z}^{[1]}_{J_{\mathrm{o}}\left(\bm{q}\right) - K_{\mathrm{o}}} = -\bm{z}^{[-1]}_{J_{\mathrm{o}}\left(\bm{q}\right) - K_{\mathrm{o}}}\right]\nonumber\\
    & \hspace*{70px} \times \cos(2\beta_1)^{|K_{\mathrm{o}}|}\left(-i\sin(2\beta_1)\right)^{\left|J_{\mathrm{o}}\left(\bm{q}\right)\right| - |K_{\mathrm{o}}|}\mu_{\mathrm{C}}\left(\bm{z}^{\left[\pm 1\right]}; n\right),\label{si:eq:moment_p1_final_step_summation_step_3}
\end{align}
where $K_{\mathrm{o}} \subset J_{\mathrm{o}}\left(\bm{q}\right)$ iterates over sets of cavity spins $j$ such that the $\cos$ term is chosen, enforcing $z_j^{[1]} = z_j^{[-1]}$. Conditioned on $\bm{q}$ and $|K_{\mathrm{o}}|$, the cost path integral weight (Eq.~\ref{si:eq:path_integral_weight_cavity_decomposition}) is entirely determined as:
\begin{align}
    \mu_{\mathrm{C}}\left(\bm{z}^{\left[\pm 1\right]}; n\right) & = \exp\left[-n\gamma_1^2\left(\xi(1) - \xi\left(\frac{k - 2\left|J_{\mathrm{o}}\left(\bm{q}\right) - K_{\mathrm{o}}\right|}{n} + \frac{n - k}{n}\right)\right)\right]\nonumber\\
    & = \exp\left[-n\gamma_1^2\left(\xi(1) - \xi\left(1 - 2\frac{|J_{\mathrm{o}}\left(\bm{q}\right)| - |K_{\mathrm{o}}|}{n}\right)\right)\right]
\end{align}
Summing Eq.~\ref{si:eq:moment_p1_final_step_summation_step_3} over path steps $\bm{z}^{\left[\pm 1\right]}$ yields:
\begin{align}
    M_{\bm{q}}(1/n) & = \left\langle \prod_{j \in [k]}\left(z_j^{[2]}z_j^{[1]}\right)^{q_j} \right\rangle_{\mu(\bm{z}; n)}\nonumber\\
    & = \sum_{K_{\mathrm{o}} \subset J_{\mathrm{o}}\left(\bm{q}\right)}\cos(2\beta_1)^{|K_{\mathrm{o}}|}\left(-i\sin(2\beta_1)\right)^{\left|J_{\mathrm{o}}\left(\bm{q}\right)\right| - |K_{\mathrm{o}}|}\exp\left[-n\gamma_1^2\left(\xi(1) - \xi\left(1 - 2\frac{|J_{\mathrm{o}}\left(\bm{q}\right)| - |K_{\mathrm{o}}|}{n}\right)\right)\right]\nonumber\\
    & = \sum_{0 \leq k_{\mathrm{o}} \leq \left|J_{\mathrm{o}}\left(\bm{q}\right)\right|}\binom{\left|J_{\mathrm{o}}\left(\bm{q}\right)\right|}{k_{\mathrm{o}}}\cos(2\beta_1)^{k_{\mathrm{o}}}\left(-i\sin(2\beta_1)\right)^{\left|J_{\mathrm{o}}\left(\bm{q}\right)\right| - k_{\mathrm{o}}}\exp\left[-n\gamma_1^2\left(\xi(1) - \xi\left(1 - 2\frac{|J_{\mathrm{o}}\left(\bm{q}\right)| - k_{\mathrm{o}}}{n}\right)\right)\right].\label{si:eq:energy_density_p1_step_1}
\end{align}
Plugging this moment expression into Eq.~\ref{si:eq:path_integral_expectation_expansion} yields:
\begin{align}
    M(1/n) & = \sum_{1 \leq q \leq q_{\max}}\frac{c_q^2}{n^q}\sum_{1 \leq k \leq q}\binom{n}{k}\sum_{\substack{\bm{q} \in \mathbb{Z}_{\geq 1}^k\\|\bm{q}| = q}}\binom{q}{\bm{q}}\sum_{0 \leq k_{\mathrm{o}} \leq \left|J_{\mathrm{o}}\left(\bm{q}\right)\right|}\binom{\left|J_{\mathrm{o}}\left(\bm{q}\right)\right|}{k_{\mathrm{o}}}\cos(2\beta_1)^{k_{\mathrm{o}}}\left(-i\sin(2\beta_1)\right)^{\left|J_{\mathrm{o}}\left(\bm{q}\right)\right| - k_{\mathrm{o}}}\nonumber\\[-3pt]
    & \hspace*{180px} \times \exp\left[-n\gamma_1^2\left(\xi(1) - \xi\left(1 - 2\frac{|J_{\mathrm{o}}\left(\bm{q}\right)| - k_{\mathrm{o}}}{n}\right)\right)\right].\label{si:eq:path_integral_expectation_expansion_step_1}
\end{align}
The innermost summation only depends on $\bm{q}$ through $\left|J_{\mathrm{o}}\left(\bm{q}\right)\right|$. One may therefore replace the summation over $\bm{q}$ by summing $\binom{q}{\bm{q}}$ on each slice $\left|J_{\mathrm{o}}\left(\bm{q}\right)\right| = j_{\mathrm{o}}$ for $0 \leq j_{\mathrm{o}} \leq k$. The following Lemma provides the required sum:

\begin{lemma}[Parity-conditioned sum of multinomial coefficients]
\label{si:lemma:parity_constrained_multinomial_sum}
For $q \in \mathbb{Z}_{\geq 1}$ and $0 \leq j_{\mathrm{o}} \leq k$, the following analytic representation of the combinatorial sum holds:
\begin{align}
    \sum_{\substack{\bm{q} \in \mathbb{Z}_{\geq 1}^k\\|\bm{q}| = q\\\left|\left\{j \in [k]\,:\,q_j\,\textrm{odd}\right\}\right| = j_{\mathrm{o}}}}\binom{q}{\bm{q}} & = 2^k\binom{k}{j_{\mathrm{o}}}q!\left[w^q\right]\left(\cosh\left(\frac{w}{2}\right)^{j_{\mathrm{o}}}\sinh\left(\frac{w}{2}\right)^{2k - j_{\mathrm{o}}}\right),
\end{align}
where $[w^q]g(w)$ means coefficient $w^q$ of the power series expansion of analytic function $g(w)$ around $w = 0$.
\begin{proof}
We partition the combinatorial sum according to subset indices $K_{\mathrm{o}} \subset [k]$ such that all $q_j$, $j \in K_{\mathrm{o}}$, are odd, and all $q_j$, $j \in [k] - K_{\mathrm{o}}$, are even.
\begin{align}
    c_{q, j_{\mathrm{o}}} & := \sum_{\substack{\bm{q} \in \mathbb{Z}_{\geq 1}^k\\|\bm{q}| = q,\,\left|\left\{j \in [k]\,:\,q_j\,\textrm{odd}\right\}\right| = j_{\mathrm{o}}}}\binom{q}{\bm{q}}\nonumber\\
    & = \sum_{\substack{K_{\mathrm{o}} \subset [k]\\|K_{\mathrm{o}}| = j_{\mathrm{o}}}}\sum_{\substack{\bm{q} \in \mathbb{Z}_{\geq 1}^k\\|\bm{q}| = q\\\bm{q}_{K_{\mathrm{o}}}\,\textrm{odd}\\\bm{q}_{[k] - K_{\mathrm{o}}}\,\textrm{even}}}\frac{q!}{\prod\limits_{j \in K_{\mathrm{o}}}q_j!\prod\limits_{j \in [k] - K_{\mathrm{o}}}q_j!}.
\end{align}
From the above expansion, the exponential generating function of sequence $\left(c_{q, j_{\mathrm{o}}}\right)_{q \geq 1}$ is given by:
\begin{align}
    g\left(w\right) & := \sum_{q \geq 1}c_{q, j_{\mathrm{o}}}\frac{w^q}{q!}\nonumber\\
    & = \sum_{\substack{K_{\mathrm{o}} \subset [k]\\|K_{\mathrm{o}}| = j_{\mathrm{o}}}}\sum_{\substack{\bm{q} \in \mathbb{Z}_{\geq 1}^k\\\bm{q}_{K_{\mathrm{o}}}\,\textrm{odd}\\\bm{q}_{[k] - K_{\mathrm{o}}}\,\textrm{even}}}\frac{w^{\left|\bm{q}\right|}}{\prod\limits_{j \in K_{\mathrm{o}}}q_j!\prod\limits_{j \in [k] - K_{\mathrm{o}}}q_j!}\nonumber\\
    & = \sum_{\substack{K_{\mathrm{o}} \subset [k]\\|K_{\mathrm{o}}| = j_{\mathrm{o}}}}\left(\sum_{q_{\mathrm{o}} \geq 1\,\textrm{odd}}\frac{w^{q_{\mathrm{o}}}}{q_{\mathrm{o}}!}\right)^{\left|K_{\mathrm{o}}\right|}\left(\sum_{q_{\mathrm{e}} \geq 1\,\textrm{even}}\frac{w^{q_{\mathrm{e}}}}{q_{\mathrm{e}}!}\right)^{k - \left|K_{\mathrm{o}}\right|}\nonumber\\
    & =  \sum_{\substack{K_{\mathrm{o}} \subset [k]\\|K_{\mathrm{o}}| = j_{\mathrm{o}}}}\sinh\left(w\right)^{\left|K_{\mathrm{o}}\right|}\left(\cosh(w) - 1\right)^{k - \left|K_{\mathrm{o}}\right|}\nonumber\\
    & = \binom{k}{j_{\mathrm{o}}}\sinh\left(w\right)^{j_{\mathrm{o}}}\left(\cosh(w) - 1\right)^{k - j_{\mathrm{o}}}\nonumber\\
    & = 2^k\binom{k}{j_{\mathrm{o}}}\cosh\left(\frac{w}{2}\right)^{j_{\mathrm{o}}}\sinh\left(\frac{w}{2}\right)^{2k - j_{\mathrm{o}}}.
\end{align}
\end{proof}
\end{lemma}

Plugging Lemma~\ref{si:lemma:parity_constrained_multinomial_sum}'s combinatorial formula into Eq.~\ref{si:eq:path_integral_expectation_expansion_step_1} yields,
\begin{align}
    M(1/n) & = \sum_{\substack{1 \leq q \leq q_{\max}\\1 \leq k \leq q\\0 \leq j_{\mathrm{o}} \leq k\\0 \leq k_{\mathrm{o}} \leq j_{\mathrm{o}}}}\frac{q!c_q^2}{n^q}2^k\binom{n}{k}\binom{k}{j_{\mathrm{o}}}\binom{j_{\mathrm{o}}}{k_{\mathrm{o}}}\cos(2\beta_1)^{k_{\mathrm{o}}}\left(-i\sin(2\beta_1)\right)^{j_{\mathrm{o}} - k_{\mathrm{o}}}\exp\left[-n\gamma_1^2\left(\xi(1) - \xi\left(1 - 2\frac{j_{\mathrm{o}} - k_{\mathrm{o}}}{n}\right)\right)\right]\nonumber\\[-25pt]
    & \hspace*{60px} \times \left[w^q\right]\left(\cosh\left(\frac{w}{2}\right)^{j_{\mathrm{o}}}\sinh\left(\frac{w}{2}\right)^{2k - j_{\mathrm{o}}}\right).\label{si:eq:path_integral_expectation_expansion_final_expression_1}
\end{align}
Rearranging binomial coefficients:
\begin{align}
    \binom{n}{k}\binom{k}{j_{\mathrm{o}}} & = \frac{n!}{(n - k)!j_{\mathrm{o}}!\left(k - j_{\mathrm{o}}\right)!} = \frac{n!}{\left((n - j_{\mathrm{o}}) - \left(k - j_{\mathrm{o}}\right)\right)!\left(k - j_{\mathrm{o}}\right)!j_{\mathrm{o}}!},
\end{align}
the above can be partially summed over $k$, yielding alternative expression
\begin{align}
    M(1/n) & = \sum_{\substack{1 \leq q \leq q_{\max}\\0 \leq j_{\mathrm{o}} \leq q\\0 \leq k_{\mathrm{o}} \leq j_{\mathrm{o}}}}\frac{q!c_q^2}{n^q}\binom{n}{j_{\mathrm{o}}}\binom{j_{\mathrm{o}}}{k_{\mathrm{o}}}\cos(2\beta_1)^{k_{\mathrm{o}}}\left(-i\sin(2\beta_1)\right)^{j_{\mathrm{o}} - k_{\mathrm{o}}}\exp\left[-n\gamma_1^2\left(\xi(1) - \xi\left(1 - 2\frac{j_{\mathrm{o}} - k_{\mathrm{o}}}{n}\right)\right)\right]\nonumber\\[-15pt]
    & \hspace*{55px} \times \left[w^q\right]\left(\sinh\left(w\right)^{j_{\mathrm{o}}}\cosh\left(w\right)^{n - j_{\mathrm{o}}}\right)\nonumber\\
    & = \sum_{\substack{1 \leq q \leq q_{\max}\\0 \leq j_{\mathrm{o}} \leq q\\0 \leq k_{\mathrm{o}} \leq j_{\mathrm{o}}}}c_q^2\binom{j_{\mathrm{o}}}{k_{\mathrm{o}}}\cos(2\beta_1)^{k_{\mathrm{o}}}\left(-i\sin(2\beta_1)\right)^{j_{\mathrm{o}} - k_{\mathrm{o}}}\exp\left[-n\gamma_1^2\left(\xi(1) - \xi\left(1 - 2\frac{j_{\mathrm{o}} - k_{\mathrm{o}}}{n}\right)\right)\right]P_{q, j_{\mathrm{o}}}\left(1/n\right),\label{si:eq:path_integral_expectation_expansion_final_expression_2}
\end{align}
where
\begin{align}
    P_{q, j_{\mathrm{o}}}\left(1/n\right) & := q!n^{-q}\binom{n}{j_{\mathrm{o}}}\left[w^q\right]\left(\sinh(w)^{j_{\mathrm{o}}}\cosh(w)^{n - j_{\mathrm{o}}}\right),\label{si:eq:parity_conditioned_multinomial_sum_polynomial_definition}
\end{align}
is a polynomial in $1/n$ of degree at most $q$, which we show in the following Lemma:

\begin{lemma}[Parity-conditioned sum of multinomial coefficients as polynomial recursion]
\label{si:lemma:parity_conditioned_multinomial_sum_polynomial_evaluation}
The quantity $P_{q, j_{\mathrm{o}}}$, defined by generating function in Eq.~\ref{si:eq:parity_conditioned_multinomial_sum_polynomial_definition}, is a polynomial in $1/n$ of degree at most $q$. The polynomials can be computed recursively in $q$ by:
\begin{align}
    P_{0, j_{\mathrm{o}}}\left(x\right) & = \bm{1}\left[j_{\mathrm{o}} = 0\right],\\
    P_{q + 1, j_{\mathrm{o}}}\left(x\right) & = \left(1 - \left(j_{\mathrm{o}} - 1\right)x\right)P_{q, j_{\mathrm{o}} - 1}\left(x\right) + \left(j_{\mathrm{o}} + 1\right)xP_{q, j_{\mathrm{o}} + 1}\left(x\right), \qquad q \geq 0.
\end{align}
Given a fixed evaluation point $x$, the above recursion allows one to compute all $P_{q, j_{\mathrm{o}}}(x)$, $0 \leq j_{\mathrm{o}} \leq q_{\max}$ using $\mathcal{O}(q_{\max}^2)$ arithmetic operations. Conventionally, and consistent with the above recursion, we also let $P_{q, j_{\mathrm{o}}}\left(x\right) := 0$ for all $j_{\mathrm{o}} < 0$ or $j_{\mathrm{o}} > q$. Polynomials $P_{q, j_{\mathrm{o}}}\left(x\right)$ further satisfy $P_{q, j_{\mathrm{o}}}\left(x\right) = 0$ for $q \not\equiv j_{\mathrm{o}}\,(\mathrm{mod}\,2)$, and $P_{q, j_{\mathrm{o}}}\left(x\right) = \mathcal{O}\left(x^{(q - j_{\mathrm{o}})/2}\right)$ for $q \geq j_{\mathrm{o}}$, $q \equiv j_{\mathrm{o}}\,(\mathrm{mod}\,2)$.
\begin{proof}
We verify the initialization by evaluating the right-hand side of Eq.~\ref{si:eq:parity_conditioned_multinomial_sum_polynomial_definition} at $q = 0$:
\begin{align}
    \binom{n}{j_{\mathrm{o}}}\left[w^0\right]\left(\sinh(w)^{j_{\mathrm{o}}}\cosh(w)^{n - j_{\mathrm{o}}}\right) = \binom{n}{j_{\mathrm{o}}}\bm{1}\left[j_{\mathrm{o}} = 0\right] = \bm{1}\left[j_{\mathrm{o}} = 0\right],
\end{align}
which is the claimed polynomial. To derive the recursion, introduce for all $j_{\mathrm{o}}$ the generating function in $q$ of quantity defined in Eq.~\ref{si:eq:parity_conditioned_multinomial_sum_polynomial_definition}:
\begin{align}
    g_{j_{\mathrm{o}}}\left(v\right) & := \sum_{q \geq 0}\frac{v^q}{q!}P_{q, j_{\mathrm{o}}}\left(1/n\right)\nonumber\\
    & = \binom{n}{j_{\mathrm{o}}}\sum_{q \geq 0}\left(\frac{v}{n}\right)^q\left[w^q\right]\left(\sinh(w)^{j_{\mathrm{o}}}\cosh(w)^{n - j_{\mathrm{o}}}\right)\nonumber\\
    & = \binom{n}{j_{\mathrm{o}}}\sinh\left(\frac{v}{n}\right)^{j_{\mathrm{o}}}\cosh\left(\frac{v}{n}\right)^{n - j_{\mathrm{o}}}.
\end{align}
By definition of the generating function, $P_{q, j_{\mathrm{o}}} = q!\left[v^q\right]g_{j_{\mathrm{o}}}\left(v\right)$ and $P_{q + 1, j_{\mathrm{o}}} = q!\left[v^q\right]g_{j_{\mathrm{o}}}'\left(v\right)$. We then obtain the linear recursion in $q$ by deriving a linear relation between the derivative of the generating function and the generating function itself:
\begin{align}
    g_{j_{\mathrm{o}}}'\left(v\right) & = \binom{n}{j_{\mathrm{o}}}\frac{j_{\mathrm{o}}}{n}\sinh\left(\frac{v}{n}\right)^{j_{\mathrm{o}} - 1}\cosh\left(\frac{v}{n}\right)^{n - j_{\mathrm{o}} + 1} + \binom{n}{j_{\mathrm{o}}}\frac{n - j_{\mathrm{o}}}{n}\sinh\left(\frac{v}{n}\right)^{j_{\mathrm{o}} + 1}\cosh\left(\frac{v}{n}\right)^{n - j_{\mathrm{o}} - 1}\nonumber\\
    & = \frac{n - j_{\mathrm{o}} + 1}{n}\binom{n}{j_{\mathrm{o}} - 1}\sinh\left(\frac{v}{n}\right)^{j_{\mathrm{o}} - 1}\cosh\left(\frac{v}{n}\right)^{n - j_{\mathrm{o}} + 1}\nonumber\\
    & \hspace*{20px} + \frac{j_{\mathrm{o}} + 1}{n}\binom{n}{j_{\mathrm{o}} + 1}\sinh\left(\frac{v}{n}\right)^{j_{\mathrm{o}} + 1}\cosh\left(\frac{v}{n}\right)^{n - j_{\mathrm{o}} - 1}\nonumber\\
    & = \left(1 - \frac{j_{\mathrm{o}} - 1}{n}\right)g_{j_{\mathrm{o}} - 1}\left(v\right) + \frac{j_{\mathrm{o}} + 1}{n}g_{j_{\mathrm{o}} + 1}\left(v\right),
\end{align}
which gives the desired polynomial recursion after extracting generating function coefficients.

We now verify the parity properties inductively in $q \geq 0$ using the polynomial recursion. At $q = 0$, the statement is $P_{0, 0}\left(x\right) = \mathcal{O}\left(x^{(0 - 0)/2}\right) = \mathcal{O}\left(1\right)$, which holds since $P_{0, 0}\left(x\right) = 1$. Next, assume the statement holds through level $q$ and consider $0 \leq j_{\mathrm{o}} \leq q + 1$. From the recursion,
\begin{align}
    P_{q + 1, j_{\mathrm{o}}}\left(x\right) & = \left(1 - \left(j_{\mathrm{o}} - 1\right)x\right)P_{q, j_{\mathrm{o}} - 1}\left(x\right) + \left(j_{\mathrm{o}}+ 1\right)xP_{q, j_{\mathrm{o}} + 1}\left(x\right).
\end{align}
Assume the left-hand side polynomial indices are of even type: $(q + 1) - j_{\mathrm{o}} \equiv 0\,(\mathrm{mod}\,2)$. Then, the indices of the right-hand side polynomials are also of even types, and by the induction hypothesis,
\begin{align}
    P_{q + 1, j_{\mathrm{o}}}\left(x\right) & = \left(1 - (j_{\mathrm{o}} - 1)x\right)\mathcal{O}\left(x^{\left(q - j_{\mathrm{o}} + 1\right)/2}\right) + \left(j_{\mathrm{o}} + 1\right)x\mathcal{O}\left(x^{\left(q - j_{\mathrm{o}} - 1\right)/2}\right)\nonumber\\
    & = \mathcal{O}\left(x^{\left(\left(q - j_{\mathrm{o}} + 1\right)/2\right)}\right).
\end{align}
Note edge case $j_{\mathrm{o}} = 0$ is also covered by the above equalities since $P_{q, j_{\mathrm{o}} - 1}\left(x\right) = P_{q, -1}\left(x\right) = 0$. The analysis for $(q + 1, j_{\mathrm{o}})$ of odd type follows similarly from the recursion. This completes the induction step.
\end{proof}
\end{lemma}

We now describe an explicit evaluation procedure of complexity $\mathcal{O}\left(q_{\max}^2\right)$ for the finite-size energy density. For that purpose, it will be convenient to rewrite the path integral measure moment derived in Eq.~\ref{si:eq:path_integral_expectation_expansion_final_expression_2} as:
\begin{align}
    M(1/n)  & = \sum_{\substack{1 \leq q \leq q_{\max}\\0 \leq j_{\mathrm{o}} \leq q}}c_q^2M_{j_{\mathrm{o}}}\left(1/n\right)P_{q, j_{\mathrm{o}}}\left(1/n\right),\label{si:eq:moment_p1_final_formula}
\end{align}
where
\begin{align}
    M_{j_{\mathrm{o}}}\left(1/n\right) & := \sum_{0 \leq k_{\mathrm{o}} \leq j_{\mathrm{o}}}\binom{j_{\mathrm{o}}}{k_{\mathrm{o}}}\cos(2\beta_1)^{k_{\mathrm{o}}}\left(-i\sin(2\beta_1)\right)^{j_{\mathrm{o}} - k_{\mathrm{o}}}E_{j_{\mathrm{o}} - k_{\mathrm{o}}}\left(1/n\right),\label{si:eq:moment_p1_final_formula_jo_slice}\\
    E_d\left(1/n\right) & := \exp\left(-n\gamma_1^2\left(\xi(1) - \xi\left(1 - \frac{2d}{n}\right)\right)\right)\label{si:eq:moment_p1_final_formula_exp_polynomial},
\end{align}
Fix size $n$ fixed throughout the procedure. The evaluation steps are as follows:
\begin{itemize}
    \item Evaluate $E_d\left(1/n\right)$ for all $0 \leq d \leq q_{\max}$. Each evaluation requires $\mathcal{O}\left(\mathrm{deg}(\xi)\right) = \mathcal{O}\left(q_{\max}\right)$ arithmetic operations, giving a total $\mathcal{O}\left(q_{\max}^2\right)$ arithmetic operations.
    \item Given previously computed $E_d\left(1/n\right)$, evaluate $M_{j_{\mathrm{o}}}\left(1/n\right)$ for all $0 \leq j_{\mathrm{o}} \leq q_{\max}$ in $\mathcal{O}\left(q_{\max}^2\right)$ arithmetic operations.
    \item Using Lemma~\ref{si:lemma:parity_conditioned_multinomial_sum_polynomial_evaluation}, compute polynomial evaluations $P_{q, j_{\mathrm{o}}}\left(1/n\right)$ for all $0 \leq q \leq q_{\max}$ and $0 \leq j_{\mathrm{o}} \leq q$ using $\mathcal{O}\left(q_{\max}^2\right)$ total arithmetic operations.
    \item Plug in precomputed $M_{j_{\mathrm{o}}}\left(1/n\right)$ and $P_{q, j_{\mathrm{o}}}\left(1/n\right)$ into Eq.~\ref{si:eq:moment_p1_final_formula} to evaluate moment $M(1/n)$ in $\mathcal{O}\left(q_{\max}^2\right)$ arithmetic operations.
\end{itemize}

\subsection{Finite-size correction coefficients}
\label{si:sec:energy_density_p1_coefficients}

We now expand the energy density from Section~\ref{si:sec:energy_density_p1_finite_size} in powers of $1/n$. From Eq.~\ref{si:eq:energy_density_p1}, it is sufficient to derive an asymptotic expansion of $M(1/n)$. For that purpose, we regard this moment as an entire function of a complex variable $w \in \mathbb{C}$, evaluated at $w = 1/n$, where
\begin{align}
    M\left(w\right) & := \sum_{\substack{1 \leq q \leq q_{\max}\\0 \leq j_{\mathrm{o}} \leq q}}c_q^2M_{j_{\mathrm{o}}}\left(w\right)P_{q, j_{\mathrm{o}}}\left(w\right),\\
    M_{j_{\mathrm{o}}}\left(w\right) & := \sum_{0 \leq k_{\mathrm{o}} \leq j_{\mathrm{o}}}\binom{j_{\mathrm{o}}}{k_{\mathrm{o}}}\cos(2\beta_1)^{k_{\mathrm{o}}}\left(-i\sin(2\beta_1)\right)^{j_{\mathrm{o}} - k_{\mathrm{o}}}E_{j_{\mathrm{o}} - k_{\mathrm{o}}}\left(w\right),\\
    E_{d}\left(w\right) & := \exp\left(H_d\left(w\right)\right),\\
    H_d\left(w\right) & := -\frac{\gamma_1^2}{w}\left(\xi(1) - \xi\left(1 - 2dw\right)\right),
\end{align}
where $H\left(w\right)$ is a polynomial. Unlike Eqns.~\ref{si:eq:moment_p1_final_formula}, \ref{si:eq:moment_p1_final_formula_jo_slice}, \ref{si:eq:moment_p1_final_formula_exp_polynomial} defining a sequence, the above equations define entire functions of a complex variable. By Taylor expansion at the origin,
\begin{align}
    M\left(1/n\right) & = \sum_{d \geq 0}\frac{M^{(d)}(0)}{d!}\frac{1}{n^d},
\end{align}
and the asymptotic expansion reduces to evaluating derivatives of $M\left(w\right)$ at $w = 0$. We specifically discuss the complexity of evaluating the finite-size correction of order $n^{-\ell}$. By Leibniz's rule, the corresponding derivative is:
\begin{align}
    M^{(\ell)}\left(0\right) & = \sum_{\substack{1 \leq q \leq q_{\max}\\0 \leq j_{\mathrm{o}} \leq q\\0 \leq l \leq \ell}}\binom{\ell}{l}c_q^2M^{(\ell - l)}_{j_{\mathrm{o}}}\left(0\right)P^{(l)}_{q, j_{\mathrm{o}}}\left(0\right)
\end{align}
By the parity property of polynomials $P_{q, j_{\mathrm{o}}}\left(x\right)$ (Lemma~\ref{si:lemma:parity_conditioned_multinomial_sum_polynomial_evaluation}): $P_{q, j_{\mathrm{o}}}\left(x\right) = 0$ for $q - j_{\mathrm{o}}$ odd, $P_{q, j_{\mathrm{o}}}\left(x\right) = \mathcal{O}\left(x^{(q - j_{\mathrm{o}})/2}\right)$ for $q - j_{\mathrm{o}}$ even, the above summation can be restricted to $l \geq (q - j_{\mathrm{o}})/2$, i.e. $\Delta_{\mathrm{o}} := q - j_{\mathrm{o}} \leq 2l$:
\begin{align}
    M^{(\ell)}(0) & = \sum_{\substack{1 \leq q \leq q_{\max}\\0 \leq l \leq \ell\\0 \leq \Delta_{\mathrm{o}} \leq \min(2l, q)}}\binom{\ell}{l}c_q^2M^{(\ell - l)}_{q - \Delta_{\mathrm{o}}}\left(0\right)P^{(l)}_{q, q - \Delta_{\mathrm{o}}}\left(0\right).\label{si:eq:moment_p1_derivative}
\end{align}
The above sum has $\mathcal{O}\left(\min(q_{\max}^2\ell, q_{\max}\ell^2)\right)$ terms. It remains to precompute derivatives of $M_j$ and $P_{q, j}$. For $M_j$,
\begin{align}
    M^{(l)}_{j}\left(0\right) & := \sum_{0 \leq k \leq j}\binom{j}{k}\cos(2\beta_1)^{k}\left(-i\sin(2\beta_1)\right)^{j - k}E^{(l)}_{j - k}\left(0\right).\label{si:eq:moment_p1_derivative_exp_polynomial_contribution}
\end{align}

\paragraph{Evaluation of contributions $M_j^{(l)}\left(0\right)$}\mbox{}

We first show how to precompute all quantities $M_j^{(l)}(0)$ entering Eq.~\ref{si:eq:moment_p1_derivative}, satisfying $0 \leq j \leq q_{\max}$ and $0 \leq l \leq \ell$. To do so, we exploit structure of derivatives $E_d^{(l)}\left(0\right)$, $0 \leq d \leq q_{\max}$, $0 \leq l \leq \ell$. From 
\begin{align}
    E_d\left(w\right) & = \exp\left(H_d\left(w\right)\right)\nonumber\\
    & = \exp\left(-\frac{\gamma_1^2}{w}\left(\xi(1) - \xi\left(1 - 2dw\right)\right)\right)\nonumber\\
    & = \exp\left(\frac{\gamma_1^2}{w}\sum_{m \geq 1}\frac{\xi^{(m)}(1)}{m!}(-2dw)^m\right)\nonumber\\
    & = \exp\left(\gamma_1^2\sum_{m \geq 1}\frac{\xi^{(m)}(1)}{m!}(-2d)^mw^{m - 1}\right)\nonumber\\
    & = e^{-2\xi'(1)\gamma_1^2d}\exp\left(\gamma_1^2\sum_{m \geq 2}\frac{\xi^{(m)}(1)}{m!}(-2d)^mw^{m - 1}\right),
\end{align}
we infer $E_d^{(l)}\left(0\right) = e^{-2\xi'(1)\gamma_1^2d}F_l\left(d\right)$, where $F_l(w)$ is a polynomial of degree at most $2l$. Polynomials $F_l$, $0 \leq l \leq \ell$, can be determined recursively by computing
\begin{align}
    E_d^{(l + 1)}\left(0\right) & = \frac{\mathrm{d}^{l + 1}E_d\left(w\right)}{\mathrm{d}w^{l + 1}}\Bigg|_{w = 0}\nonumber\\
    & = \frac{\mathrm{d}^{l}E_d'\left(w\right)}{\mathrm{d}w^{l}}\Bigg|_{w = 0}\nonumber\\
    & = \frac{\mathrm{d}^{l}\left(H_d'(w)E_d(w)\right)}{\mathrm{d}w^{l}}\Bigg|_{w = 0}\nonumber\\
    & = \sum_{0 \leq m \leq l}\binom{l}{m}H_d^{(m + 1)}(0)E_d^{(l - m)}\left(0\right)\nonumber\\
    & = \sum_{0 \leq m \leq l}\binom{l}{m}\gamma_1^2\frac{(-2d)^{m + 2}\xi^{(m + 2)}(1)}{m + 2}e^{-2\xi'(1)\gamma_1^2d}F_{l - m}\left(d\right),
\end{align}
yielding 
\begin{align}
    F_{l + 1}\left(d\right) & = \gamma_1^2\sum_{0 \leq m \leq \min(l, q_{\max} - 2)}\binom{l}{m}\frac{(-2d)^{m + 2}\xi^{(m + 2)}(1)}{m + 2}F_{l - m}\left(d\right),
\end{align}
with initialization
\begin{align}
    F_0\left(w\right) & = 1.
\end{align}
From the above recursion, all polynomials $F_l$, $0 \leq l \leq \ell$ can be determined by their coefficient lists using $\mathcal{O}\left(\min\left(\ell^3, q_{\max}\ell^2\right)\right)$ arithmetic operations. Referring back to Eq.~\ref{si:eq:moment_p1_derivative_exp_polynomial_contribution}, we then compute
\begin{align}
    \widetilde{M}_{j, l} & := \sum_{0 \leq k \leq j}\binom{j}{k}\cos(2\beta_1)^k\left(-i\sin(2\beta_1)\right)^{j - k}e^{-2\xi'(1)\gamma_1^2(j - k)}(j - k)^l
\end{align}
for all $0 \leq j \leq q_{\max}$ and $0 \leq l \leq \ell$. For each $j, l$, this can be done by decomposing polynomial $x^l$ in the falling-factorial basis $x, x(x - 1), x(x - 1)(x - 2), \ldots$ and letting $x = (j - k)$, breaking down the computation into $l$ terms. Each such term can then be evaluated using the standard binomial theorem. For instance,
\begin{align}
    & \sum_{0 \leq k \leq j}\binom{j}{k}\cos(2\beta_1)^k\left(-i\sin(2\beta_1)\right)^{j - k}e^{-2\xi'(1)\gamma_1^2(j - k)}(j - k)(j - k - 1)\nonumber\\
    & = j(j - 1)\left(-i\sin(2\beta_1)e^{-2\xi'(1)\gamma_1^2}\right)^2\left(\cos(2\beta_1) - i\sin\left(2\beta_1\right)e^{-2\xi'(1)\gamma_1^2}\right)^{j - 2}.
\end{align}
Assuming all relevant powers of $\cos(2\beta_1), \sin(2\beta_1)e^{-2\xi'(1)\gamma_1^2}, \cos(2\beta_1) - i\sin\left(2\beta_1\right)e^{-2\xi'(1)\gamma_1^2}$ precomputed for a total cost of $\mathcal{O}\left(q_{\max}\right)$, computing a single $\widetilde{M}_{j, l}$ requires $\mathcal{O}(\ell)$ operations. Computing all $\widetilde{M}_{j, l}$ then requires $\mathcal{O}\left(q_{\max}\ell^2\right)$ operations. Finally, the required $M^{(l)}_j(0)$ can be computed from these precomputed $\widetilde{M}_{j, l}$. Explicitly, introducing notation for polynomial $F_l$ coefficients:
\begin{align}
    F_l\left(w\right) & = \sum_{0 \leq m \leq 2l}f_{l, m}w^m,
\end{align}
it holds
\begin{align}
    M^{(l)}_j(0) & = \sum_{0 \leq m \leq 2l}f_{l, m}\widetilde{M}_{j, m}.
\end{align}
Computing all $M^{(l)}_j(0)$, $0 \leq j \leq q_{\max}$, $0 \leq l \leq \ell$, from the above formula requires $\mathcal{O}\left(q_{\max}\ell^2\right)$ operations.

\paragraph{Precomputation of parity polynomials derivatives}\mbox{}

We now discuss the precomputation of $P_{q, j}$ polynomial derivatives. We need the following Corollary of Lemma~\ref{si:lemma:parity_conditioned_multinomial_sum_polynomial_evaluation}:

\begin{corollary}[Computing derivatives of sum-over-parity-polynomial]
\label{si:cor:parity_conditioned_multinomial_sum_polynomial_derivatives_evaluation}
Let $\ell$ a maximum derivative order and $\Delta$ a maximum lag between the two indices $q, j$ of polynomial $P_{q, j}\left(x\right)$. Then, all derivatives of bounded order $\ell$ for polynomials of bounded index lag $\Delta$:
\begin{align}
    \left(P_{q, j}^{(l)}\left(0\right)\right)_{\substack{1 \leq q \leq q_{\max}\\q - \Delta + 1 \leq j \leq q\\0 \leq l \leq \ell}}
\end{align}
can be evaluated in time $\mathcal{O}\left(q_{\max}\ell\Delta\right)$. More specifically, it is sufficient to evaluate
\begin{align}
    \left(P_{q, j}^{(l)}\left(0\right)\right)_{\substack{1 \leq q \leq q_{\max}\\q - \Delta + 1 \leq j \leq q\\(q - j)/2 \leq l \leq \ell}},
\end{align}
as derivatives vanish at small differentiation order:
\begin{align}
    P^{(l)}_{q, j}\left(0\right) & = 0, \qquad \forall \quad 1 \leq q \leq q_{\max}, \quad q - \Delta + 1 \leq j \leq q, \quad 0 \leq l < (q - j)/2.
\end{align}
\begin{proof}
Differentiating $l$ times the recursion from Lemma~\ref{si:lemma:parity_conditioned_multinomial_sum_polynomial_evaluation} using Leibniz's formula gives:
\begin{align}
    P_{q + 1, j}^{(l)}\left(x\right) & = \left(1 - (j - 1)x\right)P^{(l)}_{q, j - 1}\left(x\right) - l(j - 1)P_{q, j - 1}^{(l - 1)}\left(x\right) + (j + 1)xP^{(l)}_{q, j + 1}\left(x\right) + l(j + 1)P^{(l - 1)}_{q, j + 1}\left(x\right).\label{si:eq:parity_polynomial_recursion_differentiated}
\end{align}
Evaluating at $0$:
\begin{align}
    P_{q + 1, j}^{(l)}\left(0\right) & = P^{(l)}_{q, j - 1}\left(0\right) - l(j - 1)P_{q, j - 1}^{(l - 1)}\left(0\right) + l(j + 1)P^{(l - 1)}_{q, j + 1}\left(0\right).\label{si:eq:parity_polynomial_recursion_differentiated_evaluated}
\end{align}
It is sufficient to restrict to indices $(q + 1, j)$ of same parity, since for opposite parity, $P_{q + 1, j}\left(x\right) = 0$; this parity is preserved by the recursion. The above allows to compute derivatives $P_{q, j}^{(l)}\left(0\right)$ for all $0 \leq l \leq \ell$, and $0 \leq j \leq q$, recursively in $q$. Given vanishing of low-degree terms (Lemma~\ref{si:lemma:parity_conditioned_multinomial_sum_polynomial_evaluation}): $P_{q + 1, j}\left(x\right) = \mathcal{O}\left(x^{(q + 1 - j)/2}\right)$ for $(q + 1, j)$ of same parity, the only possibly nonzero derivatives at level $(q + 1)$ are
\begin{align}
    \left(P^{(l)}_{q + 1, j}\left(0\right)\right)_{\substack{q + 1 - \Delta + 1 \leq j \leq q + 1\\(q + 1 - j)/2 \leq l \leq \ell}}.\label{si:eq:parity_polynomial_step_restricted_derivatives}
\end{align}
We now observe recursion Eq.~\ref{si:eq:parity_polynomial_recursion_differentiated_evaluated} relates this restricted set of derivatives. Indeed, assume indices $(q + 1, j, l)$ on the left-hand side satisfy
\begin{align}
    \left\{\begin{array}{ccccc}
        q + 1 - \Delta + 1 & \leq & j & \leq & q + 1\\
        (q + 1 - j)/2 & \leq & l & \leq & \ell,
    \end{array}\right.,
\end{align}
indices on the right-hand side then satisfy
\begin{align}
    & \left\{\begin{array}{ccccc}
        q - \Delta + 1 & \leq & j - 1 & \leq & q\\
        (q - (j - 1))/2 & \leq & l & \leq & \ell,
    \end{array}\right.,\label{si:eq:parity_polynomial_restricted_derivatives_term_1_implied_restriction}\\
    & \left\{\begin{array}{ccccc}
        q - \Delta + 1 & \leq & j - 1 & \leq & q\\
        (q - (j - 1))/2 - 1 & \leq & l - 1 & \leq & \ell - 1,
    \end{array}\right.,\label{si:eq:parity_polynomial_restricted_derivatives_term_2_implied_restriction}\\
    & \left\{\begin{array}{ccccc}
        q - \Delta + 1 & \leq & j + 1 & \leq & q + 2\\
        (q - (j + 1))/2 & \leq & l - 1 & \leq & \ell - 1,
    \end{array}\right.\label{si:eq:parity_polynomial_restricted_derivatives_term_3_implied_restriction}
\end{align}
The second and third set of indices may violate the index restriction invariant of Eq.~\ref{si:eq:parity_polynomial_step_restricted_derivatives} at previous level $q$, i.e. inequalities:
\begin{align}
    & \left\{\begin{array}{ccccc}
        q - \Delta + 1 & \leq & j - 1 & \leq & q\\
        (q - (j - 1))/2 & \leq & l & \leq & \ell,
    \end{array}\right.,\label{si:eq:parity_polynomial_restricted_derivatives_term_1_ideal_restriction}\\
    & \left\{\begin{array}{ccccc}
        q - \Delta + 1 & \leq & j - 1 & \leq & q\\
        (q - (j - 1))/2 & \leq & l - 1 & \leq & \ell,
    \end{array}\right.,\label{si:eq:parity_polynomial_restricted_derivatives_term_2_ideal_restriction}\\
    & \left\{\begin{array}{ccccc}
        q - \Delta + 1 & \leq & j + 1 & \leq & q\\
        (q - (j + 1))/2 & \leq & l - 1 & \leq & \ell,
    \end{array}\right.\label{si:eq:parity_polynomial_restricted_derivatives_term_3_ideal_restriction}
\end{align}
The problematic edge case with inequality Eq.~\ref{si:eq:parity_polynomial_restricted_derivatives_term_2_implied_restriction} compared to ideal inequality Eq.~\ref{si:eq:parity_polynomial_restricted_derivatives_term_2_ideal_restriction} is when $l = (q + 1 - j)/2$. However, in this case, $l - 1 < (q - (j - 1))/2$, so $P^{(l - 1)}_{q, j - 1}(0) = 0$, and the second term of recursion Eq.~\ref{si:eq:parity_polynomial_recursion_differentiated_evaluated} can be trivially evaluated without querying a previous iterate satisfying constraints Eq.~\ref{si:eq:parity_polynomial_restricted_derivatives_term_2_ideal_restriction}. The problematic edge cases with inequality Eq.~\ref{si:eq:parity_polynomial_restricted_derivatives_term_3_implied_restriction} compared to ideal inequality Eq.~\ref{si:eq:parity_polynomial_restricted_derivatives_term_3_ideal_restriction} are $j \in \{q, q + 1\}$. However, in this case, $j + 1 > q$, so the third term of recursion Eq.~\ref{si:eq:parity_polynomial_recursion_differentiated_evaluated} vanishes: $P^{(l - 1)}_{q, j + 1}(0) = 0$, and the recursion can similarly proceed. All in all, all level-$(q + 1)$ derivatives from Eq.~\ref{si:eq:parity_polynomial_step_restricted_derivatives} can be evaluated from level-$q$ ones:
\begin{align}
    \left(P_{q, j}^{(l)}\left(0\right)\right)_{\substack{q - \Delta + 1 \leq j \leq q\\(q - j)/2 \leq l \leq \ell}}.
\end{align}
Each recursion step computes $\mathcal{O}\left(\Delta\ell\right)$ derivatives in the same number of arithmetic operations. Hence, the total number of arithmetic operations is $\mathcal{O}\left(q_{\max}\Delta\ell\right)$.
\end{proof}
\end{corollary}

Applying Corollary~\ref{si:cor:parity_conditioned_multinomial_sum_polynomial_derivatives_evaluation} with maximum lag $\Delta = \min(2\ell, q_{\max}) + 1$, $P_{q, j}$ derivatives entering $M^{(\ell)}(0)$ in Eq.~\ref{si:eq:moment_p1_derivative} can be computed with $\mathcal{O}\left(\min\left(q_{\max}\ell^2, q_{\max}^2\ell\right)\right)$. Finally, given precomputed contributions $M^{(\ell - l)}_{j_{\mathrm{o}}}$ and $P^{(l)}_{q, j_{\mathrm{o}}}\left(0\right)$, $M^{(\ell)}\left(0\right)$ can be assembled using $\mathcal{O}\left(\min\left(q_{\max}\ell^2, q_{\max}^2\ell\right)\right)$.

\paragraph{Finishing the moment derivative calculation}\mbox{}

We are now in a position to evaluate the final moment derivative Eq.~\ref{si:eq:moment_p1_derivative}, after precomputing all contributions $M^{(\ell - l)}_{q - \Delta_{\mathrm{o}}}(0)$ and $P^{(l)}_{q, q - \Delta_{\mathrm{o}}}(0)$ using $\mathcal{O}\left(q_{\max}\ell^2\right)$ arithmetic operations. The sum defining $M^{(\ell)}(0)$ in Eq.~\ref{si:eq:moment_p1_derivative} has $\mathcal{O}\left(\min\left(q_{\max}\ell^2, q_{\max}^2\ell\right)\right)$ terms, so the total complexity of evaluating this derivative is $\mathcal{O}\left(q_{\max}\ell^2\right)$.

\section{Spin-boson mapping of spin-glass QAOA and correlator extraction}
\label{si:sec:spin_boson_mapping_and_evaluation}

In this section, we provide details of the spin-boson mapping of spin-glass QAOA in the thermodynamic limit, and the corresponding evaluation procedjure for correlators $\bm{G}^{(d)}$. Section~\ref{si:sec:spin_boson_mapping} introduces notation for the full spin-boson dynamics and the dynamics restricted to a fixed number of initial layers; the key insight is the compatibility of these dynamics, enabled by the upper-triangular factorization of the influence functional $\bm{G}$. We refer the reader to Ref.~\cite{companion_kspin} for detailed derivations of results therein. Section~\ref{si:sec:spin_boson_evaluation} then applies this framework to derive a family of evaluation formulae for correlators $\bm{G}^{(d)}$ in terms of matrix elements of spin-boson states and operators.

\subsection{Spin-boson path integral weight and spin-boson mapping}
\label{si:sec:spin_boson_mapping}

This section collects technical details of the spin-boson system associated to spin path integral weight $\mu_{\mathrm{SB}}\left(\bm{a}\right)$, $\bm{a} \in \{1, -1\}^{\mathcal{T}_p}$. Specifically, we give detailed proofs of the formulae from the main text for reconstruction of $\bm{G}^{(d)}$ entries from spin-boson expectations. Throughout this section, we may omit superscript $d$ when denoting entries $\bm{G}^{(d)}$, writing $G_{t_1, \ldots, t_d} := G^{(d)}_{t_1, \ldots, t_d}$.

From \cite[Proposition S2.6, Proposition S2.8]{companion_kspin}, spin-boson weight
\begin{align}
    \mu_{\mathrm{SB}}\left(\bm{a}\right) & = f\left(\bm{a}\right)H\left(\bm{a}\right),\\
    f\left(\bm{a}\right) & = \frac{1}{2}\bm{1}\left[a_{p + 1} = a_{-p - 1}\right]\prod_{1 \leq t \leq p}\bra{a_t}e^{i\beta_tX}\ket{a_{t + 1}}\bra{a_{-t - 1}}e^{-i\beta_tX}\ket{a_{-t}},\\
    H\left(\bm{a}\right) & = \exp\left(-\frac{1}{2}\sum_{t, u \in \mathcal{T}_p}\Gamma_t\Gamma_u\xi'\left(G_{t, u}\right)a_ta_u\right),
\end{align}
can be realized as the path integral weight of the spin inside a spin-boson system defined by evolution:
\begin{align}
    \ket{\Psi} & = U_p \ldots U_1\ket{\Psi^{(0)}},\label{si:eq:spin_boson_evolution}\\
    \ket{\Psi^{(0)}} & = \ket{+}_{\mathrm{spin}}\ket{\overline{0}}_{\mathrm{bosons}},\\
    U_t & = \exp\left(-i\beta_tX\right)D\left(-i\gamma_tZ\bm{\Lambda}_{:, t}\right),\\
    D\left(Z\bm{\alpha}\right) & = \ket{0}\bra{0}_{\mathrm{spin}} \otimes D\left(\bm{\alpha}\right) + \ket{1}\bra{1}_{\mathrm{spin}} \otimes D\left(-\bm{\alpha}\right),\\
    D\left(\bm{\alpha}\right) & = \prod_{1 \leq \ell \leq p}D_{\ell}\left(\alpha_{\ell}\right),\\
    D_{\ell}\left(\alpha_{\ell}\right) & = \exp\left(\alpha_{\ell}\hat{c}_{\ell}^{\dagger} - \overline{\alpha_{\ell}}\hat{c}_{\ell}\right),
\end{align}
with $\hat{c}_{\ell}$ the annilation operator of $\ell$.
Here, $\bm{\Lambda} \in \mathbb{C}^{p \times p}$ an upper-triangular Cholesky factorization of the Hermitian corner of $\xi'^{\odot}\left(\bm{G}\right)$, and $\bm{\Lambda}_{:, t} \in \mathbb{C}^p$ is its $t$-th column: 
\begin{align}
    \bm{\Lambda}^{\dagger}\bm{\Lambda} = \bm{\xi}'^{\odot}\left(\bm{G}^{\mathrm{herm}}\right),
\end{align}
where
\begin{align}
    \bm{G}^{\mathrm{herm}} & = \left(G_{r, -s}\right)_{1 \leq r, s \leq p}.
\end{align}
By the spin-boson rephrasing of the spin-glass QAOA iteration~\cite{boulebnane2026spinboson,companion_kspin}, $\bm{G}^{\mathrm{herm}}$ is a Gram matrix of spin-boson states, hence non-negative Hermitian. The same property follows for $\xi'^{\odot}\left(\bm{G}^{\mathrm{herm}}\right)$ by elementwise application of positive-coefficients polynomial $\xi'$. In this work, we make the stronger assumption that $\xi'^{\odot}\left(\bm{G}^{\mathrm{herm}}\right)$ is positive, ensuring invertibility of factorization $\bm{\Lambda}$. The relation between the above spin-boson system and the path integral weight is:
\begin{align}
    \mu_{\mathrm{SB}}\left(\bm{a}\right) & = \bra{+}_{\mathrm{spin}}\bra{\overline{0}}_{\mathrm{bosons}}\ket{a_1}_{\mathrm{spin}}\left(\overrightarrow{\prod_{t = 1}^p}\bra{a_t}_{\mathrm{spin}}U_t^{\dagger}\ket{a_{t + 1}}_{\mathrm{spin}}\right)\nonumber\\
    & \hspace*{15px} \times \left(\overleftarrow{\prod_{t = 1}^p}\bra{a_{-t - 1}}_{\mathrm{spin}}U_t\ket{a_{-t}}_{\mathrm{spin}}\right)\bra{a_{-1}}_{\mathrm{spin}}\ket{+}_{\mathrm{spin}}\ket{\overline{0}}_{\mathrm{bosons}},\label{si:eq:full_spin_boson_weight_from_spin_boson_unitaries}\\
    \bm{a} & = \left(a_1, \ldots, a_{p + 1}, a_{-p - 1}, \ldots, a_{-1}\right) \in \{1, -1\}^{\mathcal{T}_p}.
\end{align}
The above evolution restricted to the first $m$ layers yields restricted path integral weight $\mu^{[m]}$ from the main text:
\begin{align}
    \mu^{[m]}_{\mathrm{SB}}\left(\bm{a}\right) & = \bra{+}_{\mathrm{spin}}\bra{\overline{0}}_{\mathrm{bosons}}\ket{a_1}_{\mathrm{spin}}\left(\overrightarrow{\prod_{t = 1}^m}\bra{a_t}_{\mathrm{spin}}U_t^{\dagger}\ket{a_{t + 1}}_{\mathrm{spin}}\right)\nonumber\\
    & \hspace*{15px} \times \left(\overleftarrow{\prod_{t = 1}^m}\bra{a_{-t - 1}}_{\mathrm{spin}}U_t\ket{a_{-t}}_{\mathrm{spin}}\right)\bra{a_{-1}}_{\mathrm{spin}}\ket{+}_{\mathrm{spin}}\ket{\overline{0}}_{\mathrm{bosons}},\label{si:eq:restricted_spin_boson_weight_from_spin_boson_unitaries}\\
    \bm{a} & = \left(a_1, \ldots, a_{m + 1}, a_{-m - 1}, \ldots, a_{-1}\right) \in \{1, -1\}^{\mathcal{T}_m}.
\end{align}
It admits the following explicit expression in terms of the spin path $\bm{a}$:
\begin{align}
    \mu^{[m]}_{\mathrm{SB}}\left(\bm{a}\right) & = f^{(m)}\left(\bm{a}\right)H^{(m)}\left(\bm{a}\right),\\
    f^{(m)}\left(\bm{a}\right) & = \frac{1}{2}\bm{1}\left[a_{m + 1} = a_{-m - 1}\right]\prod_{1 \leq t \leq m}\bra{a_t}e^{i\beta_tX}\ket{a_{t + 1}}\bra{a_{-t - 1}}e^{-i\beta_tX}\ket{a_{-t}},\\
    H^{(m)}\left(\bm{a}\right) & = \exp\left(-\frac{1}{2}\sum_{t, u \in \mathcal{T}_{p - 1}}\Gamma_t\Gamma_u\xi'\left(G_{t, u}\right)G_{t, u}\right).
\end{align}
The important point that matrix $\bm{\Lambda}$ is the same between unitaries defining the full path integral weight (Eq.~\ref{si:eq:full_spin_boson_weight_from_spin_boson_unitaries}) and the restricted weight (Eq.~\ref{si:eq:restricted_spin_boson_weight_from_spin_boson_unitaries}). Indeed, the Cholesky factorization of the restriction to the top $m \times m$ corner is the top $m \times m$ corner of the original Cholesky factorization. Specifically:
\begin{align}
    \bm{\Lambda}_{1:m, 1:m}^{\dagger}\bm{\Lambda}_{1:m, 1:m} & = \bm{G}^{\mathrm{herm}}_{1:m, 1:m},
\end{align}
while by upper triangularity, the first $m$ columns of $\bm{\Lambda}$ do not affect modes $m + 1, \ldots, p$:
\begin{align}
    \bm{\Lambda}_{m + 1:p, 1:m} & = \bm{0}_{(p - m) \times m}.
\end{align}

\subsection{Extracting correlators from spin-boson observables}
\label{si:sec:spin_boson_evaluation}

We now describe extraction of correlators $\bm{G}^{(d)}$, where
\begin{align}
    G^{(d)}_{t_1, \ldots, t_d} & = \sum_{\bm{a} \in \{1, -1\}^{\mathcal{T}_p}}\mu_{\mathrm{SB}}\left(\bm{a}\right)a_{t_1} \ldots a_{t_d}\label{si:eq:higher_order_g_tensor}
\end{align}
using spin-boson observables. Fix a degree $d$ for the remainder of this section. We start by organizing indices $t_1, \ldots, t_d$. Since $a_t^2 = 1$ for all bit $a_t \in \{1, -1\}$, one may assume each index value $t \in \mathcal{T}_p$ occurs at most once among $t_1, \ldots, t_d$; otherwise, cancelling the corresponding bits reduces the calculation to an entry of a correlator $G^{(d')}$, $d' < d$, with all index value occurring at most once. Assuming time slices $t_1, \ldots, t_d$ satisfy this property, we may denote these as a set $\mathcal{S} = \left\{t_1, \ldots, t_d\right\}$ and, by a mild abuse of notation, write $G_{\mathcal{S}} = G_{t_1, \ldots, t_d}$. We then partition $\mathcal{S}$ in the following way. First, separate between positive and negative time slices:
\begin{align}
    \mathcal{S} = \mathcal{S}_+ \sqcup \mathcal{S}_-, && \mathcal{S}_+ := \left\{t \in \mathcal{S}\,:\,t > 0\right\}, && \mathcal{S}_- = \left\{t \in \mathcal{S}\,:\,t < 0\right\},
\end{align}
and introduce the largest absolute value of an index
\begin{align}
    m + 1 & := \max_{t \in \mathcal{S}}|t|.
\end{align}
We now obtain a representation of correlator Eq.~\ref{si:eq:higher_order_g_tensor} as a dot product of modified spin-boson states. For that purpose, it will be convenient to decompose spin-boson states as a spin-path integral:
\begin{align}
    \ket{\Psi^{(p)}} & = \sum_{\bm{a}^ - \in \{1, -1\}^{\mathcal{T}^-_p}}\ket{\Psi^{(p)}\left(\bm{a}^-\right)},\label{si:eq:spin_boson_state_path_resolution}\\
    \ket{\Psi^{(p)}\left(\bm{a}^-\right)} & := \ket{a^-_{-p - 1}}_{\mathrm{spin}}\left(\overleftarrow{\prod_{t = 1}^p}\bra{a^-_{-t - 1}}_{\mathrm{spin}}U_t\ket{a^-_{-t}}_{\mathrm{spin}}\right)\ket{+}_{\mathrm{spin}}\ket{\overline{0}}_{\mathrm{bosons}},\label{si:eq:spin_boson_state_path_contribution}
\end{align}
where
\begin{align}
    \mathcal{T}_p^- & := \left\{-p - 1, -p, \ldots, -2, -1\right\}.
\end{align}
We write the analogous decomposition for the bra as:
\begin{align}
    \bra{\Psi^{(p)}} & = \sum_{\bm{a} \in \{1, -1\}^{\mathcal{T}_p^+}}\bra{\Psi^{(p)}\left(\bm{a}^+\right)},\\
    \bra{\Psi^{(p)}\left(\bm{a}^+\right)} & = \bra{+}_{\mathrm{spin}}\bra{\overline{0}}_{\mathrm{bosons}}\left(\overrightarrow{\prod_{t = 1}^p}\bra{a^+_{t}}_{\mathrm{spin}}U_t^{\dagger}\ket{a^+_{t + 1}}_{\mathrm{spin}}\right)\bra{a^+_{p + 1}}_{\mathrm{spin}},
\end{align}
where
\begin{align}
    \mathcal{T}_p^+ & := \left\{1, 2, \ldots, p, p + 1\right\}.
\end{align}
The dot product of two path-resolved states yields a path integral weight (Eq.~\ref{si:eq:full_spin_boson_weight_from_spin_boson_unitaries}):
\begin{align}
    \braket{\Psi^{(p)}\left(\bm{a}^+\right)|\Psi^{(p)}\left(\bm{a}^-\right)} & = \mu_{\mathrm{SB}}\left(\bm{a}^+, \bm{a}^-\right),\label{si:eq:spin_boson_path_resolved_states_dot_product}
\end{align}
where the argument of $\mu_{\mathrm{SB}}$ is the $\mathcal{T}_p$-indexed bitstring obtained from assembling $\mathcal{T}_p^+$-indexed bitstring $\bm{a}^+$ and $\mathcal{T}_p^-$-indexed bitstring $\bm{a}^-$. This spin path resolution will provide a convenient representation of $Z$-inserted states. A $Z$-inserted state with insertion set $\mathcal{B}$, denoted by $\ket{\Psi^{(p)}_{\mathcal{B}}}$, has the same spin-boson evolution as \ref{si:eq:spin_boson_evolution}, but with $Z$ operators inserted at time slices $\mathcal{B}$. Taking $p = 5$ for concreteness, example of $Z$-inserted states are:
\begin{align}
    \ket{\Psi^{(5)}_{\{1\}}} & = U_5U_4U_3U_2U_1\textcolor{blue}{Z}\ket{\Psi^{(0)}},\\
    \ket{\Psi^{(5)}_{\{2, 4, 5\}}} & = U_5\textcolor{blue}{Z}U_4\textcolor{blue}{Z}U_3U_2\textcolor{blue}{Z}U_1\ket{\Psi^{(0)}},\\
    \ket{\Psi^{(5)}_{\{1, 6\}}} & = \textcolor{blue}{Z}U_5U_4U_3U_2U_1\textcolor{blue}{Z}\ket{\Psi^{(0)}}
\end{align}
The spin-path resolution of a $Z$-inserted state, as defined for the ordinary spin-boson state in Eq.~\ref{si:eq:spin_boson_state_path_resolution}, is:
\begin{align}
    \ket{\Psi^{(p)}_{\mathcal{B}}} & = \sum_{\bm{a}^- \in \{1, -1\}^{\mathcal{T}_p^-}}\ket{\Psi^{(p)}_{\mathcal{B}}\left(\bm{a}^-\right)},
\end{align}
where path-conditioned state related to the ordinary one by
\begin{align}
    \ket{\Psi^{(p)}_{\mathcal{B}}\left(\bm{a}^-\right)} & = a^-_{\mathcal{B}}\ket{\Psi^{(p)}\left(\bm{a}^-\right)}, 
\end{align}
where $a^-_{\mathcal{B}} := \prod_{t \in \mathcal{B}}a_t$. The following calculation then expresses $G^{(d)}_{\mathcal{S}}$ as a dot product of $Z$-inserted states:
\begin{align}
    \braket{\Psi^{(p)}_{\mathcal{S}_+}|\Psi^{(p)}_{-\mathcal{S}_-}} & = \sum_{\substack{\bm{a}^+ \in \{1, -1\}^{\mathcal{T}_p^+}\\\bm{a}^- \in \{1, -1\}^{\mathcal{T}_p^-}}}\braket{\Psi^{(p)}_{\mathcal{S}_+}\left(\bm{a}^+\right)|\Psi^{(p)}_{-\mathcal{S}_-}\left(\bm{a}^-\right)}\nonumber\\
    & = \sum_{\substack{\bm{a}^+ \in \{1, -1\}^{\mathcal{T}_p^+}\\\bm{a}^- \in \{1, -1\}^{\mathcal{T}_p^-}}}\braket{\Psi^{(p)}\left(\bm{a}^+\right)|\Psi^{(p)}\left(\bm{a}^-\right)}a^-_{\mathcal{S}_-}a^+_{\mathcal{S}_+}\nonumber\\
    & = \sum_{\bm{a} \in \{1, -1\}^{\mathcal{T}_p}}\mu_{\mathrm{SB}}\left(\bm{a}\right)a_{\mathcal{S}}\nonumber\\
    & = G^{(d)}_{\mathcal{S}}.\label{si:eq:g_entry_from_spin_boson_states_dot_product}
\end{align}
By exploiting unitary cancellation in dot product $\braket{\Psi^{(p)}_{\mathcal{S}_+}|\Psi^{(p)}_{-\mathcal{S}_-}}$, the above correlator can be explicitly written in terms of restricted path integral weight $\mu^{[m]}$. Recalling $(m + 1)$ is the largest absolute value of an insertion time slice, unitaries $U_{m + 1}, \ldots, U_p$ can be factored out of the $Z$-inserted states:
\begin{align}
    \ket{\Psi^{(p)}_{-\mathcal{S}_-}} & = U_p \ldots U_{m + 1}\ket{\Psi^{(m)}_{-\mathcal{S}_-}},\\
    \bra{\Psi^{(p)}_{-\mathcal{S}_+}} & = \bra{\Psi^{(m)}_{\mathcal{S}_+}}U_{m + 1}^{\dagger} \ldots U_p^{\dagger}.
\end{align}
Taking dot products and using unitary cancellation $U_t^{\dagger}U_t = I$,
\begin{align}
    G^{(d)}_{\mathcal{S}} & = \braket{\Psi^{(p)}_{\mathcal{S}_+}|\Psi^{(p)}_{-\mathcal{S}_-}}\nonumber\\
    & = \braket{\Psi^{(m)}_{\mathcal{S}_+}|\Psi^{(m)}_{-\mathcal{S}_-}}\nonumber\\
    & = \sum_{\bm{a} \in \{1, -1\}^{\mathcal{T}_m}}\mu_{\mathrm{SB}}^{[m]}\left(\bm{a}\right)a_{\mathcal{S}},
\end{align}
where in the final line, we repeated the calculation leading to Eq.~\ref{si:eq:g_entry_from_spin_boson_states_dot_product}, but reasoning over the spin-boson evolution restricted to the first $m$ unitaries $U_1, \ldots, U_m$. This yields an expression in terms of the restricted spin-boson measure $\mu^{[m]}_{\mathrm{SB}}$. More generally, it holds
\begin{align}
    G_{\mathcal{S}}^{(d)} & = \sum_{\bm{a} \in \{1, -1\}^{\mathcal{T}_l}}\mu_{\mathrm{SB}}^{[l]}\left(\bm{a}\right)a_{\mathcal{S}}, \qquad m \leq l \leq p, \qquad \max_{t \in \mathcal{S}}|t| = m + 1.\label{si:eq:g_entry_from_restricted_spin_boson_state_dot_product}
\end{align}
Eq.~\ref{si:eq:g_entry_from_restricted_spin_boson_state_dot_product} gives $p - m + 1$ mathematically equivalent expressions for the $\bm{G}$ entries, with different $l$ values corresponding to different restrictions of the spin-boson dynamics. We now provide further equivalent expressions of the correlator by applying quadrature observables to $Z$-inserted states. We first consider the action of a single annihilation operator $\hat{c}_{\ell}$ on the contribution of path $\bm{a}^- \in \{1, -1\}^{\mathcal{T}_l}$ to state $\ket{\Psi^{(l)}}$ (Eqns.~\ref{si:eq:spin_boson_state_path_resolution}, \ref{si:eq:spin_boson_state_path_contribution}). Write the path contribution as:
\begin{align}
    \ket{\Psi^{(l)}\left(\bm{a}^-\right)} & = f_-^{(l)}\left(\bm{a}^-\right)\ket{a_{-l - 1}}_{\mathrm{spin}} \otimes \overleftarrow{\prod_{t = 1}^l}D\left(-i\gamma_ta_{-t}\bm{\Lambda}_{:, t}\right)\ket{\overline{0}}_{\mathrm{bosons}},\\
    f_-^{(l)}\left(\bm{a}^-\right) & := \frac{1}{\sqrt{2}}\prod_{1 \leq t \leq p}\bra{a^-_{-t - 1}}e^{-i\beta_tX}\ket{a^-_{-t}}.
\end{align}
Then, using commutation relation
\begin{align}
    \hat{c}D\left(\alpha\right) & = D\left(\alpha\right)\left(\hat{c} + \alpha\right)
\end{align}
for a single-mode annilation operator $\hat{c}$ and its corresponding single-mode displacement operator $D\left(\alpha\right)$, we commute $\hat{c}_{\ell}$ through the path-conditioned state to obtain:
\begin{align}
    \hat{c}_{\ell}\ket{\Psi^{(l)}\left(\bm{a}^-\right)} & = f_-^{(l)}\left(\bm{a}^-\right)\ket{a^-_{-l - 1}}_{\mathrm{spin}} \otimes \overleftarrow{\prod_{t = 1}^l}D\left(-i\gamma_ta^-_{-t}\bm{\Lambda}_{:, t}\right)\left(-i\sum_{1 \leq t \leq l}\gamma_t\Lambda_{\ell, t}a^-_{-t} + \hat{c}_{\ell}\right)\ket{\overline{0}}_{\mathrm{bosons}}\nonumber\\
    & = \left(-i\sum_{1 \leq t \leq l}\gamma_t\Lambda_{\ell, t}a^-_{-t}\right)\ket{\Psi^{(l)}\left(\bm{a}^-\right)},
\end{align}
where the final line used $\hat{c}_{\ell}\ket{\overline{0}} = 0$. A similar relation holds for path-conditioned $Z$-inserted states:
\begin{align}
    \hat{c}_{\ell}\ket{\Psi^{(l)}_{\mathcal{B}}\left(\bm{a}^-\right)} & = \left(-i\sum_{1 \leq t \leq l}\gamma_t\Lambda_{\ell, t}a^-_{-t}\right)\ket{\Psi^{(l)}_{\mathcal{B}}\left(\bm{a}^-\right)}.
\end{align}
Repeating the above calculation, the above further generalizes to $d^{\mathrm{op}}_-$ annihilation operators applications:
\begin{align}
    \hat{c}_{\ell^-_1} \ldots \hat{c}_{\ell^-_{d^-_{\mathrm{op}}}}\ket{\Psi^{(l)}_{\mathcal{B}}\left(\bm{a}^-\right)} & = (-i)^{d^-_{\mathrm{op}}}\sum_{1 \leq t^-_1, \ldots, t^-_{d^-_{\mathrm{op}}} \leq l}\gamma_{t^-_1} \ldots \gamma_{t^-_{d^-_{\mathrm{op}}}}\Lambda_{\ell^-_1, t^-_1} \ldots \Lambda_{\ell_{d^-_{\mathrm{op}}}, t^-_{d^-_{\mathrm{op}}}}a^-_{-t^-_1} \ldots a^-_{-t^-_{d_-^{\mathrm{op}}}}\ket{\Psi^{(l)}_{\mathcal{B}}\left(\bm{a}^-\right)}\nonumber\\
    & = \sum_{1 \leq t^-_1, \ldots, t^-_{d^-_{\mathrm{op}}} \leq l}\mathsf{A}_{\ell^-_1, t^-_1} \ldots \mathsf{A}_{\ell^-_{d^-_{\mathrm{op}}}, t^-_{d^-_{\mathrm{op}}}}a^-_{-t^-_1} \ldots a^-_{-t^-_{d^-_{\mathrm{op}}}}\ket{\Psi^{(l)}_{\mathcal{B}}\left(\bm{a}^-\right)},\label{si:eq:spin_boson_state_path_contribution_annihilation_operators_applied}
\end{align}
where 
\begin{align}
    \mathsf{A}_{\ell, t} & := -i\gamma_t\Lambda_{\ell, t}.
\end{align}
Transposing the above yields a similar identity for the action of creation operator on a single-path contribution to the $Z$-inserted bra:
\begin{align}
    \bra{\Psi^{(l)}_{\mathcal{B}}\left(\bm{a}^+\right)}\hat{c}^{\dagger}_{\ell^+_1} \ldots \hat{c}^{\dagger}_{\ell^+_{d^+_{\mathrm{op}}}} & = \sum_{1 \leq t^+_1, \ldots, t^+_{d^+_{\mathrm{op}}} \leq l}\mathsf{A}_{\ell^+_1, t^+_1}^* \ldots \mathsf{A}^*_{\ell^+_{d^+_{\mathrm{op}}}, t^+_{d^+_{\mathrm{op}}}}a^+_{t^+_1} \ldots a^+_{t^+_{d^+_{\mathrm{op}}}}\bra{\Psi^{(l)}_{\mathcal{B}}\left(\bm{a}^+\right)}.\label{si:eq:spin_boson_state_path_contribution_creation_operators_applied}
\end{align}
Next, fix $\mathcal{B}_+ \subset \mathcal{T}_m^+$ an arbitrary set of positive time slices and $\mathcal{B}_- \subset \mathcal{T}_m^-$ an arbitrary set of negative time slices, both of maximum absolute value $(m + 1)$, and let $\mathcal{B} = \mathcal{B}_+ \sqcup \mathcal{B}_-$. Using Eqns.~\ref{si:eq:spin_boson_state_path_contribution_annihilation_operators_applied}, \ref{si:eq:spin_boson_state_path_contribution_creation_operators_applied} to expand path-conditioned state, the following expectation holds:
\begin{align}
    & \bra{\Psi^{(l)}_{\mathcal{B}_+}}\hat{c}^{\dagger}_{\ell^+_1} \ldots \hat{c}^{\dagger}_{\ell^+_{d^+_{\mathrm{op}}}}\hat{c}_{\ell^-_1} \ldots \hat{c}_{\ell^-_{d^-_{\mathrm{op}}}}\ket{\Psi^{(l)}_{-\mathcal{B}_-}}\nonumber\\
    & = \sum_{\substack{\bm{a}^+ \in \{1, -1\}^{\mathcal{T}_p^+}\\\bm{a}^- \in \{1, -1\}^{\mathcal{T}^-_p}\\1 \leq t^-_1, \ldots, t^-_{d^-_{\mathrm{op}}} \leq l\\1 \leq t^+_1, \ldots, t^+_{d^+_{\mathrm{op}}} \leq l}}\mathsf{A}_{\ell^-_1, t^-_1} \ldots \mathsf{A}_{\ell^-_{d^-_{\mathrm{op}}}, t^-_{d^-_{\mathrm{op}}}}\mathsf{A}^*_{\ell^+_1, t^+_1} \ldots \mathsf{A}^*_{\ell^+_{d^+_{\mathrm{op}}}, t^+_{d^+_{\mathrm{op}}}}a^+_{t^+_1} \ldots a^+_{t^+_{d^+_{\mathrm{op}}}}a^-_{-t^-_1} \ldots a_{-t^-_{d_-^{\mathrm{op}}}}\braket{\Psi_{\mathcal{B}_+}^{(l)}\left(\bm{a}^+\right)|\Psi^{(l)}_{-\mathcal{B}_-}\left(\bm{a}^-\right)}\nonumber\\
    & = \sum_{\substack{\bm{a}^+ \in \{1, -1\}^{\mathcal{T}_p^+}\\\bm{a}^- \in \{1, -1\}^{\mathcal{T}^-_p}\\1 \leq t^-_1, \ldots, t^-_{d^-_{\mathrm{op}}} \leq l\\1 \leq t^+_1, \ldots, t^+_{d^+_{\mathrm{op}}} \leq l}}\mathsf{A}_{\ell^-_1, t^-_1} \ldots \mathsf{A}_{\ell^-_{d^-_{\mathrm{op}}}, t^-_{d^-_{\mathrm{op}}}}\mathsf{A}^*_{\ell^+_1, t^+_1} \ldots \mathsf{A}^*_{\ell^+_{d^+_{\mathrm{op}}}, t^+_{d^+_{\mathrm{op}}}}a^+_{t^+_1} \ldots a^+_{t^+_{d^+_{\mathrm{op}}}}a^-_{-t^-_1} \ldots a_{-t^-_{d_-^{\mathrm{op}}}}a^+_{\mathcal{B}_+}a^-_{\mathcal{B}_-}\mu^{[l]}_{\mathrm{SB}}\left(\bm{a}^+, \bm{a}^-\right)\nonumber\\
    & = \sum_{\substack{1 \leq t^-_1, \ldots, t^-_{d^-_{\mathrm{op}}} \leq l\\1 \leq t^+_1, \ldots, t^+_{d^+_{\mathrm{op}}} \leq l}}\mathsf{A}_{\ell^-_1, t^-_1} \ldots \mathsf{A}_{\ell^-_{d^-_{\mathrm{op}}}, t^-_{d^-_{\mathrm{op}}}}\mathsf{A}^*_{\ell^+_1, t^+_1} \ldots \mathsf{A}^*_{\ell^+_{d^+_{\mathrm{op}}}, t^+_{d^+_{\mathrm{op}}}}G_{t^+_1,\,\ldots,\,t^+_{d^+_{\mathrm{op}}},\,-t^-_1,\,\ldots,\,-t^-_{d^-_{\mathrm{op}}},\,\mathcal{B}}.\label{si:eq:mode_expectations_g_entries_relation}
\end{align}
The above linearly relates matrix elements
\begin{align}
    \bra{\Psi^{(l)}_{\mathcal{B}_+}}\hat{c}^{\dagger}_{\ell^+_1} \ldots \hat{c}^{\dagger}_{\ell^+_{d^+_{\mathrm{op}}}}\hat{c}_{\ell^-_1} \ldots \hat{c}_{\ell^-_{d^-_{\mathrm{op}}}}\ket{\Psi^{(l)}_{-\mathcal{B}_-}}, \qquad 1 \leq \ell^+_1, \ldots, \ell^+_{d^+_{\mathrm{op}}}, \ell^-_1, \ldots, \ell^-_{d^-_{\mathrm{op}}} \leq l.\label{si:eq:mode_expectations_g_entries_relation_mode_expectations}
\end{align}
to correlators
\begin{align}
    G_{t^+_1,\,\ldots,\,t^+_{d^+_{\mathrm{op}}},\,-t^-_1,\,\ldots,\,-t^-_{d^-_{\mathrm{op}}},\,\mathcal{B}}, \qquad 1 \leq t^+_1, \ldots, t^+_{d^+_{\mathrm{op}}}, t^-_1, \ldots, t^-_{d^-_{\mathrm{op}}} \leq l.\label{si:eq:mode_expectations_g_entries_relation_g_entries}
\end{align}
The linear operator relating the two quantities is 
\begin{align}
    \bm{\mathsf{A}}_{1:l, 1:l}^{\otimes d^+_{\mathrm{op}}} \otimes \bm{\overline{\mathsf{A}}}_{1:l, 1:l}^{\otimes d^-_{\mathrm{op}}}.
\end{align}
Since we assumed $\bm{\Lambda}$ invertible, further assuming $\gamma_t \neq 0$ for all $1 \leq t \leq p$ ensures $\bm{\mathsf{A}}_{1:l, 1:l} = -i\bm{\Lambda}_{1:l, 1:l}\mathrm{diag}\left(\bm{\gamma}_{1:l}\right)$ is nonsingular; this in turn implies invertibility of the above tensor product. All in all, under these assumptions, $\bm{G}$ tensor entries Eq.~\ref{si:eq:mode_expectations_g_entries_relation_g_entries} can be recovered from expectation values Eq.~\ref{si:eq:mode_expectations_g_entries_relation_mode_expectations}.

In this work, denoting by $(m + 1)$ the maximum absolute value of the $\bm{G}$ entry to recover, we use special case $l = m$ and $\left(\mathcal{B}_+, \mathcal{B}_-\right) \in \left\{(m + 1, \varnothing), (\varnothing, -m - 1)\right\}$. The case $\mathcal{B}_+ = \{m + 1\}, \mathcal{B}_- = \{-m - 1\}$ reduces to a correlator of strictly smaller degree and maximum absolute index, since for $\mathcal{S}'_+ \subset \mathcal{T}^+_{m - 1}, \mathcal{S}'_- \subset \mathcal{T}^-_{m - 1}$ (time slices of absolute values bounded by $m$), the dot product representation of correlators (Eq.~\ref{si:eq:g_entry_from_restricted_spin_boson_state_dot_product}) gives:
\begin{align}
    G_{m + 1,\,-m - 1,\,\mathcal{S}'_+,\,\mathcal{S}'_-} & = \braket{\Psi^{(m)}_{\mathcal{S}'_+ \sqcup \{m + 1\}}|\Psi^{(m)}_{-\mathcal{S}'_- \sqcup \{-m - 1\}}}\nonumber\\
    & = \bra{\Psi^{(m)}_{\mathcal{S}'_+}}ZZ\ket{\Psi^{(m)}_{-\mathcal{S}'_-}}\nonumber\\
    & = \braket{\Psi^{(m)}_{\mathcal{S}'_+}|\Psi^{(m)}_{-\mathcal{S}'_-}}\nonumber\\
    & = G_{\mathcal{S}'_+,\,\mathcal{S}'_-}.
\end{align}
By a similar calculation, choices $\left(\mathcal{B}_+, \mathcal{B}_-\right) = \left(\{m + 1\}, \varnothing\right)$ and $\left(\mathcal{B}_+, \mathcal{B}_-\right) = \left(\varnothing, \{-m - 1\}\right)$ give the same correlator entry; without loss of generality, one may then assume the first choice. The expectations-correlations relation Eq.~\ref{si:eq:mode_expectations_g_entries_relation}, applied with $l = m$ and arbitrary $d^+_{\mathrm{op}}, d^-_{\mathrm{op}}$ then yields $\bm{G}$ entries:
\begin{align}
    G_{m + 1,\,t^+_1,\,\ldots,\,t^+_{d^+_{\mathrm{op}}},\,-t^-_1,\,\ldots,\,-t^-_{d^-_{\mathrm{op}}}}, \qquad 1 \leq \ell^+_1, \ldots, \ell^+_{d^+_{\mathrm{op}}}, \ell^-_1, \ldots, \ell^-_{d^-_{\mathrm{op}}} \leq m
\end{align}
from matrix elements
\begin{align}
    \bra{\Psi^{(m)}_{\{m + 1\}}}\hat{c}^{\dagger}_{\ell^+_1} \ldots \hat{c}^{\dagger}_{\ell^+_{d^+_{\mathrm{op}}}}\hat{c}_{\ell^-_1} \ldots \hat{c}_{\ell^-_{d^-_{\mathrm{op}}}}\ket{\Psi^{(m)}}, \qquad 1 \leq \ell^+_1, \ldots, \ell^+_{d^+_{\mathrm{op}}}, \ell^-_1, \ldots, \ell^-_{d^-_{\mathrm{op}}} \leq m.
\end{align}
Finally, using $\bra{\Psi^{(m)}_{\{m + 1\}}} = \bra{\Psi^{(m)}}Z$, the above matrix elements can be computed as expectation values under the ordinary state (without $Z$ insertions):
\begin{align}
    \bra{\Psi^{(m)}}\hat{c}^{\dagger}_{\ell^+_1} \ldots \hat{c}^{\dagger}_{\ell^+_{d^+_{\mathrm{op}}}}\hat{c}_{\ell^-_1} \ldots \hat{c}_{\ell^-_{d^-_{\mathrm{op}}}}\ket{\Psi^{(m)}} & = \bra{\Psi^{(m)}_{\{m + 1\}}}\hat{c}^{\dagger}_{\ell^+_1} \ldots \hat{c}^{\dagger}_{\ell^+_{d^+_{\mathrm{op}}}}Z\hat{c}_{\ell^-_1} \ldots \hat{c}_{\ell^-_{d^-_{\mathrm{op}}}}\ket{\Psi^{(m)}}.
\end{align}
All in all, for all correlation tensor order $d$, entries of $\bm{G}^{(d)}$ can be recovered from expectation values of normally ordered creation-annihilation operator under the ordinary spin-boson state.

\section{Tools}

\subsection{Combinatorics}

\begin{definition}[Graduated tensor family and connected components]
\label{si:def:graduated_tensor_family_connected_components}
Let $\mathcal{A}$ a finite-index set. A graduated tensor family is a family $\left(\bm{C}^{(\Delta)}\right)_{\Delta \geq 1}$ of $\mathcal{A}$-indexed, complex-valued tensors, where for all $\Delta \geq 1$, $\bm{C}^{(\Delta)} \in \left(\mathbb{C}^{\mathcal{A}}\right)^{\otimes \Delta}$ is of degree $\Delta$. For all degree $d \geq 1$, the connected component of degree $d$ of this family, denoted $\bm{C}^{(d,\,\mathrm{conn})} \in \left(\mathbb{C}^{\mathcal{A}}\right)^{\otimes d}$, is defined by entries:
\begin{align}
    C^{(d,\,\mathrm{conn})}_{\alpha_1, \ldots, \alpha_d} & := \sum_{\Pi\mathrm{\,partition\,of\,} [d]}(-1)^{\left|\Pi\right| - 1}\left(\left|\Pi\right| - 1\right)!\prod_{P \in \Pi}C^{\left(\left|P\right|\right)}_{\bm{\alpha}_P},\\
    \bm{\alpha}_P & := \left(\alpha_j\right)_{j \in P},
\end{align}
where the sum is over partitions $\Pi$ of $[d]$, i.e. sets of disjoint sets of $[d]$ uniting to $[d]$:
\begin{align}
    \bigsqcup_{P \in \Pi}P & = [d], \qquad \textrm{for all partition } \Pi \textrm{ of } [d].
\end{align}
\end{definition}

\begin{proposition}[Log-derivatives generate connected components of tensors]
\label{si:prop:connected_components_generating_function}
Let $\mathcal{A}$ a finite index set and $\left(\bm{C}^{(\Delta)}\right)_{\Delta \geq 1}$ a graduated tensor family (Definition~\ref{si:def:graduated_tensor_family_connected_components}). Assume there exist constants $c > 0$ and $r > 0$ bounding uniformly all tensor entries as follows:
\begin{align}
    \left|C^{(d)}_{\alpha_1, \ldots, \alpha_d}\right| & \leq cr^dd!, \qquad \forall d \geq 1, \quad \forall \alpha_1, \ldots, \alpha_d \in \mathcal{A}.\label{si:eq:graduated_tensor_growth_condition}
\end{align}
The above bound implies function:
\begin{align}
    \varphi\left(\bm{\chi}\right) & = 1 + \sum_{\Delta \geq 1}\frac{1}{\Delta!}\left\langle \bm{\chi}^{\otimes \Delta}, \bm{C}^{(\Delta)} \right\rangle,\\
    \bm{\chi} & = \left(\chi_{\alpha}\right)_{\alpha \in \mathcal{A}},\\
    \left\langle \bm{\chi}^{\otimes \Delta}, \bm{C}^{(\Delta)} \right\rangle & = \sum_{\alpha_1, \ldots, \alpha_\Delta \in \mathcal{A}}C^{(\Delta)}_{\alpha_1, \ldots, \alpha_\Delta}\chi_{\alpha_1} \ldots \chi_{\alpha_\Delta}
\end{align}
is well-defined and analytic on $B\left(0, 1/\left(r\left|\mathcal{A}\right|\right)\right)^{\mathcal{A}}$. Its order $d$ derivatives at $\bm{0}_{\mathcal{A}}$ yield $\bm{C}^{(d)}$:
\begin{align}
     \partial_{\alpha_1, \ldots, \alpha_d}\varphi\left(\bm{0}_{\mathcal{A}}\right) & = C^{(d)}_{\alpha_1, \ldots, \alpha_d}.
\end{align}
Besides, since $\varphi\left(\bm{0}_{\mathcal{A}}\right) = 1$,
\begin{align}
    \psi\left(\bm{\chi}\right) & := \log\varphi\left(\bm{\chi}\right)
\end{align}
is analytic on a neighbourhood of the $\bm{0}_{\mathcal{A}}$ (possibly smaller than the analyticity neighbourhood of $\varphi$), and its order $d$ derivative yield the connected component of order $d$ of tensor family $\left(\bm{C}^{(\Delta)}\right)_{\Delta \geq 1}$:
\begin{align}
    \partial_{\alpha_1, \ldots, \alpha_d}\psi\left(\bm{0}_{\mathcal{A}}\right) & = C^{(d,\,\mathrm{conn})}_{\alpha_1, \ldots, \alpha_d}.
\end{align}
\begin{proof}
Analyticity follows from absolute convergence. Letting $\left\lVert \bm{\chi} \right\rVert_{\infty} \leq 1\left(R\left|\mathcal{A}\right|\right)$, with $R > r$,
\begin{align}
    1 + \sum_{\Delta \geq 1}\frac{1}{\Delta!}\sum_{\alpha_1, \ldots, \alpha_[\Delta] \in \mathcal{A}}\left|\chi_{\alpha_1}\right| \ldots \left|\chi_{\alpha_{\Delta}}\right|\left|C^{\left(\Delta\right)}_{\alpha_1}\right| \ldots \left|C^{\left(\Delta\right)}_{\alpha_{\Delta}}\right| & \leq 1 + \sum_{\Delta \geq 1}\frac{1}{\Delta!}\sum_{\alpha_1, \ldots, \alpha_{\Delta} \in \mathcal{A}}\left(1/\left(R\left|\mathcal{A}\right|\right)\right)^{\Delta}cr^{\Delta}\Delta!\nonumber\\
    & \leq 1 + \sum_{\Delta \geq 1}\frac{1}{\Delta!}\left|\mathcal{A}\right|^{\Delta}\left(1/\left(R\left|\mathcal{A}\right|\right)\right)^{\Delta}cr^{\Delta}\Delta!\nonumber\\
    & \leq 1 + c\sum_{\Delta \geq 1}\left(\frac{r}{R}\right)^{\Delta}\nonumber\\
    & = 1 - c + \frac{c}{1 - r/R}.
\end{align}
This shows analyticity of the moment-generating function on $B\left(0, 1/\left(r\left|\mathcal{A}\right|\right)\right)^{\mathcal{A}}$. Since $\varphi\left(0\right)$, the log-generating function $\psi\left(\bm{\chi}\right) := \log\varphi\left(\bm{\chi}\right)$ is well-defined and analytic in a neighbourhood of $0$ (which may be strictly smaller than $B\left(0, 1/\left(r\left|\mathcal{A}\right|\right)\right)^{\mathcal{A}}$).

We then prove that $\psi$ derivatives at $\bm{0}_{\mathcal{A}}$ generated connected correlation tensors. To do so, we proceed by induction on differentiation order $d$, showing derivatives identity:
\begin{align}
    \partial_{\alpha_1, \ldots, \alpha_d}\psi\left(\bm{\chi}\right) & = \sum_{\Pi\mathrm{\,partition\,of\,}[d]}(-1)^{\left|\Pi\right| - 1}\left(\left|\Pi\right| - 1\right)!\prod_{P \in \Pi}\frac{\partial_{\bm{\alpha}_P}\varphi\left(\bm{\chi}\right)}{\varphi\left(\bm{\chi}\right)^{|P|}}.
\end{align}
At order $d = 1$, the identity is explicitly verified:
\begin{align}
    \partial_{\alpha}\psi\left(\bm{\chi}\right) & = \partial_{\alpha}\log\varphi\left(\bm{\chi}\right)\nonumber\\
    & = \frac{\partial_{\alpha}\varphi\left(\bm{\chi}\right)}{\varphi\left(\bm{\chi}\right)}.
\end{align}
Next, assume the result holds up to order $d$ inclusive and consider derivative $\left(\alpha_1, \ldots, \alpha_{d + 1}\right)$. Ex

At degree $1$, the connected tensor coincided with the connected component:
\begin{align}
    \bm{C}^{(1)} & = \bm{C}^{(1,\,\mathrm{conn})},
\end{align}
and the derivative coincides with the log-derivative:
\begin{align}
    \partial_{\alpha}\varphi\left(\bm{0}_{\mathcal{A}}\right) & = \frac{\partial_{\alpha}\varphi\left(\bm{0}_{\mathcal{A}}\right)}{1}\nonumber\\
    & = \frac{\partial_{\alpha}\varphi\left(\bm{0}_{\mathcal{A}}\right)}{\varphi\left(\bm{0}_{\mathcal{A}}\right)}\nonumber\\
    & = \partial_{\alpha}\psi\left(\bm{0}\right),
\end{align}
and the identity is verified. Assume the identity verified up to degree $d$ inclusive, and consider an order $(d + 1)$ derivative of the log-generating function:
\begin{align}
    \partial_{\alpha_1, \ldots, \alpha_d, \alpha_{d + 1}}\psi\left(\bm{\chi}\right) & = \frac{\partial}{\partial\chi_{\alpha_{d + 1}}}\sum_{\Pi\mathrm{\,partition\,of\,}[d]}(-1)^{\left|\Pi\right| - 1}\left(\left|\Pi\right| - 1\right)!\prod_{P \in \Pi}\frac{\partial_{\bm{\alpha}_P}\varphi\left(\bm{\chi}\right)}{\varphi\left(\bm{\chi}\right)}\nonumber\\
    & = \sum_{\Pi\mathrm{\,partition\,of\,}[d]}(-1)^{\left|\Pi\right| - 1}\left(\left|\Pi\right| - 1\right)!\sum_{P \in \Pi}\left(\frac{\partial_{\bm{\alpha}_{P \sqcup \{d + 1\}}}\varphi\left(\bm{\chi}\right)}{\varphi\left(\bm{\chi}\right)^{|P|}} - \left|P\right|\frac{\partial_{\bm{\alpha}_P}\varphi\left(\bm{\chi}\right)\partial_{\alpha_{d + 1}}\varphi\left(\bm{\chi}\right)}{\varphi\left(\bm{\alpha}\right)^{2}}\right)\nonumber\\
    & \hspace*{180px} \times \prod_{Q \in \Pi,\,Q \neq P}\frac{\partial_{\bm{\alpha}_Q}\varphi\left(\bm{\chi}\right)}{\varphi\left(\bm{\chi}\right)^{|Q|}}.
\end{align}
\end{proof}
\end{proposition}

\subsection{Calculus}

\subsubsection{Complex analysis}

\begin{lemma}[Cauchy estimate on derivatives of analytic function]
\label{si:lemma:cauchy_estimate_analytic_function_derivatives}
Let $f\left(z\right)$ be analytic on an open set of $\mathbb{C}$ containing the closed disk of radius $R$. Then, for any differentiation order $d$ and any small radius $r$ satisfying
\begin{align}
    R \geq 2r,
\end{align}
the following uniform bound holds on the derivative over the disk of radius $r$:
\begin{align}
    \sup_{|z| \leq r}\left|f^{(d)}(z)\right| & \leq \frac{2^dd!}{R^d}\sup_{|z| \leq R}\left|f\left(z\right)\right|.
\end{align}
\begin{proof}
Let $|z| \leq r$. By Cauchy's formula for derivatives, applied to the positively-oriented circular contour $\mathcal{C}^+_R$ of radius $R$ and centered at the origin:
\begin{align}
    f^{(d)}\left(z\right) & = d!\oint_{\mathcal{C}^+_R}\!\frac{\mathrm{d}w}{2\pi i}\,\frac{f(w)}{\left(w - z\right)^{d + 1}}.
\end{align}
Cauchy's theorem holds since by assumption, $f$ is analytic on an open set containing the closed interior delimited by the integration contour. By the triangular inequality,
\begin{align}
    \left|f^{(d)}\left(z\right)\right| & \leq \frac{d!}{2\pi}\int_{\mathcal{C}^+_R}\!\left|\mathrm{d}w\right|\,\frac{\left|f\left(w\right)\right|}{\left|w - z\right|^{d + 1}}.
\end{align}
On the integration contour,
\begin{align}
    \left|w - z\right| & \geq |w| - |z| = R - \left|z\right| \geq R - r \geq R - \frac{R}{2} \geq \frac{R}{2},
\end{align}
whence
\begin{align}
    \left|f^{(d)}\left(z\right)\right| & \leq \frac{d!}{2\pi}\int_{\mathcal{C}^+_R}\left|\mathrm{d}w\right|\,\frac{\left|f\left(w\right)\right|}{\left(R/2\right)^{d + 1}}\nonumber\\
    & \leq \frac{2^{d + 1}d!}{R^{d + 1}}\sup_{|w| \leq R}\left|f\left(w\right)\right|.
\end{align}
\end{proof}
\end{lemma}

\subsubsection{Gaussian calculus}

\begin{lemma}[Bounding Gaussian integral of absolute value of Hermite polynomials]
\label{si:lemma:gaussian_integral_abs_hermite_polynomial}
For any $\sigma > 0$ and any Hermite polynomial $\He_d$,
\begin{align}
    \int_{\mathbb{R}}\!\mathrm{d}x\,\exp\left(-\frac{x^2}{2\sigma^2}\right)\left|\He_d\left(x\right)\right| & \leq 2^{(d + 1)/2}\Gamma\left(\frac{d + 1}{2}\right)\sigma\left(1 + \sigma^2\right)^{d/2}.
\end{align}
\begin{proof}
Recalling explicit expression of Hermite polynomials:
\begin{align}
    \He_d\left(x\right) & := \sum_{m \geq 0}\frac{(-1)^m}{m!\left(d - 2m\right)!}\frac{x^{d - 2m}}{2^m},
\end{align}
and their exponential generating function
\begin{align}
    \sum_{d \geq 0}\He_d\left(x\right)\frac{t^d}{d!} & = \exp\left(xt - \frac{t^2}{2}\right),
\end{align}
we introduced the unsigned Hermite polynomials
\begin{align}
    \He_d^+\left(x\right) & := \sum_{m \geq 0}\frac{1}{m!(d - 2m)!}\frac{x^{d - 2m}}{2^m},
\end{align}
with corresponding exponential generating function
\begin{align}
    \sum_{d \geq 0}\He^+_d\left(x\right)\frac{t^d}{d!} & = \exp\left(xt + \frac{t^2}{2}\right).
\end{align}
Hermite polynomials and unsigned Hermite polynomials satisfy inequality:
\begin{align}
    \left|\He_d\left(z\right)\right| & \leq \He^+_d\left(|z|\right), \qquad \forall z \in \mathbb{C}.
\end{align}
The following representations of standard and unsigned Hermite polynomials can be deduced from their exponential moment-generating functions:
\begin{align}
    \He_d \left(x\right) & = \mathbb{E}_{Y \sim \mathcal{N}(0, 1)}\left[\left(x + iY\right)^d\right],\\
    \He_d^+\left(x\right) & = \mathbb{E}_{Y \sim \mathcal{N}(0, 1)}\left[\left(x + Y\right)^d\right].
\end{align}
Besides, $\He_d^+$ has same parity as $\He_d$. It follows:
\begin{align}
    \frac{1}{\sqrt{2\pi\sigma^2}}\int_{\mathbb{R}}\!\mathrm{d}x\,\exp\left(-\frac{x^2}{2\sigma^2}\right)\left|\He_d\left(x\right)\right| & \leq \frac{1}{\sqrt{2\pi\sigma^2}}\int_{\mathbb{R}}\!\mathrm{d}x\,\exp\left(-\frac{x^2}{2\sigma^2}\right)\He_d^+\left(|x|\right)\nonumber\\
    & = \frac{2}{\sqrt{2\pi\sigma^2}}\int_0^{+\infty}\!\mathrm{d}x\,\exp\left(-\frac{x^2}{2\sigma^2}\right)\He_d^+\left(x\right)\nonumber\\
    & = \frac{2}{\sqrt{2\pi\sigma^2}}\int_0^{+\infty}\!\mathrm{d}x\,\exp\left(-\frac{x^2}{2\sigma^2}\right)\mathbb{E}_{Y \sim \mathcal{N}(0, 1)}\left[\left(x + Y\right)^d\right]\nonumber\\
    & = 2\mathbb{E}_{X \sim \mathcal{N}(0, \sigma^2), Y \sim \mathcal{N}(0, 1)}\left[\bm{1}_{X \geq 0}\left(X + Y\right)^d\right]\nonumber\\
    & \leq \mathbb{E}_{X \sim \mathcal{N}(0, \sigma^2), Y \sim \mathcal{N}(0, 1)}\left[\left|X + Y\right|^d\right]\nonumber\\
    & = \mathbb{E}_{Z \sim \mathcal{N}(0, 1 + \sigma^2)}\left[|Z|^d\right]\nonumber\\
    & = \frac{1}{\sqrt{2\pi\left(1 + \sigma^2\right)}}\int_{\mathbb{R}}\!\mathrm{d}z\,\exp\left(-\frac{z^2}{2\left(1 + \sigma^2\right)}\right)|z|^d\nonumber\\
    & = \frac{2}{\sqrt{2\pi\left(1 + \sigma^2\right)}}\int_0^{+\infty}\!\mathrm{d}z\,\exp\left(-\frac{z^2}{2\left(1 + \sigma^2\right)}\right)z^d\nonumber\\
    & = \sqrt{\frac{2}{\pi}}\left(1 + \sigma^2\right)^{d/2}\int_0^{+\infty}\!\mathrm{d}z\,\exp\left(-\frac{z^2}{2}\right)z^d\nonumber\\
    & = \frac{2^{d/2}}{\sqrt{\pi}}\left(1 + \sigma^2\right)^{d/2}\Gamma\left(\frac{d + 1}{2}\right).
\end{align}
\end{proof}
\end{lemma}

The next two results specify criteria for performing Gaussian integration with a complex covariance matrix. The following result first gives a criterion for existence of a complex covariance, based on the real part of the candidate inverse covariance:

\begin{lemma}[Existence of inverse from positivity of real part]
\label{si:lemma:inverse_existence_positive_real_part}
Let $\bm{A} \in \mathbb{C}^{n \times n}$ a complex-valued symmetric matrix. Then, if the real part of $\bm{A}$ is positive, $\bm{A}$ is invertible.
\begin{proof}
Write $\bm{A} = \bm{P} + i\bm{Q}$, with $\bm{P}, \bm{Q} \in \mathbb{R}^{n \times n}$. We look for an inverse of $\bm{A}$ in the form $\bm{B} = \bm{X} + i\bm{Y}$, with $\bm{X}, \bm{Y} \in \mathbb{R}^{n \times n}$. Identifying real and imaginary parts, $\bm{A}\bm{B} = \bm{I}$ is equivalent to:
\begin{align}
    \bm{P}\bm{X} - \bm{Q}\bm{Y} & = \bm{I},\\
    \bm{P}\bm{Y} + \bm{Q}\bm{X} & = \bm{0}.
\end{align}
Since by assumption $\bm{P} = \Re \bm{A} \succ 0$, the second equation solves to $\bm{Y} = -\bm{P}^{-1}\bm{Q}\bm{X}$. Plugging this into the first equation, it remains to solve $\left(\bm{P} + \bm{Q}\bm{P}^{-1}\bm{Q}\right)\bm{X} = \bm{I}$. Since $\bm{P} \succ 0$ and $\bm{Q}$ is symmetric, $\bm{P} + \bm{Q}\bm{P}^{-1}\bm{Q}$, is positive, hence invertible, and $\bm{X} = \left(\bm{P} + \bm{Q}\bm{P}^{-1}\bm{Q}\right)^{-1}$ solves the inverse equation.
\end{proof}
\end{lemma}

\begin{proposition}[Criterion for Gaussian integral existence and Wick formula]
\label{si:prop:complex_gaussian_integral}
Let $d \geq 1$ denote the dimension of a Gaussian variable. Then, for all complex symmetric matrix $\bm{A} \in \mathbb{C}^{d \times d}$ of positive real part, $\bm{\Sigma} := \bm{A}^{-1}$ exists and the Gaussian integral given by complex covariance $\bm{\Sigma}$ converges. Furthermore, Wick's formula holds for Gaussian moments; specifically, for any moment order $k \geq 0$ and variable indices $\alpha_1, \ldots, \alpha_k \in [d]$,
\begin{align}
    \int_{\mathbb{R}^d}\!\mathrm{d}\bm{x}\,\exp\left(-\frac{1}{2}\bm{x}^T\bm{A}\bm{x}\right)\prod_{1 \leq j \leq k}x_{\alpha_j} & = (2\pi)^{d/2}\det(\bm{A})^{-1/2}\sum_{\mathcal{M}\mathrm{\,matching\,of\,}[k]}\prod_{\{u, v\} \in \mathcal{M}}\Sigma_{\alpha_u, \alpha_v}.
\end{align}
\begin{proof}
Consider the open, convex (hence, simply connected) set of complex symmetric matrices
\begin{align}
    \mathcal{D} & = \left\{\bm{A} \in \mathbb{C}^{d \times d}\,:\,\Re\bm{Z} \succ \bm{0}_{d \times d}\right\}.
\end{align}
We show function
\begin{align}
    \varphi\left(\bm{A}\right) & := \int_{\mathbb{R}^{d}}\!\mathrm{d}\bm{x}\,\exp\left(-\frac{1}{2}\bm{x}^T\bm{A}\bm{x}\right)\prod_{1 \leq j \leq k}x_{\alpha_j}
\end{align}
is holomorphic over this domain. Indeed consider a compact subset $\mathcal{C}$ of $\mathcal{D}$. Then, there exists $c > 0$ (depending on $\mathcal{C}$) such that for all $\bm{A} \in \mathcal{C}$, $\Re\bm{A} \succeq c\bm{I}_d$. This in turn follows from continuity of the min-eigenvalue as a function of the matrix, positivity of the min-eigenvalue over $\mathcal{D}$, and the fact continuous functions attain their bounds on compacts. Consequently, the exponential in the integrand is uniformly bounded by an integrable function over compact $\mathcal{C}$
\begin{align}
    \left|\exp\left(-\frac{1}{2}\bm{x}^T\bm{A}\bm{x}\right)\right| & \leq \exp\left(-\frac{c}{2}\left\lVert \bm{x} \right\rVert_2^2\right), \qquad \forall \bm{A} \in \mathcal{C},
\end{align}
and holomorphy over $\mathcal{C}$ then follows from differentiation under the integral sign. Since this holds for any compact subset $\mathcal{C}$, $\varphi$ is holomorphic over $\mathcal{D}$.

Next, we observe that for $\bm{A} \in \mathcal{D} \cap \mathbb{R}^{d \times d}$, by the standard Gaussian integration formula under a real covariance,
\begin{align}
    \varphi\left(\bm{A}\right) & = (2\pi)^{d/2}\mathrm{det}(\bm{A})^{-1/2}\sum_{\mathcal{M}\mathrm{\,matching\,of\,}[k]}\prod_{\{u, v\} \in \mathcal{M}}\left[\bm{A}^{-1}\right]_{\alpha_u, \alpha_v},
\end{align}
where existence of inverse $\bm{\Sigma} := \bm{A}^{-1}$ is guaranteed by Lemma~\ref{si:lemma:inverse_existence_positive_real_part}. The right-hand side extends to a holomorphic function of $\bm{A}$ over $\mathcal{D}$, as a rational function of the entries of $\bm{A}$. By uniqueness of analytic continuation, the above equality must then hold for all $\bm{A} \in \mathcal{D}$.
\end{proof}
\end{proposition}

\subsubsection{Integral bounds}

\begin{lemma}[Bound on $\Gamma$ integral tail]
\label{si:lemma:bound_gamma_integral_tail}
Given a real number $\alpha > -1$ and $R \geq \max\left\{0, 2\alpha\right\}$,  the following bound holds on the tail of integral defining $\Gamma\left(\alpha\right)$:
\begin{align}
    \left|\int_R^{+\infty}\!\mathrm{d}x\,x^{\alpha}e^{-x}\right| & \leq 2R^{\alpha}e^{-R}.
\end{align}
\begin{proof}
The integrand is log-concave:
\begin{align}
    x^{\alpha}e^{-x} & = \exp\left(\varphi\left(x\right)\right),
\end{align}
with
\begin{align}
    \varphi\left(x\right) := \alpha \log x - x, && \varphi'\left(x\right) = \frac{\alpha}{x} - 1, && \varphi''\left(x\right) = -\frac{\alpha}{x^2} \leq 0.
\end{align}
Since $R \geq \max\left(0, 2\alpha\right)$, $\varphi'\left(R\right) \leq -1/2$, and by concavity, for all $x \geq R$,
\begin{align}
    \varphi\left(x\right) & \leq \varphi\left(R\right) + \varphi'\left(R\right)(x - R)\nonumber\\
    & \leq \varphi\left(R\right) - \frac{1}{2}\left(x - R\right).
\end{align}
Exponentiating this bound,
\begin{align}
    x^{\alpha}e^{-x} & \leq R^{\alpha}e^{-R}e^{-(x - R)/2}, \qquad \forall x \geq R.
\end{align}
Integrating the above over $x \in [R, +\infty[$, using
\begin{align}
    \int_{R}^{+\infty}e^{-(x - R)/2} & = 2,
\end{align}
yields the claimed bound
\end{proof}
\end{lemma}

\begin{lemma}[Bound on Gaussian-polynomial integral]
\label{si:lemma:gaussian_polynomial_integral_bound}
For all dimension $d \geq 1$, $\kappa > 0$ and real $\alpha > -d$, the following $d$-dimensional integral identity holds:
\begin{align}
    \left|\int_{\mathbb{R}^d}\!\mathrm{d}\bm{x}\,\left\lVert \bm{x} \right\rVert_2^{\alpha}\exp\left(-\kappa \left\lVert \bm{x} \right\rVert_2^2\right)\right| & \leq \frac{K_{d, \alpha}}{\kappa^{d/2 + \alpha/2}},
\end{align}
for some constant $K_{d, \alpha}$ depending on dimension $d$ and degree $\alpha$ but independent of $\kappa$.
\begin{proof}
Switching to polar coordinates,
\begin{align}
    \int_{\mathbb{R}^d}\!\mathrm{d}\bm{x}\,\left\lVert \bm{x} \right\rVert_2^{\alpha}\exp\left(-\kappa\left\lVert \bm{x} \right\rVert_2^2\right) & = \int_{S^{d - 1}}\mathrm{d}\bm{\Omega}_{d - 1}\int_{\mathbb{R}_+}\!\mathrm{d}r\,r^{d - 1 + \alpha}\exp\left(-\kappa r^2\right)\nonumber\\
    & = \Omega_{d - 1}\int_{\mathbb{R}_+}\!\mathrm{d}r\,r^{d - 1 + \alpha}\exp\left(-\kappa r^2\right),
\end{align}
where we integrated over the $(d - 1)$-dimensional sphere of volume $\Omega_{d - 1}$. Changing variables to $\rho > 0$, where $r := \sqrt{\rho/\kappa}$,
\begin{align}
    \int_{\mathbb{R}_+}\!\mathrm{d}r\,r^{d - 1 + \alpha}\exp\left(-\kappa r^2\right) & = \frac{1}{2}\kappa^{-d/2 - \alpha/2}\int_{\mathbb{R}_+}\!\mathrm{d}\rho\,\rho^{d/2 + \alpha/2 - 1}\exp\left(-\rho\right)\nonumber\\
    & = \frac{1}{2}\kappa^{-d/2 - \alpha/2}\Gamma\left(\frac{d + \alpha}{2}\right).
\end{align}
The result then holds by defining
\begin{align}
    K_{d, \alpha} & := \frac{\Omega_{d - 1}}{2}\Gamma\left(\frac{d + \alpha}{2}\right).
\end{align}
\end{proof}
\end{lemma}

\begin{lemma}[Bound on multidimensional Gaussian-polynomial integral tail]
\label{si:lemma:gaussian_polynomial_integral_tail_bound}
For all dimension $d \geq 1$, Gaussian decay rate $\kappa > 0$ power function degree $\alpha > -d$, and radius cutoff 
\begin{align}
    R & \geq \sqrt{\max\left\{0, d + \alpha - 2\right\}},
\end{align}
the following tail bound holds
\begin{align}
    \left|\int_{\mathbb{R}^d}\!\mathrm{d}\bm{x}\,\bm{1}\left[\left\lVert \bm{x} \right\rVert_2 \geq R\right]\left\lVert \bm{x} \right\rVert_2^{\alpha}\exp\left(-\kappa\left\lVert \bm{x} \right\rVert_2^2\right)\right| & \leq K_{d, \alpha}\frac{R^{d + \alpha - 2}\exp\left(-R^2\right)}{\kappa^{d/2 + \alpha/2}},
\end{align}
with $K_{d, \alpha}$ a constant depending only on dimensional and power function degree.
\begin{proof}
Switching to polar coordinates and changing variables as in the proof of Lemma~\ref{si:lemma:gaussian_polynomial_integral_bound}, the integral can be recast:
\begin{align}
    \int_{\mathbb{R}^d}\!\mathrm{d}\bm{x}\,\bm{1}\left[\left\lVert \bm{x} \right\rVert_2 \geq R\right]\left\lVert \bm{x} \right\rVert_2^{\alpha}\exp\left(-\kappa\left\lVert \bm{x} \right\rVert_2^2\right) & = \frac{\Omega_{d - 1}}{2}\kappa^{-d/2 - \alpha/2}\int_{R^2}^{+\infty}\!\mathrm{d}\rho\,\rho^{d/2 + \alpha/2 - 1}\exp\left(-\rho\right).
\end{align}
The remaining integral can be bounded from Lemma~\ref{si:lemma:bound_gamma_integral_tail}, which applied provided $R^2 \geq \max\left\{0, d + \alpha - 2\right\}$. This yields final bound
\begin{align}
    \left|\int_{\mathbb{R}^d}\!\mathrm{d}\bm{x}\,\bm{1}\left[\left\lVert \bm{x} \right\rVert_2 \geq R\right]\left\lVert \bm{x} \right\rVert_2^{\alpha}\exp\left(-\kappa\left\lVert \bm{x} \right\rVert_2^2\right)\right| & \leq \Omega_{d - 1}\kappa^{-d/2 - \alpha/2}R^{d + \alpha - 2}\exp\left(-R^2\right).
\end{align}
\end{proof}
\end{lemma}

\subsubsection{Miscellaneous}

\begin{lemma}[Bounding variation of product]
\label{si:lemma:bounding_variation_product}
For all complex numbers $x_1, \ldots, x_n \in \mathbb{C}$ and $y_1, \ldots, y_n \in \mathbb{C}$, the difference between the product of the $x_j$ and the product of the $y_j$ is bounded as:
\begin{align}
    \left|\prod_{j \in [n]}x_j - \prod_{j \in [n]}y_j\right| & \leq \sum_{j \in [n]}\left|x_j - y_j\right|\prod_{k \in [n] - \{j\}}\max\left\{|x_k|, |y_k|\right\}.
\end{align}
In particular, is $M$ is a common upper bound for all $x_j, y_j$, then
\begin{align}
    \left|\prod_{j \in [n]}x_j - \prod_{j \in [n]}y_j\right| & \leq M^{n - 1}\sum_{j \in [n]}\left|x_j - y_j\right|
\end{align}
\end{lemma}

\begin{lemma}[Bound on tail of exponential series]
\label{si:lemma:exponential_tail_bound}
For all non-negative $k \geq 0$, we define analytic function
\begin{align}
    \exp_{\geq k}\left(z\right) & := \sum_{m = k}^{+\infty}\frac{z^m}{m!}
\end{align}
as the tail of the exponential series starting with order $k$ term. Then, the following bound holds on this function:
\begin{align}
    \left|\exp_{\geq k}\left(z\right)\right| & \leq \frac{|z|^k}{k!}\exp\left(|z|\right), \qquad \forall z \in \mathbb{C}.
\end{align}
\begin{proof}
Applying the triangular inequality to the Taylor series definition:
\begin{align}
    \left|\exp_{\geq k}\left(z\right)\right| & = \left|\sum_{m \geq k}\frac{z^m}{m!}\right|\nonumber\\
    & \leq \sum_{m \geq k}\frac{|z|^m}{m!}\nonumber\\
    & = \frac{|z|^k}{k!}\sum_{m \geq k}\frac{|z|^{m - k}}{(m - k)!}\frac{(m - k)!k!}{m!}\nonumber\\
    & = \frac{|z|^k}{k!}\sum_{l \geq 0}\frac{|z|^l}{l!}\frac{l!k!}{(l + k)!}\nonumber\\
    & \leq \frac{|z|^k}{k!}\sum_{l \geq 0}\frac{|z|^l}{l!}\nonumber\\
    & \leq \frac{|z|^k}{k!}\exp\left(|z|\right),
\end{align}
where in the second inequality, we used $l!k!/(l + k)! = 1/\binom{l + k}{k} \leq 1$.
\end{proof}
\end{lemma}

\clearpage
\endgroup
\end{document}